\documentclass[11pt]{article}
\makeatletter
\def\input@path{{Paper XA: Foundations of Subexponential Parameterized Algorithms/arXiv version/}}
\makeatother

\usepackage{soul}

\usepackage[letterpaper,margin=1in]{geometry}
\usepackage[T1]{fontenc}
\usepackage{lmodern,microtype,amsmath,amssymb,amsthm,mathtools,aliascnt}
\usepackage[dvipsnames]{xcolor}
\usepackage{enumitem,graphicx,booktabs,tabularx,array,framed}
\setlist[itemize,enumerate]{itemsep=1pt, topsep=4pt, parsep=0pt}

\usepackage{tikz}
\usepackage{todonotes}
\usetikzlibrary{arrows.meta,positioning,calc,fit,backgrounds}
\AtBeginDocument{\DeclareFontShape{T1}{lmr}{bx}{sc}{<->ssub*lmr/m/sc}{}}
\usepackage{xr-hyper}
\usepackage{hyperref}
\usepackage{cleveref}
\usepackage{xcolor}

\usepackage[most]{tcolorbox}

\definecolor{softblue}{RGB}{245,249,255}
\definecolor{algframe}{RGB}{185,202,224}
\definecolor{deepblue}{RGB}{25,55,110}

\definecolor{citationteal}{RGB}{57,112,116}
\hypersetup{colorlinks=true,citecolor=citationteal,linkcolor=black,urlcolor=citationteal,hypertexnames=false,
 pdftitle={If ETH Fails: Parameterized Sparsification and Subexponential Algorithms},
 pdfauthor={}}
\newtheorem{theorem}{Theorem}[section]

\newaliascnt{lemma}{theorem}
\newtheorem{lemma}[lemma]{Lemma}
\aliascntresetthe{lemma}
\newaliascnt{proposition}{theorem}
\newtheorem{proposition}[proposition]{Proposition}
\aliascntresetthe{proposition}
\newaliascnt{corollary}{theorem}
\newtheorem{corollary}[corollary]{Corollary}
\aliascntresetthe{corollary}
\newaliascnt{claim}{theorem}

\aliascntresetthe{claim}
\newaliascnt{observation}{theorem}

\aliascntresetthe{observation}
\theoremstyle{definition}
\newaliascnt{definition}{theorem}
\newtheorem{definition}[definition]{Definition}
\aliascntresetthe{definition}
\newaliascnt{remark}{theorem}

\aliascntresetthe{remark}
\crefname{lemma}{Lemma}{Lemmas}
\crefname{theorem}{Theorem}{Theorems}
\crefname{proposition}{Proposition}{Propositions}
\crefname{corollary}{Corollary}{Corollaries}
\crefname{claim}{Claim}{Claims}
\crefname{observation}{Observation}{Observations}
\crefname{definition}{Definition}{Definitions}
\crefname{remark}{Remark}{Remarks}
\newcommand{\OO}{\mathcal{O}}

\newcommand{\supp}{\operatorname{supp}}
\newcommand{\poly}{\operatorname{poly}}

\setlist{itemsep=3pt,topsep=5pt,leftmargin=2em}
\tikzset{
 proofbox/.style={draw,rounded corners=2pt,align=center,inner sep=7pt,font=\small},
 proofarrow/.style={-{Stealth[length=2mm]},line width=.55pt},
 vertex/.style={circle,draw,inner sep=0pt,minimum size=5.5mm,font=\small},
 prooflabel/.style={font=\small,align=center}}

\usepackage{caption}
\usepackage{etoolbox}
\AtBeginEnvironment{definition}{\color{black}}

\usepackage{needspace,longtable}
\newcolumntype{Y}{>{\raggedright\arraybackslash}X}
\newcolumntype{P}[1]{>{\raggedright\arraybackslash}p{#1}}
\newaliascnt{assumption}{theorem}

\aliascntresetthe{assumption}
\crefname{assumption}{Assumption}{Assumptions}
\usepackage{thmtools,thm-restate}
\newcommand{\cc}{\operatorname{cc}}
\newcommand{\reduce}{\operatorname{reduce}}
\newcommand{\HS}{\mathsf H}

\newcommand{\Var}{\mathsf V}
\newcommand{\Sparse}{\mathsf S}
\newcommand{\Wide}{\mathsf J}
\newcommand{\Rand}{\mathsf R}
\newcommand{\Count}{\mathsf C}

\newcommand{\rate}[1]{2^{\mathcal{O}(#1\sqrt{\eta(#1)}/\lambda(#1)^{1/4})}}

\allowdisplaybreaks[1]
\newenvironment{proofsketch}
  {\begin{proof}[Proof sketch]}
  {\end{proof}}

\definecolor{overviewheading}{RGB}{0,0,0}

\definecolor{XAblue}{RGB}{19,62,153}
\newtcolorbox{xatool}{enhanced,colback=white,coltext=XAblue,colframe=XAblue,boxrule=.6pt,sharp corners,left=8pt,right=8pt,top=6pt,bottom=6pt,before skip=5pt,after skip=10pt}
\hypersetup{pdftitle={After ETH: Foundations of Subexponential Parameterized Algorithms}}

\author{%
Madhumita Kundu\thanks{Ben-Gurion University of the Negev, Be'er Sheva, Israel. Email: \texttt{madhumit@post.bgu.ac.il}, \texttt{meiravze@bgu.ac.il}.}
\and
Fahad Panolan\thanks{School of Computer Science, University of Leeds, Leeds, UK. Email: \texttt{F.Panolan@leeds.ac.uk}.}
\and
Saket Saurabh\thanks{Institute of Mathematical Sciences, HBNI, Chennai and Homi Bhabha National Institute, Mumbai, India. \texttt{saket@imsc.res.in}. The work has been supported by the Anusandhan National Research Foundation (ANRF), Government of India, through the J. C. Bose Grant (ANRF/JBG/2026/000288/MS).}
\and
Jie Xue\thanks{New York University Shanghai, Shanghai, China. Email: \texttt{jiexue@nyu.edu}.}
\and
Meirav Zehavi\footnotemark[2]
}
\date{}

\title{After ETH:\\Foundations of Subexponential Parameterized Algorithms\thanks{This paper is based on the manuscript \emph{Reverse Reductions: From Faster SAT to Subexponential Algorithms}.}}

\input{after-eth-boxes.tex}
\renewtcolorbox{xatool}{after eth outline,colframe=AfterETHHighlightLine}
\tcolorboxenvironment{definition}{after eth outline,colframe=AfterETHDefinitionLine}
\tcolorboxenvironment{assumption}{after eth outline,colframe=AfterETHHypothesisLine}

\begin{document}\pagenumbering{roman}\maketitle
\vspace{-1.7em}
\begingroup\setlength{\leftmargini}{0pt}
\begin{abstract}
The Exponential Time Hypothesis (ETH) has guided the search for tight running-time lower bounds in parameterized complexity. Recent work by OpenAI and Anthropic reports subexponential algorithms for deciding satisfiability and counting satisfying assignments of fixed-width CNF formulas. If these bounds hold, which problems previously thought to require exponential time admit substantially faster algorithms, and which lower bounds survive under other assumptions?

We investigate the algorithmic side of this question under explicit {\sc SAT} and counting assumptions. For several basic problems, including {\sc Vertex Cover}, {\sc $d$-Hitting Set} for fixed $d$, and {\sc $q$-Coloring} for fixed $q$, standard encodings already give algorithms subexponential in the number of vertices or universe elements. Our goal is a running time of $2^{o(k)}|I|^{O(1)}$, where $k$ is the solution size or a structural parameter that can be much smaller.

For {\sc Vertex Cover}, a kernel on at most $2k$ vertices suffices. For other problems, we develop techniques for sparsifying instances while preserving solutions and for encoding small solutions with few Boolean variables. Using these techniques together with counting arguments for connectivity, we obtain subexponential parameterized algorithms for {\sc $d$-Hitting Set}, {\sc Cluster Editing}, and {\sc Max Leaf Spanning Tree}, among other problems. In a companion paper, we extend this approach to give a randomized subexponential parameterized algorithm for {\sc Feedback Vertex Set}.

The transfer has limits. {\sc Connected Vertex Cover} and {\sc Min-Weight 3-SAT} both admit algorithms subexponential in the number of vertices or variables under our assumptions. For either problem, however, a deterministic algorithm with an effective $2^{o(k)}|I|^{O(1)}$ running-time bound in the solution size $k$ would imply $\mathrm{FPT}=\mathrm{W[1]}$.
\end{abstract}

\endgroup

\clearpage\tableofcontents

%{\small\color{red}Red text marks additions and revisions in this version.\par}
%{\small\color{XAblue}Blue text marks additions and substantial revisions to the STOC submission.\par}

\clearpage\pagenumbering{arabic}
% !TeX root = stoc-submission.tex
% Version 2: results-first introduction. Original preserved in stoc-introduction.tex.
\section{Introduction}\label{sec:intro}
The Exponential Time Hypothesis (ETH) asserts that {\sc 3-SAT}
on $n$ variables cannot be solved in time
$2^{o(n)}|F|^{\mathcal O(1)}$, where $|F|$ is the input
length~\cite{IPZ}. It has become a central assumption in the
study of exact exponential-time and parameterized algorithms.
For many fundamental problems, ETH-based lower bounds match
the parameter dependence of the best known algorithms,
providing evidence that this dependence cannot be improved
asymptotically~\cite{book,ETH-survey}.

These lower bounds are obtained through reductions that control the relationship between the number of variables in the satisfiability instance and the parameter of the resulting instance. For example, a polynomial-time reduction from $n$-variable {\sc 3-SAT} to a parameterized problem with $k=\mathcal{O}(n)$ rules out a $2^{o(k)}|I|^{\mathcal{O}(1)}$-time algorithm under ETH. To rule out $2^{o(k\log k)}|I|^{\mathcal{O}(1)}$ time, one instead seeks a reduction with $k\log k=\mathcal{O}(n)$. Such reductions have helped identify the appropriate running-time dependence for many fundamental problems.

The influence of ETH extends beyond ruling out subexponential
algorithms in the input size or solution budget. It also yields
lower bounds for larger forms of parameter dependence.
For example, ETH rules out algorithms with running times
$2^{o(k\log k)}|I|^{\mathcal O(1)}$ for {\sc Chromatic Number}
parameterized by treewidth~\cite{LMS-SlightlySuperexponential},
$2^{o(k^2)}|I|^{\mathcal O(1)}$ for {\sc Independent Set}
parameterized by rank-width~\cite{BKN-Rankwidth}, and even
$2^{2^{o(k)}}|I|^{\mathcal O(1)}$ for {\sc Edge Clique Cover}
parameterized by the number of cliques~\cite{CPP-EdgeCliqueCover}.
Thus, ETH provides a common foundation for understanding
widely different running-time dependencies on a parameter.
Its failure would invite us to revisit these dependencies,
although faster algorithms would still require new
algorithmic arguments.

Recently, OpenAI and Anthropic released manuscripts claiming deterministic subexponential algorithms for {\sc 3-SAT}, and more generally for counting satisfying assignments of fixed-width CNF formulas~\cite{OpenAI-ETH,sat}. These claims motivate a reassessment of the algorithmic landscape built around ETH. If ETH is false, the existing conditional lower-bound theorems remain valid as implications, but ETH no longer supplies a basis for ruling out faster algorithms. Some problems may still require their currently known running times for reasons captured by other assumptions. Others may admit substantial improvements. We formulate our results using explicit algorithmic premises, so that their content does not depend on the status of the claimed refutations.

There are several ways to investigate this possibility. One can seek faster algorithms directly, without using a satisfiability algorithm. Alternatively, one can ask whether improvements for {\sc $d$-SAT}, for fixed $d$, can themselves be used to obtain faster algorithms for other problems. We pursue the latter direction:
\begin{quote}
\emph{If {\sc $d$-SAT} admits faster algorithms for every fixed $d$, which parameterized and exact problems inherit these improvements, and how much of the improvement can be preserved?}
\end{quote}
Our main conceptual contribution is to develop reductions in the reverse direction. Reductions from satisfiability have long explained why many parameterized problems resist faster algorithms. We show how reductions back to {\sc $d$-SAT}, for fixed $d$, with careful control of the encoding size and the number of queries, can turn improvements for satisfiability into faster algorithms for these problems.
\begin{tcolorbox}[after eth outline,colframe=AfterETHHighlightLine]
\centering
\textbf{From lower bounds to algorithms through reverse reductions.}\par\smallskip
Reduce the target problem back to {\sc $d$-SAT}, for fixed $d$, while controlling the size and number of queries in terms of its parameter, to transfer improvements in satisfiability algorithms.
\end{tcolorbox}
Some of our results require counting satisfying assignments of $d$-SAT formulas, extending this principle beyond decision {\sc $d$-SAT}. 
%The size requirement is essential. 
A useful reduction must control the number of variables and clauses in each query, the number of queries, and the work needed to construct them. We achieve this through sparsification, compact representations of selected objects, summaries of component boundaries, and encodings of global constraints. The resulting algorithms give conditional asymptotic improvements for basic problems including {\sc Vertex Cover}, {\sc $d$-Hitting Set}, {\sc Feedback Vertex Set}, and several coloring, covering, connectivity, and above-guarantee optimization problems. Some results use only subexponential decision {\sc 3-SAT}; others need specified quantitative bounds or exact counting. We identify the premise required by each result.

\subsection{Our Questions}
\label{sec:intro-questions}
A first goal in exact algorithms is to obtain a running time
subexponential in a natural size measure, such as the number
of vertices of a graph or the number of variables of a formula.
Under the Subexponential {\sc $d$-SAT} Assumption, standard
encodings already give $2^{o(n)}|I|^{\mathcal O(1)}$-time
algorithms for several graph problems, including
{\sc Vertex Cover}, {\sc Independent Set}, and
{\sc $q$-Coloring} for every fixed $q$.
Here $n$ is the number of vertices. These encodings use
$\mathcal O(n)$ variables and fixed clause width, so the
fixed-width consequence of the assumption applies directly
(Proposition~\ref{prop:fixedwidth}).

Our main goal is to obtain subexponential algorithms for
parameterized problems, where the parameter measures the
size of a sought solution or the distance of the input from
a simpler class. Such a parameter can be much smaller than
the input size. We therefore seek running times of the form
$2^{o(k)}|I|^{\mathcal O(1)}$, where $k$ is the parameter.
%An algorithm that is subexponential in the number of verticesneed not satisfy this stronger requirement: a smallsolution may occur in a large graph. 
The challenge is to
exploit the parameter so that the size and number of SAT
queries depend sufficiently mildly on $k$. This is the
central algorithmic question of our paper.
{\sc Vertex Cover} provides a simple starting point.
The Nemhauser--Trotter reduction produces an equivalent
instance with at most $2k$ vertices, where $k$ is the requested
cover size~\cite{STOC-NemhauserTrotter1975,book}.
Combining this kernel with the SAT encoding gives a
deterministic $2^{o(k)}|I|^{\mathcal O(1)}$-time algorithm.
This example provides a benchmark for transferring
improvements between satisfiability and parameterized
problems. In one direction, the kernel and encoding turn
a subexponential algorithm for {\sc 3-SAT} into one for
{\sc Vertex Cover}. In the other direction, the standard
reduction from sparse {\sc 3-SAT} to {\sc Vertex Cover},
together with the sparsification lemma, gives the converse
implication~\cite{IPZ,ETH-survey}.
Thus, {\sc 3-SAT} admits a deterministic algorithm
subexponential in its number of variables if and only if
{\sc Vertex Cover} admits a deterministic algorithm
subexponential in its solution budget.

For other parameterized problems, we ask two questions.
\begin{enumerate}
\item \textbf{Qualitative.}
Does a subexponential algorithm for {\sc $3$-SAT}, imply a
$2^{o(k)}|I|^{\mathcal O(1)}$-time algorithm for the problem
parameterized by $k$?

\item \textbf{Quantitative.}
Given a specific running-time bound for
$d$-{\sc SAT} for a fixed $d$, how much of that improvement can we preserve
in the dependence on $k$?
For example, can a bound of
$2^{\mathcal O_d(n\log\log n/\sqrt{\log n})}|F|^{\mathcal O(1)}$
be transferred to
$2^{\mathcal O(k\log\log k/\sqrt{\log k})}|I|^{\mathcal O(1)}$?
\end{enumerate}
For {\sc Vertex Cover}, the linear bound on the number of
SAT variables gives an affirmative answer to both questions.
We investigate how far these conclusions extend to problems
without such a direct encoding. We first ask whether a subexponential algorithm for
{\sc $3$-SAT} suffices; we then ask how closely the resulting dependence on $k$ can match the dependence on the number
of variables in the assumed  $d$-SAT algorithm.

\subsection{Our Results and Methods}
\label{sec:intro-results}
\label{sec:intro-improvement}
Our results use the following algorithmic assumptions. The box
summarizes the running-time bounds for fixed clause width;
Section~\ref{sec:assumptions} gives the precise statements.

\begin{tcolorbox}[after eth outline,colframe=AfterETHHypothesisLine]
{\small
\textbf{SAT assumptions at a glance.}\par\smallskip
\begingroup
\setlength{\tabcolsep}{3pt}
\renewcommand{\arraystretch}{1.5}
\begin{tabular}{@{}p{.53\linewidth}p{.43\linewidth}@{}}
\textbf{Assumption} & \textbf{Exponential factor}\\
Subexponential {\sc 3-SAT}~(\ref{ass:Q})
  & $2^{o(N)}$\\
Quantitative $d$-{\sc SAT}~(\ref{ass:D})
  & $2^{\mathcal O_d(N\log\log N/\sqrt{\log N})}$\\
Clause-Based $d$-{\sc SAT}~(\ref{ass:D3M})
  & $2^{\mathcal O_d(M/\sqrt{\log M})}$\\
Counting $d$-{\sc SAT}~(\ref{ass:C0})
  & $2^{\mathcal O_d(N(\log\log N)^2/\sqrt{\log N})}$
\end{tabular}
\endgroup
\par\smallskip
Here $N$ is the number of variables and $M$ the number of distinct
clauses. Every bound includes a polynomial factor in the input
length; all algorithms are deterministic. The quantitative decision
row displays its variable-based bound. For counting, the output is
the exact number of satisfying assignments, and $N$ includes all
listed variables, even unused ones. Logarithms are binary; the
displayed rates concern sufficiently large inputs.
}
\end{tcolorbox}

\paragraph{Vertex Cover and $d$-Hitting Set.}
The direct transfer for {\sc Vertex Cover} relies on its
linear-size vertex kernel. For {\sc $d$-Hitting Set}, with
fixed $d\ge3$, the known element kernels do not provide an
$\mathcal O(k)$-element universe, so using one SAT variable
per element does not give the same bound. Nevertheless,
we obtain the following results.

\begin{theorem}\label{thm:intro-vc-hs}
Under the Subexponential {\sc 3-SAT} Assumption,
{\sc Vertex Cover} and, for every fixed $d\ge2$,
{\sc $d$-Hitting Set} admit deterministic
$2^{o(k)}|I|^{\mathcal O(1)}$-time algorithms, parameterized
by the solution budget $k$.
Under the Quantitative $d$-{\sc SAT} Assumption:
\begin{itemize}
\item {\sc Vertex Cover} admits a deterministic algorithm
with running time
$2^{\mathcal O(k\log\log k/\sqrt{\log k})}
 |I|^{\mathcal O(1)}$.

\item For every fixed $d\ge2$, {\sc $d$-Hitting Set} admits
both deterministic and (simpler) randomized algorithms with running
time
$2^{\mathcal O_d(k(\log\log k)^2/\sqrt{\log k})}
 |I|^{\mathcal O(1)}$.
\end{itemize}
The randomized algorithm has no false positives and
succeeds with probability at least $2/3$ on a YES-instance.
\end{theorem}

Even the recent randomized element kernel of Sheng and
Xiao~\cite{S4-ShengXiao}, with
$\mathcal O(k\log^3 k)$ elements, does not suffice for
the direct transfer. One variable per element would already
give too many variables for our SAT bound to yield
subexponential time in $k$. Moreover, the kernel can increase
the solution budget, which also matters when encoding the
selected elements compactly.

We instead begin with sparsification. Adapting the positive
sparsification theorem of Lokshtanov, Saurabh, and
Xue~\cite{hs}, we produce at most $2^{\delta k}$ families
while keeping the budget $k$ unchanged. For every fixed
admissible $\delta>0$, each surviving family has
$\mathcal O_{d,\delta}(k)$ elements and sets.
A direct SAT encoding therefore uses
$\mathcal O_{d,\delta}(k)$ variables. Under the
Subexponential {\sc 3-SAT} Assumption, this gives running
time $2^{\delta k+o(k)}|I|^{\mathcal O(1)}$.
Combining these algorithms over progressively smaller
values of $\delta$ gives a single subexponential algorithm.
This answers the qualitative question
(Theorem~\ref{thm:hs-subexponential}).

To approach the quantitative SAT bound, we need a shorter
description of a solution. After polynomial kernelization,
we choose the sparsification parameter so that each surviving
family has $k(\log k)^{\mathcal O_d(1)}$ relevant elements,
while its budget remains $k$. Candidate elements are distributed
among buckets, each with a short local list.
Each bucket stores at most one selected element, represented
by an activation bit and a binary address specifying its
position in the list. This compact representation is inspired
by the element-kernel construction of Sheng and
Xiao~\cite{S4-ShengXiao}.
The placement uses the two-choice idea of cuckoo
hashing~\cite{HS-PaghRodler2004}: each element has two possible
buckets, and the SAT formula chooses where to store it.
If two selected elements share one possible bucket, their
other choices may allow them to be stored separately.
With $\mathcal O(k)$ buckets, a fixed solution can be placed
in distinct allowed buckets with constant probability.
The resulting SAT formula uses only
$\mathcal O_d(k\log\log k)$ variables and has clause width
at most $2d$. An explicit family of bucket assignments
gives the same bound deterministically.
Thus, the {\sc $d$-Hitting Set} exponent differs from the
variable-based SAT exponent, with $n$ replaced by $k$,
by only one additional factor of $\log\log k$.
Sections~\ref{sec:vertex-cover} and~\ref{sec:constraints}
give the algorithms and proofs.

\smallskip\noindent\textcolor{overviewheading}{\emph{Applications to vertex deletion problems.}}
The {\sc $d$-Hitting Set} algorithms apply directly to vertex deletion into
any graph class characterized by a fixed finite family $\mathcal H$
of forbidden induced subgraphs. Let $d$ be the maximum number of
vertices in a member of $\mathcal H$. Use $V(G)$ as the universe
and, for every induced copy of a graph in $\mathcal H$, include its
vertex set in the {\sc $d$-Hitting Set} instance. A set of at most $k$ vertices
hits all these sets exactly when deleting it leaves an
$\mathcal H$-free graph. Since $\mathcal H$ is fixed, the reduction
takes polynomial time and preserves the budget $k$.
Thus these deletion problems inherit both the qualitative and
quantitative {\sc $d$-Hitting Set} bounds, with constants depending on~$\mathcal H$.
For {\sc Cluster Vertex Deletion}, the only forbidden induced
subgraph is the three-vertex path, so the reduction gives
{\sc 3-Hitting Set}. For tournaments, hitting every directed
triangle is equivalent to deleting a feedback vertex set,
giving the same bounds for {\sc Tournament Feedback Vertex Set}.
%The Subexponential {\sc 3-SAT} Assumption also gives adeterministic $2^{o(k)}|I|^{\mathcal O(1)}$-time algorithmfor {\sc Split Vertex Deletion}, parameterized by thedeletion budget (Section~\ref{sec:vertex-cover}).
Similar conclusions can be drawn for {\sc Split Vertex Deletion},
for which we obtain both qualitative and quantitative bounds (Section~\ref{sec:vertex-cover}).

\paragraph{{\sc Cluster Editing}.}
Given a graph $G$ and an integer $k\ge 0$, we seek to obtain a disjoint union of cliques by inserting or deleting at most $k$ edges. A graph is a \emph{cluster graph} if and only if it has no induced three-vertex path $P_3$. Every solution must edit at least one of the three vertex pairs of each induced $P_3$ in $G$. Hitting all these paths is insufficient because an edit can create a new induced $P_3$.
We show that each edit in a minimum solution is the only edited pair in some induced $P_3$ of $G$. Thus, the edited pairs form an inclusion-minimal hitting set of the triples of pairs corresponding to the induced $P_3$'s in $G$. We apply the solution-preserving sparsification theorem for {\sc $3$-Hitting Set} to obtain a list of candidate sets of vertex pairs. If $G$ admits a solution of size at most $k$, some candidate set contains all edits of a minimum solution. For each candidate set, we construct a $3$-CNF formula that selects at most $k$ pairs to edit and checks that no triple of vertices induces a $P_3$ in the resulting graph.

\begin{theorem}\label{xa:intro:cluster-editing}
Under the Quantitative $d$-{\sc SAT} Assumption, {\sc Cluster Editing} admits a deterministic algorithm that finds a solution of size at most $k$ or correctly reports that none exists, in time
\[
  2^{\mathcal O\!\left(k(\log\log(k+4))^{1/9}/(\log(k+2))^{1/18}\right)}
  |I|^{\mathcal O(1)}.
\]
\end{theorem}
%\todo[inline,color=red!15]{Add a citation to the recent arXiv paper on {\sc Cluster Editing}.}
Independently of our work, Firbas and Sorge~\cite{FirbasSorge26} also obtained a subexponential parameterized algorithm for {\sc Cluster Editing}.

\paragraph{Connected Dominating Set and Max Leaf Spanning Tree.}
Our next application is {\sc Max Leaf Spanning Tree},
parameterized by the requested number $k$ of leaves.
This problem has a kernel with $\mathcal O(k)$
vertices~\cite{Jansen2012}. For a connected graph on
$n\ge3$ vertices, a spanning tree with at least $k$ leaves
exists exactly when there is a connected dominating set
of size at most $n-k$. Thus, an algorithm for
{\sc Connected Dominating Set} that is subexponential
in the number of vertices gives a subexponential
parameterized algorithm for {\sc Max Leaf Spanning Tree}.

The difficulty is to express domination and connectivity
using few variables and bounded-width clauses.
A direct domination constraint may involve an entire
neighbourhood, while connectivity is a global condition.
We address both through counting.

\begin{theorem}\label{thm:intro-cds-maxleaf}
Under the Counting $d$-{\sc SAT} Assumption, there are
randomized algorithms with the following running times.
\begin{itemize}
\item {\sc Connected Dominating Set} on an $n$-vertex
graph can be solved in
$2^{\mathcal O(n(\log\log n)^3/\sqrt{\log n})}$ time.

\item {\sc Max Leaf Spanning Tree}, parameterized by the
requested number $k$ of leaves, can be solved in time
$2^{\mathcal O(k(\log\log k)^3/\sqrt{\log k})}\allowbreak
 |I|^{\mathcal O(1)}$.
\end{itemize}
The algorithms have no false positives and succeed with
probability at least $2/3$ on YES-instances.
\end{theorem}

We call our approach \emph{Small-Weight Cut\&Count}.
Following the cancellation principle of
Cut\&Count~\cite{B-cutcount}, we construct a formula in
which every selected vertex set that is disconnected or fails
to dominate the graph contributes an even number of
satisfying assignments, while every connected dominating
set contributes one. Fix a root that must be selected.
Give each selected component two possible colours, fixing
the root component's colour. Also give every undominated
vertex a free auxiliary bit. A disconnected selection
has a nonroot component whose two colour choices make
its contribution even; a nondominating selection has
a free bit with the same effect. These conditions can
be expressed with $\mathcal O(n)$ variables and clauses
of width at most four.

Taking the count modulo two removes invalid selections,
but an even number of valid solutions can still cancel.
Random isolation weights overcome this difficulty:
if one valid solution is uniquely minimum-weight,
its weight class has odd count~\cite{B-isolation}.
The weight range matters because checking the total
weight also requires auxiliary variables. A range of
order $n$ would give constant isolation probability,
but our encoding would then use
$\mathcal O(n\log n)$ variables.
Instead, we use weights from a range of size
$\mathcal O(\log n)$. This keeps the formula size at
$\mathcal O(n\log\log n)$ variables. The isolation
probability is smaller, but
$2^{\mathcal O(n/\log n)}$ independent trials suffice.
The cost of these repetitions is absorbed by the
counting-SAT running time, giving the first bound.
Applying this algorithm to the linear-vertex kernel
gives the second. Towards encoding the domination constraint, we use the covering identity of Nederlof and
van Rooij~\cite{NR10}. 
Section~\ref{sec:connectivity}
contains the full arguments.

%{\color{red}\hypersetup{linkcolor=red}

%\and leaves.}

\paragraph{Problems related to directed connectivity.}
We next consider three fundamental problems on directed graphs.
In {\sc Directed Steiner Tree}, given a digraph $D$, a root
$r$, and a set of terminals $R$, the goal is to find a
minimum-size out-tree rooted at $r$ that contains all the
terminals. In {\sc Strongly Connected Steiner Subgraph},
we seek a minimum-size vertex set $S$ containing all the
terminals such that $D[S]$ is strongly connected.
In {\sc Maximum Leaf Out-Branching}, the goal is to find
a spanning out-tree of $D$ with the maximum number of leaves.

The common feature of these problems is that directed
reachability can be certified using out-trees.
However, encoding the choice of the edges of such a tree
directly may require too many Boolean variables,
particularly when the input digraph is dense.
To overcome this difficulty, we construct a small family
of sparse spanning subdigraphs of $D$ that collectively
preserve the existence of such trees on every subset
of vertices. More precisely, for every set
$S\subseteq V(D)$ containing $r$ such that $D[S]$
has an out-branching rooted at $r$, there is a member
$H$ of the family such that $H[S]$ also has an
out-branching rooted at $r$.
For strong connectivity, we use the fact that a digraph
is strongly connected if and only if it contains both
an in-branching and an out-branching rooted at the
same vertex.
This sparsification allows us to encode the relevant
connectivity requirements using fewer Boolean variables.
By balancing the number of sparse subdigraphs against
the cost of solving the resulting counting instances,
we obtain the following results.

%Let $D$ be a digraph with root $r$. We construct a family of sparsespanning subdigraphs that preserves reachability on selected vertex sets.If $r\in S$ and every vertex of $S$ is reachable from $r$ in $D[S]$,then the same holds in $H[S]$ for some member $H$ of the family.For strong connectivity, we apply this construction in both orientationsand require the two trees to use the same selected vertices.

\begin{theorem}\label{xa:intro:directed-connectivity-leaves}
Under the Counting $d$-{\sc SAT} Assumption, the following hold.
\begin{enumerate}
\item On an $n$-vertex digraph, {\sc Directed Steiner Tree},
{\sc Strongly Connected Steiner Subgraph}, and
{\sc Maximum Leaf Out-Branching} admit randomized algorithms 
with running
%that
%recover an optimum solution with probability at least $2/3$ whenever
%a feasible solution exists, in 
time
\(
  2^{O(n/(\log n)^{1/4})}.
\) 
\item For {\sc Maximum Leaf Out-Branching}, given a leaf target $k$, 
%and either a prescribed or a free root, 
there is 
a randomized algorithm running in time
\(
  2^{O\!\left(k\log\log k/(\log k)^{1/8}\right)}|I|^{O(1)}.
\)
%finds
%an out-branching with at least $k$ leaves with probability at least$2/3$ whenever one exists, 
%The algorithm has one-sided error.
\end{enumerate}
The above algorithms have no false positives and succeed with
probability at least $2/3$ on YES-instances.
\end{theorem}

%The reduction for the exact algorithm also yields an unconditionalapproximate kernel when the root is prescribed.

Interestingly, the preprocessing techniques developed for
the parameterized algorithm for {\sc Maximum Leaf
Out-Branching} also yield an unconditional approximate
kernel when the root is prescribed.
In particular, we obtain the following result.

\begin{theorem}\label{xa:intro:rooted-leaf-approx-kernel}
For every $0<\varepsilon\le 1$, rooted {\sc Directed $k$-Leaf Out-Branching}
admits a deterministic polynomial-time $(1+\varepsilon)$-approximate kernel
on $O(k/\varepsilon)$ vertices.
%for the objective$\min\{k,\lvert\operatorname{leaves}(T)\rvert\}$.Every $c$-approximate solution of the reduced instance lifts in polynomialtime to a $c(1+\varepsilon)$-approximate solution of the original instance.
\end{theorem}
%}

%\todo[inline]{The above part make sense now. Check if it is aligned with tecnhical part}

\paragraph{Feedback Vertex Set.}
For {\sc Feedback Vertex Set}, the goal is to delete at most
$k$ vertices so that the remaining graph is a forest.
Here, the graph may be much larger than $k$, and cycles
cannot be described by a fixed finite family of forbidden
induced subgraphs. Thus, the direct reduction to
{\sc $d$-Hitting Set} does not apply.
We combine randomized sampling, sparsification, and a
counting encoding of forests to obtain the following result.

\begin{theorem}\label{thm:intro-fvs}
Under the Counting $d$-{\sc SAT} Assumption,
{\sc Feedback Vertex Set} admits a randomized algorithm
with running time
\[
  2^{\mathcal O\left(
    {k(\log\log k)^{3/19}/(\log k)^{1/38}}
  \right)}|I|^{\mathcal O(1)}
  =2^{o(k)}|I|^{\mathcal O(1)},
\]
where $k$ is the deletion budget.
The algorithm has no false positives and succeeds with
probability at least $2/3$ on YES-instances.
\end{theorem}

The algorithms for {\sc Feedback Vertex Set} and its variants
require a separate treatment. In the companion paper (XA~II), we give
the full proofs of the randomized and deterministic algorithms for
{\sc Feedback Vertex Set} and the randomized algorithm for
{\sc Independent Feedback Vertex Set}.

%\todo[inline]{Because of the statement in red colors, I think we may remove technical overview for FVS in this paper. --FP}

%\todo[inline]{Above paragraph headings related to problem names. Below they are related to themes.--FP}

%\paragraph{Coloring with a small modulator.}
\paragraph{Proper Coloring}
We next consider the {\sc List $q$-Coloring} problem parameterized 
by a structural parameter: the minimum number
of vertices whose deletion leaves a graph of bounded
treedepth. 
%The remaining graph may still contain arbitrarilymany vertices. 
Our approach encodes only the colors of
the deleted vertices and summarizes when these colors can be extended to the rest of the graph.

\begin{theorem}\label{thm:intro-coloring}
Fix integers $q\ge2$ and $h\ge1$.
Under the Quantitative $d$-{\sc SAT} Assumption,
{\sc $q$-Coloring} and {\sc List $q$-Coloring} admit
deterministic algorithms running in time
\[
  2^{\mathcal O_{q,h}(k\log\log k/\sqrt{\log k})}
  n^{\mathcal O_{q,h}(1)},
\]
where $n=|V(G)|$ and $k$ is the minimum size of a set
$X$ such that $G-X$ has treedepth at most $h$.
The set $X$ need not be supplied.
\end{theorem}

Recently, Pratt~\cite{Color-Pratt2026} and, independently,
Zamir~\cite{Color-Zamir2026} gave randomized
$(2-\varepsilon_q)^n$-time algorithms for {\sc $q$-Coloring},
where $\varepsilon_q>0$ for every fixed $q$.
These results break the $2^n$ barrier.
Under our SAT assumption, taking $X=V(G)$ in the encoding
gives a deterministic
$2^{\mathcal O_q(n\log\log n/\sqrt{\log n})}n^{\mathcal O_q(1)}
=2^{o(n)}$-time algorithm for every fixed $q$.
The theorem further replaces $n$ in the exponential term
by the minimum modulator size $k$, which can be much smaller.

The idea is particularly simple when $X$ is a vertex
cover. Then $G-X$ is an independent set, so a proper
coloring of $X$ extends to the whole graph precisely
when every outside vertex has an available color.
If an outside vertex cannot be colored, one neighbor
in $X$ for each blocked color certifies this failure.
For example, with three colors, neighbors assigned
colors $1$, $2$, and $3$ already prevent an outside
vertex from receiving any color. A clause forbids
these three assignments from occurring together.
Introducing $q$ Boolean variables per vertex of $X$
therefore gives a formula with $q|X|$ variables and
width at most $q$. No variables are needed for the
outside vertices.

For a bounded-treedepth remainder, outside vertices
can no longer be colored independently. Nevertheless,
the bounded-certificate property of Jaffke and
Jansen~\cite{JJ} gives an analogous description:
if a coloring of $X$ does not extend to a graph of
treedepth at most $h$, its restriction to at most
$q^h$ vertices of $X$ already prevents extension.
We enumerate these small partial colorings and
forbid each one that fails to extend. Together with
the clauses enforcing a proper coloring of $X$,
this gives a formula with $q|X|$ variables and
width at most $q^h$. For fixed $q$ and $h$, all
extension tests and the formula construction take
polynomial time.

Finally, a polynomial-time procedure finds a set
$X'$ of size $\mathcal O_h(k)$ whose removal leaves
treedepth bounded by a constant depending only on $h$.
Thus the modulator need not be part of the input.
The resulting SAT formula has $\mathcal O_{q,h}(k)$
variables and fixed clause width, giving the stated
bound. The essential saving is that the entire
graph outside the modulator contributes clauses but no additional
variables. Section~\ref{sec:coloring-boundaries}
gives the construction and proof.

\paragraph{MaxSAT above half.}
Our next result concerns a parameter measured above a
guaranteed solution value. Every formula with $m$ nonempty
clauses has an assignment satisfying at least
$\lceil m/2\rceil$ clauses: a uniformly random assignment
satisfies each clause with probability at least one half.
In {\sc MaxSAT Above Half}, we ask whether at least
$\lceil m/2\rceil+k$ clauses can be satisfied, and the
parameter is the excess $k$. Clauses may have arbitrary
length, and repeated clauses count separately.

\begin{theorem}\label{thm:intro-maxsat}
Under the Clause-Based $d$-{\sc SAT} Assumption,
{\sc MaxSAT Above Half} admits a deterministic algorithm
running in time
\(
  2^{\mathcal O\left(
    k\sqrt{\log\log k}/(\log k)^{1/4}
  \right)}|I|^{\mathcal O(1)}.
\)
For every fixed $d$, if each clause contains at most $d$
literals, the running time improves to
$2^{\mathcal O_d(k/\sqrt{\log k})}|I|^{\mathcal O(1)}$.
\end{theorem}

Classical preprocessing for the above-half
parameterization~\cite{S-abovehalf} either finds an assignment
meeting the target or reduces the instance to
$\mathcal O(k)$ clauses with a new total target
$\mathcal O(k)$. A standard {\sc MaxSAT}
kernel~\cite[Theorem~2.16]{book} additionally bounds the
number of variables by $\mathcal O(k)$.
For fixed-width clauses, we can now encode the problem
directly: compute one satisfaction bit for each clause
and use a counter to require sufficiently many of these
bits to be true. The resulting 3-CNF formula has
$\mathcal O_d(k)$ clauses, giving the stronger bound.

For arbitrary clause lengths, the kernel alone does not
suffice for this encoding. Although it has only
$\mathcal O(k)$ variables and clauses, it may contain
$\mathcal O(k^2)$ literal occurrences. Evaluating all
clauses by binary OR gates could therefore produce
$\mathcal O(k^2)$ SAT clauses. To overcome this, we shorten the
clauses by branching.
Choose a cutoff $w$. From a clause longer than $w$,
take a subclause $E$ containing $w$ literals.
In one branch, require $E$ to be true and count the
original clause as satisfied. This requirement is
retained as a hard clause, which restricts assignments
but contributes nothing to the score.
In the other branch, set all literals of $E$ to false
and simplify. Thus one branch removes a clause whose
contribution remains undecided, while the other fixes
$w$ variables. This gives at most
$2^{\mathcal O(k\log w/w)}$ leaves. Each leaf has $\mathcal O(k)$ hard and soft clauses,
all of length at most $w$. Encoding their evaluations
and the remaining score requirement gives a 3-SAT
formula with $\mathcal O(kw)$ clauses. The assumed
SAT algorithm solves it in time
$2^{\mathcal O(kw/\sqrt{\log k})}|I|^{\mathcal O(1)}$.
Choosing
$w=\Theta((\log k)^{1/4}\sqrt{\log\log k})$
balances the number of leaves against the cost per
leaf and yields the stated bound.
Section~\ref{sec:maxsat} gives the full algorithm.

\subsection{Limits of the Transfer}
\iffalse % This label belongs to the full limits section in XA I.
\label{sec:intro-search}
\fi
The positive results above do not extend automatically
to closely related problems. We illustrate this with
two barriers.

Requiring a vertex cover to be connected changes the
picture. Although our counting-based algorithm for
{\sc Connected Vertex Cover} is subexponential in the
number of vertices, a deterministic
$2^{o(k)}|I|^{\mathcal O(1)}$-time algorithm parameterized
by the requested cover size $k$ would imply
$\mathrm{FPT}=\mathrm{W[1]}$
(Theorem~\ref{thm:connected-vc-wone}).
Thus the solution-size speedup for {\sc Vertex Cover}
does not extend to its connected version unless this
collapse occurs.

A similar distinction separates {\sc $d$-Hitting Set}
from {\sc Min-Weight $d$-SAT}. The latter asks for a
satisfying assignment with at most $k$ variables set
to one. When all literals are positive, this is exactly
{\sc $d$-Hitting Set}. Allowing negative literals,
however, creates a barrier: already for width three,
a deterministic $2^{o(k)}|I|^{\mathcal O(1)}$-time
algorithm would imply $\mathrm{FPT}=\mathrm{W[1]}$
(Theorem~\ref{thm:minweight-3sat-wone}).
%Both implications use effective subexponential bounds,with computable thresholds for the asymptotic savings.

For any fixed $d$, $d$-SAT must also be distinguished from unrestricted
{\sc CNF-SAT}. A subexponential algorithm for every fixed clause
width does not by itself give one when clause width grows with the
input. Lower bounds based on unrestricted satisfiability can
therefore remain relevant; Section~\ref{sec:coloring-sat-lower-bounds}
explains this distinction for {\sc $q$-Coloring} parameterized by the feedback vertex set number. 
An effectively subexponential
algorithm for unrestricted {\sc CNF-SAT} would additionally imply
$\mathrm{FPT}=\mathrm{W[1]}$; Proposition~\ref{prop:unrestricted-cnf-wone}
in Appendix~\ref{app:common:unrestricted-cnf} gives the encoding
argument and the required uniformity convention. The complementary
investigation of surviving lower bounds is pursued in the PolyFPT
project initiated by Karthik; here we focus on positive algorithmic
transfers.

%\todo[inline]{Should be make the below part a subsection and add before organization?}

\subsection{Precise Running Times}

Table~\ref{tab:results} records the parameters, assumptions, and
running-time bounds. For convenience, we use the following notation
to state the running times compactly.

\begin{tcolorbox}[after eth outline,colframe=AfterETHHypothesisLine]
\small
\textbf{Running-time notation.}\par\smallskip
For $t\ge0$, write $\lambda(t)=\log_2(t+2)$ and $\eta(t)=\log_2\log_2(t+4)$. The rate functions below suppress constants in the exponent:
\[
\begin{aligned}
\HS_d(k)&=2^{\mathcal{O}_d(k/\lambda(k)^{1/(8d-6)})},&
\Var(k)&=2^{\mathcal{O}(k\eta(k)/\sqrt{\lambda(k)})},\\
\Sparse(k)&=2^{\mathcal{O}(k/\sqrt{\lambda(k)})},&
\Count(k)&=2^{\mathcal{O}(k\eta(k)^2/\sqrt{\lambda(k)})},\\
\Rand(k)&=2^{\mathcal{O}(k\eta(k)^3/\sqrt{\lambda(k)})},&
\Wide(k)&=2^{\mathcal{O}(k\sqrt{\eta(k)}/\lambda(k)^{1/4})}.
\end{aligned}
\]

For {\sc $d$-Hitting Set}, the constants in $\Count(k)$ may depend on $d$.
\end{tcolorbox}

Every bound in Table~\ref{tab:results} includes a polynomial factor in the original input length. %Structural quantities declared fixed may affect constants. 
The constants hidden in the asymptotic notation may depend on quantities that are assumed to be fixed.
%``Search'' includes decision and recovery of a verified original-instance solution. 
Randomized algorithms have no false positives and return YES for an YES-instance with probability at least $2/3$.

%\todo[inline]{Should we remove the lossy kernel result from the table? --FP}

% !TeX root = stoc-submission.tex
\begingroup\small
\setlength{\tabcolsep}{3pt}\renewcommand{\arraystretch}{1.16}
\begin{longtable}{@{}P{.4\textwidth}P{.22\textwidth}P{.19\textwidth}P{.14\textwidth}@{}}
\caption{%Selected results, in section order. 
Running times hides polynomial input factors. For the premise names, refer to Section~\ref{sec:assumptions}. 
The numbers $d$ and $q$ are fixed constants. 
}\label{tab:results}\\
\toprule Problem and parameter & Premise & Running time & Det./Random.\\\midrule
\endfirsthead
\toprule Problem and parameter & Premise & Running time & Det./Random.\\\midrule
\endhead
\bottomrule\endfoot
{\sc Vertex Cover}; budget $k$ & Subexponential {\sc 3-SAT} / Quantitative $d$-{\sc SAT} & $2^{o(k)}$ / $\Var(k)$ & Det.\\
{\sc Split Vertex Deletion}; budget $k$ & Subexponential {\sc 3-SAT} / Quantitative $d$-{\sc SAT} & $2^{o(k)}$ / $\Var(k)$ & Det.\\
% {\sc VC/FVS}; supplied {\sc FVS} size $k$, each tree boundary at most $C\lambda(k)^{1/20}$ & Quantitative $d$-{\sc SAT}; fixed $C$ & $2^{\mathcal{O}_C(k/\lambda(k)^{1/40})}$ & Det.; search\\
\midrule
{\sc $d$-Hitting Set}; budget $k$ & Subexponential {\sc 3-SAT} & $2^{o(k)}$ & Det.\\
{\sc $d$-Hitting Set}; budget $k$& Clause-Based $d$-{\sc SAT} & $\HS_d(k)$ & Det.\\
{\sc $d$-Hitting Set}; budget $k$& Quantitative $d$-{\sc SAT} & $\Count(k)$ & Det.\\
{\sc $\mathcal H$-Vertex Deletion}; budget $k$ & Quantitative $d$-{\sc SAT} & $\Count(k)$ & Det.\\
%{\sc Tournament FVS}, {\sc Cluster Vertex Deletion}; budget $k$ & Quantitative $d$-{\sc SAT} & $\Count(k)$ & Det.; search\\
{\sc Cluster Editing}, edit budget $k$ & Quantitative $d$-{\sc SAT} & $2^{O(k\eta(k)^{1/9}/\lambda(k)^{1/18})}$ & Det.\\
\midrule
{\sc List $q$-Coloring}; vertex-cover number $k$ & Quantitative $d$-{\sc SAT} & $\Var(k)$ & Det.\\
% Earlier wording retained for reference; updated to match the active results.
% {\sc 3-Coloring}; distance $k$ to fixed treedepth & Subexponential {\sc 3-SAT} & $2^{o(k)}$ & Det.; decision\\
{\sc List $q$-Coloring}; distance $k$ to fixed treedepth $d$ & Quantitative $d$-{\sc SAT} & $\Var(k)$
%; constants depend on $q,d$ 
& Det.\\
\midrule
{\sc Dominating Set}; number of vertices $n$ & Counting $d$-{\sc SAT} & $\Count(n)$ & Det.\\
{\sc Connected Dominating Set}, {\sc Connected Vertex Cover}, {\sc Steiner Tree}; number of vertices $n$ & Counting $d$-{\sc SAT} & $\Rand(n)$ & Random.\\
{\sc Max Leaf Spanning Tree}; leaf target $k$ & Counting $d$-{\sc SAT} & $\Rand(k)$ & Random.\\
{{\sc Directed Steiner Tree}, {\sc Strongly Connected Steiner Subgraph}, {\sc Maximum Leaf Out-Branching}, number of vertices $n$} & {Counting $d$-{\sc SAT}} & 
%{$2^{O(n/\lambda(n)^{1/4})}$} 
$2^{O(n\eta(n)^2/\lambda(n)^{1/3})}$
& {Random.}\\
{{\sc Maximum Leaf Out-Branching}, leaf target $k$, prescribed or free root} & {Counting $d$-{\sc SAT}} & {$2^{O(k\eta(k)/\lambda(k)^{1/8})}$} & {Random.}\\
%{\color{red}Rooted {\sc Directed $k$-Leaf Out-Branching}
%leaf count capped at $k$} & {\color{red}Unconditional} & {\color{red}$1$ (polynomial time)} & {\color{red}Det. approx. kernel}\\
\midrule
{\sc FVS}; deletion budget $k$ & Counting $d$-{\sc SAT} & $2^{\mathcal{O}(k\eta(k)^{3/19}/\lambda(k)^{1/38})}$ & Random.\\
\midrule
{\sc MaxSAT} above half; surplus $k$ & Clause-Based $d$-{\sc SAT} & $\Wide(k)$ & Det.\\
{\sc Max $d$-SAT} above half; surplus $k$ & Clause-Based $d$-{\sc SAT} & $\Sparse(k)$ & Det.\\
% Withheld from the STOC draft: Max-Cut and related algorithms.
% \midrule
% Simple unweighted {\sc Max-Cut} above average; surplus $k$ & Subexponential {\sc 3-SAT} & $2^{o(k)}$ & Det.; decision\\
% Simple unweighted {\sc Max-Cut} above Edwards--Erd\H{o}s; quarter surplus $K$ & Subexponential {\sc 3-SAT} & $2^{o(K)}$ & Det.; decision\\
% 
\end{longtable}
\endgroup

%{\color{red}For the approximate kernel, $0<\varepsilon\le1$.The reduced digraph has $O(k/\varepsilon)$ vertices. For the leaf countcapped at $k$, every $c$-approximate solution of the reduced instancelifts in polynomial time to a $c(1+\varepsilon)$-approximate solution of the original instance.\par}
%The {\sc MaxSAT} baseline uses the number of nonempty clause occurrences, including multiplicity. Full problem conventions are collected in Appendix~\ref{app:problems}.

%{\color{red}
Our methods also give subexponential algorithms for several other well-known parameterized problems. Appendix~\ref{app:problem-compendium} collects these applications. For each problem we state the parameter and the SAT assumption and give a short argument showing how to obtain the algorithm.
%\par}

%{\color{red}This paper and its companion together form an extended version of our STOC submission, \emph{Reverse Reductions: From Faster SAT to Subexponential Algorithms}.Here we develop the general techniques and give further applications to {\sc Cluster Editing}, directed connectivity, and out-branchings with many leaves.
%The companion develops the randomized and deterministic algorithms for \textsc{Feedback Vertex Set} and extends the randomized approach to \textsc{Independent Feedback Vertex Set}.These two papers begin the \emph{After ETH} series. Throughout the series, we ask which improvements in SAT algorithms lead to faster algorithms for other problems, what new ideas are needed to obtain these algorithms, and which running-time barriers remain.\par}

\paragraph{Organization.}
Section~\ref{sec:overview} gives the technical overview. 
%The companion paper gives the overview for \textsc{Feedback Vertex Set}. 
Section~\ref{sec:input-conventions} gives the preliminaries, and Section~\ref{sec:assumptions} states the SAT assumptions and encoding tools. Sections~\ref{sec:vertex-cover} and~\ref{sec:constraints} treat {\sc Vertex Cover} and {\sc $d$-Hitting Set}. They also give applications to vertex deletion problems. Section~\ref{xa:sec:cluster-editing} applies sparsification to {\sc Cluster Editing}. Section~\ref{sec:coloring-boundaries} treats coloring. Section~\ref{sec:connectivity} gives the counting algorithms for covering and undirected connectivity. Section~\ref{sec:sparse-connectivity} constructs sparse subgraphs and applies the directed construction to Steiner and out-branching problems. Section~\ref{sec:maxsat} treats {\sc MaxSAT} above half. Section~\ref{sec:subexp-barriers} gives the barriers for {\sc Connected Vertex Cover} and {\sc Min-Weight $d$-SAT}. Section~\ref{sec:limits} concludes with open directions.

%\input{xa-stoc-companion-references}
% !TeX root = stoc-submission.tex
\section{Overview}\label{sec:overview}
We explain how the SAT assumptions lead to the algorithms
stated in the introduction. The central task is to encode
the relevant choices using few variables or clauses,
while keeping the number of SAT queries small.
We begin with {\sc Vertex Cover}, where a linear-size
kernel makes this direct. The subsequent applications
show how sparsification, compact descriptions of solutions,
boundary constraints, and counting overcome the obstacles
to such a direct encoding.

% !TeX root = stoc-submission.tex
% Technical Overview excerpt, v01, 2026-11-03.
% Insert into the paper's Technical Overview, not the detailed HS section.
% All labels defined here use the ov-vchs: prefix to avoid collisions.
% External references use the existing project labels.
% Requires the existing bibliography entries hs, S4-FafianieKratsch,
% S4-ShengXiao, and HS-PaghRodler2004 (the latter is supplied with HS v02).
% The detailed sections and the supplied FVS overview are unchanged.

\subsection{Vertex Cover}
\label{ov-vchs:vc}
We begin with {\sc Vertex Cover}, where a kernel with
$\mathcal O(k)$ vertices allows us to apply the SAT algorithm
directly. The input is $I=(G,k)$, and we seek at most $k$
vertices meeting every edge. Recall that
$\lambda(k)=\log_2(k+2)$ and
$\eta(k)=\log_2\log_2(k+4)$. The full algorithm and proof appear in
Section~\ref{sec:vertex-cover}.

\begin{restatable}{theorem}{stocVcOverviewTheorem}
\label{ov-vchs:vc-result}
Under the Quantitative $d$-{\sc SAT} Assumption, there is a
deterministic algorithm that, given an instance $I=(G,k)$ of
{\sc Vertex Cover}, decides whether $G$ has a vertex cover
of size at most $k$
%, and finds one if it exists, 
in time
$2^{\mathcal O(k\eta(k)/\sqrt{\lambda(k)})}|I|^{\mathcal O(1)}$.
\end{restatable}

\begin{proof}[Proof sketch]
Apply the Nemhauser--Trotter reduction. It either certifies
a NO-instance or produces an equivalent instance $(G',k')$
with $0\le k'\le k$ and $|V(G')|\le2k'$.
Introduce a selection variable $x_v$ for each vertex of $G'$,
where $x_v=1$ means that $v$ belongs to the cover. Require
\[
  \bigwedge_{uv\in E(G')}(x_u\vee x_v),
  \qquad
  \sum_{v\in V(G')}x_v\le k'.
\]
The counter encoding of Lemma~\ref{B:lem:counters}, together
with the gate encoding of Lemma~\ref{B:lem:tseitin}, expresses
the cardinality constraint using $\mathcal O(k)$ additional
variables and clauses of width at most three. The resulting
3-CNF formula therefore has $\mathcal O(k)$ variables.
Applying the Quantitative $d$-{\sc SAT} Assumption gives the
claimed running time. A satisfying assignment yields a cover
of $G'$, which the reduction lifts to a cover of $G$.
\end{proof}

Although $G'$ may have $\mathcal O(k^2)$ edges, each edge
contributes a clause using existing selection variables.
Thus the formula has $\mathcal O(k)$ variables even when
it has $\mathcal O(k^2)$ clauses. This is sufficient because
we use the variable-based SAT bound.

The same linear-variable encoding also gives a qualitative transfer:
any deterministic $2^{o(N)}|F|^{\mathcal O(1)}$ algorithm for
{\sc 3-SAT} yields a deterministic $2^{o(k)}|I|^{\mathcal O(1)}$
algorithm for {\sc Vertex Cover}. 
%, including solution recovery.
The reduction of Cygan and Pilipczuk~\cite{STOC-SplitVC} transfers
both this conclusion and the quantitative bound above to
{\sc Split Vertex Deletion}: delete at most $k$ vertices so that
the remainder can be partitioned into a clique and an independent
set. It makes $2^{\mathcal O(\log^2(k+2))}$ Vertex Cover calls with
budget at most $k$, an overhead absorbed by either bound.
Corollary~\ref{cor:split-vc} gives the reduction.

\subsection{$d$-Hitting Set}
\label{ov-vchs:hs}
In {\sc $d$-Hitting Set}, the input is $I=(U,\mathcal F,k)$, where
$\mathcal F\subseteq2^U$, every $F\in\mathcal F$ has size at most
$d$, and $k\ge0$. We seek $S\subseteq U$ with $|S|\le k$ and
$S\cap F\ne\varnothing$ for every $F\in\mathcal F$.
Here $d\ge2$ is fixed. We first note that the {\sc Vertex Cover}
encoding from Section~\ref{ov-vchs:vc} would use one selection variable
per element. However, for $d\ge3$, the known kernels
do not provide the $\mathcal O(k)$ elements needed to repeat
the argument. We therefore combine sparsification with an
encoding that describes the at most $k$ selected elements
using short binary addresses. More information is given below, while the
complete treatment appears in Section~\ref{sec:constraints}.

\begin{restatable}{theorem}{stocHsOverviewTheorem}
\label{ov-vchs:hs-result}
Under the Quantitative $d$-{\sc SAT} Assumption, for every fixed
$d\ge2$ there is a randomized algorithm for {\sc $d$-Hitting Set}
with running time
$2^{\mathcal O_d(k\eta(k)^2/\sqrt{\lambda(k)})}|I|^{\mathcal O(1)}$.
On a yes-instance it returns a hitting set of size at most $k$
with probability at least $3/4$; on a no-instance it always returns no.
There is also a deterministic algorithm with the same asymptotic
running time. Its construction is given in
Section~\ref{sec:s4-deterministic-representation}.
\end{restatable}

\smallskip\noindent
\textcolor{overviewheading}{\emph{The Vertex Cover argument
does not suffice.}}
Let $n=|U|$. A direct encoding introduces a selection variable
$x_u$ for each element, the clause $\bigvee_{u\in F}x_u$ for
each $F\in\mathcal F$, and a counter enforcing
$\sum_{u\in U}x_u\le k$. Including the counter, the formula has
$\mathcal O(n)$ variables and clause width at most
$\max\{3,d\}$. The Quantitative $d$-{\sc SAT} Assumption
therefore immediately gives an algorithm with running time $
  2^{\mathcal O_d(n\eta(n)/\sqrt{\lambda(n)})}
  |I|^{\mathcal O(1)}$.
This is subexponential in the universe size $n$. To obtain
a comparable bound in terms of $k$, the {\sc Vertex Cover} argument
used a kernel with $\mathcal O(k)$ vertices. For
{\sc $d$-Hitting Set} with $d\ge3$, the standard kernels do
not provide such a bound on the number of elements.

The recent randomized element kernel of Sheng and
Xiao~\cite{S4-ShengXiao} produces an instance with
$n'=\mathcal O(k\log^3 k)$ elements, whose new parameter
$k'$ is of the same order as $n'$. Applying the direct SAT
encoding to this kernel gives $\mathcal O(n')$ variables.
Substituting the bound on $n'$ into the SAT running time
therefore gives only $
  2^{\mathcal O_d(k(\log k)^{5/2}\log\log k)}
  |I|^{\mathcal O(1)}$,
which does not yield a subexponential running time in $k$. A sufficiently small logarithmic overhead in the universe
size would be tolerable. For example, a kernel with
$\mathcal O(k(\log k)^{1/4})$ elements would give running time
$
  2^{\mathcal O_d(k\log\log k/(\log k)^{1/4})}
  |I|^{\mathcal O(1)}
  =2^{o(k)}|I|^{\mathcal O(1)}$ 
through the direct encoding. More generally, an element bound
$n'=k f(k)$ with
$f(k)=o(\sqrt{\log k}/\log\log k)$ would suffice.
The $\log^3 k$ overhead in the known kernel is too large
for this argument.

We therefore take a sparsification approach, a technique
that has played a central role in the study of exact
exponential-time algorithms and parameterized complexity.
Sparsification replaces the input by a collection of
simpler instances while preserving the budget $k$ in each
branch. This already yields our first subexponential
algorithm. To obtain a faster algorithm, we combine
sparsification with a compact encoding of the selected
elements. We explain these two steps below.

\smallskip\noindent
\textcolor{overviewheading}{\emph{Sparsification.}}
We first apply sparsification directly to the input family.
Each input set contains at most $d$ elements. The family's \emph{frequency} is the maximum
number of sets containing any one element, with value zero
for an empty family. Its \emph{support} is
$\supp(\mathcal H)=\bigcup_{H\in\mathcal H}H$, the elements
occurring in at least one of its sets.

We use a form of the sparsification theorem of Lokshtanov,
Saurabh, and Xue~\cite[Theorem~2.1]{hs} that makes its
solution-preservation properties explicit. Besides preserving
the existence of a solution of size at most $k$, we need two
further guarantees: every hitting set of a returned family,
even one larger than $k$, hits the original family; and every
set in a returned family is contained in a set in the original family.
%These properties will also be used in our algorithm for {\sc Feedback Vertex Set}.

\begin{restatable}{theorem}{stocHsOverviewSparsification}
\label{ov-vchs:B:thm:sparsify}
Fix $d\ge2$. Given a family $\mathcal F\subseteq2^U$ of sets of size at most $d$, an integer $k\ge0$, and
$\delta=2^{-j}$ for an integer $j\ge2$, one can construct
families $\mathcal F_1,\ldots,\mathcal F_r\subseteq2^U$,
where $r\le2^{\delta k}$, in time
$2^{\delta k}\poly_d(|I|,\operatorname{bits}(\delta))$.
The returned families satisfy the following properties:
\begin{enumerate}
\item Each returned family $\mathcal F_i$ consists of sets of size at most $d$ and has frequency at most
$T_d(\delta):=1+\sum_{p=1}^{d-1}\frac{(2d/\delta)^{4p}}{4d}
=\mathcal O_d(\delta^{-(4d-4)})$.
\item Every hitting set $X\subseteq U$ of $\mathcal F$
with $|X|\le k$ hits at least one $\mathcal F_i$.
Conversely, every hitting set of any $\mathcal F_i$,
regardless of its size, hits $\mathcal F$.
\item Every set in every $\mathcal F_i$ is contained in
some set of $\mathcal F$.
\end{enumerate}
Each returned instance has the same budget $k$.
\end{restatable}

The frequency bound immediately bounds the size of every
returned instance that can have a solution. To see this, put
$T=T_d(\delta)$. Each selected element hits at most $T$
sets, so $k$ selected elements can hit at most $kT$ sets.
We therefore discard any returned family $\mathcal H$
with $|\mathcal H|>kT$. Every remaining family has at most $kT$ sets and at most
$d|\mathcal H|\le dkT$ elements in its support.
We can remove elements outside the support, since they
hit no set in $\mathcal H$. If an original
solution survives in this branch, its intersection with
the support still hits $\mathcal H$. Conversely, every
hitting set we find for $\mathcal H$ hits the original
family by Theorem~\ref{ov-vchs:B:thm:sparsify}.

Applying the direct SAT encoding to each remaining family gives a 3-CNF formula with $\mathcal O_d(kT)$ variables and clauses, including the counter enforcing the budget $k$. Under the Clause-Based $d$-{\sc SAT} Assumption, choosing an admissible $\delta=\Theta_d(\lambda(k)^{-1/(8d-6)})$ balances the number of branches against the SAT running time and gives a deterministic algorithm with solution recovery in time $2^{\mathcal O_d(k/\lambda(k)^{1/(8d-6)})}|I|^{\mathcal O_d(1)}$. To obtain a bound closer to the variable-based SAT running time, we next combine sparsification with kernelization and a compact encoding of the selected elements.

\smallskip\noindent
\textcolor{overviewheading}{\emph{Sparsification combined
with kernelization and compact encoding.}}
For the faster algorithm, first apply a standard polynomial-time
kernelization~\cite{S4-AbuKhzam2010,S4-vanBevern2014} to obtain an
equivalent instance with $\mathcal O_d(k^{d-1})$ elements and
$\mathcal O_d(k^d)$ sets. This limits the subsequent list construction
and formula generation to an instance of size polynomial in $k$.

We sparsify this kernel, now choosing the parameter to prepare for
the compact encoding.
Put $L=\lceil\lambda(k)\rceil$ and
$H=\lceil\log_2(L+2)\rceil$, so $L=\Theta(\log k)$ and
$H=\Theta(\log\log k)$ for sufficiently large $k$.
Choose an admissible sparsification parameter
$\delta=\Theta(L^{-1/2})$. This gives at most
$2^{\mathcal O(k/\sqrt L)}$ branches, each with frequency
$T=\mathcal O_d(L^{2d-2})$ and the same budget $k$.
Like before, a family with more than $kT$ sets cannot be hit by $k$ elements,
so we discard it. Every remaining family $\mathcal H$ therefore satisfies
\begin{equation}\label{ov-vchs:eq:hs-common-leaf}
 m=|\mathcal H|\le kT,\qquad
 n=|\supp(\mathcal H)|\le dkT=kL^{\mathcal O_d(1)}.
\end{equation}
If $n\le k$, its whole support is a solution; hence we only need
to consider $n>k$. Bounded values of $k$ are handled directly on
the kernel.

One variable per element would still give too many variables.
Instead, we store selected elements in buckets, using a short binary
address within each bucket. We first give each element one random
bucket, and then improve the algorithm by giving it two choices.
In both constructions, each bucket stores at most one selected element.

\smallskip\noindent
\textcolor{overviewheading}{\emph{One random bucket per element.}}
\label{ov-vchs:sec:hs-one-choice}
Fix an integer $t\ge2$ and make $q=kt$ buckets. Assign each element
independently and uniformly to one bucket. A fixed solution {\em fits} if
its elements receive distinct buckets. More buckets make this event
more likely, but also increase the number of variables in our encoding.

The candidate list of a bucket consists of all elements assigned to it.
Its expected size is $n/q$. A concentration bound shows that, with
probability at least $1-q^{-5}$, every list has size at most
$B=1+\lceil2n/q\rceil+6\lceil\log_2 q\rceil
=\mathcal O(n/q+\log q)$.
We check this bound and abandon the trial if any list is too large. 
For our choice of $t$ below, $B=L^{\mathcal O_d(1)}$, so a candidate's
local address uses only $\ell=\lceil\log_2 B\rceil=\mathcal O_d(H)$ bits.
The following activation/address representation adapts the ideas
of Sheng and Xiao~\cite[Sections~3.3--3.4, 5.3]{S4-ShengXiao}.

\begin{tcolorbox}[enhanced,frame hidden,interior hidden,
  borderline={0.8pt}{0pt}{algframe},arc=2mm,
  left=8pt,right=8pt,top=6pt,bottom=6pt,
  before skip=8pt,after skip=8pt]
Our idea is to describe a solution through the buckets containing
its elements. Fix a hitting set $S$ of size at most $k$, and suppose
its elements lie in distinct buckets. For each bucket, we need to
record only whether it contains an element of $S$ and, if so, the
position of that element in its candidate list. This requires one
bit and a short binary address per bucket.
\end{tcolorbox}

The algorithm does not know $S$. We therefore introduce variables
for these choices and let the SAT formula find bucket contents
that form a hitting set of size at most $k$.

\smallskip\noindent
\emph{Encoding a bucket.}
\label{ov-vchs:sec:hs-bucket-encoding} For each bucket $j$, introduce an activation bit $a_j$ and $\ell$
address bits. Setting $a_j=1$ means that we select an element from
this bucket; the address bits specify its position in the candidate
list. Setting $a_j=0$ means that we select nothing from this bucket.  For example, if its list
is $(u,v,w,x)$ with addresses $00,01,10,11$, then
$(a_j,z_{j,1},z_{j,2})=(1,1,0)$ selects $w$.
The statement that this bucket selects $w$ is therefore
$P_w=a_j\land z_{j,1}\land\neg z_{j,2}$.
Here $P_w$ is only an abbreviation for these literals, not an
additional variable.

The formula must check that every set is hit and that at most $k$
elements are selected. For a set $E$, require
$\bigvee_{u\in E}P_u$. This is a disjunction of at most $d$
conjunctions. Distribute it into CNF: choose one literal from each
conjunction and include their disjunction for every such choice.
For example,
\[
 (a\land b)\lor(c\land e)
 \equiv(a\lor c)\land(a\lor e)\land(b\lor c)\land(b\lor e).
\]
Every resulting clause has width at most $d$, and this conversion
adds no variables. It produces at most $(\ell+1)^d$ clauses per set,
which is polynomial in $k$ for fixed $d$.
Finally, enforce $\sum_j a_j\le k$ using the counter and gate
encodings of Lemmas~\ref{B:lem:counters} and~\ref{B:lem:tseitin}.
This adds only $\mathcal O(q)$ variables and clauses of width at most
three. An unused address selects nothing but still consumes an
activation, so it cannot create a false solution.

The formula has $N=\mathcal O_d(qH)=\mathcal O_d(ktH)$ variables
and width at most $\max\{3,d\}$. Every satisfying assignment gives
a hitting set of size at most $k$. Conversely, a solution whose
elements received distinct buckets gives a satisfying assignment.
Thus the encoding is always sound; randomization is used only to
make a solution fit into the buckets.

\begin{restatable}{theorem}{stocHsOneChoiceOverviewTheorem}
\label{ov-vchs:thm:hs-one-choice}
\textnormal{[Simpler algorithm with a worse running time than Theorem~\ref{ov-vchs:hs-result}.]}
Under the Quantitative $d$-{\sc SAT} Assumption, for every fixed $d\ge2$
there is a randomized algorithm for {\sc $d$-Hitting Set} with running time
$2^{\mathcal O_d(k\eta(k)/\lambda(k)^{1/4})}|I|^{\mathcal O(1)}$.
On a yes-instance it finds a hitting set of size at most $k$ with
probability at least $3/4$; on a no-instance it always returns no.
\end{restatable}

\begin{proof}[Proof sketch]
Fix a solution $S$ of size $s\le k$ in one branch where it survives.
The probability that its elements receive distinct buckets is
$\prod_{i=0}^{s-1}(1-i/q)\ge e^{-k/t}$.
Conditional on this event, $S$ contributes at most one candidate to
each bucket, while all other elements remain independent and uniform.
The same concentration bound therefore gives probability at least
$1-q^{-5}$ that every list passes the size check
(Lemma~\ref{lem:hs-random-list-size}). Thus the check loses only a
constant factor in the probability of a successful trial, and
$2^{\mathcal O(k/t)}$ independent trials suffice for constant success
probability. We need this guarantee for just one
fixed solution in one branch, rather than simultaneously for all
solutions or branches.

For each trial, apply the variable-based SAT algorithm at width
$\max\{3,d\}$. Since the formula has $\mathcal O_d(ktH)$ variables,
the SAT exponent is $\mathcal O_d(ktH^2/\sqrt L)$ for the choice of
$t$ below. The branches, trials, and SAT calls together give exponent
\[
 \mathcal O_d\!\left(
 \frac{k}{\sqrt L}+\frac{k}{t}+\frac{ktH^2}{\sqrt L}\right).
\]
Taking $t=\max\{2,\lceil L^{1/4}/H\rceil\}$ balances the last two
terms and gives $\mathcal O_d(kH/L^{1/4})$.
Recover a satisfying assignment by self-reduction
(Lemma~\ref{B:lem:witness}), read the stored elements, lift the solution
through the kernel reduction, and check it against the original input.
These operations add only polynomial factors.
Section~\ref{sec:hs-one-choice} gives the full proof, including the
constant factors in the success probability.
\end{proof}

\smallskip\noindent
\textcolor{overviewheading}{\emph{Two choices per element.}}
\label{ov-vchs:sec:s4-improved-transfer}
With one choice per element, two elements of a solution may be
assigned to the same bucket. Since each bucket stores at most one
selected element, that assignment cannot represent the solution.
We can repeat the random assignment until the solution's elements
land in distinct buckets. Alternatively, we can use more buckets
to make collisions less likely, but this increases the number of
variables in the SAT encoding. The one-choice algorithm balances
the cost of repetitions against the cost of solving larger formulas.

We now give each element two possible buckets among only $q=8k$
buckets. If two selected elements share one possible bucket, their
other choices may allow us to store them separately. Independently
for each element, choose a uniformly random pair of distinct buckets.
The SAT formula chooses both the selected elements and where to store
them. This is the placement principle behind cuckoo
hashing~\cite{HS-PaghRodler2004}.

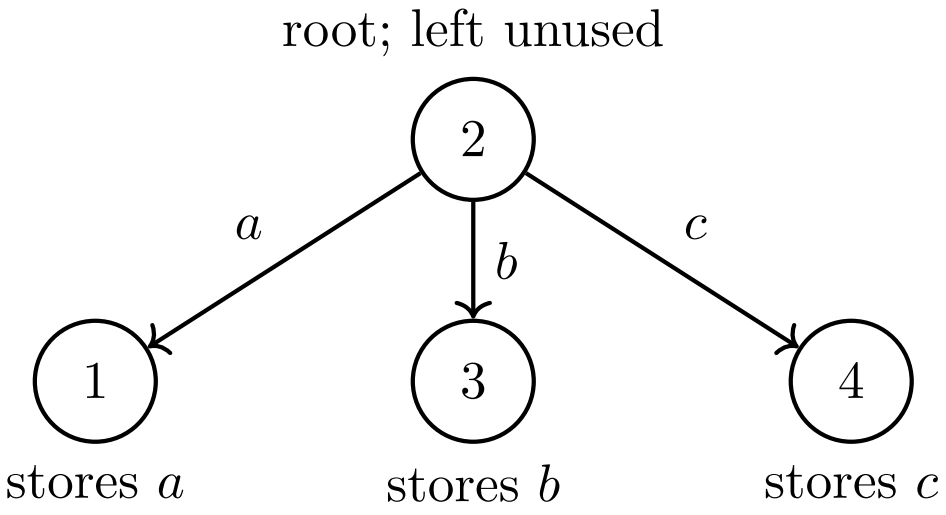
\begin{figure}[t]
\centering
\begin{tikzpicture}[font=\small,
 bucket/.style={circle,draw=overviewheading,line width=.8pt,
 minimum size=8mm,inner sep=1pt},
 assign/.style={->,thick,draw=overviewheading}]
\node[bucket,label=above:{root; left unused}] (r) at (0,1.6) {$2$};
\node[bucket,label=below:{stores $a$}] (a) at (-2.5,0) {$1$};
\node[bucket,label=below:{stores $b$}] (b) at (0,0) {$3$};
\node[bucket,label=below:{stores $c$}] (c) at (2.5,0) {$4$};
\draw[assign] (r)--node[above left,text=black] {$a$}(a);
\draw[assign] (r)--node[right,text=black] {$b$}(b);
\draw[assign] (r)--node[above right,text=black] {$c$}(c);
\end{tikzpicture}
\caption{Each selected element is an edge joining its two allowed
buckets: $g(a)=\{1,2\}$, $g(b)=\{2,3\}$, and $g(c)=\{2,4\}$.
An arrow points to the bucket that stores the element.
All three elements can use bucket $2$, but their second choices
allow them to occupy distinct buckets $1,3,4$.
This graph is used only in the analysis of a fixed solution;
the SAT formula finds the solution and its placement together.}
\label{ov-vchs:fig:hs-two-row-forest}
\end{figure}

To analyze the placement, fix a solution $S$ of size at most $k$.
Form a multigraph whose vertices are the $8k$ buckets and whose
edges are the pairs chosen by elements of $S$.
If this graph is a forest, root each tree and store each element at
the child endpoint of its edge. No vertex is the child endpoint of
two edges, so no bucket receives two selected elements.
Figure~\ref{ov-vchs:fig:hs-two-row-forest} illustrates this placement.
A short cycle-counting argument shows that the probability of any
cycle, including two parallel edges, is less than $1/16$.
The full calculation appears in
Lemma~\ref{lem:hs-random-pairs} in Section~\ref{sec:constraints}.

The encoding changes very little. Each element now occurs in two
candidate lists, so the expected list size is $2n/q$. With probability
at least $1-q^{-5}$, every list has size at most
$B=1+\lceil4n/q\rceil+6\lceil\log_2 q\rceil
=\mathcal O(n/k+\log k)$.
We abandon maps that fail this check and keep the original $8k$ buckets
for all others. Each bucket again needs only $\mathcal O_d(H)$ address
bits. For each set $E$, its hitting condition now includes both
possible locations of each element. It is therefore a disjunction
of at most $2d$ conjunctions, and the same distribution into CNF
gives width at most $2d$ without additional variables.
The counter still allows at most $k$ active buckets. If an element
is stored twice, we include it only once in the recovered hitting
set; this can only decrease the solution size.

Each formula consequently has $\mathcal O_d(kH)$ variables and
width at most $2d$. One random map per branch suffices: for a fixed
solution in a branch where it survives, the probability that the map
is generated successfully, passes the list-size check, and permits a
placement is greater than $3/4$. Indeed, conditional on generation,
a union bound gives probability greater than $7/8$ for the last two
events, and generation succeeds with probability at least $15/16$. The SAT exponent per branch is
$\mathcal O_d(kH^2/\sqrt L)$. Including all
$2^{\mathcal O(k/\sqrt L)}$ branches and solution recovery gives
$2^{\mathcal O_d(k\eta(k)^2/\sqrt{\lambda(k)})}|I|^{\mathcal O(1)}$,
as claimed in the randomized part of Theorem~\ref{ov-vchs:hs-result}.
No-instance formulas are always unsatisfiable, so errors are one-sided.
The general construction appears in Section~\ref{sec:hs-bucket-encoding}.
Lemma~\ref{lem:hs-bounded-list-encoding} proves its correctness and bounds its size. The full randomized analysis appears in Section~\ref{sec:s4-improved-transfer}.

\smallskip\noindent
\textcolor{overviewheading}{\emph{The deterministic counterpart.}}
We obtain the same running-time bound deterministically by replacing
the random pair map with an explicit family of maps. For every set
of at most $k$ elements, some map in this family allows its elements
to occupy distinct buckets. We enumerate the maps and solve their
SAT formulas. Each map uses $\mathcal O(k)$ buckets. These maps need
not have short candidate lists, so here we split long lists into chunks
as in Lemma~\ref{lem:s4-address-encoding}. This preserves every placement
in distinct original buckets and leaves $\mathcal O(k)$ buckets with
$\mathcal O_d(H)$ address bits each. The variable bound therefore
remains $\mathcal O_d(kH)$.
For $n\le kL^{\mathcal O_d(1)}$, the family can be constructed and
enumerated in time $2^{\mathcal O_d(L^3+k/L)}$; this cost is absorbed
by the displayed bound. The construction and proof appear in
Section~\ref{sec:s4-deterministic-representation}.

\smallskip\noindent
\textcolor{overviewheading}{\emph{Vertex-deletion applications.}}
Fix a finite family $\mathcal A$ of forbidden induced graphs,
each with at most $d$ vertices. To delete at most $k$ vertices
and eliminate every forbidden copy, use $V(G)$ as the universe
and make the vertex set of each copy a hitting-set constraint.
A valid deletion set must hit every copy. Conversely, deleting
vertices cannot create a new induced copy, since adjacencies
among surviving vertices do not change. Thus the two solutions
are exactly the same, with the same budget. Each resulting set has size at most $d$.
For fixed $\mathcal A$, the constraints can be enumerated in
polynomial time. Corollary~\ref{B:cor:deletion} transfers both
deterministic Hitting Set bounds, including solution recovery.

For {\sc Cluster Vertex Deletion}, the target is a disjoint union
of cliques, so the constraints are precisely the vertex sets of
induced three-vertex paths $P_3$. The same idea applies to
{\sc Tournament Feedback Vertex Set}: a tournament is acyclic
exactly when it has no directed triangle, so we hit the vertex
sets of all directed triangles. Both applications yield instances of {\sc $3$-Hitting Set}
(Section~\ref{B:sec:deletion}).

\smallskip\noindent
\textcolor{overviewheading}{\emph{Why negative literals are different.}}
With only positive literals, satisfying a formula with at most
$k$ variables set to one is precisely Hitting Set. Allowing
negative literals gives {\sc Min-Weight 3-SAT} already at width
three, and our parameterized speedup does not automatically extend:
Theorem~\ref{thm:minweight-3sat-wone} shows that a deterministic
$2^{o(k)}|I|^{\mathcal O(1)}$ algorithm with an effective
subexponential bound would imply $\mathrm{FPT}=\mathrm{W[1]}$.
Here the polynomial exponent is fixed, and effectiveness means
that, writing the bound as $2^{g(k)}|I|^C$, for each integer $a\ge1$
one can compute $b(a)$ such that $g(t)\le t/a$ for all $t\ge b(a)$.
The barrier concerns the allowed number of ones $k$, not the total
number of variables (Section~\ref{sec:hs-minweight-boundary}).

\subsection{Finding the candidate pairs for {\sc Cluster Editing}}
In {\sc Cluster Editing}, we seek at most $k$ edge insertions and deletions that turn the input graph into a disjoint union of cliques. Every induced three-vertex path in the input requires an edit to at least one of its three vertex pairs. Hitting all these paths is necessary, but an edit can create a new induced path. We therefore use the input paths to find a small set of candidate pairs and then check which edits among them produce a cluster graph.

Let $S$ be a minimum edit set of size at most $k$. Lemma~\ref{xa:lem:cluster-private} shows that every pair $e\in S$ has a \emph{private input path}, an induced three-vertex path on which $e$ is the only pair edited by $S$. For example, if $uv$ is inserted, then $u$ and $v$ have a common input neighbor $w$ in their final clique. Thus $u,w,v$ is an induced path in the input, and $uv$ is its only edited pair.

Consider a branch of the sparsifier whose family is hit by $S$. Each pair occurs in at most $T$ sets, so the family has at most $kT$ sets and contains at most $3kT$ distinct pairs. We claim that these pairs include every edit in $S$. If some $e\in S$ were absent, then $S\setminus\{e\}$ would still hit the family. By the converse direction of the sparsification theorem, it would also hit every input path. This contradicts the existence of a private path for $e$.

We introduce one Boolean variable for the final adjacency of each candidate pair. All other pairs retain their input adjacencies. For each vertex triple, three clauses forbid the three ways in which exactly two of its pairs can be edges. A budget constraint allows at most $k$ candidate pairs to change adjacency. Checking all triples increases the number of clauses, while the variable count depends only on the candidate pairs and the budget counter.

\subsection{Connected Dominating Set and Related Problems: Cancelling Invalid Selections}\label{sec:overview-cds}
Our motivating goal is to solve {\sc Max Leaf Spanning Tree} on
an undirected graph: find a spanning tree with at least $k$ leaves.
We approach this through {\sc Connected Dominating Set}.
For {\sc Connected Dominating Set}, we seek a set $X$ of at most
$b$ vertices that dominates the graph and induces a connected
subgraph. For a
connected graph on $n\ge3$ vertices, it is known that a spanning tree with at least
$k$ leaves exists exactly when there is a nonempty connected
dominating set of size at most $n-k$. In one direction, take the
internal vertices of the tree. In the other, take a spanning tree
of the connected dominating set and attach each outside vertex
to one of its neighbours in that set. Every outside vertex is then
a leaf, so there are at least $k$ leaves. Disconnected graphs and
graphs with fewer than three vertices are handled directly.

A standard kernelization~\cite{Jansen2012} either correctly returns
YES or NO, or produces an equivalent instance $(G',k')$ with
$|V(G')|=\mathcal O(k)$. A $2^{o(n)}$ algorithm for connected
domination can therefore solve this kernel with budget
$|V(G')|-k'$ in $2^{o(k)}$ time. In particular, the algorithm below
yields running time
$2^{\mathcal O(k\eta(k)^3/\sqrt{\lambda(k)})}\poly(n)$ for
{\sc Max Leaf Spanning Tree}, under the Counting $d$-{\sc SAT}
Assumption. 
%
%Theorem~\ref{B:thm:maxleaf} also gives recovery of atree in the original graph, using amplified decision calls and edge-deletion self-reduction, with success probability at least$2/3$ and no false positives. We now describe the connected domination algorithm that makes this transfer possible.
%
Under the Counting $d$-{\sc SAT} Assumption, we obtain
a randomized algorithm for {\sc Connected Dominating Set} with running time
$2^{\mathcal O(n\eta(n)^3/\sqrt{\lambda(n)})}$, where $n$ is the
number of graph vertices. 
%, not the solution budget. 
The algorithm have no false positives and succeed with probability at least 2/3 on YES-instances.
%
%It returns avalid solution with probability at least $2/3$ on a YES instance and always reports NO on a NO instance (Theorem~\ref{thm:cds}).
%
We call our approach \emph{Small-Weight Cut\&Count}. It combines
the Cut\&Count cancellation idea~\cite{B-cutcount} with a small
range of isolation weights, keeping the counting formula short
and compensating for the lower isolation probability by repetition.

\smallskip\noindent
\textcolor{overviewheading}{\emph{Two reasons for an even contribution.}}
We build a CNF formula whose membership bits $x_v$ describe
$X=\{v:x_v=1\}$. Fix a root $r$ that must belong to $X$; the
algorithm tries every root. Give selected vertices two colours,
requiring adjacent
selected vertices to have the same colour and fixing the root's
colour to one. Each component of $G[X]$ is then monochromatic.
Its root component has one choice, and every other component has
two. Thus a fixed $X$ has $2^{\operatorname{cc}(G[X])-1}$
colourings. Fix the colour bits of unselected vertices to zero,
so they introduce no additional choices.

To detect failed domination, give each vertex $u$ another bit $z_u$.
If any selected vertex lies in the closed neighbourhood $N[u]$,
force $z_u=0$; otherwise leave it free. Writing $a(X)$ for the
number of undominated vertices, these bits have $2^{a(X)}$
assignments. Together, the two independent choices give exactly
$2^{a(X)+\operatorname{cc}(G[X])-1}$ extensions of a fixed $X$.
This number is one when $X$ is connected and dominating, and even
otherwise. We therefore use one count combining both mechanisms,
not separate tests for domination and connectivity
(Lemma~\ref{lem:cds-cancellation}).

There are initially $3n$ Boolean variables: membership, colour,
and domination bits for each vertex. Local clauses of width at
most four enforce the choices above. Edges contribute clauses,
not new variables. A unique-extension counter enforces $|X|\le b$.
Thus a fixed admissible $X$ has exactly the displayed number of
satisfying extensions to the CNF formula, including its auxiliary
variables. Taking the parity of the number of satisfying assignments
leaves precisely the parity of the number of valid sets.

\smallskip\noindent
\textcolor{overviewheading}{\emph{Why weights are needed.}}
The count may still be even when solutions exist: two distinct
valid sets each contribute one and cancel modulo two. Assign
independent uniform vertex weights from $[W]$, and count separately
for each total weight $t\in\{0,\ldots,nW\}$. The weight of $X$
is $\sum_{v\in X}\omega(v)$. It does not depend on colour or
domination bits, so invalid selections still contribute evenly
within each weight class. If a valid set is the unique minimum-weight
one, its weight class contains exactly one valid set and has odd
count. For a fixed root belonging to a solution,
Lemma~\ref{B:lem:isolation} guarantees this event with probability
at least $(1-1/W)^n\ge2^{-3n/W}$, for $W\ge2$.

\smallskip\noindent
\textcolor{overviewheading}{\emph{Small weights keep the formula short.}}
A larger weight range improves the isolation guarantee, but also
increases the cost of checking the total weight. The sampled
weights are constants in the formula; nevertheless, the counter
must add their binary representations for the selected vertices.
Encoding this computation with unique gate extensions gives
$N=\mathcal O(n\log W)$ variables and
$\mathcal O(n+m+n\log W)$ clauses, still of width at most four
(Lemma~\ref{lem:cds-bins}). Unique extensions preserve the
multiplicity, and hence the parity, of every accepted selection.

A range of order $n$ would give constant isolation probability,
but our encoding would then use $\mathcal O(n\log n)$ variables.
Instead, choose $W=\lceil\log_2 n\rceil+2$. Then the formula uses only
$\mathcal O(n\log\log n)$ variables, while the isolation probability
is at least $2^{-3n/W}$. Repeat with fresh weights
$T=4\cdot2^{\lceil3n/W\rceil}=2^{\mathcal O(n/\log n)}$ times,
trying every root and target weight in each trial. An even count is inconclusive; we report NO only if every trial
fails to find an odd count. The probability of missing a solution
in all trials is at most $e^{-4}<1/3$.

This is the Small-Weight Cut\&Count trade-off: pay for more trials
in exchange for fewer variables in each counting formula. Under
the Counting $d$-{\sc SAT} Assumption, the resulting counting cost
is $2^{\mathcal O(n\eta(n)^3/\sqrt{\lambda(n)})}$; multiplying
by $T$ and the polynomial number of roots and weights preserves
that bound.

%\smallskip\noindent
%\textcolor{overviewheading}{\emph{Recovering a solution.}}Start with a formula whose count is odd, and keep its root,vertex weights, target weight, and budget fixed. Process themembership bits $x_v$ one at a time. Temporarily add the unitclause $\neg x_v$ and query the parity of the resulting count.If it is odd, retain $x_v=0$. Otherwise, replace this restrictionby $x_v=1$: the counts with $x_v=0$ and $x_v=1$ sum to the current odd count, so exactly one of them is odd. Keep all earlier membership choices fixed and continue with the next vertex. This uses at most one additional counting query per vertex.

%Throughout this process, leave the colour and domination bits free subject to their existing clauses; fixing them could destroy the cancellation of invalid selections. The counter variables also remain governed by their unique-extension constraints. After all membership bits are fixed, only one selected set $X$ remains, and its contribution is still odd. The identity $2^{a(X)+\operatorname{cc}(G[X])-1}$ therefore forces $a(X)=0$ and $\operatorname{cc}(G[X])=1$. The retained counter constraints ensure that $X$ meets the budget and target weight. Verify directly that $X$ is connected, dominating, and within budget before returning it.

Finally, we note that the same rooted-colouring
primitive also handles {\sc Connected Vertex Cover} and unweighted
{\sc Steiner Tree} (Theorem~\ref{B:thm:cutcount}).

\subsection{Subexponential algorithms for directed connectivity problems}
\label{subsec:directed-connectivity}

In Section~\ref{sec:sparse-connectivity}, we develop subexponential algorithms for
several directed connectivity problems, including Directed
Steiner Tree, Strongly Connected Steiner Subgraph, and
Maximum Leaf Out-Branching. Our approach combines
reachability-preserving sparsification with counting-based
algorithms. The main challenge is to reduce the number of
arcs while preserving the reachability structure of feasible
solutions.

We first develop a sparsification technique for preserving
reachability from a prescribed root. Given a digraph
$D=(V,A)$ with $n$ vertices and a positive integer $b$,
we construct a family $\mathcal{F}$ of spanning
subdigraphs of $D$, each containing at most $n(b+1)$
arcs, such that
\[
    |\mathcal{F}|=n^{O(n/b+1)}.
\]
The crucial property is that, for every set
$X\subseteq V$ containing the root $r$, if every vertex
of $X$ is reachable from $r$ in $D[X]$, then there is
a member $D'\in\mathcal{F}$ in which every vertex of
$X$ remains reachable from $r$ in $D'[X]$.
The construction is based on an ordered list of vertices
that successively cover many previously uncovered
out-neighbours. We retain the arcs from listed vertices
to the vertices they newly cover, while retaining only
a bounded number of the remaining outgoing arcs of
each unlisted vertex. This gives a sparse family while
preserving the reachability needed by a feasible solution.

We use this sparsification to obtain a subexponential
algorithm for Directed Steiner Tree under the quantitative
Counting $d$-SAT assumption (Theorem~\ref{xa:thm:directed-steiner}).
The main idea is to represent a candidate solution by
choosing one incoming arc for every selected vertex
other than the root. These choices define a digraph in
which every selected vertex except the root has exactly
one incoming arc. Such a digraph need not be connected,
and hence need not be an out-arborescence. To enforce
connectivity, we introduce a two-colouring of the selected
vertices and require the endpoints of every chosen arc
to receive the same colour. If the chosen arcs have
$c$ weakly connected components, there are exactly
$2^{c-1}$ compatible colourings, since the colour of
the root is fixed. Thus, counting these colourings modulo
two eliminates disconnected choices and retains precisely
the out-arborescences rooted at $r$.

Then, we assign random weights
to the arcs and use the Isolation Lemma to obtain a
unique minimum-weight feasible out-arborescence with
sufficiently high probability. We encode the parent
choices, vertex selection, colours, and total weight in
a fixed-width CNF formula. In particular, the choice
of an incoming arc is represented using a constant
number of digits in a suitable base, rather than one
Boolean variable per incoming arc. This keeps the
clause width constant while controlling the number of
variables, allowing us to apply the quantitative
Counting $d$-SAT assumption.

The same reachability-preserving sparsification idea
also yields an algorithm for {\sc Strongly Connected Steiner
Subgraph}. Here, we apply the sparsification to both
the original digraph and its reversal. Preserving
reachability from a chosen root in both orientations
ensures that every vertex of a feasible solution remains
reachable from the root and can also reach the root.
Taking the union of the two resulting sparse subdigraphs
therefore preserves strong connectivity.

We next apply the Directed Steiner Tree algorithm to
Maximum Leaf Out-Branching (Corollary~\ref{xa:cor:directed-maxleaf}).
%xa:cor:max-leaf-outbranching}).
The key observation is that the internal vertices of an
out-branching rooted at $r$ form an $r$-rooted dominating
set: they induce a subdigraph in which every vertex is
reachable from $r$, and every vertex outside the set
has an in-neighbour in it. Conversely, every such
rooted dominating set can be extended to an
out-branching by attaching the remaining vertices as
leaves. We reduce the problem of finding a minimum
$r$-rooted dominating set to Directed Steiner Tree
by introducing a sink terminal for every original
vertex $v$, with incoming arcs from $v$ and all its
in-neighbours. The minimum Steiner cost is then
exactly one less than the minimum size of an
$r$-rooted dominating set. This establishes the
connection between the two problems and gives an
algorithm for Maximum Leaf Out-Branching.

Finally, in Section~\ref{xa:sec:directed-leaf-target}, 
%{subsec:requested-leaves}, 
we
consider Maximum Leaf Out-Branching parameterized by
the requested number $k$ of leaves. This requires an
additional structural argument. We use the reductions
of Daligault and Thomassé~~\cite{XA-DaligaultThomasse2009} to identify a special set
$S$ of $O(k)$ vertices such that the vertices outside
$S$ can be organized into weak bipaths whose
extremities belong to $S$. A weak bipath is a sequence
$P=(v_1,\ldots,v_p)$, where, for every internal vertex
$v_i$,
\[
    N^-(v_i)=\{v_{i-1},v_{i+1}\}
    \subseteq N^+(v_i).
\]
In particular, every internal vertex has exactly its
two path-neighbours as in-neighbours, while it may
have additional out-neighbours in $S$. This structure
restricts how an out-branching can use the internal
vertices of each weak bipath: the parent of an internal
vertex must be one of its two path-neighbours, and
arcs leaving the internal vertices towards the rest
of the graph go to $S$. We exploit these restrictions
to construct smaller equivalent instances, preserving
the existence of an out-branching with at least $k$
leaves. 

%This yields the parameterized algorithm developed in Section~\ref{subsec:requested-leaves}.

\subsection{Subexponential algorithms for directed
connectivity problems}

In Section~\ref{sec:sparse-connectivity}, we develop subexponential algorithms for
several directed connectivity problems. Our approach
combines structural sparsification techniques with
counting-based algorithms. The main challenge is to
preserve reachability while substantially reducing the
number of arcs in the instance. We first develop a
sparsification technique that preserves reachability
from a prescribed root and then use it to obtain
subexponential algorithms for Directed Steiner Tree
and related problems.

%We first consider undirected connectivity problems (Section~10.1). 
The main challenge in sparsifying an
instance of Connected Dominating Set is to preserve both
domination and connectivity. To address this, we construct
a small set of \emph{anchors} $A$ from an unknown connected
dominating set $S$. The construction ensures that
$|A|=O(n/q)$ and that the vertices of $S$ have fewer than
$q$ neighbours outside $N[A]$. In particular, if
$U=V(G)\setminus N[A]$, then
$S\subseteq P$, where
\[
 P=\{v\in V(G):|N(v)\cap U|<q\}.
\]
The set $A$ dominates $N[A]$, while the remaining
domination requirements can be preserved by retaining
the edges between $P$ and $U$.

The connectivity requirement is more delicate. We show
that there is a set $W\subseteq S$ of size at most
$2|A|$ such that the connectivity between the anchors
in $G[S\cap N[A]]$ is already captured by $G[A\cup W]$.
This allows us to preserve connectivity using only a
small set of additional vertices. By enumerating the
possible choices of these vertices, we obtain a family
of annotated instances $(H,K,P)$, where $K$ is a
prescribed subset of the solution and $P$ is the set
of allowed vertices. The family has size
$2^{O(n\log(q+1)/q)}$, and every connected dominating
set of $G$ is represented in at least one of these
instances. Moreover, every feasible solution to an
annotated instance is also a connected dominating set
of the original graph. This gives the required
sparsification while preserving the optimum.
The same general approach, with suitable changes to
the local constraints, also applies to Connected
Vertex Cover. For Maximum Leaf Spanning Tree, we
combine the relation between its internal vertices
and connected dominating sets with a linear-size
kernel to obtain a subexponential algorithm
parameterized by the requested number of leaves.

We next turn to directed connectivity problems
(Section~10.2). Here, the central difficulty is to
preserve reachability from a specified root. We prove
that, for every threshold $b$, one can construct a
family of $n^{O(n/b+1)}$ spanning subdigraphs, each
with at most $n(b+1)$ arcs, such that every rooted
vertex set remains reachable from the root in at
least one member of the family. The construction
uses a small ordered list of vertices with many
previously uncovered out-neighbours. For a listed
vertex, we retain its arcs to newly covered vertices,
while for every unlisted vertex we retain only a
bounded number of its remaining outgoing arcs.
This gives sparse subdigraphs without losing the
reachability structure of a feasible solution.

We use this sparsification to obtain a subexponential
algorithm for Directed Steiner Tree under the
Counting $d$-SAT assumption. The main idea is to
represent a candidate solution by selecting a parent
arc for every selected vertex other than the root.
To enforce connectivity, we introduce a two-colouring
of the selected vertices and require the endpoints
of every chosen arc to have the same colour. If the
chosen arcs have $c$ weakly connected components,
there are exactly $2^{c-1}$ compatible colourings,
since the colour of the root is fixed. Thus, counting
these colourings modulo two eliminates disconnected
choices and retains precisely the rooted out-trees.
We then use random arc weights to isolate a unique
minimum-weight feasible tree. The resulting parity
count can be encoded as a fixed-width CNF formula
using a digit-based representation of the parent
choices, allowing us to apply the Counting $d$-SAT
assumption. The same framework also yields an
algorithm for unit-vertex-cost Strongly Connected
Steiner Subgraph, by applying the reachability
sparsification to both the original digraph and
its reversal.

Finally, we use the Directed Steiner Tree algorithm
to obtain an algorithm for Maximum Leaf Out-Branching.
The key observation is that the internal vertices of
an out-branching form a rooted dominating set.
We encode this condition as a Directed Steiner Tree
instance by introducing a sink terminal for every
original vertex, reachable from the vertex itself
and all its in-neighbours. This establishes a direct
correspondence between minimum rooted dominating
sets and minimum-cost Steiner trees, up to the
contribution of the root.

We also consider Maximum Leaf Out-Branching
parameterized by the requested number of leaves
(Section~10.2.1). A direct application of the
preceding algorithm is not sufficient, since the
available kernel can have quadratically many vertices
in the leaf parameter. Instead, we exploit the
structural reductions of Daligault and Thomassé,
which yield a set of $O(k)$ special vertices such
that every component outside this set is a
\emph{weak bipath}, that is, a digraph whose
underlying undirected graph is a path and which
contains both orientations of every edge. The
structure of an out-branching restricts how a
solution can interact with these paths and the
special vertices. We exploit this restriction to
construct smaller instances while preserving the
existence of an out-branching with at least $k$
leaves, and then apply the algorithm developed
above.

\subsection{Coloring from Small Boundary Constraints}\label{sec:overview-coloring}
Fix $q\ge2$. We first show that under the Quantitative $d$-{\sc SAT} Assumption,
{\sc $q$-Coloring} on an $n$-vertex graph with vertex-cover number $k$
has a deterministic algorithm running in time
$2^{\mathcal O_q(k\eta(k)/\sqrt{\lambda(k)})}n^{\mathcal O_q(1)}$
(Corollary~\ref{cor:coloring-vc}). The same holds for
{\sc List $q$-Coloring} with lists contained in $[q]$.
Towards this, we keep variables only for a vertex cover $X$
and express when its coloring extends to the rest of the graph.

\smallskip\noindent
\textcolor{overviewheading}{\emph{Encoding only a vertex cover.}}
Since $G-X$ is independent, its vertices can be colored separately
once $X$ is colored. Extension fails exactly when an outside vertex
has every allowed color blocked by its neighbors in $X$.
Introduce a bit $z_{x,c}$ for each $x\in X$ and $c\in[q]$,
indicating that $x$ receives color $c$. Clauses require exactly one
allowed color per boundary vertex and different colors on adjacent
boundary vertices. For each outside vertex, forbid every choice of
boundary neighbors that blocks all its allowed colors. For an outside
vertex with list $\{1,2,3\}$, if $x_1,x_2,x_3$ block these colors, add
$\neg z_{x_1,1}\lor\neg z_{x_2,2}\lor\neg z_{x_3,3}$.
Each obstruction uses at most $q$ assignments. Thus the formula has
width at most $q$ and only $q|X|$ variables, regardless of the number
of outside vertices (see the encoding before Lemma~\ref{lem:vc-extension}).

Since $k\le n$, this also gives a conditional deterministic
$2^{o(n)}$ algorithm for every fixed $q$. Independent work of
Zamir~\cite{Color-Zamir2026} and Pratt~\cite{Color-Pratt2026} gives
unconditional randomized $(2-\varepsilon_q)^n$ algorithms, for some
$\varepsilon_q>0$. Our subexponential bound is conditional on the
SAT assumption.

\smallskip\noindent
\textcolor{overviewheading}{\emph{Extending to bounded treedepth.}}
Suppose $G-X$ has treedepth at most a fixed $d\ge1$.
Outside vertices now interact, but failed extension still has a
small certificate. The argument follows the small-certificate construction
of Jaffke and Jansen~\cite[Lemma~11]{JJ}.
To see this, let $r$ be the root of an elimination tree for a component whose
coloring cannot be extended. Try assigning a color $c$ to $r$.
If a neighbor of $r$ in $X$ already has color $c$, that neighbor
blocks this choice. Otherwise, remove $c$ from the allowed colors
of every neighbor of $r$ below it. At least one component below
$r$ must then be uncolorable; otherwise, colorings of all these
components together with $r$ colored $c$ would give an extension.  Recursing on one such component for each
color gives a certificate involving at most $q^d$ boundary vertices.
Their assigned colors alone prevent extension; other boundary
vertices impose no restrictions. Forbidding all such partial
assignments gives a formula with $q|X|$ variables and width at most
$q^d$ (Lemmas~\ref{lem:td-extension} and~\ref{lem:td-coloring-sat}).

Consequently, for minimum treedepth-$d$ modulator size $k$, the
running time is 
\[ 2^{\mathcal O_{q,d}(k\eta(k)/\sqrt{\lambda(k)})}n^{\mathcal O_{q,d}(1)}\]
(Corollary~\ref{cor:q-coloring-treedepth}). We remark that a modulator need not be
supplied: repeatedly remove $2^d$ consecutive vertices from a
root-to-leaf path of the current DFS forest whenever possible.
Every removed path meets every treedepth-$d$ modulator, so the removed
set $X'$ has size at most $2^d k$. At termination, the DFS forest
is an elimination forest of height at most $2^d-1$. Applying the
encoding with this fixed depth still gives $\mathcal O_{q,d}(k)$
variables and fixed clause width.

\smallskip\noindent
\textcolor{overviewheading}{\emph{Barrier for extension to feedback vertex set number.}}
Forests can contain arbitrarily long paths, so their treedepth is
unbounded and the certificate argument gives no fixed clause width.
For every fixed $q\ge3$, Lokshtanov, Marx, and
Saurabh~\cite[Theorem~4 and Lemma~14]{LMS} show that a deterministic
$(q-\varepsilon)^{\operatorname{fvs}(G)}n^{\mathcal O(1)}$ coloring
algorithm, for any fixed $\varepsilon\in(0,1)$, would give a
deterministic $(2-\delta)^N|F|^{\mathcal O(1)}$ algorithm for
unrestricted {\sc CNF-SAT}, for some $\delta>0$.
Thus weak SETH for unrestricted {\sc CNF-SAT} rules out this
fixed-base improvement and, in particular, subexponential dependence
on $\operatorname{fvs}(G)$. Our fixed-width SAT assumption does not
itself supply such an unrestricted-CNF algorithm; see
Section~\ref{sec:coloring-sat-lower-bounds}.

\subsection{MaxSAT Above Half: Shortening Long Clauses}\label{sec:overview-maxsat}
In {\sc MaxSAT Above Half}, the input is a multiset of $m$ nonempty
clauses, and we ask for an assignment satisfying at least
$\lceil m/2\rceil+k$ of them. Repeated clause occurrences count
separately. Under the Clause-Based $d$-{\sc SAT} Assumption, used
only at width three, we obtain a deterministic algorithm with running
time $\rate{k}|I|^{\mathcal O(1)}$ that returns a qualifying assignment
or correctly reports that none exists (Theorem~\ref{S:thm:main}).
The obstacle is that a small number of clauses need not give a small
encoding: the clauses themselves may be long.

\smallskip\noindent
\textcolor{overviewheading}{\emph{Reducing the total target.}}
The half-clause guarantee comes from a uniformly random truth
assignment: each nonempty clause is satisfied with probability at
least $1/2$. By linearity of expectation, the expected number of
satisfied clauses is at least $m/2$, so some assignment satisfies
at least $\lceil m/2\rceil$ clauses. The parameter $k$ asks for
additional satisfied clauses beyond this guarantee.

We first turn this question into ordinary {\sc MaxSAT} with a small
\emph{total target} $K$: satisfy at least $K$ clauses in total,
rather than $K$ clauses above a guarantee. For $k\ge1$, classical
above-half preprocessing~\cite{S-abovehalf} either finds an assignment meeting the
original target or produces an equivalent instance with at most
$10k-3$ clauses and total target $K\le6k-1$; the case $k=0$ is solved directly.
The standard kernel for total-target {\sc MaxSAT} then either
solves this instance or leaves at most $K$ variables and $2K$
clauses, with a target no larger than $K$. Both reductions permit
recovery of an assignment for the original instance. Even with
these bounds, there may still be $\mathcal O(K^2)$ literal
occurrences, so directly encoding every clause evaluation is too
expensive.

\smallskip\noindent
\textcolor{overviewheading}{\emph{Branching on a short part of a long clause.}}
During branching, we distinguish the clauses we want to satisfy from
the conditions that define a branch. The remaining original clause
occurrences are called \emph{soft clauses}: each contributes one to
the score if satisfied and zero otherwise. A soft clause is allowed
to be false. We also introduce \emph{hard clauses}, which every
assignment considered in that branch must satisfy; they do not
contribute to the score. Initially all clauses are soft and there
are no hard clauses. Each branch also keeps a tally of original
clauses already known to be satisfied. Its goal is to satisfy enough
remaining soft clauses to reach the target after adding this tally.

Choose a cutoff $w\ge3$. If a soft clause $C$ has more than $w$
literals, choose $w$ of them and let $E$ be their disjunction.
Split into the following two cases.
\begin{enumerate}
\item \emph{$E$ is true.} Add $E$ as a hard clause. This guarantees
that $C$ is satisfied, so remove this occurrence of $C$ from the
soft clauses and increase the tally by one. The new hard clause
ensures that every assignment in this branch justifies this credit.
\item \emph{$E$ is false.} Fix all its literals to false and simplify
every clause. This shortens $C$, whose remaining literals may still
satisfy it later. Every soft clause made true is removed and added
to the tally; one made false is removed without credit. If a hard
clause becomes false, discard the branch.
\end{enumerate}
These cases partition the assignments and preserve their scores.
For example, if $C=x_1\vee x_2\vee x_3\vee x_4$ and $w=3$,
the first branch requires $x_1\vee x_2\vee x_3$ and counts $C$
as already satisfied. The second fixes $x_1=x_2=x_3=0$, leaving
the soft clause $x_4$ to determine whether $C$ contributes to the score.

The two cases make different kinds of progress: the first removes
a soft-clause occurrence, while the second fixes $w$ distinct
unset variables. Here we use the preprocessing that removes repeated
literals within clauses and accounts for tautologies before branching.
Thus the measure $\mu=$ number of unset variables $+$ number of
remaining soft-clause occurrences starts at most $3K$ and decreases
by at least one or $w$, respectively. Hard clauses are excluded
from this measure, so replacing a soft clause by a hard one counts
as progress. The leaf count therefore satisfies
$L(\mu)\le L(\mu-1)+L(\mu-w)$, giving
$2^{\mathcal O(K\log w/w)}=2^{\mathcal O(k\log w/w)}$ leaves
(Lemma~\ref{S:lem:branch}).

We stop when every soft clause has length at most $w$.
Every hard clause was introduced with $w$ literals and can only
shrink. Moreover, a branching step replaces one soft clause by
one hard clause or merely simplifies clauses, so their combined
number never exceeds $2K$. Each leaf therefore has at most $2K$
clauses in total, all of length at most $w$.

\smallskip\noindent
\textcolor{overviewheading}{\emph{Encoding and balancing the two costs.}}
At each leaf, we build a Boolean circuit whose output for each
remaining clause is $1$ exactly when that clause is satisfied.
For a hard clause, we require this output to be $1$. For a
soft-clause occurrence, we count its output toward the score.
A counter then requires at least $K-t$ of the remaining soft
clauses to be satisfied, where $t$ is the tally of clauses already
satisfied along the branch. We encode every gate by clauses that
force its output to equal the result of its operation. Together
with the counter and the required outputs, this gives a 3-SAT
formula with $\mathcal O(Kw)$ variables and clauses. Satisfying
this formula is equivalent to meeting the target in that branch.

The clause-based SAT assumption solves each leaf formula in time
$2^{\mathcal O(Kw/\sqrt{\lambda(K)})}|I|^{\mathcal O(1)}$.
Multiplying this cost by the number of leaves gives total time
$2^{\mathcal O(K\log w/w+Kw/\sqrt{\lambda(K)})}|I|^{\mathcal O(1)}$.
The first term in the exponent is the cost of branching; the
second is the cost of solving a leaf. A smaller cutoff $w$
reduces the second term but increases the first. Choosing
$w=\Theta(\lambda(K)^{1/4}\sqrt{\eta(K)})$, rounded to an integer
at least three, balances the two terms and yields
$2^{\mathcal O(K\sqrt{\eta(K)}/\lambda(K)^{1/4})}|I|^{\mathcal O(1)}$.
Since the above-half preprocessing gives $K=\mathcal O(k)$, this
is the stated bound in terms of $k$. To recover an assignment,
we fix the original variables one at a time, each time retaining
a value for which the formula remains satisfiable, and then
undo the preprocessing.

If every original clause has length at most a fixed $d$, the
above-half preprocessing leaves only $\mathcal O_d(k)$ literal
occurrences across all remaining clauses. The same circuit
encoding therefore uses $\mathcal O_d(k)$ variables and clauses,
without any branching to shorten clauses. Applying the
clause-based SAT assumption directly gives the stronger running
time $2^{\mathcal O_d(k/\sqrt{\lambda(k)})}|I|^{\mathcal O(1)}$.

%{\color{red}\noindent\textbf{Author note.} Explain how the sparse certificates give weighted-counting algorithms for \textsc{Connected Dominating Set}, \textsc{Connected Vertex Cover}, and \textsc{Max Leaf Spanning Tree}. For the directed problems, explain how we certify reachability for \textsc{Directed Steiner Tree} and unit-vertex-cost \textsc{Strongly Connected Steiner Subgraph}. For \textsc{Maximum Leaf Out-Branching}, explain how we pass from graph order to the leaf target and what the unconditional approximate kernel preserves.\par}

% !TeX root = stoc-submission.tex
\section{Preliminaries}\label{sec:input-conventions}

We use $\log$ and $\ln$ for the binary and natural logarithms, respectively. As in Section~\ref{sec:intro}, write $\lambda(t)\coloneqq \log_{2}(t+2)$ and $\eta(t)\coloneqq \log_{2}\bigl(\log_{2}(t+4)\bigr)$. The additive shifts ensure that both functions are positive for all $t\geq 0$ without changing their asymptotic growth rates. A CNF formula has \emph{width at most $d$} if every clause contains at most $d$ literals. For fixed $d$, we call the corresponding satisfiability problem $d$-{\sc SAT}. We write $|I|$ and $|F|$ for the lengths of the explicit binary encodings of an instance $I$ and a formula $F$, respectively, and assume that both encodings are nonempty. We write $\poly(s)$ for $s^{\mathcal{O}(1)}$ and $\operatorname{bits}(a)$ for the length of the binary encoding of an integer $a$. Subscripts on $\mathcal{O}$ and $\poly$ indicate that the hidden constants and polynomial degrees may depend on the specified fixed quantities. Running-time bounds for graph problems are stated for graphs with at least one vertex; instances with no vertices are handled separately in constant time.

% Withheld from the STOC draft: Max-Cut and related algorithms.
% 
% \paragraph{Graphs, Set Systems, and Constraints.}
% Input graphs are finite and simple unless stated otherwise. For a graph $G$, write $V(G)$ and $E(G)$ for its vertex and edge sets, $G[S]$ for the subgraph induced by $S\subseteq V(G)$, and $G-S=G[V(G)\setminus S]$. The open neighborhood of $v$ is $N_G(v)$, its closed neighborhood is $N_G[v]=N_G(v)\cup\{v\}$, and $N_G(S)=(\bigcup_{v\in S}N_G(v))\setminus S$. We omit the subscript when the graph is clear. Parallel attachment edges can occur in the intermediate {\sc FVS} reductions. The weighted directed-cut extension in Appendix~\ref{Q:sec:csp} also allows repeated arcs. Set-system universes are explicitly listed. Elements not occurring in any constraint may be irrelevant to decision but still contribute to exact counts. Families contain no repeated sets unless an objective uses multiplicity, as in {\sc MaxSAT}, or an indexed family is explicitly specified. In Section~\ref{B:sec:coverincidence}, equal indexed sets represent distinct choices. In particular, equal neighborhoods of different vertices must remain distinct when counting dominating sets. Constraint domains and arities are fixed where stated, and predicates are explicitly evaluable on their scopes. Repeated variables in a scope are identified before applying a bound based on arity.

\paragraph{Graphs, Set Systems, and Constraints.}
Input graphs are finite and simple unless stated otherwise. For a graph $G$, write $V(G)$ and $E(G)$ for its vertex and edge sets, $G[S]$ for the subgraph induced by $S\subseteq V(G)$, and $G-S=G[V(G)\setminus S]$. The open neighborhood of $v$ is $N_G(v)$, its closed neighborhood is $N_G[v]=N_G(v)\cup\{v\}$, and $N_G(S)=(\bigcup_{v\in S}N_G(v))\setminus S$. We omit the subscript when the graph is clear. The sparsification step for {\sc Feedback Vertex Set} also applies to loopless multigraphs, where parallel attachment edges are counted separately. Set-system universes are explicitly listed. Elements not occurring in any constraint may be irrelevant to decision but still contribute to exact counts. Families contain no repeated sets unless an objective uses multiplicity, as in {\sc MaxSAT}, or an indexed family is explicitly specified. In Section~\ref{B:sec:coverincidence}, equal indexed sets represent distinct choices. In particular, equal neighborhoods of different vertices must remain distinct when counting dominating sets. Constraint domains and arities are fixed where stated, and predicates are explicitly evaluable on their scopes. Repeated variables in a scope are identified before applying a bound based on arity.

\begin{definition}[Frequency and support.] \label{def:hs-rank-frequency} \label{def:hs-support} Let $\mathcal F\subseteq 2^U$ be a set family. For $u\in U$, let $f(u)\coloneqq |\{F\in\mathcal F : u\in F\}|$. The \emph{frequency} of $\mathcal F$ is $\max_{u\in U}f(u)$.
%, with value zero when $U$ is empty. 
Its \emph{support} is $\supp(\mathcal F)\coloneqq\bigcup_{F\in\mathcal F}F$, the elements occurring in at least one set. \end{definition}

%\todo{Should we keep the following two paragraphs on budgets and arithmetic and on total running time?}
%\paragraph{Budgets and Arithmetic.}Budgets are integers; negative budgets are handled before the main reduction. For a constraint that selects at most $k$ objects from a universe $U$, replacing $k$ by $\min\{k,|U|\}$ preserves feasibility. A budget on numerical weights cannot in general be capped at $|U|$. All numerical inputs are binary, and their bit lengths count toward $|I|$. Unless a weighted variant is explicitly stated, a solution's weight is its cardinality. Arithmetic is exact and charged in bit operations. For example, any count of subsets of an $n$-element universe is at most $2^n$ and therefore has at most $n+1$ bits. Products, sums, and binomial coefficients are computed in time polynomial in their operand lengths; the reductions account for those lengths and for the size of the output.

%\paragraph{Total Running Time.}We include formula construction, all solver calls, and solution recovery in our running-time bounds. If the reduction makes $B$ calls and recovery makes $R$ further calls, each costing at most $T$, while the remaining work costs $P$, the total is at most $P+(B+R)T$. For a randomized algorithm, $p$ denotes the success probability of the whole trial, including sampling, isolation, and the subsequent solver. Provided every reported solution is valid, $\lceil p^{-1}\ln(1/\delta)\rceil$ independent trials reduce the failure probability to at most $\delta$, for $0<\delta<1$.

\section{{\sc SAT} Assumptions and Encoding Tools}\label{sec:assumptions}\label{B:sec:assumptions}\label{sec:sat-tools}
We state the {\sc SAT} assumptions used by our algorithms, explain their consequences for fixed clause widths, and give the Boolean encodings and solution-recovery procedures used in the reductions.

\subsection{Assumptions for Deciding {\sc SAT}}\label{sec:decision-assumptions}
We state three assumptions on the running time of algorithms for
deciding satisfiability. Each result below specifies the assumption
it uses.

For the decision assumptions, $F$ is a CNF formula with $N$ occurring
variables, $M$ distinct clauses, and clause width at most $d$.
All algorithms below are uniform, and all polynomial input factors
have fixed exponents.

% The box titles carry the existing assumption counter and labels.
% Styling is local to these three decision assumptions.
\begingroup
\tcbset{decision assumption/.style={
  enhanced,coltext=black,coltitle=black,fonttitle=\bfseries,
  boxrule=.8pt,arc=3mm,left=10pt,right=10pt,top=10pt,bottom=8pt,
  before skip=12pt,after skip=10pt,
  attach boxed title to top left={xshift=10pt,yshift=-2mm},
  boxed title style={colback=white,colframe=white,boxrule=0pt,
    arc=1mm,left=4pt,right=4pt,top=2pt,bottom=2pt}}}

\refstepcounter{assumption}\label{ass:Q}
\begin{tcolorbox}[after eth outline,colframe=AfterETHHypothesisLine,title={Subexponential {\sc 3-SAT} Assumption~(\theassumption)}]
There is a deterministic algorithm that decides whether a given
3-CNF formula $F$ on $N$ occurring variables is satisfiable in time
$2^{o(N)}|F|^{\mathcal{O}(1)}$.
\end{tcolorbox}

Both OpenAI~\cite{OpenAI-ETH} and Claude
(Anthropic)~\cite{sat} give deterministic subexponential algorithms
for exactly counting the satisfying assignments of CNF formulas
of every fixed clause width,
and hence for deciding satisfiability. We use this assumption when
our reductions need a subexponential algorithm without a specified
quantitative rate.

\refstepcounter{assumption}\label{ass:D}\label{B:eq:D}
\begin{tcolorbox}[after eth outline,colframe=AfterETHHypothesisLine,title={Quantitative $d$-{\sc SAT} Assumption~(\theassumption)}]
There is a single deterministic algorithm that, for every clause
width $d$, decides whether a given CNF formula $F$ of width at most
$d$ is satisfiable in time
$2^{\mathcal{O}(\min\{d^2N\eta(N)/\sqrt{\lambda(N)},\,dM/\sqrt{\lambda(M)}\})}|F|^{\mathcal{O}(1)}$,
where
\[
  \lambda(t)=\log_2(t+2),
  \qquad
  \eta(t)=\log_2\!\bigl(\log_2(t+4)\bigr).
\]
The constant in the exponential bound and the exponent of the
polynomial input factor are absolute and independent of $d$.
\end{tcolorbox}

Claude (Anthropic)~\cite[Theorem~1]{sat} gives this running-time
bound for exact counting, with a constant independent of the clause
width. Deciding whether the number of satisfying assignments is
positive gives the stated satisfiability algorithm.

\refstepcounter{assumption}\label{ass:D3M}\label{S:eq:premise}
\begin{tcolorbox}[after eth outline,colframe=AfterETHHypothesisLine,title={Clause-Based $d$-{\sc SAT} Assumption~(\theassumption)}]
There is a single deterministic algorithm that, for every clause
width $d$, decides whether a given CNF formula $F$ of width at most
$d$ is satisfiable in time
$2^{\mathcal{O}(dM/\sqrt{\lambda(M)})}|F|^{\mathcal{O}(1)}$,
where $\lambda(t)=\log_2(t+2)$.
The constant in the exponential bound and the exponent of the
polynomial input factor are absolute and independent of $d$.
\end{tcolorbox}

Claude (Anthropic)~\cite[Theorem~1]{sat} gives this clause-based
bound for exact counting, and hence also for deciding satisfiability.
We state it separately because some reductions need only this
consequence of the Quantitative $d$-{\sc SAT} Assumption.
Our reductions use this assumption with $d=3$.
\endgroup

The Quantitative $d$-{\sc SAT} Assumption implies the Clause-Based
$d$-{\sc SAT} Assumption directly and the Subexponential {\sc 3-SAT}
Assumption by taking $d=3$. The Subexponential {\sc 3-SAT} Assumption does not
specify either quantitative rate. This distinction matters when a
reduction produces more than linearly many variables or clauses in
the parameter. None of these decision assumptions is used to infer
an algorithm for exact or weighted counting.

The Subexponential {\sc 3-SAT} Assumption also gives subexponential algorithms for every fixed clause width.

\begin{proposition}\label{prop:fixedwidth}
Under the Subexponential {\sc 3-SAT} Assumption, for every fixed $d\ge3$, there is a deterministic algorithm deciding $d$-{\sc SAT} on $N$ variables in time $2^{o(N)}|F|^{\mathcal{O}_d(1)}$.
\end{proposition}
This is a standard consequence of the sparsification lemma of Impagliazzo, Paturi, and Zane~\cite{IPZ}; see also~\cite[Theorems~14.3 and~14.5]{book}. Sparsification reduces a fixed-width formula to sparse instances, each of which can be converted to 3-CNF with only a linear increase in the number of variables. Applying the assumed subexponential {\sc 3-SAT} algorithm yields the claim.

The Strong Exponential Time Hypothesis (SETH) states that, for every $\varepsilon\in(0,1)$, there is a fixed $d\ge3$ for which no deterministic algorithm decides $d$-{\sc SAT} in time $(2-\varepsilon)^N|F|^{\mathcal{O}(1)}$~\cite{IPZ,book}. Proposition~\ref{prop:fixedwidth} gives a subexponential algorithm for every fixed $d$, and therefore the Subexponential {\sc 3-SAT} Assumption falsifies SETH.

\begin{tcolorbox}[after eth outline,colframe=AfterETHHypothesisLine,title={Hypotheses not known to be ruled out}]
The assumptions above falsify ETH and fixed-width SETH. They do not,
by themselves, establish that any of the following hypotheses is false.
All algorithmic hypotheses here concern uniform deterministic algorithms
and include a factor $|F|^{\mathcal O(1)}$ with a fixed exponent.
\begin{itemize}
\item \emph{Fixed-power Weak ETH.} For every fixed $\varepsilon\in(0,1)$,
there is no algorithm for {\sc 3-SAT} on $N$ variables running in
$2^{\mathcal O(N^{1-\varepsilon})}|F|^{\mathcal O(1)}$ time.
\item $\mathrm{FPT}\ne\mathrm{W[1]}$.
\item \emph{No subexponential algorithm for unrestricted {\sc CNF-SAT}.}
There is no single algorithm handling all clause widths in
$2^{o(N)}|F|^{\mathcal O(1)}$ time.
\item \emph{Weak SETH for unrestricted {\sc CNF-SAT}.}
For every fixed $\varepsilon\in(0,1)$, there is no single algorithm
handling all clause widths in
$(2-\varepsilon)^N|F|^{\mathcal O(1)}$ time.
\end{itemize}
Weak SETH implies the preceding no-subexponential hypothesis;
we use only this direction. Proposition~\ref{prop:unrestricted-cnf-wone} shows that
$\mathrm{FPT}\ne\mathrm{W[1]}$ excludes an \emph{effectively}
subexponential unrestricted {\sc CNF-SAT} algorithm: the convergence
of its exponent to $o(N)$ must have the computable bound specified
there. We assert no converse. Fixed-power Weak ETH is a separate
hypothesis about {\sc 3-SAT}; the stated quantitative bounds improve
its exponent by logarithmic factors, not by a fixed power of $N$.
These observations do not prove that the hypotheses are jointly
consistent with our assumptions.
\end{tcolorbox}

\subsection{Assumption for Exact {\sc SAT} Counting}\label{sec:counting-assumptions}
Even more remarkably, these algorithms can compute the exact number of satisfying assignments in subexponential time for every fixed clause width $d$. Although a formula on $N$ variables may have as many as $2^N$ satisfying assignments, the algorithms count them without enumerating them. We state below the quantitative counting assumption used by our reductions.

The input specifies the set of variables over which assignments are counted, including any variables that occur in no clause.

\begingroup
\tcbset{decision assumption/.style={
  enhanced,coltext=black,coltitle=black,fonttitle=\bfseries,
  boxrule=.8pt,arc=3mm,left=10pt,right=10pt,top=10pt,bottom=8pt,
  before skip=12pt,after skip=10pt,
  attach boxed title to top left={xshift=10pt,yshift=-2mm},
  boxed title style={colback=white,colframe=white,boxrule=0pt,
    arc=1mm,left=4pt,right=4pt,top=2pt,bottom=2pt}}}

\refstepcounter{assumption}\label{ass:C0}\label{B:eq:C0}
\begin{tcolorbox}[after eth outline,colframe=AfterETHHypothesisLine,title={Counting $d$-{\sc SAT} Assumption~(\theassumption)}]
For every fixed clause width $d$, there is a deterministic algorithm that returns the exact number of satisfying assignments of a CNF formula $F$ of width at most $d$ in time
$|F|^{\mathcal{O}_d(1)}\,2^{\mathcal{O}_d(N\eta(N)^2/\sqrt{\lambda(N)})}$,
where $\lambda(t)=\log_2(t+2)$ and
$\eta(t)=\log_2\!\bigl(\log_2(t+4)\bigr)$.
Here $N$ counts all Boolean variables listed in the input, including those that appear in no clause. The input length $|F|$ includes this list. The hidden constants and polynomial exponent may depend on $d$.
\end{tcolorbox}
\endgroup

The exact counting algorithm of OpenAI~\cite{OpenAI-ETH} satisfies this bound for every fixed clause width.

Variables that appear in no clause still contribute to the count. For example, if a formula has five satisfying assignments on its occurring variables and two additional unused variables, then it has $5\cdot 2^2=20$ satisfying assignments in total. In general, we count assignments on the occurring variables and multiply by $2^u$, where $u$ is the number of unused variables.

\subsection{Boolean Encodings and Solution Recovery}\label{B:sec:circuits}
Many decision problems considered in this paper ask whether there is a solution of size at most $k$ satisfying certain additional conditions. For example, in the {\sc SAT} encoding of {\sc Vertex Cover}, an edge clause requires at least one endpoint of the edge to be selected. A separate constraint bounds the number of selected vertices by $k$, as in the encoding in Section~\ref{sec:vc-linear-encoding}. Weighted problems similarly require a bound on the total weight of the selected elements. Since our {\sc SAT} running times depend on the number of variables, we need compact encodings of these bounds. We first give such encodings for cardinality and weighted sums, then describe how to encode Boolean circuits in 3-CNF and how to recover a solution using decision or parity queries.

In {\sc Min-Weight $d$-SAT}, we ask whether a $d$-CNF formula $F$ on variables $x_1,\ldots,x_a$ has a satisfying assignment with at most $k$ ones. To count these assignments, we encode $x_1+\cdots+x_a\leq k$ by a formula $B$ and count the satisfying assignments of $F\land B$. For example, when $F\coloneqq(x_1\lor x_2)$ and $k\coloneqq 1$, exactly two assignments qualify, namely $(1,0)$ and $(0,1)$. If $B$ allows $(1,0)$ to extend to a satisfying assignment with either value of an auxiliary variable $y$, then $F\land B$ counts $(1,0)$ at least twice.

% TODO: When reviewing this budget encoding, consider whether the earlier “Budgets and Arithmetic” and “Total Running Time” paragraphs are needed.
For decision, each input assignment satisfying the bound must have at least one satisfying extension to $B$, and each assignment violating the bound must have none. For counting, each assignment satisfying the bound must have exactly one such extension. Lemma~\ref{B:lem:counters} constructs a budget formula with this \emph{unique-extension property} using $\mathcal{O}(a)$ variables and clauses.

\begin{lemma}\label{B:lem:counters}
Let $x_1,\ldots,x_a$ be Boolean variables, where $a\geq 1$, and let $k$ be an integer with $0\leq k\leq a$. In polynomial time, we can construct a 3-CNF formula $B$ with $\mathcal{O}(a)$ variables in total, including $x_1,\ldots,x_a$, and $\mathcal{O}(a)$ clauses. Every assignment to $x_1,\ldots,x_a$ with at most $k$ ones extends to exactly one satisfying assignment of $B$. An assignment with more than $k$ ones has no satisfying extension.
\end{lemma}
\begin{proof}
We construct a Boolean circuit that computes the sum $S\coloneqq x_1+\cdots+x_a$ in binary and outputs one exactly when $S\leq k$.

The circuit computes $S$ by adding pairs of partial sums in a balanced binary tree. For example, with eight inputs, the first level computes the four pair sums $p_i\coloneqq x_{2i-1}+x_{2i}$ for $1\leq i\leq 4$. The second level computes $q_1\coloneqq p_1+p_2$ and $q_2\coloneqq p_3+p_4$, and the last level computes $S=q_1+q_2$. The four pair sums require two bits each, the next two sums require three bits each, and the final sum requires four bits. Thus each successive level has half as many additions, while each partial sum requires only one more bit.

For general $a$, let $A$ be the smallest power of two at least $a$. We append $A-a$ constant zero bits, so the tree has $A<2a$ leaves. At level $j$, for $1\leq j\leq\log_2 A$, the circuit performs $A/2^j$ additions. Each operand is the sum of $2^{j-1}$ input bits, so its value is at most $2^{j-1}$ and fits in $j$ bits. To add two such operands, the circuit passes a carry from the least significant position to the most significant. At each position, a constant number of bounded-fan-in gates computes the sum bit and the outgoing carry from the two operand bits and the incoming carry. Each addition therefore uses $\mathcal{O}(j)$ gates. Since $\sum_{j\geq 1}j/2^j=2$, the total number of gates in the tree is
\[
 \mathcal{O}\!\left(\sum_{j=1}^{\log_2 A}\frac{Aj}{2^j}\right)
 =\mathcal{O}(A)=\mathcal{O}(a).
\]
When $a=1$, the circuit uses $S=x_1$ directly.

To compare $S$ with $k$, we pad their binary representations with leading zeros to the same length. The circuit reads the bits from most to least significant and records whether the prefixes read so far are equal and whether the prefix of $S$ is smaller. Each new pair of bits updates these two flags using a constant number of gates. At the last position, their disjunction is one exactly when $S\leq k$. The comparison uses $\mathcal{O}(\log(a+2))$ gates, so the entire circuit has $\mathcal{O}(a)$ gates.

Applying the circuit-to-3-CNF conversion proved below in Lemma~\ref{B:lem:tseitin} gives, in polynomial time, a formula $B$ with $\mathcal{O}(a)$ variables and clauses and the required unique-extension property.
\end{proof}

\paragraph{Weighted budgets.}
Let $w_1,\ldots,w_a$ be nonnegative integer weights given in binary. We adapt the construction of Lemma~\ref{B:lem:counters} to encode $\sum_{i=1}^{a}w_ix_i\leq k$. The constraint is always false if $k<0$ and always true if $k\geq\sum_{i=1}^{a}w_i$. These cases also cover an empty sum and the case in which all weights are zero. For counting, we retain every input variable, including those of weight zero.

Suppose $0\leq k<\sum_{i=1}^{a}w_i$. Let $W\coloneqq\max_i w_i$ and $b\coloneqq\lceil\log_2(W+1)\rceil$. We represent $w_ix_i$ by replacing each one in the binary representation of $w_i$ with $x_i$ and keeping each zero. For example, if $w_i=5=(101)_2$, the three bits are $(x_i,0,x_i)$. Both occurrences refer to the same variable, so these bits represent zero when $x_i=0$ and five when $x_i=1$.

We pad the list with zero terms to a power of two and add the terms in a balanced binary tree as in Lemma~\ref{B:lem:counters}. At level $j$, each sum is less than $2^j\cdot 2^b=2^{b+j}$, so it fits in $b+j$ bits. There are $\mathcal{O}(a/2^j)$ additions at this level. Thus the tree uses
\[
\mathcal{O}\!\left(\sum_{j\geq 1}\frac{a(b+j)}{2^j}\right)=\mathcal{O}(ab)
\]
gates. Since $k<\sum_i w_i\leq aW$, comparing the sum with $k$ uses $\mathcal{O}(b+\log(a+2))$ additional gates. By Lemma~\ref{B:lem:tseitin}, we can construct in polynomial time a 3-CNF formula with $\mathcal{O}(a\log(W+2))$ variables and clauses. Each input assignment satisfying the weighted bound has exactly one satisfying extension, and each assignment violating it has none. The same construction handles equality and lower bounds by changing the final comparison.

\paragraph{Encoding Boolean circuits.}
Both budget constructions use a Boolean circuit to test whether the input satisfies the given bound. The following lemma gives the general conversion from a bounded-fan-in circuit to a 3-CNF formula and proves the unique-extension property used in both constructions.

\begin{lemma}\label{B:lem:tseitin}
Fix a positive integer $d$. Let $C$ be a Boolean circuit with $p$ inputs,
$g$ gates, and one output, where each gate has at most $d$ inputs.
In polynomial time, we can construct a 3-CNF formula $F$ with the $p$
input variables, $\mathcal{O}(g+1)$ auxiliary variables, and
$\mathcal{O}(g+1)$ clauses. For every input assignment
$\alpha\in\{0,1\}^p$, if $C(\alpha)=1$, then $\alpha$ extends to
exactly one satisfying assignment of $F$. If $C(\alpha)=0$, then
$\alpha$ has no satisfying extension. The constants in the size bounds
may depend on $d$.
\end{lemma}
\begin{proof}
Since $d$ is fixed, each gate can be replaced by a constant-size circuit
of two-input AND and OR gates and one-input NOT gates. Introduce a
variable for the output of each gate in the resulting circuit.
For a gate with output variable $z$, impose the appropriate equivalence
using the following clauses:
\begin{align*}
 z\leftrightarrow(x\land y)
 &:\quad (\neg z\lor x)\land(\neg z\lor y)
          \land(z\lor\neg x\lor\neg y),\\
 z\leftrightarrow(x\lor y)
 &:\quad (z\lor\neg x)\land(z\lor\neg y)
          \land(\neg z\lor x\lor y),\\
 z\leftrightarrow\neg x
 &:\quad (z\lor x)\land(\neg z\lor\neg x).
\end{align*}
If constants are needed, use one variable fixed to zero and one fixed
to one by unit clauses. Finally, add a unit clause requiring the
circuit output to be one. Let $F$ be the conjunction of all these clauses. Each gate introduces one variable and a
constant number of clauses, all of width at most three. This gives
the stated size bounds and a polynomial-time construction. Retain
all $p$ input variables, including any that the circuit does not use.

Fix an input assignment $\alpha\in\{0,1\}^p$. In a topological order
of the gates, the displayed clauses force each gate output to its value
on $\alpha$ once the values of its inputs are fixed. Together with the
unit clauses for constants, the gate clauses therefore determine a
unique extension of $\alpha$ to the auxiliary variables. This extension
satisfies the output clause exactly when $C(\alpha)=1$. Hence $\alpha$
has exactly one satisfying extension to $F$ if $C(\alpha)=1$ and none
if $C(\alpha)=0$.
\end{proof}

Lemma~\ref{B:lem:tseitin} also applies when $r\geq 1$ circuit outputs
have prescribed values. For each such output, we use the output itself
as a literal if its prescribed value is one and its negation if its
prescribed value is zero. Using $\mathcal{O}(r)$ additional gates, we
form the conjunction of these literals. By Lemma~\ref{B:lem:tseitin},
an input assignment has exactly one satisfying extension if all
prescribed values are attained and none otherwise.

A clause with $b$ literals can similarly be expressed by a circuit
of $\mathcal{O}(b)$ gates that computes their OR. Apply the lemma to
require this output to be one. We use this conversion only when
3-CNF is required; if the chosen {\sc SAT} assumption permits the
original clause width, we retain the clause without adding variables.

\paragraph{Recovering a solution.}
Once we have encoded a problem as a CNF formula, we may also want to
recover the solution represented by a satisfying assignment. It suffices
to determine the values of the variables that specify the solution.
We use self-reduction to fix these variables one at a time. In the
decision setting, each choice preserves satisfiability. In the parity
setting, we start with an odd number of satisfying assignments and
preserve this property at each step. A \emph{parity query} asks whether
the number of satisfying assignments is odd. An exact counting algorithm
answers this query by reducing its answer modulo two.

\begin{lemma}\label{B:lem:witness}
Let $F$ be a CNF formula, and let $X$ be a set of $s$ variables of $F$.
For any partial assignment $\alpha$ whose domain is contained in $X$, let $F|_{\alpha}$ denote the formula
obtained by substituting the values given by $\alpha$.
We count assignments to all variables of $F$ left unfixed by $\alpha$,
including those that no longer occur in any clause.
\begin{enumerate}
\item If $F$ is satisfiable, we can find an assignment $\alpha$ to $X$
such that $F|_{\alpha}$ is satisfiable using at most $s$ decision queries.
\item If $F$ has an odd number of satisfying assignments, we can find an
assignment $\alpha$ to $X$ such that $F|_{\alpha}$ has an odd number of
satisfying assignments using at most $s$ parity queries.
\end{enumerate}
Each query fixes some variables in $X$ and asks about the resulting
restriction of $F$. Every such restriction has at most as many variables
and clauses as $F$, and its clause width is at most that of $F$.
\end{lemma}
\begin{proof}
We process the variables in $X$ in a fixed order. At each step, let
$\alpha$ denote the assignment chosen so far. Initially, $\alpha$ is
empty and $F|_{\alpha}=F$. For decision, query
the formula obtained from the current restriction by setting the next
variable to zero. If it is satisfiable, keep zero. Otherwise keep one:
the current restriction is satisfiable, so it must have a satisfying
assignment with this variable equal to one.

For parity, let $c_0$ and $c_1$ be the numbers of satisfying extensions
obtained by setting the next variable to zero and one, respectively.
Every satisfying assignment of the current restriction belongs to
exactly one of these two cases. Hence $c_0+c_1$ is odd, and exactly one
of $c_0,c_1$ is odd. Query the zero case and keep zero if its count is
odd; otherwise keep one.

After each step, substitute the chosen value, discard satisfied clauses,
and remove false literals from the remaining clauses. These operations
do not increase the variable count, clause count, or clause width.
One query per variable proves
both bounds.
\end{proof}

\subsection{Isolation with Small Integer Weights}\label{sec:small-range-isolation}
We assign random integer weights to the elements of the universe to
\emph{isolate a solution}, that is, to make one solution the unique
minimum-weight solution. A small weight range keeps the counting
encoding short. The following bound of Ta-Shma~\cite{B-isolation}
quantifies the isolation probability guaranteed by a given weight range.

\begin{lemma}[{\cite[Theorem~2]{B-isolation}}]\label{B:lem:isolation}
Let $\mathcal A$ be a nonempty family of subsets of a universe $U$
with $|U|=u$. Assign each element $x\in U$ an independent uniform integer
weight $w(x)$ from $[R]=\{1,\ldots,R\}$, where $R\ge2$.
For each $S\in\mathcal A$, let $w(S)\coloneqq\sum_{x\in S}w(x)$.
The minimum-weight member of $\mathcal A$ is unique with probability
at least $(1-1/R)^u\ge2^{-3u/R}$.
\end{lemma}
\begin{proof}
We follow Ta-Shma's injection argument.
Positive weights ensure that every minimum is inclusion-minimal.
We may therefore restrict to the inclusion-minimal members, which
form an antichain: no distinct member contains another.
For each weight vector $w\in\{2,\ldots,R\}^u$, choose a
minimum-weight member $S$ using a fixed tie rule and put
$w'=w-\mathbf1_S$, where $\mathbf1_S$ is the indicator vector of $S$.
For every other antichain member $T$,
$w'(T)-w'(S)=w(T)-w(S)+|S\setminus T|>0$.
Indeed, $w(T)\ge w(S)$ by the choice of $S$, and $S\setminus T\neq\varnothing$
because $S$ and $T$ are distinct members of an antichain.
Thus $S$ is the unique minimum under $w'\in[R]^u$.
Since $w'$ determines its unique minimizer $S$, it also determines
$w=w'+\mathbf1_S$. The map is therefore injective, giving at least
$(R-1)^u$ isolating weight vectors out of $R^u$.
Finally, $\ln(1-1/R)\ge-2/R$ for $R\ge2$, so
$(1-1/R)^u\ge e^{-2u/R}\ge2^{-3u/R}$.
This is a counting argument; sampling the weights requires no
procedure for finding a minimum in $\mathcal A$.
\end{proof}

\section{Subexponential Algorithms for {\sc Vertex Cover}}\label{sec:vertex-cover}
Given a finite simple graph $G$ and an integer $k\geq0$, {\sc Vertex
Cover} asks for a set of at most $k$ vertices meeting every edge.
We combine the budget formula of Lemma~\ref{B:lem:counters} with the Nemhauser--Trotter kernel to obtain a 3-CNF formula with $\mathcal{O}(k)$ variables. Our {\sc SAT} assumptions therefore give running-time bounds in terms of $k$. Section~\ref{sec:split-vc} transfers these bounds to {\sc Split Vertex Deletion}.
In Section~\ref{sec:connected-vc-barrier}, we show that a deterministic algorithm for {\sc Connected Vertex Cover} with an effectively subexponential dependence on the cover size $k$ would imply $\mathrm{FPT}=\mathrm{W[1]}$.

\subsection{Encoding {\sc Vertex Cover} with Linearly Many {\sc SAT} Variables}
\label{sec:vc-linear-encoding}\label{sec:vc-adder-encoding}

We use the classical Nemhauser--Trotter kernelization
\cite{STOC-NemhauserTrotter1975,book}, including its reconstruction
guarantee.

\begin{proposition}\label{prop:nt-kernel}
There is a polynomial-time algorithm that, given $(G,k)$, either
correctly determines that $G$ has no vertex cover of size at most $k$,
or produces an induced subgraph $G'$, an integer $0\leq k'\leq k$,
and a set $P\subseteq V(G)\setminus V(G')$ such that
\begin{enumerate}
\item $|V(G')|\leq2k'$ and $|P|=k-k'$;
\item $G$ has a vertex cover of size at most $k$ if and only if $G'$
has one of size at most $k'$;
\item For every vertex cover $Y$ of $G'$ with $|Y| \le k'$, the
set $P \cup Y$ is a vertex cover of $G$ of size at most $k$.
\end{enumerate}
\end{proposition}

If the algorithm reports that no such cover exists, we return
$\mathrm{NO}$. Otherwise, let $s \coloneqq |V(G')|$. If $k' \ge s$,
then $V(G')$ is a vertex cover of $G'$ of size at most $k'$, so we
return $P \cup V(G')$ by Proposition~\ref{prop:nt-kernel}(3).
It remains to consider the case $0 \le k' < s \le 2k'$.

\begin{lemma}\label{lem:vc-sat-encoding}
Given a graph $G'$ on $s$ vertices and an integer $0 \le k' < s$,
one can construct in polynomial time a $3$-CNF formula $F$ with
$\mathcal{O}(s)$ variables and $\mathcal{O}(s+|E(G')|)$ clauses
such that $G'$ has a vertex cover of size at most $k'$ if and only
if $F$ is satisfiable. Moreover, given any satisfying assignment of $F$, one can recover a
vertex cover of $G'$ of size at most $k'$ in $\mathcal{O}(s)$ time.
\end{lemma}

\begin{proof}
For each $v\in V(G')$, let $x_v$ indicate whether $v$ is selected. We construct $F$ by taking the clause $x_u\lor x_v$ for each edge $uv\in E(G')$ and adjoining the formula from Lemma~\ref{B:lem:counters} for $\sum_{v\in V(G')}x_v\leq k'$. The edge clauses hold exactly when the selected vertices form a vertex cover. By Lemma~\ref{B:lem:counters}, a selection extends to a satisfying assignment of $F$ exactly when it is a vertex cover of size at most $k'$, and this extension is unique. The construction takes polynomial time and uses $\mathcal{O}(s)$ variables and $\mathcal{O}(s+|E(G')|)$ clauses. Given a satisfying assignment, we recover the cover in $\mathcal{O}(s)$ time by reading the $s$ selection variables.
\end{proof}

Although $G'$ may have $\mathcal{O}(k^2)$ edges, each edge contributes a clause using existing selection variables. Thus the formula has $\mathcal{O}(k)$ variables even when it has $\mathcal{O}(k^2)$ clauses. We therefore use the variable-based {\sc SAT} bound.

\begin{theorem}\label{thm:vc-adder-algorithm}\label{thm:s4-vc-direct}
Under the Quantitative $d$-SAT Assumption (Assumption~\ref{ass:D}),
{\sc Vertex Cover} can be decided deterministically in time
$2^{\mathcal{O}(k\eta(k)/\sqrt{\lambda(k)})}|I|^{\mathcal{O}(1)}$,
and a vertex cover of size at most $k$ can be found within the same
time bound whenever one exists. Under the Subexponential $3$-SAT
Assumption (Assumption~\ref{ass:Q}), the running time is
$2^{o(k)}|I|^{\mathcal{O}(1)}$.
\end{theorem}

\begin{proof}
We apply Proposition~\ref{prop:nt-kernel} and handle the direct cases
as above. In the remaining case, $s \le 2k' \le 2k$, so
Lemma~\ref{lem:vc-sat-encoding} gives an equivalent $3$-CNF formula
$F$ with $N=\mathcal{O}(k)$ variables and polynomial encoding length.

Under Assumption~\ref{ass:D}, we can decide whether $F$ is satisfiable
in time $2^{\mathcal{O}(N\eta(N)/\sqrt{\lambda(N)})}|I|^{\mathcal{O}(1)}$.
Since $t\eta(t)/\sqrt{\lambda(t)}$ is increasing for $t\ge 1$ and
scaling $t$ by a fixed constant changes this expression by at most a
constant factor, the running time is at most
$2^{\mathcal{O}(k\eta(k)/\sqrt{\lambda(k)})}|I|^{\mathcal{O}(1)}$.
Under Assumption~\ref{ass:Q}, the bound $N=\mathcal{O}(k)$ gives a
running time of $2^{o(k)}|I|^{\mathcal{O}(1)}$.

If $F$ is unsatisfiable, we return $\mathrm{NO}$. Otherwise, Lemma~\ref{B:lem:witness} of Section~\ref{B:sec:circuits} recovers the $s$ selection bits using at most $s$ additional decision queries. Each query has at most $N$ variables and clause width at most three, so recovery preserves both running-time bounds. For the resulting cover $Y$ of $G'$, Proposition~\ref{prop:nt-kernel}(3) gives the cover $P\cup Y$ of $G$ of size at most $k$.
\end{proof}

More generally, if {\sc 3-SAT} on $N$ variables is decidable in
time $T(N)|F|^{\mathcal{O}(1)}$ for a nondecreasing function $T\geq1$,
the same construction solves {\sc Vertex Cover}, including recovery,
in time $T(c(k+1))|I|^{\mathcal{O}(1)}$ for an absolute integer
constant $c$.

Theorem~\ref{thm:s4-vc-direct} gives one direction of the following equivalence. For the converse, the standard
reduction from sparse {\sc 3-SAT} to {\sc Vertex Cover},
together with the sparsification lemma, transfers a subexponential algorithm for {\sc Vertex Cover} to {\sc 3-SAT}~\cite{IPZ,ETH-survey}.
Thus, {\sc 3-SAT} admits a deterministic algorithm
subexponential in its number of variables if and only if
{\sc Vertex Cover} admits a deterministic algorithm
subexponential in its solution budget.

\subsection{A Consequence for {\sc Split Vertex Deletion}}\label{sec:split-vc}

A graph is \emph{split} if its vertex set can be partitioned into a clique and an independent set. Given a graph $G$ and a nonnegative integer $k$, {\sc Split Vertex Deletion} asks whether there is a set $S\subseteq V(G)$ of size at most $k$ such that $G-S$ is split. The reduction of Cygan and Pilipczuk~\cite{STOC-SplitVC} enumerates candidate partitions of a reduced graph. For each partition, it constructs a {\sc Vertex Cover} instance in which the edges are precisely the nonedges within the proposed clique side and the edges within the proposed independent side.

\begin{corollary}\label{cor:split-vc}
Suppose a deterministic algorithm decides {\sc Vertex Cover} on each
instance $J=(H,\ell)$ in time $T_{\rm VC}(\ell)|J|^{\mathcal{O}(1)}$,
where $T_{\rm VC}\geq 1$ is nondecreasing. Then there is a deterministic
algorithm that, given a {\sc Split Vertex Deletion} instance $I=(G,k)$,
finds a set $S\subseteq V(G)$ of size at most $k$ such that $G-S$ is
split, or correctly reports that no such set exists. Its running time is
$2^{\mathcal{O}(\log^2(k+2))}T_{\rm VC}(k)|I|^{\mathcal{O}(1)}$.
In particular, the running time is $2^{o(k)}|I|^{\mathcal{O}(1)}$
under Assumption~\ref{ass:Q} and
$2^{\mathcal{O}(k\eta(k)/\sqrt{\lambda(k)})}|I|^{\mathcal{O}(1)}$
under Assumption~\ref{ass:D}.
\end{corollary}
\begin{proof}
The reduction of Cygan and Pilipczuk~\cite{STOC-SplitVC} first produces an equivalent instance $(H,\ell)$ of {\sc Split Vertex Deletion} with $\ell\leq k$ and $(k+1)^{\mathcal{O}(1)}$ vertices. It then enumerates a family of at most $2^{\mathcal{O}(\log^2(k+2))}$ partitions $(C,D)$ of $V(H)$. For every pair of disjoint sets $K,J\subseteq V(H)$ such that $K$ is a clique and $J$ is an independent set, some partition in the family satisfies $K\subseteq C$ and $J\subseteq D$.

For each enumerated partition $(C,D)$, let $H_{C,D}$ be the graph on $V(H)$ whose edges are precisely the nonedges of $H[C]$ and the edges of $H[D]$. A set $S\subseteq V(H)$ is a vertex cover of $H_{C,D}$ if and only if $C\setminus S$ is a clique in $H$ and $D\setminus S$ is independent in $H$. By the partition guarantee, $(H,\ell)$ is therefore feasible if and only if some $H_{C,D}$ has a vertex cover of size at most $\ell$. Testing all enumerated partitions gives the claimed decision bound, since $T_{\rm VC}(\ell)\leq T_{\rm VC}(k)$.

On a yes-instance, we recover a solution by self-reduction as in Section~\ref{B:sec:circuits}. Starting with $(R,b)\coloneqq(G,k)$, we repeatedly delete a vertex $v$ for which $(R-v,b-1)$ is feasible and decrease $b$ by one, stopping when $R$ is split. While $R$ is not split, any deletion set $S$ of size at most $b$ contains such a vertex, since $S\setminus\{v\}$ is a solution for $R-v$ for every $v\in S$. The deleted vertices form a solution, and testing at most $|V(G)|$ vertices per deletion uses at most $|V(G)|\min\{k,|V(G)|\}$ additional decision queries.

The two stated bounds follow from Theorem~\ref{thm:s4-vc-direct}, since $\log^2(k+2)$ is both $o(k)$ and $o\bigl(k\eta(k)/\sqrt{\lambda(k)}\bigr)$. In the subexponential case, if $T(k)=2^{o(k)}$ is the parameter factor from Theorem~\ref{thm:s4-vc-direct}, then $T_{\rm VC}(k)\coloneqq\max_{0\leq j\leq k}T(j)$ is nondecreasing and still satisfies $T_{\rm VC}(k)=2^{o(k)}$.
\end{proof}

\section{Hitting Set via Sparsification and Hashing}\label{xa:t1}\label{sec:constraints}
% \section{Hitting Set via Sparsification and Hashing}
% \label{sec:constraints}
In {\sc $d$-Hitting Set}, the input consists of a universe $U$, a family $\mathcal F\subseteq 2^U$ in which each set has size at most $d$, and an integer $k\ge 0$. A \emph{hitting set} is a set $H\subseteq U$ such that $H\cap F\ne\varnothing$ for every $F\in\mathcal F$. We ask whether $\mathcal F$ has a hitting set of size at most $k$. Throughout this section, $d\ge 2$ is fixed and $k$ is the parameter.

Section~\ref{B:sec:hs} gives the sparsification theorem and the preprocessing used by our algorithms. Sparsification produces a collection of families in which each element occurs in a bounded number of sets. If each element occurs in at most $r$ sets of a returned family, then any set of at most $k$ elements hits at most $kr$ sets of that family. Our first {\sc SAT} encoding uses one variable for each element occurring in a returned family. For the faster algorithms, we adapt the representation of Sheng and Xiao~\cite{S4-ShengXiao}, in which a selected element is specified by its address within a bucket.

Under the Quantitative $d$-{\sc SAT} Assumption, we obtain two randomized algorithms using this representation. Let $\lambda(k)\coloneqq\log_2(k+2)$ and $\eta(k)\coloneqq\log_2\log_2(k+4)$. The first algorithm assigns each element to one random bucket and runs in time $2^{\mathcal O_d(k\eta(k)/\lambda(k)^{1/4})}|I|^{\mathcal O(1)}$. The second gives each element two random candidate buckets and runs in time $2^{\mathcal O_d(k\eta(k)^2/\sqrt{\lambda(k)})}|I|^{\mathcal O(1)}$. On a yes-instance, each algorithm finds a hitting set of size at most $k$ with probability at least $3/4$. On a no-instance, both always return no. Under the same assumption, Section~\ref{sec:s4-deterministic-representation} gives a deterministic algorithm that attains the second running-time bound and finds a hitting set of size at most $k$ whenever one exists.

\subsection{Sparsification and Preprocessing}
\label{B:sec:hs}
\label{app:hs-clause-based}
The sparsification procedure keeps the budget $k$ fixed and returns families of bounded frequency. We use the definitions of frequency and support from Section~\ref{sec:input-conventions}. Suppose a returned family $\mathcal H$ has frequency at most $T$ and admits a hitting set of size at most $k$. Each selected element belongs to at most $T$ sets, so $|\mathcal H|\leq kT$. Since each set has at most $d$ elements, $|\supp(\mathcal H)|\leq d|\mathcal H|\leq dkT$.
% Recall from Definition~\ref{def:hs-support} that a family $\mathcal H\subseteq 2^U$ has frequency at most $T$ if each element of $U$ belongs to at most $T$ sets in $\mathcal H$. Its support is $\supp(\mathcal H)=\bigcup_{H\in\mathcal H}H$. 

Theorem~\ref{B:thm:sparsify} adapts the positive sparsification result of Lokshtanov, Saurabh, and Xue~\cite[Theorem~2.1]{hs} to {\sc $d$-Hitting Set}. At each branching step, we choose a flower with core $C$. The core is a nonempty proper subset of each set $F$ in the flower, and the corresponding petal is $F\setminus C$. In the first branch, we replace the sets of the flower by the single set $C$. In the second branch, we replace each set $F$ of the flower by its petal $F\setminus C$. Both branches retain the other sets and the budget $k$. We then remove duplicates and strict supersets in each branch, since any set that hits a member of the family also hits each of its supersets.

\begin{theorem}\label{B:thm:sparsify} {\normalfont (Sparsification).}
Fix $d\geq 2$. Let $I=(U,\mathcal F,k)$ be an instance of {\sc $d$-Hitting Set}, and let $\delta=2^{-j}$ for an integer $j\geq 2$. In time $2^{\delta k}\poly_d(|I|,\operatorname{bits}(\delta))$, the algorithm returns a list $\mathcal H_1,\ldots,\mathcal H_m$ of families of subsets of $U$, where $m\leq 2^{\delta k}$. The list contains one entry for each branch that outputs a family.
\begin{enumerate}
\item Each $\mathcal H_i$ consists of sets of size at most $d$ and has frequency at most
\[
 T_d(\delta)\coloneqq 1+\sum_{p=1}^{d-1}\frac{(2d/\delta)^{4p}}{4d}
 =\mathcal{O}_d\!\left(\delta^{-(4d-4)}\right).
\]
\item Every hitting set $X\subseteq U$ of $\mathcal F$ with $|X|\leq k$ hits at least one $\mathcal H_i$. Conversely, for each $i$, every hitting set of $\mathcal H_i$ hits $\mathcal F$, regardless of its size.
\item For each $i$ and each $H\in\mathcal H_i$, there is an $F\in\mathcal F$ such that $H\subseteq F$.
\end{enumerate}
In particular, $\mathcal F$ has a hitting set of size at most $k$ if and only if some $\mathcal H_i$ does. A hitting set may hit more than one $\mathcal H_i$, and the list may contain repeated families.
\end{theorem}

\begin{proofsketch}
Let $X$ be a hitting set of the parent family. If $X$ meets the core $C$, it hits every set in the first child. If $X$ avoids $C$, then it meets each flower set $F$ in its petal $F\setminus C$, so it hits every set in the second child. Conversely, a hitting set of the first child meets the core, and a hitting set of the second child meets every petal. In either case, it hits every flower set. The sets outside the flower occur in both children before duplicates and strict supersets are removed, and these removals preserve all hitting sets. Thus every hitting set of a child, regardless of its size, hits the parent family and hence, by induction, the original family $\mathcal F$. Now fix a hitting set $X$ of $\mathcal F$ with $|X|\leq k$. At each step, at least one child still has $X$ as a hitting set. By Lemma~\ref{B:lem:positive}, such a child is never pruned, so $X$ hits some returned family $\mathcal H_i$. Finally, each new set is a subset of a parent set, so every member of every $\mathcal H_i$ is contained in an original input set. To bound the number of leaves, we adapt the analysis of~\cite[Theorem~2.1]{hs} by assigning greater weight to sets of smaller cardinality. The resulting measure bounds the number of leaves by $2^{\delta k}$, so the algorithm returns at most $2^{\delta k}$ families. If an element occurs in more than $T_d(\delta)$ sets of a family, that family contains a flower to which the branching rule applies. Since the algorithm returns a family only when no such flower remains, each returned family has frequency at most $T_d(\delta)$. Appendix~\ref{app:sparsifier} gives the full proof and running-time analysis.
\end{proofsketch}

\begin{corollary}\label{lem:rank-three-frequency}
For $d=3$, every family returned by Theorem~\ref{B:thm:sparsify} has frequency at most
\[
 T_3(\delta)=1+\frac{(6/\delta)^4+(6/\delta)^8}{12}
 =\mathcal{O}(\delta^{-8}).
\]
\end{corollary}

\smallskip\noindent\textcolor{overviewheading}
For general $d$, let $T\coloneqq T_d(\delta)$. We discard each family $\mathcal H$ returned by Theorem~\ref{B:thm:sparsify} with $|\mathcal H|>kT$. For each remaining family, let $A\coloneqq\supp(\mathcal H)$ and $a\coloneqq|A|$. The encoding uses one selection variable for each element of $A$, hence at most $dkT$ selection variables.

\paragraph{Encoding {\sc $d$-Hitting Set} as {\sc 3-SAT}.}\label{sec:hs-clause-encoding}
For each $u\in A$, let $x_u$ indicate whether $u$ is selected. To hit a set $H\in\mathcal H$, the selected elements must satisfy $\bigvee_{u\in H}x_u$. For $H=\varnothing$, we use the empty clause. For $H=\{u\}$, we use the unit clause $x_u$. For $|H|\geq 2$, we compute the disjunction with binary OR gates and apply Lemma~\ref{B:lem:tseitin} to encode the requirement that the output is one. Let $\Phi$ be the conjunction of these constraints. If $k<a$, we adjoin the formula from Lemma~\ref{B:lem:counters} for $\sum_{u\in A}x_u\leq k$. If $k\geq a$, every selection already satisfies the budget. When $\mathcal H=\varnothing$, $\Phi$ is the empty formula on no variables.

\begin{lemma}\label{lem:hs-support-encoding}
Suppose $|\mathcal H|\leq kT$. For an assignment $\alpha$ to the selection variables, let $Y_\alpha\coloneqq\{u\in A:\alpha(x_u)=1\}$. Then $\alpha$ extends to a satisfying assignment of $\Phi$ if and only if $Y_\alpha$ is a hitting set of $\mathcal H$ of size at most $k$. The formula $\Phi$ has $\mathcal{O}_d(a+|\mathcal H|)=\mathcal{O}_d(kT)$ variables, clauses, and literal occurrences. It can be constructed in time polynomial in the explicit input length, with degree depending only on $d$.
\end{lemma}
\begin{proof}
Fix an assignment $\alpha$ to the selection variables. For each $H\in\mathcal H$, the disjunction $\bigvee_{u\in H}x_u$ is true under $\alpha$ exactly when $Y_\alpha\cap H\neq\varnothing$. By the direct encoding for $|H|\leq 1$ and Lemma~\ref{B:lem:tseitin} for $|H|\geq 2$, this is precisely when $\alpha$ extends to a satisfying assignment of the constraint for $H$. If $k<a$, Lemma~\ref{B:lem:counters} gives a satisfying extension for the budget constraint exactly when $|Y_\alpha|\leq k$. If $k\geq a$, this inequality holds for every $\alpha$. Since the constraints use disjoint sets of auxiliary variables, $\alpha$ extends to a satisfying assignment of $\Phi$ exactly when $Y_\alpha$ hits every member of $\mathcal H$ and $|Y_\alpha|\leq k$. For $\mathcal H=\varnothing$, the empty assignment satisfies $\Phi$ and gives $Y_\alpha=\varnothing$.

The formula has $a$ selection variables. Since each $H\in\mathcal H$ has at most $d$ elements, its disjunction requires at most $d-1$ binary OR gates. By Lemma~\ref{B:lem:tseitin}, each set constraint contributes $\mathcal{O}_d(1)$ auxiliary variables and clauses, including the output requirement. When $k<a$, the budget formula from Lemma~\ref{B:lem:counters} contributes $\mathcal{O}(a)$ auxiliary variables and clauses. Thus $\Phi$ has $\mathcal{O}_d(a+|\mathcal H|)$ variables and clauses. Each clause contains at most three literals, so the same bound holds for the total number of literal occurrences. Since $a\leq d|\mathcal H|$ and $|\mathcal H|\leq kT$, all three counts are $\mathcal{O}_d(kT)$. We can construct $\Phi$ in time polynomial in the explicit input length, with degree depending only on $d$.
\end{proof}

For each family retained after sparsification, we construct the 3-CNF formula defined before Lemma~\ref{lem:hs-support-encoding}. We choose $\delta$ to balance the number of formulas against the time needed to solve each one. Under the Clause-Based $d$-{\sc SAT} Assumption, this yields the following deterministic algorithm for {\sc $d$-Hitting Set} with running time subexponential in $k$. \begin{theorem}\label{B:thm:hsdecision}
Fix $d\ge 2$. Under the Clause-Based $d$-{\sc SAT} Assumption, there is a deterministic algorithm that, given a {\sc $d$-Hitting Set} instance $I=(U,\mathcal{F},k)$, finds a hitting set of size at most $k$ or correctly reports that none exists. Its running time is $2^{\mathcal{O}_d(k/\lambda(k)^{1/(8d-6)})}|I|^{\mathcal{O}_d(1)}$. The same conclusion holds under the Quantitative $d$-{\sc SAT} Assumption.
\end{theorem}

\begin{proof}
If $\emptyset\in\mathcal F$, no hitting set exists. If $\mathcal F=\emptyset$, we return $\emptyset$. In the remaining cases, we report that no hitting set exists if $k=0$. We may assume that $k\le |U|$ by replacing $k$ with $\min\{k,|U|\}$. Let $\alpha\coloneqq 4d-4$ and $L\coloneqq\lceil\log_2(k+2)\rceil$. For sparsification, we choose $\delta\coloneqq 2^{-j}$, where $j\ge 2$ is the least integer such that $2^{(8d-6)j}\ge L$. For sufficiently large $k$, the minimality of $j$ gives $L^{-1/(8d-6)}/2<\delta\le L^{-1/(8d-6)}$.

We apply Theorem~\ref{B:thm:sparsify} to $\mathcal F$ with parameter $\delta$. We discard each leaf family that contains the empty set or has more than $kT_d(\delta)$ sets. For each remaining family, we construct the 3-CNF formula defined before Lemma~\ref{lem:hs-support-encoding} and test it using the clause-based SAT algorithm. If $S$ is a hitting set for $\mathcal F$ of size at most $k$, then Theorem~\ref{B:thm:sparsify} guarantees that $S$ hits every set of some leaf family. This family is retained because it contains no empty set and each element of $S$ occurs in at most $T_d(\delta)$ sets. Its formula is therefore satisfiable by Lemma~\ref{lem:hs-support-encoding}. Conversely, if a formula is satisfiable, Lemma~\ref{lem:hs-support-encoding} gives a hitting set of size at most $k$ for its leaf family, and Theorem~\ref{B:thm:sparsify} shows that the same set hits every member of $\mathcal F$.

Let $Q\coloneqq C_d k\delta^{-\alpha}$, where $C_d\ge 1$ is chosen so that each formula has at most $Q$ variables and at most $Q$ clauses. Since $x/\sqrt{\log_2(x+2)}$ is increasing for $x\ge 0$, the Clause-Based $d$-{\sc SAT} Assumption bounds the time to solve each formula by $2^{\mathcal O_d(Q/\sqrt{\lambda(Q)})}$ times a polynomial in its length. There are at most $2^{\delta k}$ leaves. Since $Q\ge k$, the exponent in the total running time is at most
\begin{equation}\label{B:eq:hsbalance}
 \mathcal O_d\!\left(\delta k+
 \frac{k\delta^{-\alpha}}{\sqrt{\lambda(k)}}\right)
 =\mathcal O_d\!\left(\frac{k}{\lambda(k)^{1/(8d-6)}}\right).
\end{equation}
For the equality, let $r\coloneqq 1/(8d-6)$. For sufficiently large $k$, the upper bound $\delta\le L^{-r}$ gives $\delta k\le k/\lambda(k)^r$, since $L\ge\lambda(k)$. The lower bound $\delta>L^{-r}/2$ gives $\delta^{-\alpha}<2^\alpha L^{\alpha r}$. As $L\le 2\lambda(k)$ and $\alpha r-1/2=-r$, the second term is also $\mathcal O_d(k/\lambda(k)^r)$.
For fixed $d$, the construction at each leaf takes polynomial time. For bounded $k$, we can find a hitting set of size at most $k$, if one exists, by enumerating all subsets of $U$ of size at most $k$. If every formula is unsatisfiable, we report that no hitting set exists. Otherwise, we recover an assignment to the first satisfiable formula by the self-reduction from Section~4.3. This requires at most $Q$ additional SAT queries, since the formula has at most $Q$ variables. Fixing variables increases neither the number of clauses nor their width, so these queries preserve the stated running time. The selection variables identify a hitting set of size at most $k$, which we check against the original family $\mathcal F$. The algorithm is deterministic. Under the Quantitative $d$-{\sc SAT} Assumption, the claimed running time follows from the stronger bound in Theorem~\ref{thm:s4-hs-improved}.
\end{proof}

For $d=2$, Theorem~\ref{thm:s4-vc-direct} gives the stronger deterministic running time $2^{\mathcal O(k\eta(k)/\sqrt{\lambda(k)})}|I|^{\mathcal O(1)}$. If $\mathcal F$ contains the empty set, no hitting set exists. Otherwise, let $S\coloneqq\{u\in U:\{u\}\in\mathcal F\}$. Every hitting set contains $S$, so we may return a no-instance if $|S|>k$. Each set disjoint from $S$ has exactly two elements. We take these pairs as the edges of a graph on $U\setminus S$. A set $C\subseteq U\setminus S$ is a vertex cover of this graph if and only if $S\cup C$ is a hitting set for $\mathcal F$. We therefore apply Theorem~\ref{thm:s4-vc-direct} with budget $k-|S|$.

\subsection{Preprocessing for the Faster Algorithms}
We first reduce the {\sc $d$-Hitting Set} instance to an equivalent instance in which both the number of elements and the number of sets are bounded in terms of $k$ for fixed $d$. Lemma~\ref{lem:s4-kernel-first} states the bounds provided by Abu-Khzam's element kernel~\cite{S4-AbuKhzam2010} in the form given by van Bevern~\cite[Theorem~2]{S4-vanBevern2014}.

\begin{lemma}
\label{lem:s4-kernel-first}
Fix $d\ge 2$. Given a {\sc $d$-Hitting Set} instance $I=(U,\mathcal F,k)$ with $k\ge 1$, a deterministic algorithm computes an equivalent {\sc $d$-Hitting Set} instance $I'=(U',\mathcal F',k)$ with $|U'|=\mathcal O_d(k^{d-1})$ and $|\mathcal F'|=\mathcal O_d(k^d)$. From any hitting set for $\mathcal F'$ of size at most $k$, we can construct in polynomial time a hitting set for $\mathcal F$ of size at most $k$. The reduction uses $f(d)|I|^{\mathcal O(1)}+k^{\mathcal O_d(1)}$ bit operations for some computable function $f$, where the exponent of $|I|$ is independent of $d$.
\end{lemma}

After applying Lemma~\ref{lem:s4-kernel-first}, we sparsify the resulting kernel and encode each retained family as a 3-CNF formula. Under the Subexponential {\sc 3-SAT} Assumption, solving these formulas yields an algorithm for {\sc $d$-Hitting Set} that runs in time subexponential in $k$ for every fixed $d\ge 2$.

\begin{theorem}\label{thm:hs-subexponential}
Under the Subexponential {\sc 3-SAT} Assumption, for every fixed $d\ge 2$, there is a deterministic algorithm that, given a {\sc $d$-Hitting Set} instance $I=(U,\mathcal F,k)$, finds a hitting set of size at most $k$ or correctly reports that none exists, in time $2^{o(k)}|I|^{\mathcal O(1)}$.
\end{theorem}
\begin{proof}
We handle the cases $\emptyset\in\mathcal F$, $\mathcal F=\emptyset$, and $k=0$ as in the proof of Theorem~\ref{B:thm:hsdecision}. On the remaining instances, $k\ge 1$, so we apply Lemma~\ref{lem:s4-kernel-first} once to obtain an equivalent kernel with budget $k$ for all subsequent algorithms.

For each integer $j\ge 1$, let $\delta_j\coloneqq 2^{-(j+1)}$. The algorithm ${\tt A}_j$ applies Theorem~\ref{B:thm:sparsify} to the kernel with parameter $\delta_j$. It discards each returned family with more than $kT_d(\delta_j)$ sets and encodes each remaining family using the 3-CNF construction preceding Lemma~\ref{lem:hs-support-encoding}. By Theorem~\ref{B:thm:sparsify} and Lemma~\ref{lem:hs-support-encoding}, the kernel has a hitting set of size at most $k$ if and only if at least one of these formulas is satisfiable. If all formulas are unsatisfiable, ${\tt A}_j$ reports that no hitting set of size at most $k$ exists. Otherwise, it recovers a satisfying assignment of the first satisfiable formula by the self-reduction from Section~4.3 and returns the kernel hitting set specified by the selection variables.

Fix $d$ and $j$. By Lemma~\ref{lem:hs-support-encoding}, each formula has $\mathcal O_{d,j}(k)$ variables and clauses. Under the Subexponential {\sc 3-SAT} Assumption, each satisfiability query therefore takes $2^{o_j(k)}$ time. Recovering a satisfying assignment requires at most one additional query per variable, so the recovery time is also $2^{o_j(k)}$. Theorem~\ref{B:thm:sparsify} returns at most $2^{\delta_j k}$ families. Since the kernel has size polynomial in $k$ for fixed $d$, sparsification takes $2^{\delta_j k}k^{\mathcal O_d(1)}$ time for fixed $j$, and encoding each retained family takes polynomial time in $k$. Thus ${\tt A}_j$ runs on the kernel in time $2^{\delta_j k+o_j(k)}$.

A single procedure implements ${\tt A}_j$ from $j$ by computing $\delta_j$ and using it as the parameter of the sparsifier. For $1\le j\le k$, we can simulate these runs in round-robin order with fixed polynomial overhead in their total work, including initialization. As a fallback, we branch on the elements of an unhit set. Each branch selects one element, so the search tree has depth at most $k$ and at most $d$ children per node. Since $\delta_j\to 0$, Lemma~\ref{lem:uniform} gives a single deterministic algorithm that solves the kernel instance in $2^{o(k)}$ time. By Lemma~\ref{lem:s4-kernel-first}, the common preprocessing takes $f(d)|I|^{\mathcal O(1)}+k^{\mathcal O_d(1)}$ time. If the algorithm returns a hitting set for the kernel, we use Lemma~\ref{lem:s4-kernel-first} to lift it and check it against the original family in polynomial time. For fixed $d$, the total running time is $2^{o(k)}|I|^{\mathcal O(1)}$.
\end{proof}

To obtain an explicit running-time bound under the Quantitative $d$-{\sc SAT} Assumption, we use hashing to encode a hitting set at each sparsification leaf. If a hash function maps the elements of the hitting set to distinct buckets, we can identify each selected element by its position in its bucket's list of candidates. To bound the lengths of these lists, we first bound the number of elements in the support of each retained family.

\smallskip\noindent\textbf{Bounding the support at each leaf.}
We handle the base cases as in the proof of Theorem~\ref{thm:hs-subexponential} and replace $k$ with $\min\{k,|U|\}$. We apply Lemma~\ref{lem:s4-kernel-first}, remove unused elements from the kernel, and relabel the remaining elements. We retain the inverse relabeling map so that we can lift a hitting set to the original instance. For bounded $k$, we solve the kernel directly. Otherwise, let $L\coloneqq\lceil\log_2(k+2)\rceil$ and $H\coloneqq\lceil\log_2(L+2)\rceil$. We apply Theorem~\ref{B:thm:sparsify} to the kernel with $\delta\coloneqq 2^{-j}$, where $j\ge 2$ is the least integer satisfying $2^{2j}\ge L$. Each returned family has frequency at most $T\coloneqq T_d(\delta)$. For sufficiently large $k$, the minimality of $j$ gives $1/(2\sqrt{L})<\delta\le 1/\sqrt{L}$. Thus Theorem~\ref{B:thm:sparsify} returns at most $2^{\delta k}\le 2^{k/\sqrt{L}}$ families.

We discard each leaf whose family $\mathcal H$ contains the empty set or has more than $kT$ sets. For each remaining leaf, let $n\coloneqq|\supp(\mathcal H)|$ and $m\coloneqq|\mathcal H|$. If $n\le k$, the support itself is a hitting set of size at most $k$, since every member of $\mathcal H$ is nonempty. We lift this solution to the original instance and check it before returning it. For each leaf that still requires a SAT call, each of the $m\le kT$ sets has at most $d$ elements, and hence
\begin{equation}\label{eq:hs-common-leaf}
 k<n\le dm\le dkT,\qquad m\le kT,\qquad T=\mathcal O_d(L^{2d-2}).
\end{equation}
By Theorem~\ref{B:thm:sparsify} and the lower bound on $\delta$, we have $T=\mathcal O_d(\delta^{-(4d-4)})=\mathcal O_d(L^{2d-2})$. Thus $n/k\le dT=\mathcal O_d(L^{2d-2})$, which gives $1+\log_2(n/k)=\mathcal O_d(H)$.

\subsection{Constructing Bucket Lists and Encoding Them in SAT}
\label{sec:hs-bucket-encoding}
For each family retained after sparsification in Section~6.2, we form a candidate list for each bucket and encode each selected element by its position in one of these lists. We first bound the number of bits needed when each element has one allowed bucket. We then show how giving each element two allowed buckets reduces this bound.

Let $\mathcal H$ be the family at a retained leaf. Fix $c\in\{1,2\}$ and an integer $q\ge c$, and index the $q$ buckets by $[q]$. A \emph{bucket assignment} $g$ gives each element $u\in\supp(\mathcal H)$ a set $g(u)\subseteq[q]$ of exactly $c$ \emph{allowed buckets}. For each $j\in[q]$, the \emph{candidate list} of bucket $j$ consists of the elements in $C_j\coloneqq\{u\in\supp(\mathcal H):j\in g(u)\}$.

We identify $\supp(\mathcal H)$ with $[n]$. Independently for each $u\in[n]$, we choose $g(u)$ uniformly from the $c$-element subsets of $[q]$. Lemma~\ref{lem:hs-random-list-size} bounds the maximum candidate-list length $\max_{j\in[q]}|C_j|$ with high probability. When $c=1$, the same probability bound holds even after conditioning on the elements of a fixed set $S\subseteq[n]$, with $|S|\le q$, receiving distinct buckets.

\begin{lemma}\label{lem:hs-random-list-size}
Let $c\in\{1,2\}$ and let $q\ge 2$ be an integer. Independently for each $u\in[n]$, choose $g(u)$ uniformly from the $c$-element subsets of $[q]$. Let $B_c\coloneqq 1+\lceil 2cn/q\rceil+6\lceil\log_2 q\rceil$. With probability at least $1-q^{-5}$, we have $\max_{j\in[q]}|C_j|\le B_c$. When $c=1$, for every fixed set $S\subseteq[n]$ with $|S|\le q$, the same bound holds with conditional probability at least $1-q^{-5}$ given that the elements of $S$ receive distinct buckets.
\end{lemma}
\begin{proof}
Fix $j\in[q]$ and let $X_j\coloneqq |C_j|$. Each element belongs to $C_j$ with probability $c/q$, independently of the other elements. Thus $X_j$ is binomial with mean $\mu\coloneqq cn/q$, and $\mathbb E[2^{X_j}]=(1+c/q)^n\le e^\mu\le 2^{2\mu}$. By Markov's inequality,
\[
 \Pr[X_j>2\mu+6\log_2 q]
 \le \frac{\mathbb E[2^{X_j}]}{2^{2\mu+6\log_2 q}}
 \le q^{-6}.
\]
Since $B_c\ge 2\mu+6\log_2 q$, a union bound over the $q$ buckets gives $\Pr[\max_{j\in[q]}|C_j|>B_c]\le q\cdot q^{-6}=q^{-5}$.

Now suppose $c=1$. Fix $S\subseteq[n]$ with $|S|\le q$, and condition on its elements receiving distinct buckets. Each bucket then contains at most one element of $S$. Since the conditioning event depends only on the choices for elements of $S$, the elements outside $S$ still choose their buckets independently and uniformly. Thus, for each $j\in[q]$, the number $|C_j\setminus S|$ is binomial with mean $(n-|S|)/q\le n/q$. By the tail bound above, the conditional probability that $|C_j\setminus S|>2n/q+6\log_2 q$ is at most $q^{-6}$. A union bound shows that, with conditional probability at least $1-q^{-5}$, every bucket contains at most $2n/q+6\log_2 q$ elements outside $S$. Including the possible element of $S$ gives $|C_j|\le 1+2n/q+6\log_2 q\le B_1$ for every $j\in[q]$.
\end{proof}

\smallskip\noindent\textbf{Encoding in SAT.}
We fix a bucket assignment $g$ and an integer $B\ge 1$ such that $|C_j|\le B$ for every $j\in[q]$. The family $\mathcal H$ has $m\coloneqq|\mathcal H|$ sets, each of size at most $d$. Its support is $[n]$, and the budget satisfies $1\le k<n$. Following Sheng and Xiao~\cite[Sections~3.3--3.4 and~5.3]{S4-ShengXiao}, we represent the choice in each bucket by an activation bit and an address in its candidate list.

\begin{enumerate}
\item \textbf{Bucket variables.} Let $\ell\coloneqq\lceil\log_2 B\rceil$. For each bucket $j\in[q]$, we introduce an activation bit $a_j$ and address bits $z_{j,1},\ldots,z_{j,\ell}$. Since $|C_j|\le B\le 2^\ell$, we can assign distinct $\ell$-bit labels to the elements of $C_j$. For $u\in C_j$, let $P_{u,j}$ be the conjunction of $a_j$ and the literals specifying the label of $u$. The literal at position $t$ is $z_{j,t}$ for a one and $\neg z_{j,t}$ for a zero. For example, the label $10$ gives $P_{u,j}=a_j\land z_{j,1}\land\neg z_{j,2}$. Thus $P_{u,j}$ holds exactly when bucket $j$ is active and its address selects $u$. An inactive bucket or a bucket with an unused address selects no element. When $B=1$, we have $\ell=0$, so $P_{u,j}=a_j$ for the sole element of any nonempty candidate list.
\item \textbf{Hitting clauses.} For each $E\in\mathcal H$, at least one element $u\in E$ must be selected by a bucket $j\in g(u)$. We express this requirement as $\bigvee_{u\in E}\bigvee_{j\in g(u)}P_{u,j}$. Each term $P_{u,j}$ is a conjunction of literals. To obtain an equivalent CNF formula, we include one clause for each way of choosing one literal from every term. The clause is the disjunction of the chosen literals. For example, $(a\land b)\lor(c\land e)$ gives the four clauses $(a\lor c)$, $(a\lor e)$, $(b\lor c)$, and $(b\lor e)$. If $E=\varnothing$, we include the empty clause.
\item \textbf{Budget clauses.} We require at most $k$ buckets to be active by encoding $\sum_{j=1}^q a_j\le k$ with the counter and gate encodings of Lemmas~\ref{B:lem:counters} and~\ref{B:lem:tseitin}.
\end{enumerate}
Let $\Phi$ denote the conjunction of the hitting and budget clauses.

\begin{lemma}\label{lem:hs-bounded-list-encoding}
The formula $\Phi$ is satisfiable if and only if there exist a hitting set $S\subseteq[n]$ for $\mathcal H$ with $|S|\le k$ and an injective map $f\colon S\to[q]$ such that $u\in C_{f(u)}$ for every $u\in S$. From any satisfying assignment of $\Phi$, we can recover such a hitting set in polynomial time.

Let $A\coloneqq 1+\log_2 B$. The formula $\Phi$ has $\mathcal O(qA)$ variables, $\mathcal O_d(mA^{cd}+q)$ clauses, and width at most $\max\{3,cd\}$. For fixed $d$, we can construct $\Phi$ in time polynomial in $n+m+q+\log_2 B$.
\end{lemma}
\begin{proof}
Fix $E\in\mathcal H$. We show that the hitting clauses for $E$ are satisfied exactly when some bucket selects an element of $E$. If $E=\varnothing$, the encoding contains the empty clause, so the equivalence holds. Now suppose $E\ne\varnothing$. If some term $P_{u,j}$ is true, every literal in that term is true. Each hitting clause for $E$ contains a literal from that term and is therefore satisfied. Conversely, if every term is false, each term contains a false literal. The disjunction of one such literal from each term is one of the hitting clauses for $E$, and that clause is false.

Suppose $\Phi$ has a satisfying assignment, and let $S$ be the set of elements selected by the active buckets. By the preceding paragraph, $S$ hits every member of $\mathcal H$. The budget clauses ensure that at most $k$ buckets are active. Since each bucket selects at most one element, $|S|\le k$. For each $u\in S$, let $f(u)$ be the least index of a bucket that selects $u$. Then $u\in C_{f(u)}$, and $f$ is injective because no bucket selects two distinct elements. We can recover $S$ in polynomial time by reading the active buckets and looking up their addresses in the candidate lists.

Conversely, suppose $S$ and $f$ are as in the lemma. For each $u\in S$, we activate bucket $f(u)$ and assign its address bits the label of $u$ in $C_{f(u)}$. This label exists because $u\in C_{f(u)}$, and injectivity ensures that distinct elements of $S$ use distinct buckets. We deactivate all remaining buckets. Since $S$ hits every member of $\mathcal H$ and each $u\in S$ is selected by bucket $f(u)$, all hitting clauses are satisfied. Exactly $|S|\le k$ buckets are active, so the activation bits satisfy the budget bound. The bucket assignment therefore extends to a satisfying assignment of $\Phi$.

The $q$ buckets use $q(\ell+1)$ variables. For each $E\in\mathcal H$, the hitting condition has at most $c|E|\le cd$ terms, each containing $\ell+1$ literals. Choosing one literal from each term therefore produces at most $(\ell+1)^{cd}$ clauses, each of width at most $cd$, using only the bucket variables. The budget encoding adds $\mathcal O(q)$ variables and $\mathcal O(q)$ clauses of width at most three. Since $\ell+1=\lceil\log_2 B\rceil+1\le 2A$, summing over the $m$ sets gives $\mathcal O(qA)$ variables and $\mathcal O_d(mA^{cd}+q)$ clauses. The width is at most $\max\{3,cd\}$. For fixed $d$, we can enumerate the clauses and write their variable indices in time polynomial in $n+m+q+\log_2 B$.
\end{proof}

\smallskip\noindent\textcolor{overviewheading}{\emph{SAT calls and solution recovery.}}
By Lemma~\ref{lem:hs-bounded-list-encoding}, each formula has width at most $\max\{3,cd\}$, which is fixed for fixed $d$ since $c\in\{1,2\}$. Let $N_0$ be a common upper bound on the number of variables. We pad each formula to $N_0$ variables by adding fresh variables, each fixed to zero by a unit clause. Under the Quantitative $d$-{\sc SAT} Assumption at this width, each query takes $2^{\mathcal O_d(N_0\eta(N_0)/\sqrt{\lambda(N_0)})}$ time times a polynomial in the padded formula length. If the formula is satisfiable, the self-reduction from Section~4.3 recovers an assignment using at most $N_0$ additional queries. Fixing variables does not increase the width or the number of variables, so padding each restricted formula to $N_0$ variables gives the same bound per query. From the recovered assignment, we obtain a hitting set for the kernel by Lemma~\ref{lem:hs-bounded-list-encoding}, lift it using Lemma~\ref{lem:s4-kernel-first}, and check it against the original family. The exponential bounds below absorb the polynomial factors in $k$. Since we perform these operations on the kernel, the polynomial exponent on the original input size is independent of $d$.

\smallskip\noindent\textcolor{overviewheading}{\emph{Generating a random map in bounded time.}}
For each of the $b$ index samples, we allow $L\coloneqq\lceil\log_2(16b)\rceil$ rejection-sampling attempts using independent unbiased bits. Each attempt succeeds with probability at least $1/2$, so the sampling takes polynomial worst-case time and the probability of abandoning the trial is at most $b\cdot 2^{-L}\le 1/16$. Conditional on completion, the samples are independent and uniform on their respective ranges. For two distinct buckets, we sample the first uniformly from $[q]$ and the second uniformly from the remaining $q-1$ buckets, obtaining a uniform unordered pair.

\subsection{One Random Bucket per Element}
\label{sec:hs-one-choice}
We assign each element independently and uniformly to one of $q$ buckets. A fixed hitting set can be represented exactly when its elements receive distinct buckets. Increasing $q$ makes this event more likely but introduces more bucket variables. We choose $q$ to balance the number of trials against the time needed to solve each formula.

\begin{theorem}\label{thm:hs-one-choice}
Fix $d\ge 2$. Under the Quantitative $d$-{\sc SAT} Assumption, there is a randomized algorithm for {\sc $d$-Hitting Set} that, on input $I=(U,\mathcal F,k)$, runs in time $2^{\mathcal O_d(k\eta(k)/\lambda(k)^{1/4})}|I|^{\mathcal O(1)}$. If $\mathcal F$ has a hitting set of size at most $k$, the algorithm returns such a set with probability at least $3/4$. If no such set exists, the algorithm always returns no. Every SAT formula queried by the algorithm has width at most $\max\{3,d\}$.
\end{theorem}
\begin{proof}
\smallskip\noindent\textcolor{overviewheading}{\textbf{Algorithm.}}
We apply the kernelization and sparsification procedures described above. Fix an integer $t\ge 2$, to be chosen in the running-time analysis, and let $q\coloneqq kt$. For each surviving leaf, we perform up to $R\coloneqq 2^{\lceil 2k/t\rceil+2}$ independent trials. In each trial, we use the bounded-time sampling procedure to assign each element of the leaf's support independently and uniformly to one of the $q$ buckets. We discard the trial if sampling fails or if any candidate list has more than $B_1$ elements, where $B_1$ is the bound from Lemma~\ref{lem:hs-random-list-size}. Otherwise, we construct and solve the formula described in Section~\ref{sec:hs-bucket-encoding} with $c=1$ and $B=B_1$. If the formula is satisfiable, we recover and return a hitting set as described in Section~\ref{sec:hs-bucket-encoding}. If all trials finish without finding a solution, we return no.

\smallskip\noindent\textcolor{overviewheading}{\textbf{Success probability.}}
Suppose the kernel has a hitting set of size at most $k$. Fix such a set and a leaf in which it survives. Let $S$ be its intersection with the support of that leaf, and let $s\coloneqq |S|$. Conditional on successful sampling, the elements of $S$ receive distinct buckets with probability
\[
 p\coloneqq\prod_{i=0}^{s-1}\left(1-\frac{i}{q}\right)
 \ge \exp\!\left(-\frac{s(s-1)}{q}\right)
 \ge e^{-k/t}.
\]
The first inequality follows from $\ln(1-x)\ge -2x$ for $0\le x\le 1/2$, since $i/q\le k/q=1/t\le 1/2$. The second follows from $s\le k$ and $q=kt$.

Conditional on this placement, Lemma~\ref{lem:hs-random-list-size} shows that all candidate lists have size at most $B_1$ with probability at least $1-q^{-5}\ge 15/16$. When both conditions hold, Lemma~\ref{lem:hs-bounded-list-encoding} shows that the formula is satisfiable. The sampling procedure itself completes with probability at least $15/16$, so a trial in the fixed leaf succeeds with probability at least $p'\coloneqq (15/16)^2p$. Since $R\ge 4\cdot 2^{2k/t}$ and $p\ge e^{-k/t}$, we have $Rp\ge 4(4/e)^{k/t}\ge 4$. Thus the probability that all $R$ independent trials in this leaf fail is at most
\[
 (1-p')^R\le e^{-Rp'}\le e^{-225/64}<\frac14.
\]
A successful trial in this leaf suffices to recover a solution. Every returned set has size at most $k$ and is checked against the original family, so the algorithm always returns no on a no-instance.

\smallskip\noindent\textcolor{overviewheading}{\textbf{Running time.}}
Let $t\coloneqq\max\{2,\lceil L^{1/4}/H\rceil\}$. By~\eqref{eq:hs-common-leaf}, $B_1=\mathcal O(n/q+\log q)=L^{\mathcal O_d(1)}$, so $1+\log_2 B_1=\mathcal O_d(H)$. Lemma~\ref{lem:hs-bounded-list-encoding} therefore shows that the formula has $\mathcal O_d(ktH)$ variables, $k^{\mathcal O_d(1)}$ clauses, and width at most $\max\{3,d\}$. We pad each formula to $N_0\coloneqq\lceil C_dktH\rceil$ variables for a sufficiently large constant $C_d$. Then $\eta(N_0)=\mathcal O_d(H)$ and $\lambda(N_0)=\Omega(L)$, so each SAT query takes $2^{\mathcal O_d(ktH^2/\sqrt L)}k^{\mathcal O_d(1)}$ time.

There are at most $2^{\mathcal O(k/\sqrt L)}$ leaves and at most $R$ trials per leaf. For sufficiently large $k$, we have $t=\Theta(L^{1/4}/H)$, so the total exponent is
\[
 \mathcal O_d\!\left(\frac{k}{\sqrt L}+\frac{k}{t}+\frac{ktH^2}{\sqrt L}\right)
 =\mathcal O_d\!\left(\frac{kH}{L^{1/4}}\right).
\]
We solve the finitely many remaining cases directly on the kernel. Including the polynomial factors for preprocessing, formula construction, and solution recovery gives the claimed running time $2^{\mathcal O_d(k\eta(k)/\lambda(k)^{1/4})}|I|^{\mathcal O(1)}$.
\end{proof}

\subsection{Two Choices Give the Faster Bound}
\label{sec:s4-improved-transfer}
We improve the running time by giving each element two possible buckets. With $8k$ buckets, one trial per surviving leaf suffices. The next lemma shows that, for any fixed hitting set of size at most $k$, the random bucket pairs admit a placement with probability greater than $15/16$. In such a placement, each element uses one of its two buckets, and distinct elements use distinct buckets. This placement principle underlies cuckoo hashing~\cite{HS-PaghRodler2004}. The SAT formula finds both a hitting set and its placement.

\begin{lemma}\label{lem:hs-random-pairs}
Let $k\ge 1$. For each element $u$, let $g(u)$ be an unordered pair of distinct buckets chosen uniformly from $[8k]$, independently across elements. Fix a set $S$ of at most $k$ elements. Let $G$ be the multigraph on $[8k]$ in which each $u\in S$ labels an edge joining the two buckets in $g(u)$. With probability greater than $15/16$, $G$ is a forest. Consequently, with probability greater than $15/16$, there is an injective map $f\colon S\to[8k]$ such that $f(u)\in g(u)$ for every $u\in S$.
\end{lemma}
\begin{proof}
Let $A\coloneqq\binom{8k}{2}=4k(8k-1)\ge 28k^2$ be the number of possible bucket pairs. The graph $G$ has no loops because the two buckets in each pair are distinct. Two distinct elements of $S$ choose the same pair with probability $1/A$. Hence the expected number of pairs of parallel edges is at most $\binom{k}{2}/A\le 1/56$.

For $3\le j\le |S|$, we count simple cycles of length $j$ by listing their buckets in cyclic order and specifying the element that labels each successive edge. There are at most $(8k)^j k^j$ such lists with distinct buckets and distinct labels. For a fixed list, the probability that all $j$ elements choose the prescribed bucket pairs is $A^{-j}$, since their choices are independent. Each labeled cycle appears in exactly $2j$ lists, one for each choice of starting bucket and direction. Thus the expected number of simple cycles of length $j$ is at most
\[
 \frac{(8k)^j k^j}{2jA^j}\le \frac{(2/7)^j}{2j}.
\]
If $G$ contains a cycle, it contains a pair of parallel edges or a simple cycle of length at least three. It follows that
\[
 \Pr[G\text{ contains a cycle}]
 \le \frac{1}{56}+\sum_{j=3}^{\infty}\frac{(2/7)^j}{2j}
 \le \frac{1}{56}+\frac{(2/7)^3}{6(1-2/7)}
 <\frac{1}{16}.
\]

When $G$ is a forest, we root each tree and define $f(u)$ to be the child endpoint of the edge labeled $u$. Then $f(u)\in g(u)$ for every $u\in S$. Each nonroot bucket has exactly one parent edge, so distinct edges have distinct child endpoints. Thus $f$ is injective.
\end{proof}

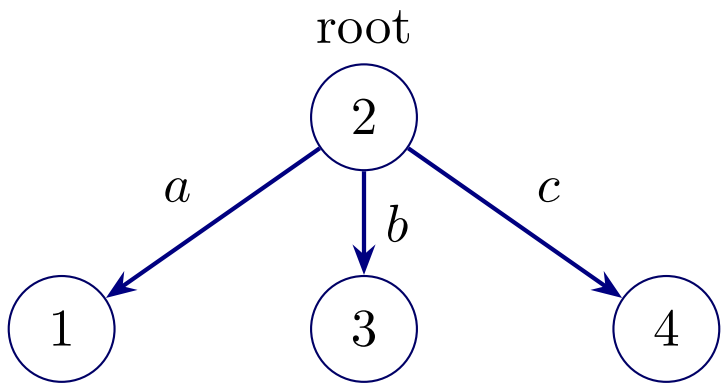
\begin{figure}[tb]
\centering
\begin{tikzpicture}[font=\small,
 bucket/.style={circle,draw=blue!40!black,minimum size=7mm,inner sep=1pt},
 assign/.style={-{Stealth[length=2mm]},thick,blue!50!black}]
\node[bucket,label=above:{root}] (r) at (0,1.4) {$2$};
\node[bucket] (a) at (-2,0) {$1$};
\node[bucket] (b) at (0,0) {$3$};
\node[bucket] (c) at (2,0) {$4$};
\draw[assign] (r)--node[above left,black] {$a$}(a);
\draw[assign] (r)--node[right,black] {$b$}(b);
\draw[assign] (r)--node[above right,black] {$c$}(c);
\end{tikzpicture}
\caption{Buckets are vertices and selected elements are edges.
Here $g(a)=\{1,2\}$, $g(b)=\{2,3\}$, and $g(c)=\{2,4\}$.
Assigning each edge to its child endpoint stores $a,b,c$ in buckets
$1,3,4$. The algorithm does not know the selected set; the SAT formula
chooses the elements and their locations.}
\label{fig:hs-two-row-forest}
\end{figure}

\begin{theorem}\label{thm:hs-two-choice}
Fix $d\ge 2$. Under the Quantitative $d$-{\sc SAT} Assumption, there is a randomized algorithm for {\sc $d$-Hitting Set} that, on input $I=(U,\mathcal F,k)$, runs in time $2^{\mathcal O_d(k\eta(k)^2/\sqrt{\lambda(k)})}|I|^{\mathcal O(1)}$. If $\mathcal F$ has a hitting set of size at most $k$, the algorithm returns such a set with probability at least $3/4$. Otherwise, it always returns no. Every SAT formula queried by the algorithm has width at most $\max\{3,2d\}$. For every integer $a\ge 1$, $a$ independent runs reduce the failure probability to at most $4^{-a}$ and increase the running time by a factor of at most $a$.
\end{theorem}
\begin{proof}
\smallskip\noindent\textcolor{overviewheading}{\textbf{Algorithm.}}
We apply the kernelization and sparsification procedures used in Theorem~\ref{thm:hs-one-choice}. Let $q\coloneqq 8k$. For each surviving leaf that requires a SAT call, we perform one trial. Using the bounded-time procedure from Section~\ref{sec:hs-bucket-encoding}, we sample an unordered pair $g(u)$ of distinct buckets for each element $u$ of the leaf's support. If sampling fails or some candidate list has more than $B_2$ elements, where $B_2$ is the bound from Lemma~\ref{lem:hs-random-list-size}, we continue to the next leaf. Otherwise, we construct and solve the formula described in Section~\ref{sec:hs-bucket-encoding} with $c=2$ and $B=B_2$. From the first satisfiable formula, we recover a hitting set, lift it to the original instance, and return it after checking it against $\mathcal F$. If we exhaust the leaves without finding a solution, we return no.

\smallskip\noindent\textcolor{overviewheading}{\textbf{Success probability.}}
Suppose the kernel has a hitting set of size at most $k$. Fix such a set and a leaf in which it survives. If the leaf is solved directly, the algorithm succeeds. Otherwise, let $S$ be the intersection of the fixed hitting set with the leaf's support. Conditional on successful sampling, the pairs $g(u)$ are independent and uniform. By Lemma~\ref{lem:hs-random-pairs}, the probability that $S$ has no injective placement is less than $1/16$. By Lemma~\ref{lem:hs-random-list-size}, the probability that some candidate list has more than $B_2$ elements is at most $q^{-5}\le 1/16$. A union bound shows that, conditional on successful sampling, both requirements hold with probability greater than $1-1/16-1/16=7/8$.

When both requirements hold, Lemma~\ref{lem:hs-bounded-list-encoding} shows that the formula is satisfiable. Sampling completes with probability at least $15/16$, so the trial in this leaf succeeds with probability greater than $(15/16)(7/8)=105/128>3/4$. On a no-instance, the algorithm always returns no because every returned set must be a hitting set of size at most $k$ for the original family. On a yes-instance, the probability that all $a$ independent runs fail is at most $(1/4)^a=4^{-a}$.

\smallskip\noindent\textcolor{overviewheading}{\textbf{Running time.}}
By Lemma~\ref{lem:hs-random-list-size} and~\eqref{eq:hs-common-leaf}, $B_2=\mathcal O(n/k+\log k)=L^{\mathcal O_d(1)}$, so each bucket uses $\mathcal O_d(H)$ address bits. Since $q=8k$, Lemma~\ref{lem:hs-bounded-list-encoding} shows that the formula has $\mathcal O_d(kH)$ variables, $k^{\mathcal O_d(1)}$ clauses, and width at most $\max\{3,2d\}$. We pad each formula to $N_0\coloneqq\lceil C_dkH\rceil$ variables for a sufficiently large constant $C_d$. Then $\eta(N_0)=\mathcal O_d(H)$ and $\lambda(N_0)=\Omega(L)$. By the SAT bound and the recovery procedure from Section~\ref{sec:hs-bucket-encoding}, the total time per leaf, including formula construction and solution recovery, is $2^{\mathcal O_d(kH^2/\sqrt L)}k^{\mathcal O_d(1)}$.

There are at most $2^{\mathcal O(k/\sqrt L)}$ leaves, with one trial per leaf. Multiplying the per-leaf bound by the number of leaves and including preprocessing gives the claimed running time $2^{\mathcal O_d(k\eta(k)^2/\sqrt{\lambda(k)})}|I|^{\mathcal O(1)}$.
\end{proof}

{\color{black}
\subsection[One primary bucket and two choices for overflow]{\textcolor{black}{One primary bucket and two choices for overflow}}\label{xa:mixed}
We reduce the total number of buckets from $8k$ to $6k+\mathcal O(1)$ by giving each element one primary bucket and two distinct auxiliary buckets.

\smallskip\noindent\textcolor{black}{\textbf{Allowed buckets and placements.}}
Let $\mathcal B$ be the union of the disjoint sets of primary and auxiliary buckets. For each $u\in[n]$, let $g(u)\subseteq\mathcal B$ consist of its three allowed buckets. For $S\subseteq[n]$, a \emph{placement} of $S$ is an injective map $f\colon S\to\mathcal B$ such that $f(u)\in g(u)$ for every $u\in S$.

\smallskip\noindent\textcolor{black}{\textbf{Encoding a hitting set with three bucket choices.}}
Fix the bucket choices and let $B\ge 1$ be an upper bound on the size of every candidate list. As in Section~\ref{sec:hs-bucket-encoding}, each bucket has one activation bit and $\ell\coloneqq\lceil\log_2 B\rceil$ address bits. For each input set $E$, the formula requires some $u\in E$ to be selected by a bucket in $g(u)$. For each $u\in E$ and each bucket in $g(u)$, one term tests whether the bucket is active and its address names $u$. We express the disjunction of these terms in CNF as in Section~\ref{sec:hs-bucket-encoding}. A single counter bounds the number of active buckets by $k$.

Let $b\coloneqq|\mathcal B|$ and $A\coloneqq 1+\log_2 B$. The $b$ buckets use $b(\ell+1)$ variables, and the budget counter adds $\mathcal O(b)$ variables and $\mathcal O(b)$ clauses of width at most three. For each input set $E$, the hitting condition has at most $3|E|\le 3d$ terms, each with $\ell+1$ literals. Distributing the disjunction gives at most $(\ell+1)^{3d}$ clauses of width at most $3d$, using only the bucket variables. Since $\ell+1\le 2A$, the formula for $m$ input sets has $\mathcal O(bA)$ variables, $\mathcal O_d(mA^{3d}+b)$ clauses, and width at most $\max\{3,3d\}$.

\begin{lemma}\label{xa:mixed-lemma}
Fix $k\ge 1$ and $S\subseteq[n]$ with $|S|\le k$. Let $q\coloneqq 4k$ and $h\coloneqq\max\{1,\lceil k(k-1)/q\rceil\}$. For each element, we choose one of $q$ primary buckets uniformly and a pair of distinct auxiliary buckets uniformly from the $8h$ auxiliary buckets. These choices are independent across elements, and the primary choices are independent of the auxiliary choices.
\begin{enumerate}
\item $S$ admits a placement with probability at least $15/32$.
\item Let $B$ be the larger of the two list-size bounds from Lemma~\ref{lem:hs-random-list-size}, applied with one choice among $q$ buckets and with two choices among $8h$ buckets. With probability at least $15/32-q^{-5}-(8h)^{-5}$, $S$ admits a placement and every candidate list has size at most $B$.
\item For every map satisfying the list bound in item~2, the encoding above has the stated size and width bounds with $b=q+8h$, and it is satisfiable if and only if some hitting set of size at most $k$ admits a placement.
\end{enumerate}
\end{lemma}
\begin{proof}
\smallskip\noindent\textcolor{black}{\textbf{1. Placement.}}
In each primary bucket chosen by an element of $S$, we place the least such element. Let $X$ be the set of remaining elements of $S$. A bucket chosen by $j\ge 1$ elements contributes $j-1\le\binom{j}{2}$ elements to $X$. Thus $|X|$ is at most the number of pairs of elements of $S$ that choose the same primary bucket. Each pair does so with probability $1/q$, so
\[
 \mathbb E[|X|]\le \frac{\binom{|S|}{2}}{q}
 \le \frac{k(k-1)}{2q}\le \frac h2.
\]
Markov's inequality gives $\Pr[|X|\le h]\ge 1/2$. Fix any primary choices for which $|X|\le h$. These choices determine $X$, and the auxiliary pairs of its elements remain independent and uniform. By Lemma~\ref{lem:hs-random-pairs} with $h$ in place of $k$, the elements of $X$ admit a placement in the auxiliary buckets with conditional probability greater than $15/16$. Since the primary and auxiliary buckets are disjoint, the probability that all of $S$ admits a placement is at least $(1/2)(15/16)=15/32$.

\smallskip\noindent\textcolor{black}{\textbf{2. Placement and list size.}}
By Lemma~\ref{lem:hs-random-list-size}, the probability that some primary list exceeds $B$ is at most $q^{-5}$, and the probability that some auxiliary list exceeds $B$ is at most $(8h)^{-5}$. By item~1 and the union bound, a placement exists and all lists have size at most $B$ with probability at least $15/32-q^{-5}-(8h)^{-5}$. The bounded-time sampler from Section~\ref{sec:hs-bucket-encoding} generates this distribution conditional on completion and abandons the trial with probability at most $1/16$.

\smallskip\noindent\textcolor{black}{\textbf{3. SAT encoding.}}
Fix a map satisfying the list bound in item~2. There are $b=q+8h$ buckets, so the size and width bounds follow from the calculation preceding the lemma. Given a satisfying assignment, let $T$ be the set of elements named by valid addresses in active buckets. The counter allows at most $k$ active buckets, so $|T|\le k$. For each input set $E$, the hitting condition ensures that some active bucket names an element of $E$. Thus $T$ hits every input set. We place each element of $T$ in an active bucket that names it. This placement is injective because each bucket names at most one element.

Conversely, suppose a hitting set $T$ of size at most $k$ admits a placement $f$. For each $u\in T$, we activate bucket $f(u)$ and set its address to the entry for $u$ in its candidate list. Since $f$ is injective, these assignments are consistent. We leave all other buckets inactive. Every input set contains an element of $T$ selected by its assigned bucket, and exactly $|T|\le k$ buckets are active. Hence the bucket variables satisfy all hitting conditions and extend to a satisfying assignment of the budget counter.
\end{proof}

The primary and auxiliary buckets together number $q+8h=6k+\mathcal{O}(1)$, compared with $8k$ in Lemma~\ref{lem:hs-random-pairs}. It pays for three possible addresses per element in the clause width. With one choice the width is $\max\{3,d\}$, and with two it is $\max\{3,2d\}$. None of these bucket formulas guarantees one assignment per solution. Even an inactive bucket can have several addresses, and a selected element with two allowed locations can have two placements.
\par}
\subsection{A Deterministic Algorithm}
\label{app:hs-deterministic}
\label{sec:s4-deterministic-representation}
We give a deterministic algorithm for {\sc $d$-Hitting Set} with the same running-time bound as the randomized algorithm of Theorem~\ref{thm:hs-two-choice}. At each surviving leaf, we construct a family of maps, each of which assigns two allowed buckets to every element. For every set $S$ of at most $k$ elements in the leaf's support, some map in the family allows the elements of $S$ to occupy distinct buckets. The algorithm tries each map in turn. The family can be constructed and enumerated in $2^{\mathcal O_d(L^3+k/L)}$ time per leaf, and solving the resulting SAT formulas preserves the running-time bound of Theorem~\ref{thm:hs-two-choice}.

\begin{theorem}
\label{thm:s4-hs-improved}
Fix $d\ge 2$. Under the Quantitative $d$-{\sc SAT} Assumption, there is a deterministic algorithm that, given a {\sc $d$-Hitting Set} instance $I=(U,\mathcal F,k)$ with $k\ge 0$, returns a hitting set of size at most $k$ if one exists and returns no otherwise. Its running time is $\widehat{\HS}_d(k)|I|^{\mathcal O(1)}$, where $\widehat{\HS}_d(k)\coloneqq 2^{\mathcal O_d(k\eta(k)^2/\sqrt{\lambda(k)})}$. The exponent of $|I|$ is independent of $d$. The algorithm uses only the variable-based SAT bound for CNF formulas of width at most $\max\{3,2d\}$.
\end{theorem}

A map in the deterministic family may give a bucket a long candidate list. We first show how to split such lists while preserving every placement allowed by the original map. This lets us use the encoding from Section~\ref{sec:hs-bucket-encoding}, which represents each bucket by an activation bit and address bits. We then construct a family of maps for small selected sets. To handle sets of size at most $k$, we combine these maps over intervals of the ordered universe, assigning each interval its own buckets.

\subsubsection{Shortening Candidate Lists}
We split each long candidate list into shorter lists and treat each resulting list as a separate bucket. Elements placed in distinct original buckets still occupy distinct buckets after splitting. Lemma~\ref{lem:s4-address-encoding} shows that this construction uses at most twice the original number of buckets and bounds the number of address bits needed for each bucket.

\begin{lemma}\label{lem:s4-address-encoding}
Let $\mathcal H$ be a family of $m$ sets, each of size at most $d$, with support $[n]$, where $n>k\ge 1$. Let $c\in\{1,2\}$ and $q\ge\max\{k,c\}$. Suppose $g$ assigns each element $u\in[n]$ a set $g(u)\subseteq[q]$ of exactly $c$ allowed buckets. Let $D\coloneqq 1+\log_2(1+n/q)$. For fixed $d$, we can construct in time polynomial in $n+m+q$ a CNF formula $F_g$ with $\mathcal O(qD)$ variables, $\mathcal O_d(mD^{cd}+q)$ clauses, and width at most $\max\{3,cd\}$. From every satisfying assignment of $F_g$, we can recover a hitting set for $\mathcal H$ of size at most $k$. Conversely, if a hitting set of size at most $k$ admits a placement under $g$, then $F_g$ is satisfiable.
\end{lemma}
\begin{proof}
Let $C_j$ be the candidate list of bucket $j$, and let $B\coloneqq\lceil cn/q\rceil$. We partition each nonempty $C_j$ into $\lceil |C_j|/B\rceil$ parts of size at most $B$. Each part becomes a separate bucket. Since each element occurs in exactly $c$ original lists, the number $q'$ of new buckets satisfies
\[
 q'=\sum_{j=1}^{q}\left\lceil\frac{|C_j|}{B}\right\rceil
 \le \frac{1}{B}\sum_{j=1}^{q}|C_j|+q
 =\frac{cn}{B}+q
 \le 2q.
\]

For each $u\in[n]$ and each $j\in g(u)$, exactly one part of $C_j$ contains $u$. Thus $u$ has exactly $c$ allowed buckets after splitting. We construct $F_g$ from the new lists using the encoding defined before Lemma~\ref{lem:hs-bounded-list-encoding}. By that lemma, every satisfying assignment of $F_g$ yields a hitting set of size at most $k$. Conversely, suppose a hitting set $S$ of size at most $k$ has a placement $f$ under $g$. We assign each $u\in S$ to the part of $C_{f(u)}$ containing $u$. Since $f$ assigns distinct elements to distinct original buckets, the resulting buckets are also distinct. Lemma~\ref{lem:hs-bounded-list-encoding} therefore gives a satisfying assignment of $F_g$.

Finally, $B\le 1+cn/q\le 2(1+n/q)$, so $1+\log_2 B\le D+1\le 2D$. Substituting this bound and $q'\le 2q$ into Lemma~\ref{lem:hs-bounded-list-encoding} gives the stated variable and clause counts and width bound. Forming the new lists takes time polynomial in $n+q$, and the construction-time bound in Lemma~\ref{lem:hs-bounded-list-encoding} is polynomial in $n+m+q$ for fixed $d$.
\end{proof}

\subsubsection{A Family for Small Selected Sets}
Lemma~\ref{lem:hs-random-pairs} shows that a random assignment of bucket pairs gives a placement for any fixed set of at most $r$ elements with probability greater than $15/16$. We now construct a family of maps deterministically so that every such set admits a placement under at least one map in the family.

\begin{lemma}\label{lem:s4-local-pairs}
Let $1\le r\le n$ be integers. We can deterministically construct a family $\mathcal L_{n,r}$ of maps $h\colon[n]\to\binom{[8r]}{2}$, where $h(u)$ is the pair of buckets allowed for element $u$, with the following guarantees.
\begin{enumerate}
\item The family has size $\mathcal O(r\log(n+1))$.
\item For every $S\subseteq[n]$ with $|S|\le r$, some $h\in\mathcal L_{n,r}$ makes the following multigraph a forest. Its vertex set is $[8r]$, and for each $u\in S$ it has an edge labeled $u$ joining the two buckets in $h(u)$. Consequently, there is an injective map $\phi\colon S\to[8r]$ with $\phi(u)\in h(u)$ for every $u\in S$, as illustrated in Figure~\ref{fig:hs-two-row-forest}.
\item Constructing the family and writing all its maps takes $2^{\mathcal O(r\log(n+1))}$ bit operations.
\end{enumerate}
\end{lemma}

\begin{proof}
\smallskip\noindent\textbf{Constructing the maps.}
We say that a map $h$ \emph{covers} a set $R$ if the multigraph defined by $h$ and $R$ is a forest. We first construct maps that cover every $r$-element subset of $[n]$. Let $\mathcal R$ be the collection of sets still to be covered, initially $\binom{[n]}{r}$, and let $A\coloneqq\binom{8r}{2}$. If each element independently receives a uniform pair of buckets, Lemma~\ref{lem:hs-random-pairs} gives a coverage probability greater than $3/4$ for each $R\in\mathcal R$. By linearity of expectation, a random map covers at least $3|\mathcal R|/4$ members of $\mathcal R$ in expectation.

We fix $h(1),\ldots,h(n)$ in order. For each of the $A$ possible values of $h(i)$, we compute the conditional expected number of sets in $\mathcal R$ covered by the completed map, with the remaining pairs chosen independently and uniformly. The average of these $A$ values is the conditional expectation before fixing $h(i)$. We choose a pair attaining the maximum, so the conditional expectation does not decrease.

To compute this expectation for a candidate pair, fix $R\in\mathcal R$ and let $t$ be the number of elements of $R$ whose pairs remain unassigned. We enumerate the $A^t$ assignments to these elements and count how many produce a forest. If this count is $z_R$, then the conditional probability of covering $R$ is $z_R/A^t$. Its contribution with denominator $A^r$ therefore has numerator $z_RA^{r-t}$. Summing these numerators over $R\in\mathcal R$ lets us compare the candidate pairs exactly.

Once all values of $h$ are fixed, the conditional expectation equals the number of sets that $h$ covers. We add $h$ to the family and remove those sets from $\mathcal R$, leaving at most one quarter of the sets present at the start of the round. After $j$ rounds, at most $\binom nr 4^{-j}$ sets remain. Thus $\lfloor\log_4\binom nr\rfloor+1=\mathcal O(r\log(n+1))$ rounds suffice.

\smallskip\noindent\textbf{Sets of size at most $r$.}
Every $S\subseteq[n]$ with $|S|<r$ is contained in an $r$-element set $R$. A map covering $R$ also covers $S$, since the multigraph for $S$ is obtained by deleting the edges labeled by $R\setminus S$. For any covered set, rooting each tree and assigning each edge to its child endpoint gives the injective placement in item~2.

\smallskip\noindent\textbf{Construction time.}
Each map requires at most $nA$ candidate-pair evaluations. For each candidate, we inspect at most $n^r$ sets and test at most $A^r$ completions per set. Each forest test takes time polynomial in $r$, and the summed numerator is at most $n^rA^r$, so it has $\mathcal O(r\log(n+1))$ bits. Since $A=\mathcal O(r^2)$ and $r\le n$, these computations over all rounds, including writing the $n$ pairs of each map, take $2^{\mathcal O(r\log(n+1))}$ bit operations.
\end{proof}

\subsubsection{Combining the Local Maps}
Lemma~\ref{lem:s4-local-pairs} gives a deterministic construction for sets of size at most $k$ in $2^{\mathcal O(k\log(n+1))}$ bit operations. To obtain the running time in Theorem~\ref{thm:s4-hs-improved}, we use the lemma with a parameter $r\le k$ and enumerate partitions of $[n]$ into consecutive intervals. For every $S\subseteq[n]$ of size at most $k$, some partition has at most $r$ elements of $S$ in each interval. We give each interval its own block of buckets so that the placements obtained within the intervals combine into a placement of $S$.

\begin{lemma}
\label{lem:s4-global-pairs}
Let $n>k\ge 1$, and let $L_0\coloneqq\lceil\log_2(k+2)\rceil$, $r\coloneqq\min\{k,L_0^2\}$, $b\coloneqq\lceil k/r\rceil$, and $Q\coloneqq 8rb$. Let $\mathcal L_{n,r}$ be the family of maps from Lemma~\ref{lem:s4-local-pairs}. We can deterministically construct a family $\mathcal G$ of maps $g\colon[n]\to\binom{[Q]}{2}$ with the following guarantees.
\begin{enumerate}
\item For every $S\subseteq[n]$ with $|S|\le k$, there exist $g\in\mathcal G$ and an injective map $\phi\colon S\to[Q]$ such that $\phi(u)\in g(u)$ for every $u\in S$.
\item The number of buckets satisfies $8k\le Q\le16k$, and $|\mathcal G|\le(n+1)^{b-1}|\mathcal L_{n,r}|^b$.
\item For fixed $a\ge0$ and $C\ge1$, if $n\le CkL_0^a$, constructing the family and writing its maps takes $2^{\mathcal O_{a,C}(L_0^3+k/L_0)}$ bit operations.
\end{enumerate}
\end{lemma}
\begin{proof}
\smallskip\noindent\textbf{Constructing the family.}
We construct $\mathcal L_{n,r}$ once using Lemma~\ref{lem:s4-local-pairs}. We enumerate all nondecreasing sequences of cut positions $0=c_0\le c_1\le\cdots\le c_b=n$. Each sequence partitions $[n]$ into the possibly empty intervals $I_i\coloneqq\{c_{i-1}+1,\ldots,c_i\}$. For each sequence, we enumerate all tuples $(h_1,\ldots,h_b)\in\mathcal L_{n,r}^b$. For $u\in I_i$, we define $g(u)\coloneqq\{8r(i-1)+j:j\in h_i(u)\}$. Thus $g$ agrees with $h_i$ on $I_i$ after relabeling its buckets, and different intervals use disjoint blocks of $8r$ buckets. There are at most $(n+1)^{b-1}$ choices for the internal cuts and $|\mathcal L_{n,r}|^b$ tuples of local maps. This gives the stated bound on $|\mathcal G|$. Since $k\le rb<k+r\le2k$, we also have $8k\le Q\le16k$.

\smallskip\noindent\textbf{Placing a fixed set.}
Fix $S\subseteq[n]$ with $|S|\le k$. For each $1\le i<b$, let $c_i$ be the $ir$-th smallest element of $S$ if $|S|\ge ir$, and let $c_i=n$ otherwise. These cuts occur in our enumeration. Each of the first $b-1$ intervals contains at most $r$ elements of $S$, and the same holds for the last interval because $|S|\le k\le br$. By Lemma~\ref{lem:s4-local-pairs}, for each $i$ there is a map $h_i\in\mathcal L_{n,r}$ under which $S\cap I_i$ admits a placement. After relabeling the buckets, these placements have disjoint images. Their union is therefore a placement of $S$ under the map $g$ obtained from $(h_1,\ldots,h_b)$.

\smallskip\noindent\textbf{Construction time.}
Suppose $n\le CkL_0^a$. Then $\log_2(n+1)=\mathcal O_{a,C}(L_0)$. Since $r\le L_0^2$, Lemma~\ref{lem:s4-local-pairs} constructs the local family in $2^{\mathcal O_{a,C}(L_0^3)}$ bit operations and gives $|\mathcal L_{n,r}|=\mathcal O_{a,C}(L_0^3)$.

If $r=k$, there is one interval and the global family is the local family. Otherwise $r=L_0^2$ and $b=\lceil k/L_0^2\rceil$. Let $P\coloneqq(n+1)^{b-1}|\mathcal L_{n,r}|^b$. The enumeration visits at most $P$ combinations of cuts and local maps, where
\[
 \log_2 P=(b-1)\log_2(n+1)+b\log_2|\mathcal L_{n,r}|
 =\mathcal O_{a,C}(k/L_0+L_0).
\]
For each combination, we construct and write the map in time polynomial in $n$ and $Q$. Since $Q\le16k$ and $n\le CkL_0^a$, this contributes a factor of $2^{\mathcal O_{a,C}(L_0)}$. Including the construction of the local family gives the claimed bound of $2^{\mathcal O_{a,C}(L_0^3+k/L_0)}$ bit operations.
\end{proof}

\subsubsection{Proof of the Deterministic Running Time}
For each surviving leaf, we test the maps from Lemma~\ref{lem:s4-global-pairs}. If the leaf has a hitting set of size at most $k$, at least one of these maps admits a placement of that set. We use the list-splitting construction in the proof of Lemma~\ref{lem:s4-address-encoding} to test each map.

\begin{proof}[Proof of Theorem~\ref{thm:s4-hs-improved}]
\smallskip\noindent\textbf{Algorithm.}
We apply the preprocessing, kernelization, and sparsification procedures from Section~\ref{B:sec:hs}. For each leaf that still requires a SAT query, we construct the family $\mathcal G$ from Lemma~\ref{lem:s4-global-pairs}. For each $g\in\mathcal G$, we split its candidate lists and construct the formula $F_g$ using the encoding from Section~\ref{sec:hs-bucket-encoding}. Here $c=2$ and the number of buckets before splitting is $Q$, where $8k\le Q\le16k$. If $F_g$ is satisfiable, we recover an assignment by the self-reduction of Lemma~\ref{B:lem:witness}, read the selected elements, and lift the resulting hitting set to the original instance. We return this set after checking it against the original family. If we exhaust the leaves without finding a solution, we return no.

\smallskip\noindent\textbf{Correctness.}
Suppose the kernel has a hitting set of size at most $k$. It survives in some leaf, and its intersection with the support of that leaf hits every set there. If the leaf is solved directly, the algorithm succeeds. Otherwise, Lemma~\ref{lem:s4-global-pairs} guarantees that this intersection admits a placement under some $g\in\mathcal G$. By Lemma~\ref{lem:s4-address-encoding}, $F_g$ is satisfiable. Conversely, every satisfying assignment of $F_g$ gives a hitting set of size at most $k$ for the leaf. The sparsification guarantee implies that this set hits the kernel, and Lemma~\ref{lem:s4-kernel-first} lifts it to a hitting set of size at most $k$ for the original instance.

\smallskip\noindent\textbf{Running time.}
Recall that $L=\lceil\log_2(k+2)\rceil$ and $H=\lceil\log_2(L+2)\rceil$. By~\eqref{eq:hs-common-leaf}, every leaf requiring a SAT query has support size $n\le kL^{\mathcal O_d(1)}$ and $m\le k^{\mathcal O_d(1)}$ sets. Lemma~\ref{lem:s4-global-pairs} therefore constructs and enumerates $\mathcal G$ in $2^{\mathcal O_d(L^3+k/L)}$ time per leaf. Since $Q\ge8k$, we have $D\coloneqq 1+\log_2(1+n/Q)=\mathcal O_d(H)$. Using $Q\le16k$, Lemma~\ref{lem:s4-address-encoding} shows that each $F_g$ has $\mathcal O_d(kH)$ variables, $k^{\mathcal O_d(1)}$ clauses, and width at most $\max\{3,2d\}$.

We pad each formula to $N_0\coloneqq\lceil C_dkH\rceil$ variables for a sufficiently large constant $C_d$. As in the proof of Theorem~\ref{thm:hs-two-choice}, the assumed SAT algorithm takes $2^{\mathcal O_d(kH^2/\sqrt L)}k^{\mathcal O_d(1)}$ time per query. Recovering an assignment to the first satisfiable formula requires at most $N_0$ additional queries with the same variable and width bounds. There are at most $2^{\mathcal O(k/\sqrt L)}$ leaves. Including all maps and SAT queries gives a total exponent of
\[
 \mathcal O_d\!\left(\frac{k}{\sqrt L}+L^3+\frac{k}{L}
 +\frac{kH^2}{\sqrt L}\right)
 =\mathcal O_d\!\left(\frac{kH^2}{\sqrt L}\right).
\]
The equality holds for sufficiently large $k$, and we solve the bounded cases directly on the kernel. The kernelization takes polynomial time in $|I|$ with an exponent independent of $d$. All subsequent formula construction and SAT queries operate on instances of size polynomial in $k$ for fixed $d$. This gives the deterministic running time $\widehat{\HS}_d(k)|I|^{\mathcal O(1)}$.
\end{proof}

\subsection{Vertex Deletion for Finitely Many Forbidden Induced Subgraphs}\label{B:sec:deletion}
Cai's framework~\cite{STOC-Cai1996} gives fixed-parameter algorithms for graph modification problems whose target class is characterized by finitely many forbidden induced subgraphs. For vertex deletion, each induced copy of a forbidden graph gives a set of vertices that the deletion set must meet. This lets us apply the deterministic {\sc Hitting Set} algorithms from this section.

\begin{corollary}\label{B:cor:deletion}
Fix $d\ge 2$ and a finite family $\mathcal A$ of graphs, each with at most $d$ vertices. Given $I=(G,k)$ with $k\ge 0$, a deterministic algorithm finds a set $X\subseteq V(G)$ of size at most $k$ such that $G-X$ contains no induced copy of any graph in $\mathcal A$, or correctly reports that no such set exists. Its running time is
\begin{enumerate}
\item $2^{\mathcal O_d(k\eta(k)^2/\sqrt{\lambda(k)})}|I|^{\mathcal O_{\mathcal A}(1)}$ under the Quantitative $d$-{\sc SAT} Assumption.
\item $2^{\mathcal O_d(k/\lambda(k)^{1/(8d-6)})}|I|^{\mathcal O_{\mathcal A}(1)}$ under the Clause-Based $d$-{\sc SAT} Assumption.
\end{enumerate}
\end{corollary}
\begin{proof}
Let $\mathcal F\coloneqq\{W\subseteq V(G):G[W]\text{ is isomorphic to some }H\in\mathcal A\}$. Every member of $\mathcal F$ has size at most $d$, so $(V(G),\mathcal F,k)$ is a {\sc $d$-Hitting Set} instance. For any $X\subseteq V(G)$ and $W\subseteq V(G)\setminus X$, we have $(G-X)[W]=G[W]$. Thus $G-X$ contains an induced copy of a graph in $\mathcal A$ if and only if some $W\in\mathcal F$ is disjoint from $X$. It follows that $X$ is a valid deletion set if and only if it hits every member of $\mathcal F$.

To construct $\mathcal F$, we enumerate the vertex subsets of $G$ whose sizes occur among the graphs in $\mathcal A$. For each such subset $W$, we test whether $G[W]$ is isomorphic to a member of $\mathcal A$ of the same size. Since $\mathcal A$ is fixed, the construction time and the resulting instance size are both $|I|^{\mathcal O_{\mathcal A}(1)}$. The budget remains $k$. Applying Theorem~\ref{thm:s4-hs-improved} under the Quantitative $d$-{\sc SAT} Assumption gives the first bound, and applying Theorem~\ref{B:thm:hsdecision} under the Clause-Based $d$-{\sc SAT} Assumption gives the second. In either case, the hitting set returned by the algorithm is the required deletion set.
\end{proof}

\begin{corollary}\label{cor:cluster-tournament-deletion}
Let $k\ge 0$. The following statements hold.
\begin{enumerate}
\item {\sc Cluster Vertex Deletion}. Given a graph $G$, a deterministic algorithm finds a set $X\subseteq V(G)$ of size at most $k$ such that $G-X$ is a disjoint union of cliques, or correctly reports that no such set exists.
\item {\sc Tournament Feedback Vertex Set}. Given a tournament $T$, a deterministic algorithm finds a set $X\subseteq V(T)$ of size at most $k$ such that $T-X$ is acyclic, or correctly reports that no such set exists.
\item {\sc Split Vertex Deletion}. Given a graph $G$, a deterministic algorithm finds a set $X\subseteq V(G)$ of size at most $k$ such that $V(G-X)$ can be partitioned into a clique and an independent set, or correctly reports that no such set exists.
\item {\sc Min-Weight $3$-SAT}. If a deterministic algorithm decides in time $2^{o(k)}|I|^{\mathcal O(1)}$ whether a $3$-CNF formula has a satisfying assignment with at most $k$ variables set to true, with an effective subexponential bound, then $\mathrm{FPT}=\mathrm{W[1]}$.
\end{enumerate}
Under the Quantitative $d$-{\sc SAT} Assumption, the running time on an instance $I$ is $2^{\mathcal O(k\eta(k)^2/\sqrt{\lambda(k)})}|I|^{\mathcal O(1)}$ for items~1 and~2 and $2^{\mathcal O(k\eta(k)/\sqrt{\lambda(k)})}|I|^{\mathcal O(1)}$ for item~3. Under the Clause-Based $d$-{\sc SAT} Assumption, the running time is $2^{\mathcal O(k/\lambda(k)^{1/18})}|I|^{\mathcal O(1)}$ for items~1 and~2 and $2^{\mathcal O(k/\lambda(k)^{1/34})}|I|^{\mathcal O(1)}$ for item~3.
\end{corollary}
\begin{proof}
For item~1, a graph is a disjoint union of cliques if and only if it has no induced three-vertex path $P_3$. Corollary~\ref{B:cor:deletion} with $\mathcal A=\{P_3\}$ and $d=3$ gives both bounds.

For item~2, let $\mathcal F$ consist of the vertex sets of all directed triangles in $T$. Every cyclic tournament contains a directed triangle. Indeed, if a shortest directed cycle had length at least four, a chord between two nonconsecutive vertices would give a shorter directed cycle in either orientation. Thus $T-X$ is acyclic if and only if $X$ hits every member of $\mathcal F$. We construct $\mathcal F$ in polynomial time by inspecting all vertex triples. Applying Theorem~\ref{thm:s4-hs-improved} under the Quantitative $d$-{\sc SAT} Assumption and Theorem~\ref{B:thm:hsdecision} under the Clause-Based $d$-{\sc SAT} Assumption to $(V(T),\mathcal F,k)$ gives the stated bounds for $d=3$. The hitting set returned by either algorithm is the required feedback vertex set.

For item~3, Corollary~\ref{cor:split-vc} gives the quantitative bound by reduction to {\sc Vertex Cover}. A graph is split if and only if it has no induced $2K_2$, $C_4$, or $C_5$. Corollary~\ref{B:cor:deletion} with $d=5$ therefore gives the clause-based bound, since $8\cdot 5-6=34$.

For item~4, the elements of a hitting set correspond to variables set to true, and each set gives a clause containing its elements as positive literals. Allowing negative literals gives {\sc Min-Weight $d$-SAT}. Theorem~\ref{thm:minweight-3sat-wone} gives the stated implication already for $d=3$.
\end{proof}

% !TeX root = xa-arxiv.tex
\section{{\sc Cluster Editing}}\label{xa:sec:cluster-editing}

A \emph{cluster graph} is a disjoint union of cliques. Equivalently, it
contains no induced path on three vertices, denoted by $P_3$. In
{\sc Cluster Editing}, we may insert or delete at most $k$ edges of a
simple undirected graph $G$ to obtain a cluster graph. The number of
cliques is unrestricted.

Every solution must change at least one of the three pairs of every
induced $P_3$ in the input. Hitting these paths alone does not solve the
problem. For example, adding the two distance-two pairs of a four-vertex
path hits both input paths on three vertices and leaves a diamond, which
still contains an induced $P_3$.
We use the input paths to identify candidate pairs. We then test all
triples in the edited graph.

\begin{theorem}\label{xa:thm:cluster-editing}
Under the Quantitative $d$-{\sc SAT} Assumption, there is a deterministic
algorithm for {\sc Cluster Editing} that returns a set of at most $k$
edits or correctly reports that none exists. Its running time is
\[
  2^{\mathcal O\!\left(k\,\eta(k)^{1/9}/\lambda(k)^{1/18}\right)}
  |I|^{\mathcal O(1)}.
\]
\end{theorem}

\paragraph{A private path for every edit.}
Reunanen showed that every pair changed by a minimum solution belongs
to an induced $P_3$ of the input.\footnote{Tuomas Reunanen,
\emph{Engineering Fixed Parameter Algorithms for the Cluster Editing
Problem}, Aalto University, 2022, Theorem~2.}
We need the other two pairs of the path to keep their input adjacencies.
We call such an input path a \emph{private path} for the edit.

\begin{lemma}\label{xa:lem:cluster-private}
Let $S$ be a minimum-cardinality edit set that transforms $G$ into a
cluster graph. For each $e\in S$ there is a set $X$ of three vertices
such that $G[X]$ is a $P_3$ and $S\cap\binom{X}{2}=\{e\}$.
\end{lemma}
\begin{proof}
Let $\mathcal P$ be the partition of $V(G)$ into the cliques of the
edited graph. Its edit cost is the number of input nonedges within parts
plus the number of input edges between parts. For a part $A$, write
$d_A(u)\coloneqq |N_G(u)\cap A|$.

Suppose first that $uv$ is inserted in a part $A$ of size $a$.
Moving $u$ to a singleton would require $d_A(u)$ additional deletions
and save $a-1-d_A(u)$ insertions. Optimality implies $2d_A(u)\ge a-1$.
The same inequality holds for $v$. Both neighborhoods lie in
$A\setminus\{u,v\}$, which has size $a-2$, so they have a common vertex
$w$. The input path $u,w,v$ is private to $uv$.

Suppose next that $uv$ is deleted, with $u\in A$ and $v\in B$. Put
$a\coloneqq |A|$ and $b\coloneqq |B|$. If $uv$ has no private path,
then each input neighbor of $u$ in $A$ is adjacent to $v$. Otherwise,
such a neighbor together with $u,v$ gives a private path. Since $uv$ is
an input edge, $d_A(v)\ge d_A(u)+1$. Similarly,
$d_B(u)\ge d_B(v)+1$. Consider separately moving $u$ to $B$ and moving
$v$ to $A$. The changes in edit cost are
\[
 \Delta_u=2d_A(u)-a+1+b-2d_B(u),\qquad
 \Delta_v=2d_B(v)-b+1+a-2d_A(v).
\]
Indeed, moving $u$ creates $d_A(u)$ deletions and saves $a-1-d_A(u)$
insertions in $A$. It creates $b-d_B(u)$ insertions and saves $d_B(u)$
deletions in $B$. The analogous calculation gives $\Delta_v$.
The two degree inequalities imply $\Delta_u+\Delta_v\le -2$.
One move therefore lowers the edit cost, contradicting optimality.
\end{proof}

\begin{proof}[Proof of Theorem~\ref{xa:thm:cluster-editing}]
Let $n\coloneqq |V(G)|$. We return the empty set if $G$ is already a
cluster graph. Otherwise a zero budget gives a no-instance. If
$k\ge |E(G)|$, deleting every edge gives a solution. We may therefore
assume $1\le k<|E(G)|$.

\smallskip\noindent\textbf{Candidate pairs.}
Let $\mathcal F$ contain the set $\binom{X}{2}$ for each triple $X$
that induces a $P_3$ in $G$. This family has rank three and can be
constructed in polynomial time. For a dyadic $\delta=2^{-j}$ with
$j\ge2$, Theorem~\ref{B:thm:sparsify} gives at most $2^{\delta k}$
families $\mathcal H$, each of frequency at most
$T\coloneqq T_3(\delta)=\mathcal O(\delta^{-8})$.
We discard a family if it contains more than $kT$ sets. For each
remaining family we use $A\coloneqq\bigcup_{H\in\mathcal H}H$ as the
candidate pairs, so $|A|\le 3kT$.

Suppose a minimum edit set $S$ has size at most $k$. Then $S$ hits
$\mathcal F$. The sparsification theorem supplies a family $\mathcal H$
hit by $S$. It has at most $|S|T\le kT$ sets and survives. If some
$e\in S$ were absent from its support $A$, then $S\setminus\{e\}$
would still hit $\mathcal H$. By the converse implication in
Theorem~\ref{B:thm:sparsify}, it would hit $\mathcal F$. This contradicts
the private path of $e$ given by Lemma~\ref{xa:lem:cluster-private}.
Hence $S\subseteq A$ on this branch.

\smallskip\noindent\textbf{Testing all final triples.}
For each $uv\in A$, a variable $x_{uv}$ records whether to toggle
$uv$. Write $a_{uv}$ for its final adjacency. For a candidate pair,
$a_{uv}$ is $x_{uv}$ if $uv$ is an input nonedge, and $\neg x_{uv}$ if
$uv$ is an input edge. For every other pair it is the input adjacency
constant. For each unordered triple we include the clause
$\neg a_{uv}\vee\neg a_{vw}\vee a_{uw}$ for each of the three
choices of middle vertex $v$. After substitution each clause has width
at most three. A clause is false precisely when the triple induces a
final $P_3$ with that middle vertex.

If $k<|A|$, the counter of Lemma~\ref{B:lem:counters} imposes
$\sum_{uv\in A} x_{uv}\le k$ using $\mathcal O(|A|+1)$ variables and
clauses. If $k\ge |A|$, every selection satisfies the budget.
The formula is satisfiable exactly when some set of at most $k$ edits
from $A$ produces a cluster graph. Thus an accepting branch gives a
solution, and the branch containing $S$ accepts whenever a solution
exists. Fixing the candidate variables one at a time on an accepting
branch recovers the edits with at most $|A|$ additional decision calls.

\smallskip\noindent\textbf{Running time.}
The triple tests use at most $3\binom n3$ clauses and no auxiliary
variables. We add $k$ variables forced to zero, so the total variable
count $N$ satisfies $k\le N=\mathcal O(k\delta^{-8})$. All formulas
have polynomial length in $|I|$. For inverse-polylogarithmic $\delta$,
we have $\eta(N)=\mathcal O(\eta(k))$ and $\lambda(N)\ge\lambda(k)$.
The width-three case of Assumption~\ref{ass:D} therefore bounds the
total exponent, including the number of branches, by
\[
 \mathcal O\!\left(k\delta+
       k\delta^{-8}\frac{\eta(k)}{\sqrt{\lambda(k)}}\right).
\]
For an integer choice of $j$, let $L\coloneqq\lceil\log_2(k+2)\rceil$
and $b\coloneqq\lceil\log_2(L+2)\rceil$. Let $j$ be the least integer
at least two with $2^{18j}b^2\ge L$. For all sufficiently large $k$,
$j>2$, and
\[
 \tfrac12(b/\sqrt L)^{1/9}<2^{-j}\le (b/\sqrt L)^{1/9}.
\]
Since $L=\Theta(\lambda(k))$ and $b=\Theta(\eta(k))$, substitution
gives the claimed exponent. Bounded values of $k$ are absorbed by the
constant in the running time.
\end{proof}

 \section{Boundary Constraints and \texorpdfstring{{\sc $q$-Coloring}}{q-Coloring}}\label{sec:coloring-boundaries}

For an integer $q\ge1$, write $[q]=\{1,\ldots,q\}$.
A \emph{$q$-coloring} of a graph $G$ is a map
$\alpha:V(G)\to[q]$ assigning a color to each vertex.
It is \emph{proper} if $\alpha(u)\ne\alpha(v)$ for every edge
$uv\in E(G)$.
The \textsc{$q$-Coloring} problem asks whether $G$ admits a proper
$q$-coloring.

Under the Quantitative $d$-{\sc SAT} Assumption, we give deterministic algorithms for {\sc $q$-Coloring} and {\sc List $q$-Coloring} for every fixed $q\ge 2$. Their running times are subexponential in the vertex cover number and, more generally, in the minimum number of vertices whose deletion leaves a graph of fixed bounded treedepth. We begin with a vertex cover $X$. Since $G-X$ is an independent set, a proper list coloring of $G[X]$ extends to $G$ exactly when each vertex outside $X$ has an allowed color unused by its neighbors in $X$. We then extend this approach to the case where the components of $G-X$ have bounded treedepth.

\subsection{SAT Encoding for Coloring Parameterized by Vertex Cover
}

\label{sec:boundary-extension}

In {\sc List $q$-Coloring}, each vertex $v$ of $G$ has a list $L(v)\subseteq[q]$ of allowed colors. We seek a proper coloring $\alpha$ of $G$ such that $\alpha(v)\in L(v)$ for every vertex $v$. Ordinary {\sc $q$-Coloring} is the special case in which $L(v)=[q]$ for every $v$. When $q=1$, a proper list coloring exists if and only if $G$ has no edges and every list contains color $1$. For the remainder of this subsection, we fix an integer $q\ge 2$.

Let $X$ be a vertex cover of $G$ of size $k$, and fix a proper list coloring $\alpha$ of $G[X]$. Every neighbor of a vertex $v\in V(G)\setminus X$ lies in $X$, so the colors still available to $v$ form its \emph{residual list} $L_\alpha(v)\coloneqq L(v)\setminus\{\alpha(x)\mid x\in N_G(v)\}$. Since $G-X$ is an independent set, we can choose a color for each of its vertices independently. Thus $\alpha$ extends to a proper list coloring of $G$ if and only if $L_\alpha(v)\ne\emptyset$ for every $v\in V(G)\setminus X$.

We use SAT to find a coloring of $X$ that extends to all of $G$. The formula needs only $q|X|$ variables, so for fixed $q$, the exponential part of the running time depends only on the size of the vertex cover.

\smallskip\noindent\textbf{SAT encoding.}
For each vertex $x\in X$ and color $c\in[q]$, we use a Boolean variable $z_{x,c}$ that is true exactly when $x$ receives color $c$.

\smallskip\noindent\textit{Color assignment and edge clauses.}
For each $x\in X$, we include the list clause $\bigvee_{c\in L(x)}z_{x,c}$. For each pair of colors $c,d\in[q]$ with $c<d$, we also include $\neg z_{x,c}\vee\neg z_{x,d}$. Together, these clauses require each vertex of $X$ to receive exactly one color from its list. For each edge $xy\in E(G[X])$ and each $c\in[q]$, we include the edge clause $\neg z_{x,c}\vee\neg z_{y,c}$, which forbids $x$ and $y$ from both receiving color $c$.

\begin{figure}[!tb]
    \centering
    \includegraphics[width=0.75\textwidth]{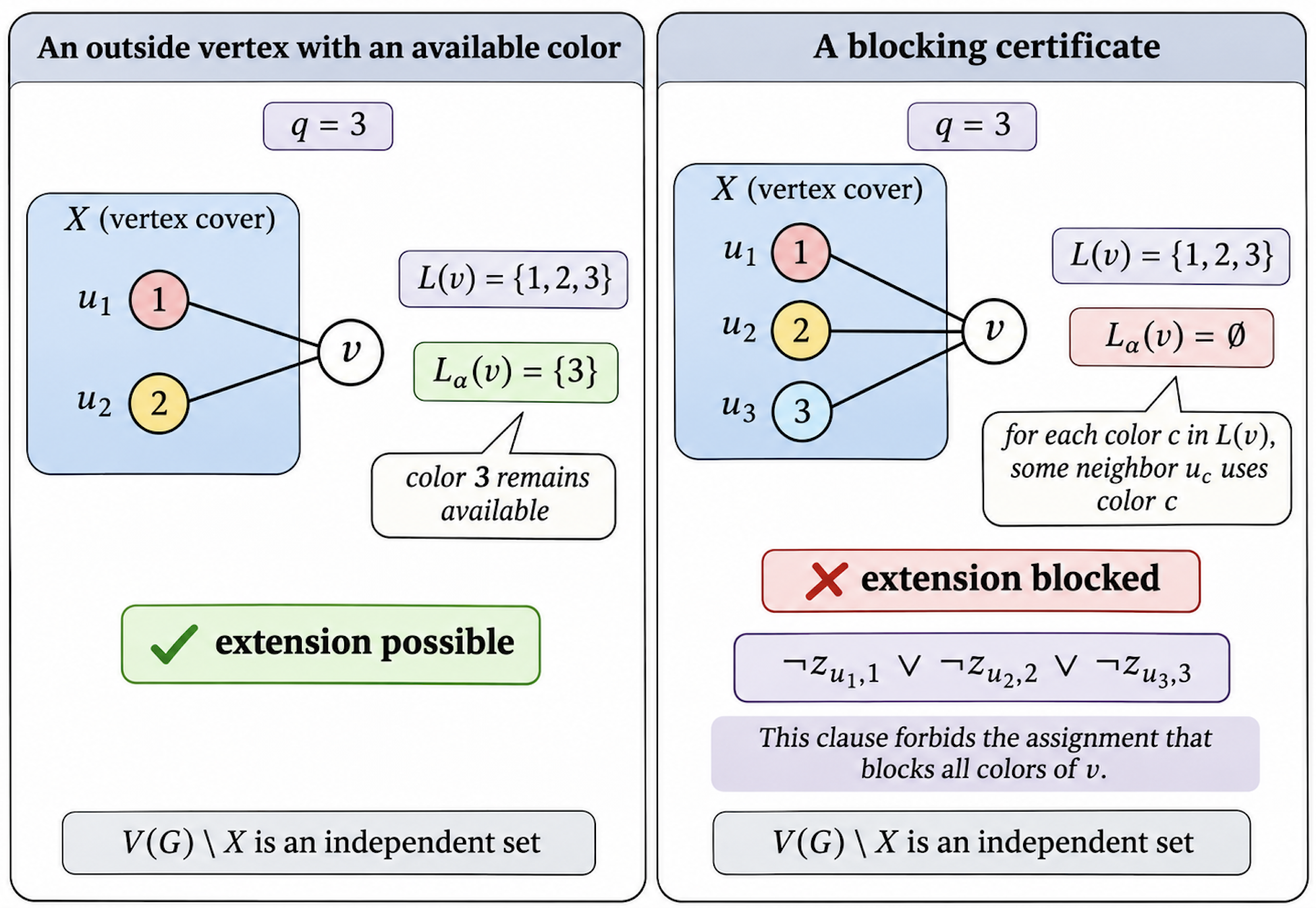}
    \caption{Extension constraints for a vertex $v$ with $L(v)=\{1,2,3\}$. On the left, no neighbor of $v$ has color $3$, so assigning color $3$ to $v$ extends the coloring of $X$ to $v$. On the right, neighbors $u_1,u_2,u_3$ have colors $1,2,3$, respectively. This assignment leaves no color available for $v$ and falsifies the extension clause $\neg z_{u_1,1}\vee\neg z_{u_2,2}\vee\neg z_{u_3,3}$.}
    \label{fig:FigColVC}
\end{figure}

\smallskip\noindent\textit{Extension clauses.}
A vertex $v\notin X$ has an empty residual list exactly when, for every $c\in L(v)$, some neighbor of $v$ receives color $c$ (see Figure~\ref{fig:FigColVC}). For each vertex $v\in V(G)\setminus X$ and every tuple $(x_c)_{c\in L(v)}$ with $x_c\in N_G(v)$ for every $c\in L(v)$, we include the clause $\bigvee_{c\in L(v)}\neg z_{x_c,c}$. This clause rules out assigning color $c$ to $x_c$ for every $c\in L(v)$ simultaneously. If $L(v)=\emptyset$, the empty tuple gives the empty clause.

\smallskip\noindent\textit{Number of variables and clauses.}
Let $\psi$ be the conjunction of the color assignment, edge, and extension clauses. Its only variables are the $qk$ variables $z_{x,c}$. The list clauses and extension clauses have width at most $q$, and all other clauses have width two. Since $q\ge 2$, $\psi$ is a $q$-CNF formula. It has at most $\sum_{i=0}^{q}2^i\binom{qk}{i}=\mathcal O((k+1)^q)$ distinct clauses. For each $v\notin X$, we enumerate at most $(k+1)^{|L(v)|}$ tuples of neighbors to generate its extension clauses. For fixed $q$, generating all clauses and removing duplicates takes polynomial time.

\begin{lemma}\label{lem:vc-extension}
The formula $\psi$ is satisfiable if and only if $G$ admits a proper list $q$-coloring with respect to $L$.
\end{lemma}
\begin{proof}
Suppose $G$ has a proper list $q$-coloring $\alpha$. For each $x\in X$ and $c\in[q]$, we set $z_{x,c}$ to true exactly when $\alpha(x)=c$. This assignment satisfies the color assignment and edge clauses. For each $v\notin X$, the color $\alpha(v)$ belongs to $L(v)$ and is unused by every neighbor of $v$. Hence all extension clauses for $v$ are satisfied, and the assignment satisfies $\psi$.

Conversely, a satisfying assignment of $\psi$ specifies a proper list coloring $\alpha$ of $G[X]$. For each $v\notin X$, the extension clauses ensure that $L_\alpha(v)\ne\emptyset$. We choose a color from $L_\alpha(v)$ for each such vertex. Since $G-X$ is independent, these choices extend $\alpha$ to a proper list $q$-coloring of $G$.
\end{proof}

The encoding uses $q|X|$ variables for a vertex cover $X$. If the minimum vertex-cover size is $k$, we can find a cover of size at most $2k$ in polynomial time. We can therefore apply the Quantitative $d$-{\sc SAT} Assumption to a formula of width at most $q$ with at most $2qk$ variables.

\begin{corollary}\label{cor:coloring-vc}
Assume the Quantitative $d$-{\sc SAT} Assumption and fix an integer $q\ge 2$. On an $n$-vertex graph $G$ with vertex-cover number $k$, both {\sc $q$-Coloring} and {\sc List $q$-Coloring} admit deterministic algorithms with running time $2^{\mathcal O_q(k\eta(k)/\sqrt{\lambda(k)})}n^{\mathcal O_q(1)}$. On a yes-instance, each algorithm returns a proper $q$-coloring within the same time bound. For {\sc List $q$-Coloring}, the returned coloring respects the input lists.
\end{corollary}
\begin{proof}
We prove the result for {\sc List $q$-Coloring}. Taking $L(v)=[q]$ for every vertex $v$ gives the result for {\sc $q$-Coloring}. We greedily compute a maximal matching $M$ and let $X$ be the set of its endpoints. Every edge has an endpoint in $X$, since an edge disjoint from $X$ could be added to $M$. Thus $X$ is a vertex cover. Every vertex cover contains at least one endpoint of each edge of $M$, and these edges are pairwise disjoint. Hence $|M|\le k$ and $|X|=2|M|\le 2k$. If $M$ is empty, $G$ is edgeless. In this case, we return no if some list is empty and otherwise choose any color from each list.

Suppose $M\ne\emptyset$. Using the encoding before Lemma~\ref{lem:vc-extension}, we construct a $q$-CNF formula $\psi$ with $N\coloneqq q|X|$ variables in polynomial time. By Lemma~\ref{lem:vc-extension}, $\psi$ is satisfiable if and only if $G$ admits a proper list $q$-coloring. Since $k\le |X|\le 2k$, we have $k\le N\le 2qk$. Thus $\lambda(N)\ge\lambda(k)$ and $\eta(N)=\mathcal O_q(\eta(k))$. The Quantitative $d$-{\sc SAT} Assumption~\ref{ass:D} with $d=q$ gives the claimed decision time.

If $\psi$ is satisfiable, the self-reduction of Lemma~\ref{B:lem:witness} recovers a satisfying assignment using at most $N$ additional SAT queries. Each query adds only unit clauses to $\psi$, so it has the same $N$ variables and width at most $q$. We read the colors of $X$ from the assignment and choose a color from the nonempty residual list of each vertex outside $X$. By the proof of Lemma~\ref{lem:vc-extension}, this gives a proper list coloring of $G$. Since $N\le qn$, recovery preserves the stated running time.
\end{proof}

\subsection{\texorpdfstring{{\sc $q$-Coloring}}{q-Coloring}
Parameterized by Deletion to Bounded Treedepth}
\label{sec:coloring-treedepth}

In Section~\ref{sec:boundary-extension}, deleting a vertex cover leaves an independent set, which has treedepth at most one. We now fix an integer $d\ge 1$ and parameterize the problem by the size of a vertex set $X$ whose deletion leaves a graph of treedepth at most $d$. An \emph{elimination forest} of a graph $H$ is a rooted forest on $V(H)$ in which, for every edge of $H$, one endpoint is an ancestor of the other. The \emph{treedepth} of $H$, denoted by $\operatorname{td}(H)$, is the minimum height of an elimination forest of $H$. We measure height by the number of vertices on a longest root-to-leaf path.

Let $X\subseteq V(G)$ satisfy $\operatorname{td}(G-X)\le d$, and fix a proper $q$-coloring $\alpha$ of $G[X]$. Since there are no edges between distinct components of $G-X$, $\alpha$ extends to $G$ if and only if it extends to each component separately. Suppose $\alpha$ fails to extend to a component $C$. We show that there is a set $S\subseteq X$ of at most $q^d$ vertices such that no proper $q$-coloring of $G[V(C)\cup S]$ agrees with $\alpha$ on $S$. The clause $\bigvee_{x\in S}\neg z_{x,\alpha(x)}$ rules out every coloring of $X$ that agrees with $\alpha$ on $S$. It has one literal for each vertex of $S$, so its width is at most $q^d$.

We now prove the $q^d$ bound for list coloring using the argument of Jaffke and Jansen~\cite{JJ}.

Let $H$ be a graph and let $X$ be a set of boundary vertices disjoint from $V(H)$, with arbitrary edges between $X$ and $V(H)$. Each vertex $v\in V(H)$ has a list $L(v)\subseteq[q]$ of allowed colors. For $S\subseteq X$ and an assignment $\beta:S\to[q]$, a proper list coloring $\gamma$ of $H$ is \emph{compatible} with $\beta$ if $\gamma(v)\ne\beta(x)$ for every edge $vx$ with $v\in V(H)$ and $x\in S$.

\begin{lemma}\label{lem:td-extension}
Fix integers $q,d\ge 1$. Suppose that $\operatorname{td}(H)\le d$, and let $\alpha:X\to[q]$ be an assignment. If $H$ has no proper list coloring compatible with $\alpha$, then there exists a set $S\subseteq X$ of size at most $q^d$ such that $H$ has no proper list coloring compatible with $\alpha|_S$.
\end{lemma}
\begin{proof}
We proceed by induction on $d$. If every connected component of $H$ had a proper list coloring compatible with $\alpha$, their union would give such a coloring of $H$. Hence some component $C$ has no proper list coloring compatible with $\alpha$. Suppose $d=1$. Then $C$ consists of a single vertex $r$. For each $c\in L(r)$, there is a neighbor $x_c\in X$ with $\alpha(x_c)=c$, since otherwise $r$ could receive color $c$. Let $S\coloneqq\{x_c\mid c\in L(r)\}$. Then $|S|\le |L(r)|\le q$, and every color in $L(r)$ is blocked under $\alpha|_S$. Thus $C$, and hence $H$, has no proper list coloring compatible with $\alpha|_S$. If $L(r)=\emptyset$, the same construction gives $S=\emptyset$.

Suppose $d>1$. We restrict $H$ to $C$. Let $r$ be the root of an elimination tree of $H$ of height at most $d$. Removing $r$ leaves an elimination forest of height at most $d-1$, so every component of $H-r$ has treedepth at most $d-1$. Fix $c\in L(r)$. If some boundary neighbor $x\in X$ of $r$ satisfies $\alpha(x)=c$, let $S_c\coloneqq\{x\}$. Otherwise, assigning color $c$ to $r$ is compatible with $\alpha$. We remove $c$ from the list of each neighbor of $r$ in $H-r$. With these modified lists, some component $C_c$ of $H-r$ has no proper list coloring compatible with $\alpha$. Indeed, compatible colorings of all components, together with color $c$ on $r$, would give a proper list coloring of $H$ compatible with $\alpha$. By the induction hypothesis applied to $C_c$ with its modified lists, there is a set $S_c\subseteq X$ of size at most $q^{d-1}$ such that $C_c$ has no proper list coloring compatible with $\alpha|_{S_c}$.

Let $S\coloneqq\bigcup_{c\in L(r)}S_c$. Suppose that $\gamma$ is a proper list coloring of $H$ compatible with $\alpha|_S$, and let $c\coloneqq\gamma(r)$. Since $S_c\subseteq S$, the coloring $\gamma$ is compatible with $\alpha|_{S_c}$. If $S_c$ was chosen because a boundary neighbor $x$ of $r$ has $\alpha(x)=c$, then $\gamma(r)=\alpha(x)$, contradicting compatibility. In the other case, every neighbor of $r$ in $C_c$ receives a color different from $c$. Thus the restriction of $\gamma$ to $C_c$ respects the modified lists and is compatible with $\alpha|_{S_c}$, contradicting the choice of $S_c$. Hence $H$ has no proper list coloring compatible with $\alpha|_S$. In both cases $|S_c|\le q^{d-1}$, since $1\le q^{d-1}$. Therefore $|S|\le\sum_{c\in L(r)}|S_c|\le |L(r)|\cdot q^{d-1}\le q^d$.
\end{proof}

\noindent\textbf{SAT encoding.} Fix integers $q\ge 2$ and $d\ge 1$. Let $G$ be a graph with a list $L(v)\subseteq[q]$ for each $v\in V(G)$, and let $X\subseteq V(G)$ have size $k$ and satisfy $\operatorname{td}(G-X)\le d$. We construct a CNF formula $\psi$ to decide whether a coloring of $X$ extends to a proper list coloring of $G$. For each $x\in X$ and $c\in[q]$, we introduce a Boolean variable $z_{x,c}$ indicating whether $x$ receives color $c$. These are the only $qk$ variables of $\psi$. We include the color assignment and edge clauses from Section~\ref{sec:boundary-extension}. The color assignment clauses require each $x\in X$ to receive exactly one color from $L(x)$, and the edge clauses require adjacent vertices in $G[X]$ to receive different colors.

Let $H\coloneqq G-X$ and $b\coloneqq q^d$. To construct the extension clauses, we consider every set $S\subseteq X$ with $|S|\le b$ and every assignment $\beta:S\to[q]$. For each $v\in V(H)$, the residual list $L_\beta(v)\coloneqq L(v)\setminus\{\beta(x)\mid x\in N_G(v)\cap S\}$ excludes the colors that $\beta$ assigns to neighbors of $v$. Thus a proper list coloring of $H$ is compatible with $\beta$ if and only if it assigns each $v\in V(H)$ a color from $L_\beta(v)$.

If $H$ has no proper coloring from the residual lists $L_\beta$, we include the clause $\bigvee_{x\in S}\neg z_{x,\beta(x)}$ in $\psi$. A proper list coloring of $G[X]$ falsifies this clause exactly when it agrees with $\beta$ on all of $S$. The clause has one literal for each vertex of $S$, so its width is $|S|\le b=q^d$.

\noindent\textit{Number of variables and clauses.} The formula uses exactly $qk$ variables. For each $0\le i\le\min\{b,k\}$, there are $\binom{k}{i}$ choices of $S\subseteq X$ of size $i$ and $q^i$ assignments $\beta:S\to[q]$. Thus we test $\sum_{i=0}^{\min\{b,k\}}\binom{k}{i}q^i=\mathcal{O}_{q,d}((k+1)^b)$ pairs $(S,\beta)$. We compute a depth-first search forest of $H$ once and use it for all tests. This is an elimination forest of height at most $2^d-1$, since every root-to-leaf path is a path in $H$ and a graph of treedepth at most $d$ contains no path on $2^d$ vertices. For each pair, we form the residual lists $L_\beta$. At each vertex $v$, the dynamic program records, for every coloring of its strict ancestors, whether that coloring extends to the subtree rooted at $v$. An entry is true if and only if some color in $L_\beta(v)$ differs from the colors of all ancestor neighbors of $v$ and yields a true entry at every child. The residual lists admit a proper coloring of $H$ if and only if the entry at every root is true for the empty assignment. Since $q$ and $d$ are fixed, each test takes $\mathcal{O}_{q,d}(|V(G)|+|E(G)|)$ time. We include one extension clause for each pair whose test fails.

The color assignment constraints contribute $k+k\binom{q}{2}$ clauses, and the edge constraints contribute $q|E(G[X])|\le q\binom{k}{2}$ clauses. Since $b=q^d\ge 2$, these clauses and the $\mathcal{O}_{q,d}((k+1)^b)$ extension clauses give $\mathcal{O}_{q,d}((k+1)^{q^d})$ clauses in total. The number of tests is polynomial in $k$ for fixed $q$ and $d$, and each test takes linear time in the size of $G$. Thus the construction runs in polynomial time. The color assignment and edge clauses have width at most $q$, so every clause has width at most $q^d$.

\begin{lemma}\label{lem:td-coloring-sat}
The formula $\psi$ is satisfiable if and only if $G$ admits a proper list $q$-coloring with respect to $L$.
\end{lemma}
\begin{proof}
Suppose that $\alpha$ is a proper list $q$-coloring of $G$. For each $x\in X$ and $c\in[q]$, we set $z_{x,c}$ to true if and only if $\alpha(x)=c$. Since $\alpha|_X$ is a proper list coloring of $G[X]$, this assignment satisfies the color assignment and edge clauses. Suppose it falsifies an extension clause for a partial assignment $\beta:S\to[q]$. Then $\beta=\alpha|_S$. For every $v\in V(H)$, the color $\alpha(v)$ belongs to $L(v)$ and differs from the color of every neighbor of $v$ in $S$. Hence $\alpha(v)\in L_\beta(v)$, so $\alpha|_{V(H)}$ is a proper coloring of $H$ from the residual lists. The construction therefore includes no clause for $\beta$, a contradiction. Thus the assignment satisfies $\psi$.

Conversely, fix a satisfying assignment of $\psi$. The color assignment and edge clauses determine a proper list coloring $\alpha$ of $G[X]$. Suppose that $\alpha$ does not extend to a proper list coloring of $G$. Then $H$ has no proper list coloring compatible with $\alpha$. By Lemma~\ref{lem:td-extension}, there exists a set $S\subseteq X$ with $|S|\le b$ such that $H$ has no proper list coloring compatible with $\beta\coloneqq\alpha|_S$. The construction therefore includes the clause $\bigvee_{x\in S}\neg z_{x,\beta(x)}$. For every $x\in S$, the variable $z_{x,\beta(x)}$ is true because $\beta(x)=\alpha(x)$. Thus the clause is false, contradicting the choice of a satisfying assignment. Hence $\alpha$ extends to a proper list $q$-coloring of $G$.
\end{proof}

The algorithm also applies when the input gives only the graph and the color lists. Let $k$ be the minimum size of a set whose deletion leaves a graph of treedepth at most $d$. We compute in polynomial time a set $X'$ of size at most $2^d k$ such that $\operatorname{td}(G-X')\le 2^d-1$. Using $X'$ in the encoding above gives a formula with at most $q\cdot 2^d k$ variables and clause width at most $q^{2^d-1}$.

\begin{corollary}\label{cor:q-coloring-treedepth}
Assume the Quantitative $d$-{\sc SAT} Assumption and fix integers $q\ge 2$ and $d\ge 1$. Let $G$ be an $n$-vertex graph, and let $k$ be the minimum size of a set $X\subseteq V(G)$ such that $\operatorname{td}(G-X)\le d$. Both {\sc $q$-Coloring} and {\sc List $q$-Coloring} admit deterministic algorithms with running time $2^{\mathcal{O}_{q,d}(k\eta(k)/\sqrt{\lambda(k)})}n^{\mathcal{O}_{q,d}(1)}$. 
%On a yes-instance, each algorithm returns a proper $q$-coloring within this time bound. For {\sc List $q$-Coloring}, the returned coloring respects the input lists.
\end{corollary}
\begin{proof}
We initialize $X'\coloneqq\emptyset$ and compute a depth-first search forest of $G-X'$. While the forest has a root-to-leaf path with at least $2^d$ vertices, we add the first $2^d$ vertices of that path to $X'$ and recompute the forest. To bound $|X'|$, let $X^\star$ be a set of size $k$ such that $\operatorname{td}(G-X^\star)\le d$. Each selected path segment has $2^d$ vertices and hence treedepth $d+1$. Thus $X^\star$ must contain a vertex of each segment. The segments are pairwise vertex-disjoint because we remove all vertices of each segment before selecting the next one. We therefore select at most $k$ segments, giving $|X'|\le 2^d k$. At termination, the final forest has height at most $d'\coloneqq 2^d-1$. Every edge of $G-X'$ joins an ancestor and a descendant in this forest, so the forest is an elimination forest of $G-X'$. The procedure computes both $X'$ and the forest in polynomial time.

If $X'=\emptyset$, the dynamic program on the computed elimination forest decides list $q$-colorability of $G$.
%and recovers a coloring on yes-instances. 
Otherwise, we construct the formula for $X'$ with treedepth bound $d'$ as described before Lemma~\ref{lem:td-coloring-sat}. By that lemma, the formula is satisfiable if and only if $G$ admits a proper list coloring. The formula has $N\coloneqq q|X'|\le q\cdot 2^d k$ variables and width at most $q^{d'}$, which is constant for fixed $q$ and $d$. The variable-based bound in Assumption~\ref{ass:D} therefore gives an algorithm with running time $2^{\mathcal{O}_{q,d}(k\eta(k)/\sqrt{\lambda(k)})}n^{\mathcal{O}_{q,d}(1)}$, including the time to construct the formula. 
%If the formula is satisfiable, we recover a coloring of $X'$ using at most $N$ additional SAT queries, fixing one variable at a time as in Section~\ref{sec:boundary-extension}. With these colors fixed, we form the residual lists on $G-X'$ and recover a compatible coloring by tracing the choices in the dynamic program. The queries preserve the variable and width bounds, and the final traceback takes polynomial time, so the same running-time bound holds for coloring recovery.
\end{proof}

\subsection{Fixed Clause Width and Coloring Lower Bounds}\label{sec:coloring-sat-lower-bounds}
Section~\ref{sec:coloring-treedepth} shows that if $\operatorname{td}(G-X)\le d$, then each extension clause has width at most $q^d$. When $X$ is a feedback vertex set, $G-X$ can be a path of arbitrarily large treedepth. Even for fixed $q$, the bound $q^d$ can therefore grow with the size of $G$. The fixed-width SAT argument from Section~\ref{sec:coloring-treedepth} therefore does not yield a subexponential algorithm for {\sc $q$-Coloring} parameterized by the feedback vertex set number.

The reduction underlying the coloring lower bound starts from a CNF formula of unrestricted clause width. To state the resulting lower bound, we distinguish the hypotheses for fixed-width and unrestricted CNF formulas. For background on ETH and SETH, see~\cite{ETH-survey,book}.

\begin{definition}
Let $N$ denote the number of variables in a CNF formula $F$, and let $|F|$ denote its encoding length. The \emph{fixed-width Strong Exponential Time Hypothesis} (SETH) states that for every $0<\epsilon<1$, there exists an integer $d\ge 3$ such that no deterministic algorithm decides satisfiability in time $(2-\epsilon)^N|F|^{\mathcal{O}(1)}$ on all CNF formulas of clause width at most $d$.

The \emph{unrestricted {\sc CNF-SAT} hypothesis} states that for every $0<\epsilon<1$, no deterministic algorithm decides satisfiability in time $(2-\epsilon)^N|F|^{\mathcal{O}(1)}$ on all CNF formulas.
\end{definition}

Fixed-width SETH implies the unrestricted {\sc CNF-SAT} hypothesis. A deterministic algorithm that decides satisfiability in time $(2-\epsilon)^N|F|^{\mathcal{O}(1)}$ on all CNF formulas achieves the same bound at every fixed clause width. If fixed-width SETH is false, then there exists $0<\epsilon<1$ such that, for every fixed $d\ge 3$, some deterministic algorithm achieves this bound on formulas of clause width at most $d$. Both the algorithm and the polynomial exponent may depend on $d$. Thus the failure of fixed-width SETH alone does not imply the same running-time bound for unrestricted {\sc CNF-SAT}.

The Subexponential {\sc 3-SAT} Assumption implies that fixed-width SETH is false. Let $\operatorname{fvs}(G)$ denote the minimum size of a feedback vertex set of $G$. By Theorem~4 of Lokshtanov, Marx, and Saurabh~\cite{LMS}, for every fixed $q\ge 3$ and $0<\epsilon<1$, a deterministic algorithm for {\sc $q$-Coloring} running in time $(q-\epsilon)^{\operatorname{fvs}(G)}n^{\mathcal{O}(1)}$ would yield a deterministic algorithm for unrestricted {\sc CNF-SAT} running in time $(2-\delta)^N|F|^{\mathcal{O}(1)}$ for some $\delta>0$. Their treewidth lower bounds also use reductions from unrestricted {\sc CNF-SAT}. The unrestricted hypothesis therefore rules out this running time for {\sc $q$-Coloring}. The failure of fixed-width SETH alone does not imply that such a coloring algorithm exists.

\section{Covering and Connectivity via Counting}\label{sec:connectivity}\label{xa:t5}
We first count set covers, dominating sets, and total dominating sets of size at most $b$. We then consider problems in which the selected vertices must also be connected. Finally, we use the algorithm for {\sc Connected Dominating Set} to decide whether a graph has a spanning tree with at least $k$ leaves.

\subsection{Counting Set Covers and Dominating Sets}\label{B:sec:coverincidence}

We first show how to count set covers using a {\sc SAT} counting algorithm. We then apply the same method to count dominating sets and total dominating sets using closed and open neighborhoods, respectively. To this end, the following theorem gives the counting algorithm for {\sc Set Cover}.

\begin{theorem}\label{B:thm:coverincidence}
Assume the Counting $d$-{\sc SAT} Assumption. Let $U$ be a universe of $p$ elements and $S_1,\ldots,S_q\subseteq U$ an explicitly given indexed family. Let $t\coloneqq p+q$. 
For any integer budget $b$, the number of index sets $X\subseteq[q]$ satisfying
$|X|\le b$ and $\bigcup_{i\in X}S_i=U$
can be computed deterministically in time
$
 2^{\mathcal{O}(t\eta(t)^2/\sqrt{\lambda(t)})}|I|^{\mathcal{O}(1)}.
$
\end{theorem}
\begin{proof}
For $b<0$ the count is zero. Otherwise we replace $b$ by $\min\{b,q\}$. We introduce a selection bit $x_i$ for each indexed set and an auxiliary bit $z_u$ for each universe element. For each incidence $u\in S_i$, we include the binary clause
\begin{equation}\label{B:eq:coverincidence}
 \neg x_i\lor\neg z_u.
\end{equation}
For a fixed selection $X\coloneqq\{i:x_i=1\}$, the bits indexed by uncovered elements
$U_X=U\setminus\bigcup_{i\in X}S_i$
remain free; all other $z$ bits are zero. 
We enforce $\sum_i x_i\le b$ using Lemma~\ref{B:lem:counters}. An XOR circuit with $\mathcal{O}(p)$ gates computes the parity of the $z$ bits, with parity zero for an empty list. We encode its gates by the full equivalences of Lemma~\ref{B:lem:tseitin}. Let $C_{\mathrm{even}}$ and $C_{\mathrm{odd}}$ be the counts with the parity output fixed to zero and one, respectively.

We claim that $C_{\mathrm{even}}-C_{\mathrm{odd}}$ is the
number of set covers of size at most $b$. 
To see this, fix selection $X\subseteq[q]$ with $|X|\le b$. If $X$ covers $U$, all $z$ bits are forced to zero, so $X$ contributes exactly one to $C_{\mathrm{even}}$ and nothing to $C_{\mathrm{odd}}$. 
Otherwise, let $r=|U_X|\ge 1$ be the number of uncovered
elements. The corresponding $r$ auxiliary bits are free,
while all other $z$ bits are forced to zero. Of the $2^r$
assignments to these free bits, exactly $2^{r-1}$ have even
parity and $2^{r-1}$ have odd parity. Thus, the fixed selection
$X$ contributes $2^{r-1}$ to each of $C_{\mathrm{even}}$ and
$C_{\mathrm{odd}}$, and hence contributes zero to their difference.

The {\sc SAT} formulas created to count $C_{\rm even}$ and $C_{\rm odd}$ have $\mathcal{O}(t)$ variables and width at most three. Their $\mathcal{O}(t+\sum_i|S_i|)$ clauses include one binary clause per incidence, without further variables. 
The Counting $d$-{\sc SAT} Assumption gives the stated running time. Each count and their difference have $\mathcal{O}(t)$ bits, so construction and arithmetic contribute polynomial factors to the running time. 
\end{proof}

The cancellation in $C_{\mathrm{even}}-C_{\mathrm{odd}}$ is an application
of classical inclusion--exclusion for set covers~\cite{BHK09}.
A closely related covering identity is due to Nederlof and
van Rooij~\cite[Lemma~2]{NR10}; see also the parity version in
\cite[Lemma~4.2]{Intro-CNFSAT}.
Here, a subset $Z$ of the uncovered elements contributes with sign
$(-1)^{|Z|}$, so every selection that fails to cover the universe cancels.
We implement this cancellation as two bounded-width {\sc SAT} counts
with $\mathcal{O}(p+q)$ variables, using binary incidence clauses and
counter and parity circuits with unique extensions.
By standard self-reducibility, a set cover of size at most $b$,
if one exists, can be recovered using at most $q+1$ invocations
of the counting algorithm in Theorem~\ref{B:thm:coverincidence}.
For {\sc Hitting Set} on a universe $V$ with sets $F_1,\ldots,F_p$, one can construct a {\sc Set Cover} instance with universe $[p]$ and one indexed set $S_v=\{j:v\in F_j\}$ for each $v\in V$. A subset of $V$ hits every set in the {\sc Hitting Set} instance if and only if the corresponding indexed sets cover the universe $[p]$ of the {\sc Set Cover} instance. This is a cardinality-preserving bijection, proving the counting and recovery claims.

A vertex set \emph{dominates} a graph if every vertex is either selected or adjacent to a selected vertex. It \emph{totally dominates} the graph if every vertex, including each selected vertex, has a selected neighbor. 
For domination we take the indexed sets $N[v]$ for $v\in V(G)$. For total domination we take $N(v)$ instead. Both constructions preserve the cardinality of each selection, including when two neighborhoods coincide.

\begin{corollary}\label{B:cor:domination}
Assume the Counting $d$-{\sc SAT} Assumption. Given an $n$-vertex graph and an integer $b$, we can count its dominating sets of size at most $b$, or its total dominating sets of size at most $b$, deterministically in time $2^{\mathcal{O}(n\eta(n)^2/\sqrt{\lambda(n)})}|I|^{\mathcal{O}(1)}$.
\end{corollary}

\subsection{Finding Connected Solutions by Parity and Isolation}\label{B:sec:cutcount}
To enforce connectivity, we use a different counting identity based on the Cut \& Count technique~\cite{B-cutcount,book}. We fix a root that must belong to the solution and assign one of two colors to each selected component, with the root component's color fixed. A selection with $j$ components then has $2^{j-1}$ colorings. This number is odd exactly when the selection is connected. Thus the parity of the auxiliary-assignment count is the parity of the number of connected selections. An even count remains inconclusive because valid solutions may also occur in even numbers. We assign random integer weights and group selections by total weight; a group with a prescribed total is a \emph{weight bin}. If the minimum-weight valid solution is unique, its bin has odd count. This event is called \emph{isolation}. We use Ta-Shma's isolation bound~\cite{B-isolation}, which permits a small weight range.

\paragraph{The Connected Problems.}
{\sc Connected Dominating Set} asks for at most $b$ vertices that dominate the graph and induce a connected subgraph. {\sc Connected Vertex Cover} asks for at most $b$ vertices that hit every edge and induce a connected subgraph. 
Unweighted {\sc Steiner Tree} has a terminal set $R\subseteq V(G)$ and asks for a tree containing $R$ with at most $b$ edges. Negative budgets, edgeless graphs, and Steiner instances with at most one terminal are handled directly under the conventions of Appendix~\ref{app:problems}. In the remaining cases every feasible solution contains a vertex that can serve as the root.

\begin{theorem}\label{B:thm:cutcount}
Assume the Counting $d$-{\sc SAT} Assumption. 
Unweighted {\sc Steiner Tree}, {\sc Connected Vertex Cover}, and {\sc Connected Dominating Set} admit randomized 
algorithms with running time
$
 2^{\mathcal{O}(n\cdot \eta(n)^3/\sqrt{\lambda(n)})},
$
where $n$ is the number of vertices in the input graph. 
The algorithms have no false positives and succeed with
probability at least $2/3$ on YES-instances.
%Each algorithm returns a feasible solution with probability at least $2/3$ on a yes-instance and always reports NO on a no-instance.
%On a YES instance, each algorithm returns a valid solution with probability at least $2/3$; on a NO instance it always reports NO. 
\end{theorem}

\paragraph{Isolating a Solution}

Small weights keep the encoding short but weaken the guaranteed
isolation probability. Lemma~\ref{B:lem:isolation} in
Section~\ref{sec:small-range-isolation} quantifies this tradeoff.

For a family on a universe of $u$ elements, set
\(
W=\max\{2,\lceil\log_2(u+2)\rceil\}.
\)
Since $W\geq 2$, we have
\[
\left(1-\frac1W\right)^u
\geq e^{-2u/W}
\geq 2^{-3u/W}.
\]
Suppose we perform
\(
T=4\cdot 2^{\lceil 3u/W\rceil}
=2^{\mathcal{O}(u/\log u)}
\)
independent trials. For any nonempty family,
the probability that none of these trials produces a
unique minimum-weight set is at most
\[
\left(1-2^{-3u/W}\right)^T
\leq e^{-4}<\frac13.
\]
In each trial, the weight of any set is at most $uW$,
so it suffices to consider target weights in
$\{0,\ldots,uW\}$. By Lemmas~\ref{B:lem:counters} and~\ref{B:lem:tseitin},
a prescribed total weight can be enforced using
$\mathcal{O}(u\log W)=\mathcal{O}(u\log\log u)$ gates, with unique
extensions to the auxiliary variables.

\paragraph{Encoding Connectivity with Two Colors}

Write $\cc(H)$ for the number of connected components of a graph $H$. For every vertex $v$, introduce a membership bit $x_v$ and a binary color $c_v$. The selected set is $X=\{v:x_v=1\}$. Add
\begin{equation}\label{B:eq:absentcolor}
 x_v\lor\neg c_v\qquad(v\in V(G)),
\end{equation}
forcing the colors of unselected vertices to zero. For every edge $uv$, add
$$\neg x_u\lor\neg x_v\lor\neg c_u\lor c_v \text{ and } \neg x_u\lor\neg x_v\lor c_u\lor\neg c_v.$$
These clauses require selected endpoints of an edge to have the same color. Thus each component of $G[X]$ is monochromatic.
Fix a root $r$ and add the unit clauses $x_r=c_r=1$. For each fixed $X$ containing $r$, its root component has color one and every other component has two color choices. There are exactly $2^{\cc(G[X])-1}$ auxiliary assignments, an odd number precisely when $G[X]$ is connected. Unselected vertices have fixed colors because of (\ref{B:eq:absentcolor}).

\paragraph{Combining Domination and Connectivity in One Counting Identity}
For connected domination we must also remove selections that leave vertices undominated. Give each such vertex a free auxiliary bit. Any failure of domination then doubles the extension count and makes it even.

\begin{lemma}\label{lem:cds-cancellation}
Let $G$ be a simple graph with $n$ vertices and $m>0$ edges, and fix $r\in V(G)$. For a selection $X$, let $a(X)$ be the number of vertices not dominated by $X$. There is a $4$-CNF formula on $3n$ variables with $\mathcal{O}(n+m)$ clauses such that every fixed $X\subseteq V(G)$ containing $r$ has exactly
\begin{equation}\label{B:eq:cdscancellation}
 2^{a(X)+\cc(G[X])-1}
\end{equation}
extensions. This number is odd exactly for connected dominating sets. Cardinality and weight restrictions encoded with unique extensions preserve the multiplicity of every accepted selection.
\end{lemma}
\begin{proof}
Use the membership and color constraints above. Add a bit $z_u$ for each vertex $u$ and, for every $v\in N[u]$, the clause
$\neg z_u\lor\neg x_v$.
For fixed $X$, every dominated vertex has $z_u=0$, while the $a(X)$ undominated vertices have free $z$ bits. Independently, the color constraints give $2^{\cc(G[X])-1}$ choices. Multiplying gives~\eqref{B:eq:cdscancellation}. Its exponent is nonnegative because $r\in X$, and is zero exactly when $X$ dominates and is connected.

There are $n$ membership bits, $n$ color bits, and $n$ bits for domination. The edge-consistency, domination, and root constraints give $\mathcal{O}(n+m)$ clauses of width at most four. A uniquely encoded cardinality or weight test has one extension for each accepted selection and none otherwise, proving the last assertion.
\end{proof}

Here, we take the parity of the number of satisfying assignments of the {\sc SAT} formula. 
An odd result certifies a connected dominating set; an even result remains inconclusive. For $X\subseteq V(G)$, let
\(
a(X)=\bigl|V(G)\setminus N[X]\bigr|
\) denote the number of vertices not dominated by $X$. 

\par\smallskip\refstepcounter{definition}\label{def:cds-bin-family}
\noindent\textbf{Definition~\thedefinition.}\enspace Let $G$ be a simple graph on $n$ vertices and $m>0$ edges. Fix a root $r\in V(G)$, a budget $0\le b\le n$, integer weights $\omega\colon V(G)\to[W]$ with $W\ge 2$, and a target $0\le t\le nW$. Let $D\subseteq V(G)$ and let $\rho\colon D\to\{0,1\}$ specify which vertices of $D$ must be included or excluded. We write $\mathcal X_{r,b,t}^{\omega}(\rho)$ for the family of all sets $X\subseteq V(G)$ satisfying the following conditions.
\begin{enumerate}
\item $X$ contains $r$ and has at most $b$ vertices.
\item The total weight of $X$ is exactly $t$, that is, $\sum_{v\in X}\omega(v)=t$.
\item For each $v\in D$, we have $v\in X$ if and only if $\rho(v)=1$.
\end{enumerate}
\par

\smallskip\noindent\textbf{SAT encoding.}
We construct a formula in which each set $X$ from Definition~\ref{def:cds-bin-family} contributes an odd number of satisfying assignments exactly when $X$ is a connected dominating set. For each vertex $v$, we introduce a membership bit $x_v$, a color bit $c_v$, and an auxiliary bit $z_v$. For every $u\in N[v]$, we include the clause $\neg x_u\lor\neg z_v$. We use the connectivity clauses described above to force the colors of unselected vertices to zero and to require adjacent selected vertices to have the same color. Unit clauses fix $x_r=c_r=1$ and $x_v=\rho(v)$ for every $v\in D$.

Let $X\coloneqq\{v\in V(G):x_v=1\}$. Using Lemma~\ref{B:lem:counters}, we construct circuits that test $|X|\le b$ and $\sum_{v\in X}\omega(v)=t$. We encode the circuits by Lemma~\ref{B:lem:tseitin} and require both outputs to be true. The domination clauses have width two, the connectivity clauses have width at most four, and the circuit clauses have width at most three. The resulting $4$-CNF formula has $\mathcal{O}(n\log_2 W)$ variables and $\mathcal{O}(n+m+n\log_2 W)$ clauses and can be constructed in polynomial time.

\begin{lemma}\label{lem:cds-bins}
The number of satisfying assignments of the formula above is
\begin{equation}\label{eq:cds-bin-count}
 C_{r,b,t}^{\omega}(\rho)=
 \sum_{X\in\mathcal X_{r,b,t}^{\omega}(\rho)}
 2^{a(X)+\cc(G[X])-1}.
\end{equation}
Moreover,
\begin{equation}\label{eq:cds-bin-parity}
 C_{r,b,t}^{\omega}(\rho)\equiv
 \bigl|\{X\in\mathcal X_{r,b,t}^{\omega}(\rho):X\text{ is connected and dominating}\}\bigr|
 \pmod2.
\end{equation}
\end{lemma}
\begin{proof}
The membership bits of any satisfying assignment determine a set $X\in\mathcal X_{r,b,t}^{\omega}(\rho)$. Fix such a set $X$. Its membership bits uniquely determine the variables in the circuits that test the size and total weight, and both tests pass.

For every vertex dominated by $X$, the domination clauses force its auxiliary bit to zero. The remaining $a(X)$ auxiliary bits are free, giving $2^{a(X)}$ choices. Independently, the color is constant on each component of $G[X]$. The component containing $r$ has its color fixed, and every other component has two choices. Since unselected vertices have color zero, there are exactly $2^{\cc(G[X])-1}$ color assignments.

Thus $X$ contributes $2^{a(X)+\cc(G[X])-1}$ satisfying assignments. Summing over $X\in\mathcal X_{r,b,t}^{\omega}(\rho)$ gives~\eqref{eq:cds-bin-count}. Since $r\in X$, this contribution is odd exactly when $a(X)=0$ and $\cc(G[X])=1$, that is, when $X$ is a connected dominating set. This proves~\eqref{eq:cds-bin-parity}.
\end{proof}

\paragraph{Connected Dominating Set}
We use random weights to isolate a connected dominating set and detect it by the parity identity in Lemma~\ref{lem:cds-bins}.

\begin{theorem}\label{thm:cds}
Assume the Counting $d$-{\sc SAT} Assumption. Given an $n$-vertex graph $G$ and an integer budget $b$, there is a randomized algorithm with running time $2^{\mathcal{O}(n\eta(n)^3/\sqrt{\lambda(n)})}$ that returns a connected dominating set of size at most $b$ or reports NO. On a yes-instance, it returns such a set with probability at least $2/3$. On a no-instance, it always reports NO.
\end{theorem}
\begin{proof}
We handle $n\le 1$ directly. For $n\ge 2$, a connected dominating set can exist only if $G$ is connected and $b\ge 1$. If either test fails, we report NO. If both pass and $b\ge n$, we return $V(G)$.

\smallskip\noindent\textbf{Algorithm and success probability.}
Let $W\coloneqq\lceil\log_2 n\rceil+2$ and $T\coloneqq 4\cdot 2^{\lceil 3n/W\rceil}$. In each of $T$ independent trials, we give each vertex an independent uniform weight from $[W]$. For every root $r\in V(G)$ and every integer target $0\le t\le nW$, we compute $C^\omega_{r,b,t}(\emptyset)$ using the encoding preceding Lemma~\ref{lem:cds-bins}. At the first odd count, we fix the root, weights, and target and apply the parity self-reduction from Section~\ref{B:sec:circuits} to the membership bits. After at most $n$ additional queries, the bits specify a single set whose restricted count is odd, so Lemma~\ref{lem:cds-bins} implies that it is a connected dominating set of size at most $b$. If all trials end without an odd count, we report NO.

On a yes-instance, fix a root $r$ belonging to some connected dominating set of size at most $b$. By Lemma~\ref{B:lem:isolation}, with probability at least $p\coloneqq 2^{-3n/W}$, the family of all such sets containing $r$ has a unique minimum-weight member. At its weight $t$, exactly one connected dominating set contributes to the parity count for $r$, so $C^\omega_{r,b,t}(\emptyset)$ is odd. Since each trial tests every root and target unless it has already found a solution, the probability that all trials fail is at most $(1-p)^T\le e^{-pT}\le e^{-4}<1/3$.

\smallskip\noindent\textbf{Running time.}
Including recovery, the algorithm makes at most $Tn(nW+1)+n=2^{\mathcal{O}(n/\log n)}n^{\mathcal{O}(1)}$ exact-count queries. By the encoding preceding Lemma~\ref{lem:cds-bins}, each query uses a $4$-CNF formula with $N=\mathcal{O}(n\log W)=\mathcal{O}(n\eta(n))$ variables and polynomially many clauses. The encoding includes a membership bit for every vertex, so $N\ge n$. Thus $\lambda(N)\ge\lambda(n)$ and $\eta(N)=\mathcal{O}(\eta(n))$. Under the Counting $d$-{\sc SAT} Assumption, each query takes time $2^{\mathcal{O}(N\eta(N)^2/\sqrt{\lambda(N)})}n^{\mathcal{O}(1)}$. Substituting the bounds on $N$ and multiplying by the number of queries gives the stated running time.
\end{proof}

\paragraph{Steiner Tree and Connected Vertex Cover}

Neither problem requires a separate test for domination, so we omit the auxiliary bits $z_v$ and their clauses. We keep the membership bits $x_v$, the color constraints used to test connectivity, and the circuit that checks the total weight.

For unweighted {\sc Steiner Tree}, let $R$ be the nonempty terminal set and fix $r\in R$ as the root. We require $x_v=1$ for every $v\in R$ and use the bound $|X|\le b+1$, where $b$ is the edge budget. A tree with at most $b$ edges has at most $b+1$ vertices. Conversely, if a connected set $X$ contains $R$ and has at most $b+1$ vertices, a spanning tree of $G[X]$ is a Steiner tree with at most $b$ edges. Every feasible set contains $r$, so this single root suffices.

For {\sc Connected Vertex Cover}, we retain the bound $|X|\le b$ and include the clause $x_u\lor x_v$ for every edge $uv\in E(G)$. These clauses require $X$ to be a vertex cover. We try every vertex as the root, so every nonempty feasible cover is considered for some root.

In either construction, an admissible set $X$ containing the root has exactly $2^{\cc(G[X])-1}$ satisfying extensions. Thus the count at a fixed weight is odd exactly when the number of connected admissible sets of that weight is odd. The isolation and recovery argument from Theorem~\ref{thm:cds} applies to both problems. 
%To recover a solution, fix membership bits one at a time, retaining a restriction whose count remains odd.

\subsection{From Connected Dominating Set to Max Leaf Spanning Tree}\label{B:sec:maxleaf}
The following characterization relates the number of leaves to the size of a connected dominating set~\cite{Jansen2012}.

\begin{proposition}\label{prop:leafcds}\label{B:eq:leafcds}
Let $G$ be a connected graph on $n\ge 3$ vertices. Then $G$ has a spanning tree with at least $k$ leaves if and only if it has a connected dominating set of size at most $n-k$.
\end{proposition}
\begin{proof}
The internal vertices of a spanning tree form a nonempty connected set that dominates all its leaves. Conversely, let $D$ be a connected dominating set. We take a spanning tree of $G[D]$ and attach each vertex outside $D$ to one of its neighbors in $D$. Every vertex outside $D$ is a leaf of the resulting spanning tree.
\end{proof}

\begin{theorem}\label{B:thm:maxleaf}
Assume the Counting $d$-{\sc SAT} Assumption. Given an $n$-vertex graph $G$ and an integer $k$, a randomized algorithm finds a spanning tree with at least $k$ leaves or reports NO in time $2^{\mathcal{O}(k\eta(k)^3/\sqrt{\lambda(k)})}n^{\mathcal{O}(1)}$. It always rejects no-instances and returns such a tree on a yes-instance with probability at least $2/3$.
\end{theorem}
\begin{proof}
We handle graphs on at most two vertices directly and reject disconnected graphs. In a connected graph on $n\ge 3$ vertices, every spanning tree has at least two and at most $n-1$ leaves, so we may assume $3\le k\le n-1$.

We apply the deterministic kernel of Estivill-Castro, Fellows, Langston, and Rosamond~\cite{B-maxleafkernel} (see also~\cite[Section~1]{Jansen2012}) to obtain an equivalent instance $(G',k')$ with $|V(G')|=\mathcal{O}(k)$. After handling the same elementary cases on the kernel, we apply Theorem~\ref{thm:cds} to $G'$ with budget $|V(G')|-k'$. By Proposition~\ref{prop:leafcds}, we accept when this call returns a connected dominating set within budget and reject otherwise. The kernelization takes polynomial time, and the bound on $|V(G')|$ gives the stated running time. The single randomized call preserves the one-sided error and the success probability of at least $2/3$.

To recover a tree in the original graph, we first test the original instance and then consider its $m$ edges in a fixed order. We delete an edge if the decision procedure accepts the graph without it, using the original target $k$ throughout. Each of the at most $m+1$ tests accepts if any of $\lceil\log_3(3(m+1))\rceil$ fresh independent calls accepts. Conditional on the previous answers, the probability of a false negative in a test is at most $1/(3(m+1))$. Thus all answers are correct with probability at least $2/3$.

On this event a yes-instance retains a witnessing tree at every deletion. Let $T$ be such a tree in the final graph. Any surviving edge outside $T$ could have been deleted when it was tested, since $T$ was already present. Hence the surviving edges form $T$. We return the result only after checking that it is a spanning tree of the original graph with at least $k$ leaves. The polynomial number of decision calls preserves the running time.
\end{proof}

\section{Sparse Subgraphs for Connectivity Problems}\label{sec:sparse-connectivity}
The counting formulas of Section~\ref{sec:connectivity} express undirected connectivity with a constant number of variables per vertex. For directed reachability, our encoding also specifies which incoming arc each selected vertex uses. 
%We first show how to preserve each connected dominating set in a sparse spanning subgraph. 
We give a directed construction that preserves reachability from a root and bounds the number of parent choices in the counting formula.

\subsection{Directed Steiner Tree and Maximum Leaf Out-Branching}\label{xa:directed-rooted}
Let $D$ be a digraph with root $r$. A set $S\subseteq V(D)$ is \emph{rooted} if $r\in S$ and every vertex of $S$ is reachable from $r$ in $D[S]$. In {\sc Directed Steiner Tree}, we seek a rooted set containing a prescribed terminal set $T$ and using as few vertices outside $T\cup\{r\}$ as possible. An out-branching is a spanning tree whose arcs point away from its root. We measure both running times in the number $n$ of vertices.

In the undirected construction, we preserve connectivity by keeping edges that join selected vertices. In a digraph, we must also ensure that the root can reach the tail of each arc used to reach a new vertex. We therefore record the order in which a few selected vertices first cover their out-neighbors. The resulting list suffices to construct a sparse graph without knowing the rest of the solution.

\begin{lemma}
\label{xa:lem:directed-rooted-sparse}
For every integer $b\in \{1,2,\ldots, n\}$, one can construct a
family $\mathcal{F}$ of $n^{O(n/b+1)}$ spanning
subdigraphs of $D$ in $n^{O(n/b+1)}$ time such that
the following properties hold:
\begin{enumerate}
    \item Every $D'\in\mathcal{F}$ has at most
    $n(b+1)$ arcs.
%    \item For every rooted set $S$ in $D$, there    exists $D'\in\mathcal{F}$ such that $S$ is    rooted in $D'$.
\item For every vertex $r\in V(D)$ and every set
$S\subseteq V(D)$ containing $r$ such that every
vertex of $S$ is reachable from $r$ in $D[S]$,
there exists $D'\in\mathcal{F}$ such that every
vertex of $S$ is reachable from $r$ in $D'[S]$.
\end{enumerate}
%For $1\le b\le n$, one can enumerate $n^{\mathcal{O}(n/b+1)}$ spanning subdigraphs of $D$, each with at most $n(b+1)$ arcs, in polynomial time per member. For every rooted set $S$ in $D$, some member keeps $S$ rooted.
\end{lemma}

\begin{proof}
We first describe the construction of the family.
%Consider an arbitrary ordered list \(L=(h_1,\ldots,h_\ell)\) of distinct vertices of \(D\). 
Consider an arbitrary ordered list \(L=(h_1,\ldots,h_\ell)\) of distinct vertices of \(D\), where \(0\leq \ell\leq \lfloor n/(b+1)\rfloor\).
For \(i\in\{0,\ldots,\ell\}\), define
\[
C_i:=\bigcup_{j=1}^{i}N_D^+(h_j),
\]
where \(C_0=\emptyset\).
For every listed vertex \(h_i\), we retain precisely the arcs from \(h_i\) to vertices in \(C_i\setminus C_{i-1}\). For every unlisted vertex \(u\), let
\[
\tau(u):=\min\left\{i\in\{0,\ldots,\ell\}:
|N_D^+(u)\setminus C_i|\le b\right\},
\]
if such an index exists. If it does, we retain precisely the arcs from \(u\) to vertices in \(N_D^+(u)\setminus C_{\tau(u)}\). Otherwise, we retain no arc leaving \(u\).
Let \(D_L\) denote the resulting spanning subdigraph of \(D\).

\smallskip
\noindent
{\bf Number of arcs.} The sets \(C_i\setminus C_{i-1}\), for \(i\in\{1,\ldots,\ell\}\), are pairwise disjoint. Hence, the total number of retained arcs leaving listed vertices is at most \(n\). Each unlisted vertex has at most \(b\) retained outgoing arcs. Consequently,
\[
|A(D_L)|\le n+nb=n(b+1).
\]

We construct the family \(\mathcal F\) by considering every ordered list of distinct vertices of \(D\) of length at most \(\lfloor n/(b+1)\rfloor\), and including the corresponding subdigraph \(D_L\).
The number of such lists is at most
\[
\sum_{j=0}^{\lfloor n/(b+1)\rfloor}n^j
=n^{O(n/b+1)}.
\]
Each subdigraph can be constructed in polynomial time. This proves the claimed bounds on the size and construction time of \(\mathcal F\).

\smallskip
\noindent
{\bf Preservation of reachability.} Consider any \(r\in V(D)\) and any set \(S\subseteq V(D)\) containing \(r\), such that every vertex of \(S\) is reachable from \(r\) in \(D[S]\).
Let \(\sigma\) be an ordering of \(S\) in which \(r\) appears first and every other vertex has an in-neighbor preceding it in \(\sigma\). Such an ordering exists, for example, by ordering the vertices according to their distance from \(r\) in \(D[S]\).
We construct a list \(L=(h_1,\ldots,h_\ell)\) greedily. Initially, let \(C=\emptyset\) and \(L\) be empty. Process the vertices of \(S\) in the order \(\sigma\). Whenever we encounter a vertex \(u\) satisfying
\[
|N_D^+(u)\setminus C|>b,
\]
append \(u\) to \(L\) and update
\[
C\leftarrow C\cup N_D^+(u).
\]

Each vertex appended to \(L\) introduces at least \(b+1\) new vertices into \(C\). Since \(C\subseteq V(D)\), we obtain
\[
\ell\le \left\lfloor\frac{n}{b+1}\right\rfloor.
\]
Thus, the corresponding subdigraph \(D_L\) belongs to \(\mathcal F\).

For each $u\in S$, let $i(u)$ denote the number of vertices
of $L$ preceding $u$ in $\sigma$. When $u$ is processed,
the current set $C$ is precisely $C_{i(u)}$, since it
contains the out-neighbours of all previously listed
vertices. Consequently, if $u$ is unlisted, the condition
for adding $u$ was not satisfied, and hence
\[
|N_D^+(u)\setminus C_{i(u)}|\leq b.
\]
It follows that $\tau(u)\leq i(u)$. If $u$ is listed,
then $u=h_{i(u)+1}$.

%For each \(u\in S\), let \(i(u)\) denote the number of vertices of \(L\) preceding \(u\) in \(\sigma\). By construction, if \(u\) is unlisted, then\[|N_D^+(u)\setminus C_{i(u)}|\le b,\] and consequently \(\tau(u)\le i(u)\). If \(u\) is listed, then \(u=h_{i(u)+1}\).

We now show that every vertex \(v\in S\setminus\{r\}\) has an in-neighbor in \(D_L[S]\) preceding it in \(\sigma\).
Let \(u\) be an in-neighbor of \(v\) in \(D[S]\) preceding \(v\), and put \(i=i(u)\). We distinguish two cases.

\medskip
\noindent
{\bf Case 1: \(v\in C_i\).} Let \(j\) be the smallest index such that \(v\in C_j\). Then
  \[
  v\in C_j\setminus C_{j-1},
  \]
  so the arc \(h_jv\) is retained in \(D_L\). Moreover, \(j\le i\), and hence \(h_j\) precedes \(u\), and consequently \(v\), in \(\sigma\).

\medskip
\noindent
{\bf Case 2: \(v\notin C_i\).} If \(u\) is listed, then \(u=h_{i+1}\). Since \(uv\in A(D)\) and \(v\notin C_i\), we have
  \[
  v\in C_{i+1}\setminus C_i.
  \]
  Thus, the arc \(uv\) is retained in \(D_L\).
Otherwise, \(u\) is unlisted. Since \(\tau(u)\le i\), we have \(C_{\tau(u)}\subseteq C_i\). In particular, \(v\notin C_{\tau(u)}\). Since \(uv\in A(D)\), the arc \(uv\) is retained in \(D_L\).

In either case, \(v\) has an in-neighbor in \(D_L[S]\) preceding it in \(\sigma\). By induction along \(\sigma\), every vertex of \(S\) is reachable from \(r\) in \(D_L[S]\).
This establishes the required preservation property and completes the proof.
\end{proof}

\begin{theorem}\label{xa:thm:directed-steiner}
Under the Counting $d$-{\sc SAT} Assumption,  {\sc Directed Steiner Tree} on an $n$-vertex digraph admits a randomized algorithm 
%that recovers an optimum tree with probability at least $2/3$, 
in time $2^{\mathcal{O}(n/\lambda(n)^{1/4})}|I|^{\mathcal{O}(1)}$. 
%The budget test has one-sided error.
The algorithm has no false positives and succeed with
probability at least $2/3$ on YES-instances.
\end{theorem}

\begin{proof}
Write $L=\lambda(n)$. For sufficiently large $n$, apply
Lemma~10.4 with $b=\lceil L^2\rceil$. We obtain a family
$\mathcal F$ of $2^{O(n/L)}$ spanning subdigraphs of $D$,
each containing at most $m=O(nL^2)$ arcs. By Lemma~\ref{xa:lem:directed-rooted-sparse}, it is enough to solve the problem on all graphs in $\mathcal F$. 

We first describe a parity-counting procedure for a fixed
member $D'\in\mathcal F$ and a fixed budget $k$. We then
show how to implement this procedure using a fixed-width
CNF formula.

\paragraph{Encoding rooted trees by parent choices.}
We select a vertex set $X$ containing $r$ and all terminals,
with at most $k$ additional vertices. For every
$v\in X\setminus\{r\}$, we choose exactly one incoming arc
$uv$ of $D'[X]$. We call $u$ the parent of $v$.

Let $F$ be the digraph consisting of the chosen arcs, and
let $c$ be the number of weakly connected components of
$F$. We introduce a two-colouring of the selected vertices,
fix the colour of $r$, and require the endpoints of every
chosen arc to have the same colour.
Since the colour must be constant on every weakly connected
component, the number of possible colourings is exactly
\(
    2^{c-1}.
\)
In particular, this number is odd if and only if $c=1$.

If $c=1$, then $F$ is connected and has exactly $|X|-1$
arcs, since every vertex except $r$ has exactly one
incoming arc. Hence, its underlying undirected graph is
a tree, and the arcs are directed away from $r$.
Thus, $F$ is an out-arborescence rooted at $r$.

Consequently, when we count the colourings modulo two,
every disconnected parent choice contributes zero, whereas
every out-arborescence contributes exactly one.
%By Lemma~\ref{xa:lem:directed-rooted-sparse}, if $X$ is a feasible rooted set in $D$,\there is a member $D'\in\mathcal F$ in which every vertexof $X$ remains reachable from $r$. In particular,$D'[X]$ contains an out-arborescence spanning $X$.Conversely, every out-arborescence in a member of$\mathcal F$ is also an out-arborescence in $D$.

\paragraph{Isolating a feasible tree.}
Assign each arc of $D'$ an independent uniformly random
weight from $[R]$, where $R=\lceil L^3\rceil$. The weight
of a parent choice is the sum of the weights of its chosen
arcs. Since an out-arborescence has at most $n-1$ arcs,
its total weight belongs to $\{0,\ldots,(n-1)R\}$.
By Lemma~4.9, if $D'$ contains a feasible out-arborescence,
then with probability at least $2^{-3m/R}$ the minimum-weight
feasible out-arborescence is unique. In this event, the
corresponding total-weight class contains exactly one
out-arborescence and therefore has odd parity.
Conversely, an odd parity for any total-weight class
certifies the existence of a feasible out-arborescence,
by the preceding colouring argument.
Thus, it suffices to compute the parity separately for
each possible total weight.

\paragraph{Encoding parent choices in SAT.}
For each vertex $v\ne r$, enumerate its incoming arcs in
$D'$ as
\[
    e_{v,1},\ldots,e_{v,a_v}.
\]
We encode the choice for $v$ by an integer
$p_v\in\{0,1,\ldots,a_v\}$:
$p_v=0$ means that $v$ is not selected, while
$p_v=j>0$ means that $v$ is selected and $e_{v,j}$
is chosen as its parent arc.

The root is selected and has no parent choice. Every
terminal is required to be selected. For each $v\ne r$,
the code $p_v$ determines whether $v$ is selected and,
if selected, which incoming arc is chosen.

For a nonzero code $p_v=j$, we impose that the tail of
$e_{v,j}$ is also selected and that the two endpoints
of $e_{v,j}$ have the same colour. We fix the colour of
the root and fix the colours of all unselected vertices.
We also enforce the budget of at most $k$ additional
selected vertices.

For each $v\ne r$, we encode $p_v$ using twelve digits
in base
\[
 B_v=\max\left\{2,\left\lceil(a_v+1)^{1/12}\right\rceil\right\}.
\]
Since $B_v^{12}\ge a_v+1$, twelve digits suffice to
represent all possible choices.

For every digit position, introduce one Boolean variable
for each possible digit value and impose an exactly-one
constraint. We use pairwise exclusions for the
at-most-one constraint and an OR chain for the
at-least-one constraint, with uniquely determined
auxiliary variables. We forbid all digit strings
representing integers larger than $a_v$.

For each valid code $j$, the condition $p_v=j$ is
the conjunction of the twelve corresponding digit
variables. Implications from this conjunction enforce
the selection status of $v$, the binary encoding of the
weight of its chosen arc (zero for code $0$), and, for
$j>0$, the selection of the tail of $e_{v,j}$ and
equality of the colours of its endpoints.

Each such implication gives clauses of width at most
fourteen. The root is handled separately.
Finally, standard binary adders with uniquely determined
gate values enforce the budget and the prescribed total
weight. In particular, the auxiliary variables introduce
no additional multiplicity into the parity count.

It follows that the satisfying assignments of the
resulting fixed-width CNF formula, counted modulo two,
are in one-to-one correspondence with the colourings
considered above, for all parent choices of the prescribed
total weight.

\paragraph{Number of variables and running time.}
Each vertex $v$ requires $O(B_v)$ digit variables and
auxiliary variables. The selection and colour variables
contribute $O(n)$ variables, and the weight encodings and
binary adders contribute $O(n\log R)$ variables.
Since $\sum_v a_v=m$, we get that
\[
\begin{aligned}
\sum_v B_v
&=O\left(n+\sum_v a_v^{1/12}\right)\\
&=O\left(n\left(1+\frac{m}{n}\right)^{1/12}\right)\\
&=O(nL^{1/6}).
\end{aligned}
\]
Consequently, the formula has
\(
N=O(nL^{1/6}+n\log R)=O(nL^{1/6})
\)
variables and polynomially many clauses, all of
constant width.

By the quantitative Counting $d$-SAT Assumption, each
parity query can be answered in time
$2^{O(n\eta(n)^2/L^{1/3})}|I|^{O(1)}$.
Since $m/R=O(n/L)$, repeating the random weighting
$O(2^{3m/R})=2^{O(n/L)}$ times suffices to obtain
constant success probability on any branch containing
a feasible tree. As there are $2^{O(n/L)}$ branches
and polynomially many possible total weights, the
overall running time is
\[
    2^{O(n\eta(n)^2/L^{1/3})}= 2^{O(n\eta(n)^2/\lambda(n)^{1/3})}.
\]
%Moreover, the budget test has one-sided error: if nofeasible tree exists, no odd parity can occur; if afeasible tree exists, an odd parity is obtained with constant probability.

For optimization, we try budgets in increasing order
and amplify each budget test using $O(\log n)$
independent repetitions so that its error probability
is at most $1/(3(n+1))$. By the union bound, the
algorithm returns the optimum budget with probability
at least $2/3$, without increasing the asymptotic
running time.
%----------
%
%By the quantitative Counting $d$-SAT assumption, each parity query can therefore be answered in time
%\[
%2^{O(n\eta(n)^2/L^{1/3})}
%\leq 
%2^{O(n/L^{1/4})}.
%\]
%
%Since $m/R=O(n/L)$, repeating the random weighting$O(2^{3m/R})=2^{O(n/L)}$ times suffices to obtainconstant success probability on any branch containinga feasible tree. Trying all branches and all possibletotal weights preserves the claimed running-time bound.
%
%Moreover, the budget test has one-sided error: if nofeasible tree exists, no odd parity can occur; if afeasible tree exists, an odd parity is obtained withconstant probability.
%
%For optimization, try budgets in increasing order and amplify the budget tests so that each has error at most$1/(3(n+1))$. The union bound gives the required overallsuccess probability.
%
%Finally, once an odd total-weight class has been found,we recover a tree by self-reduction. Fix the parent-code bits one at a time, always choosing a value for which the restricted formula still has odd parity. Such a choice always exists. Once all parent codes are fixed, the only remaining choices are the colourings. Their number is odd only if the chosen parent arcs areconnected, in which case they form an out-arborescence.We verify the recovered tree and its budget directly.
\end{proof}

In {\sc Strongly Connected Steiner Subgraph}~\cite{XA-ChitnisSCSS}, the input is a digraph $D$ and a terminal set $T$. We minimize $|X|$ over $T\subseteq X\subseteq V(D)$ such that each terminal can reach every other terminal in $D[X]$.

\begin{corollary}\label{xa:cor:vertex-scss}
Under the Counting $d$-{\sc SAT} Assumption, unit-vertex-cost {\sc Strongly Connected Steiner Subgraph} on an $n$-vertex digraph with any number of terminals admits a randomized algorithm %that recovers an optimum solution with probability at least $2/3$ 
in time 
$2^{O(n\eta(n)^2/\lambda(n)^{1/3})}$
%$2^{\mathcal{O}(n/\lambda(n)^{1/4})}|I|^{\mathcal{O}(1)}$. 
%Its budget test has one-sided error.
The algorithm has no false positives and succeed with
probability at least $2/3$ on YES-instances.
\end{corollary}
\begin{proof}
Handle $|T|\le1$ directly and fix $r\in T$ otherwise. For any feasible $X$, the terminals lie in one strongly connected component of $D[X]$. Keeping that component alone preserves feasibility. Thus an optimum $X$ has a tree on $X$ directed away from $r$ and a tree on $X$ directed towards $r$. Conversely these two trees give paths between all terminals via $r$.

Apply Lemma~\ref{xa:lem:directed-rooted-sparse} to $D$ and to the digraph with all arcs reversed, with the threshold of Theorem~\ref{xa:thm:directed-steiner}. Try every pair of branches. For an optimum $X$, one pair preserves rootedness of this same $X$ in both orientations. Give each vertex a single selection bit shared by both encodings, require $T\subseteq X$, and enforce the budget on $|X|$ once. For each orientation use its own parent codes and its own cut colours, fixing the colour of $r$ and all unused bits as in the theorem. A pair of parent choices with $c_1,c_2$ weak components gives exactly $2^{c_1+c_2-2}$ colourings. It contributes an odd count precisely when both choices are trees.

Assign independent isolation weights to the two labelled arc sets, so a pair of trees is identified by its subset of their disjoint union. Lemma~\ref{B:lem:isolation} now applies with at most twice as many arcs. Query parity by total weight, and recover both sets of parent codes from an odd bin as in Theorem~\ref{xa:thm:directed-steiner}. The product of the two branch counts and the doubled encoding size change only constants in the exponent. Testing budgets with amplification and verifying the returned vertex set yields the guarantee.
\end{proof}

\begin{corollary}\label{xa:cor:directed-maxleaf}
Under the Counting $d$-{\sc SAT} Assumption, a maximum-leaf out-branching of an $n$-vertex digraph, with prescribed or free root, can be found with probability at least $2/3$ in time 
$2^{O(n\eta(n)^2/\lambda(n)^{1/3})}$
%$2^{\mathcal{O}(n/\lambda(n)^{1/4})}|I|^{\mathcal{O}(1)}$.
\end{corollary}

\begin{proof}
We first consider the case where the root $r$ is prescribed.
Assume that $n\geq 2$.

Call a set $X\subseteq V(D)$ an $r$-rooted dominating set
if $r\in X$, every vertex of $X$ is reachable from $r$
in $D[X]$, and every vertex outside $X$ has an in-neighbor
in $X$. Let $\gamma_r(D)$ denote the minimum size of an
$r$-rooted dominating set.
We first observe that the maximum number of leaves in an
out-branching rooted at $r$ is
\(
    n-\gamma_r(D).
\)
Indeed, consider an out-branching $B$ rooted at $r$, and
let $X$ be the set of its internal vertices. Every vertex
of $X$ is reachable from $r$ in $D[X]$, since all ancestors
of an internal vertex are also internal. Moreover, every
vertex outside $X$ is a leaf whose parent belongs to $X$.
Thus, $X$ is an $r$-rooted dominating set. Consequently,
\[
    \ell(B)=n-|X|\leq n-\gamma_r(D),
\]
where $\ell(B)$ denotes the number of leaves of $B$.

Conversely, let $X$ be a minimum $r$-rooted dominating set.
Since every vertex of $X$ is reachable from $r$ in $D[X]$,
we can take an out-branching of $D[X]$ rooted at $r$.
We then attach every vertex outside $X$ as a leaf to one
of its in-neighbors in $X$. This gives an out-branching
of $D$ with at least $n-|X|=n-\gamma_r(D)$ leaves.
This proves the observation.

We now reduce the problem of finding a minimum
$r$-rooted dominating set to Directed Steiner Tree.
Construct a digraph $\widehat D$ by retaining all vertices
and arcs of $D$, and introducing a new sink vertex $t_v$
for every $v\in V(D)$. Let
\[
    T=\{t_v:v\in V(D)\}
\]
be the terminal set. For every $u,v\in V(D)$, add the
arc $ut_v$ if and only if either $u=v$ or
$uv\in A(D)$.

We claim that the minimum cost of the resulting
Directed Steiner Tree instance $(\widehat D,r,T)$
is precisely $\gamma_r(D)-1$.

To see this, consider a feasible solution and let $X$
be the set of its original vertices. Since all new
vertices are sinks, every vertex of $X$ is reachable
from $r$ in $D[X]$. Furthermore, for every $v\notin X$,
the terminal $t_v$ must be reached from some vertex
$u\in X$. By the construction of $\widehat D$, we have
either $u=v$ or $uv\in A(D)$. Since $v\notin X$ and
$u\in X$, necessarily $uv\in A(D)$. Thus, $X$ is an
$r$-rooted dominating set.

Conversely, let $X$ be any $r$-rooted dominating set.
Take an out-branching of $D[X]$ rooted at $r$. For every
$v\in V(D)$, attach $t_v$ as a leaf: use the arc $vt_v$
if $v\in X$, and otherwise use an arc $ut_v$, where
$u\in X$ is an in-neighbor of $v$. This gives a feasible
solution to the Directed Steiner Tree instance.

Since the root is free and the new vertices are terminals,
the cost of a solution whose set of original vertices is
$X$ is $|X|-1$. This proves the claim.

We can therefore apply Theorem~\ref{xa:thm:directed-steiner}
to $(\widehat D,r,T)$, which has $2n$ vertices 
to solve the problem. 
%
%to obtainan optimal Steiner tree with probability at least $2/3$.Extracting its original vertices gives a minimum$r$-rooted dominating set. We then reconstruct anout-branching as described above, which has the maximum possible number of leaves.
%
If the root is not prescribed, we try every
$r\in V(D)$. 
%
%We first discard roots from which not allvertices are reachable, since no out-branching can berooted at such a vertex. For each remaining root, we amplify the success probability of the algorithm so that the probability of failure is at most $1/(3n)$.By a union bound, with probability at least $2/3$, all these invocations succeed. We return the out-branching with the largest number of leaves among the candidates.
%
%If no root reaches all vertices, then $D$ has noout-branching. The single-vertex case is immediate.
%
%The additional factor from trying all roots and amplifying the success probability is polynomial. Since $\widehat D$has $2n$ vertices and polynomial size in the input,the claimed running time follows fromTheorem~\ref{thm:directed-steiner}.
\end{proof}

%--OLD proof

%\begin{proof}
%Fix $r$ and suppose $n\ge2$. The internal vertices of an out-branching form a rooted set $X$, and every vertex outside $X$ has an in-neighbor in $X$. Conversely, from any such $X$ take a rooted tree on $X$ and attach each outside vertex to an in-neighbor in $X$. Thus the maximum number of leaves is $n-\min |X|$ whenever an out-branching exists.

%Keep the original digraph and add a sink terminal $t_v$ for every original vertex $v$. Add $ut_v$ precisely when $u=v$ or $uv$ is an original arc. The selected original vertices of a feasible Steiner tree form a rooted set $X$ with the required domination property: a sink cannot lie on a path between original vertices. Conversely, each such $X$ reaches all sinks. Its Steiner cost is $|X|-1$, since the root is free. Apply Theorem~\ref{xa:thm:directed-steiner} to this $2n$-vertex instance and reconstruct the out-branching as above. For a free root try all roots, retaining the best verified tree and amplifying to error at most $1/(3n)$ per root. The single-vertex case is immediate.
%\end{proof}

\subsection{Parameterizing by the requested number of leaves}\label{xa:sec:directed-leaf-target}

We now ask for an out-branching with at least $k$ leaves. The quadratic kernel for the prescribed-root problem can still have $\Theta(k^2)$ vertices, so applying Corollary~\ref{xa:cor:directed-maxleaf} to that kernel alone does not give a subexponential bound in $k$. We use the structure of the kernel to produce several smaller instances. The point is that a long bidirected path can have many arcs leaving it, but a given tree needs few of them across all paths.

Fix the root $r$. We use the polynomial-time reductions and structural bounds of Daligault and Thomass\'e~\cite[Sections~3--5]{XA-DaligaultThomasse2009}. They either decide the instance or yield an equivalent rooted digraph with a set $S$ of $\mathcal{O}(k)$ vertices, consisting of $r$ and the special vertices. The components of $D-S$ are bidirected paths, called weak bipaths. 
A \emph{weak bipath} is a digraph whose underlying
undirected graph is a path and in which every edge
is represented by two oppositely directed arcs.
The components of $D-S$ are weak bipaths.
An arc entering one of these paths from outside can enter only at an end, and every arc leaving it has its head in $S$. The bound on $|S|$ follows from their lower bound on the number of leaves in terms of the number of special vertices. For their root convention, delete arcs into $r$ and make $r$ the only possible parent of its out-neighbors: reattaching any such neighbour directly to $r$ preserves an out-branching and cannot decrease its leaf count when the graph has at least two vertices. If $r$ has just one out-neighbor, adding a private sink adjacent from $r$ increases both the leaf count and the target by one. Unreachable vertices and the single-vertex instance are handled directly.

Write $p$ for the number of paths. Every out-branching uses at least one arc from $S$ into each path. By the identity $|\operatorname{leaves}(T)|=1+\sum_v\max\{0,d_T^+(v)-1\}$, every out-branching therefore has at least $1+p-|S|$ leaves. We can answer yes if this reaches the target, and otherwise $p=\mathcal{O}(k)$.

Fix an out-branching $T$. On a path $P$, mark a vertex if it is the parent in $T$ of a vertex of $S$, and let $a_P$ be the number of marked vertices on $P$. Since each nonroot vertex of $S$ has just one parent,
\begin{equation}\label{xa:eq:directed-exit-budget}
   \sum_P a_P\le |S|-1.
\end{equation}
A path entered from one end is traversed by a single directed arm. A path entered at both ends consists of two directed arms pointing towards each other. Indeed, with two entry arcs, exactly one of its consecutive pairs is not joined by a tree arc, and the orientations on each side are forced by the indegrees. We call that pair the break. A singleton needs no shortening.

\begin{lemma}\label{xa:lem:bipath-slide}
There is an out-branching with at least as many leaves as $T$, using the same tree arcs incident with $S$, in which both vertices of every break on a path $P$ lie within the first $2a_P+2$ vertices from one of its ends.
\end{lemma}
\begin{proof}
Consider a path $v_1,\ldots,v_m$ with two entry arcs $xv_1,yv_m$. Reverse the indexing if necessary so that $x$ comes no later than $y$ in a parent-before-child order of the current tree. The case $x=y$ is allowed. If the old break lies within the last $2a_P+2$ vertices, keep it. Otherwise those last vertices contain $a_P+1$ disjoint consecutive pairs to the right of the old break. At least one pair contains no mark. Move the break to that pair by extending the arm from $x$ and shortening the arm from $y$. Keep both entry arcs and all tree arcs leaving the path.

To check reachability, the old root-to-$x$ path avoids both arms. The old root-to-$y$ path avoids the arm from $y$, whose vertices are descendants of $y$, and every arc of the old arm from $x$ remains. Both $x$ and $y$ are thus still reachable. The new arms reach all of $P$. Every other vertex keeps its parent, so it too is reachable: follow its old root path from the last visit to $P$, or use the entire old path if it avoids $P$. All nonroot indegrees remain one.

Only the old tips could have been leaves on $P$. Both new tips are leaves, since neither is marked and neither has a path child. Outdegrees outside $P$ stay fixed. Apply the operation to one path at a time. The marks and the breaks already treated stay fixed, since subsequent operations change only arcs internal to other paths.
\end{proof}

\begin{theorem}\label{xa:thm:directed-k-leaf}
Under the Counting $d$-{\sc SAT} Assumption, there is a randomized algorithm that decides whether an $n$-vertex digraph has an out-branching with at least $k$ leaves, with prescribed or free root, in time
\[
  2^{\mathcal{O}(k\eta(k)/\lambda(k)^{1/8})}|I|^{\mathcal{O}(1)}=2^{o(k)}|I|^{\mathcal{O}(1)}.
\]
%It has one-sided error and recovers a verified witness on a yes-instance with probability at least $2/3$.
The algorithm has no false positives and succeed with
probability at least $2/3$ on YES-instances.
\end{theorem}
\begin{proof}
First consider a fixed root. Choose $2\le h\le k$, handling bounded $k$ directly. Enumerate all vectors of nonnegative integers $(z_P)_P$ with $\sum_P z_P\le t=\lfloor |S|/h\rfloor$. There are $\binom{p+t}{t}=2^{\mathcal{O}(k\log(h+1)/h)}$ vectors by stars and bars and the standard binomial bound. For each path $P$ retain the first and last $b_P=2h(z_P+1)+2$ vertices, keeping all vertices if these ranges cover the path. Contract any nonempty remaining middle to one vertex. Drop loops and keep a representative original arc for each surviving arc. The order of the resulting digraph is at most
\[
 |S|+\sum_P(2b_P+1)=\mathcal{O}(kh),
\]
since $p=\mathcal{O}(k)$ and $h\sum_P z_P\le |S|$. Each branch takes polynomial time to construct.

For completeness, take a witness and apply Lemma~\ref{xa:lem:bipath-slide}. The vector $z_P=\lfloor a_P/h\rfloor$ is enumerated by~\eqref{xa:eq:directed-exit-budget}. In this branch both vertices of every break are retained. On a one-entry path its terminal tip is retained as well. Hence each contracted middle is a single directed tree segment whose last vertex has a tree child beyond the segment. Contracting it preserves the tree and its leaf count.

For soundness, take any out-branching in any branch. Its unique entry into a contracted middle comes through an end, because the retained vertices separate the middle from both ends of the original path and no outside arc enters a path interior. Expand the middle to the directed chain starting at that end. Restore each outgoing tree arc at its representative tail. The chain reaches every such tail, so all children remain reachable and the expansion is an out-branching. If the contracted vertex was a leaf, the far end of the chain is a leaf; all outside leaves are preserved. Expanding all middles therefore never decreases the leaf count.

Run Corollary~\ref{xa:cor:directed-maxleaf} on each branch with the given root and accept when a verified tree has at least $k$ leaves. For a yes-instance the one branch above suffices for constant success probability. Put $h=\max\{2,\lceil\lambda(k)^{1/8}\rceil\}$. The enumeration has exponent $\mathcal{O}(k\eta(k)/\lambda(k)^{1/8})$, and the order bound in the corollary gives exponent $\mathcal{O}(kh/\lambda(kh)^{1/4})=\mathcal{O}(k/\lambda(k)^{1/8})$ per branch. For a free root try each vertex; one correct root suffices. To recover a tree on the original input, use the amplified arc-deletion self-reduction as in Theorem~\ref{B:thm:maxleaf}: test each deletion at the original target, with the prescribed root if applicable. If all answers are correct, the surviving arcs form a witnessing out-branching. Polynomially many calls with error inverse-polynomial in $|I|$ preserve the running time, and direct verification gives the claimed guarantee.
\end{proof}

\paragraph{Using the same cutoff on every bipath.}
The exact algorithm guesses how far to keep each end of each path. A fixed cutoff produces one smaller digraph in polynomial time. Its loss can be charged to the few paths that supply many parents to $S$.

\begin{theorem}\label{xa:thm:leaf-lossy}
For $0<\varepsilon\le1$, prescribed-root {\sc Directed $k$-Leaf Out-Branching} has a deterministic $(1+\varepsilon)$-approximate kernel on $\mathcal{O}(k/\varepsilon)$ vertices for the objective $\min\{k,|\operatorname{leaves}(T)|\}$. Both reduction and lifting take polynomial time. Every $c$-approximate solution of the reduced instance lifts to a $c(1+\varepsilon)$-approximate solution of the original instance.
\end{theorem}
\begin{proof}
Handle unreachable vertices and singleton instances directly. For this optimization result we preserve the leaf count during root normalization. If the root has a unique out-neighbor $u$, delete the root and prescribe $u$ as the new root. Every out-branching must start with this arc, and restoring it leaves the number of leaves unchanged. Repeat as needed. With at least two out-neighbors, use the reattachment described above. Apply the optimum-preserving reductions of Daligault and Thomass\'e~\cite[Sections~3--5]{XA-DaligaultThomasse2009}; their lifting steps preserve or increase the leaf count of any returned tree. If the constructive bounds give a tree with at least $k$ leaves, store the witness for lifting and return a fixed solved instance. Otherwise the reduced digraph has $p=\mathcal{O}(k)$ bipaths and $|S|=\mathcal{O}(k)$ core vertices. Moreover $|S|-1\le30\ell$, where $\ell$ is its maximum leaf count, by their bound in terms of the number of special vertices.

Put $h=\lceil120/\varepsilon\rceil$. Keep the first and last $2h+2$ vertices of every path (or the whole path if the two ranges cover it), and contract each nonempty middle to one vertex. The order is at most $|S|+(4h+5)p=\mathcal{O}(k/\varepsilon)$. Each out-branching of this digraph expands in polynomial time without losing leaves, by the expansion in Theorem~\ref{xa:thm:directed-k-leaf}.

Take an optimum out-branching and use the marks from~\eqref{xa:eq:directed-exit-budget}. On a path with $a_P\le h$, Lemma~\ref{xa:lem:bipath-slide} puts both break vertices in a retained end range without losing a leaf. A path with a single entry already traverses its middle in one direction. On any remaining two-entry path, name the later entrance as in the lemma. If its end range does not contain both break vertices, move the break to the last consecutive pair at that end. The reachability proof of the lemma applies even when a new tip is marked. Both old tips might have been leaves, so the loss is at most two. All tree arcs incident with $S$ stay fixed. Now each middle is traversed in one direction, and its last vertex has a child outside the middle. Contracting these middle segments therefore preserves the remaining leaves.

There are at most $(|S|-1)/(h+1)$ paths with $a_P>h$. Writing $\ell'$ for the reduced optimum, we obtain
\[
 \ell'\ge \ell-\frac{2(|S|-1)}{h+1}
 \ge \ell\left(1-\frac{60}{h+1}\right)
 \ge (1-\varepsilon/2)\ell\ge\frac{\ell}{1+\varepsilon}.
\]
Hence $\min\{k,\ell'\}\ge \min\{k,\ell\}/(1+\varepsilon)$. A reduced tree of capped value at least $\min\{k,\ell'\}/c$ lifts with at least that value, proving the claim.
\end{proof}

For example, solving the kernel exactly gives an unconditional deterministic $(1+\varepsilon)$-approximation for the capped objective in $2^{\mathcal{O}(k/\varepsilon)}|I|^{\mathcal{O}(1)}$ time: enumerate all candidate sets of internal vertices and test rooted reachability and out-domination. Under the Counting $d$-{\sc SAT} Assumption, Corollary~\ref{xa:cor:directed-maxleaf} gives the same guarantee with high constant success probability in %$2^{O_\varepsilon(k/\lambda(k)^{1/4})}|I|^{\mathcal{O}(1)}$ 
$2^{O_{\varepsilon}(n\eta(n)^2/\lambda(n)^{1/3})} |I|^{\mathcal{O}(1)}$
time for fixed $\varepsilon$. For polynomial time, the $92$-approximation of Daligault and Thomass\'e~\cite[Section~5]{XA-DaligaultThomasse2009} gives a $92(1+\varepsilon)$-approximation when run on the kernel; their algorithm applied directly already gives factor $92$.

\section{{\sc MaxSAT} Above Half and Long Clauses}\label{sec:maxsat}
In {\sc MaxSAT}, the input consists of an explicitly listed multiset of $m$ nonempty Boolean clauses and an integer $K\ge 0$. We seek a truth assignment satisfying at least $K$ clauses, or determine that no such assignment exists. Repeated clauses are counted separately. Our first algorithm is parameterized by the \emph{absolute target} $K$.

A uniformly random truth assignment satisfies each clause with probability at least $1/2$, so some assignment satisfies at least $\lceil m/2\rceil$ clauses. In {\sc MaxSAT Above Half}, we ask whether an assignment satisfies at least $\lceil m/2\rceil+k$ clauses, where the parameter $k\ge 0$ is the \emph{excess} above this guarantee. Thus the total target may be large even when $k$ is small. In both problems, $|I|$ denotes the input encoding length.

\begin{theorem}\label{S:thm:main}
Under the Clause-Based $d$-{\sc SAT} Assumption (Assumption~\ref{ass:D3M}), the following statements hold.
\begin{enumerate}
\item {\sc MaxSAT}, parameterized by the total target $K$, can be solved in time $\rate{K}\,|I|^{\mathcal{O}(1)}$.
\item {\sc MaxSAT Above Half}, parameterized by the excess $k$ above $\lceil m/2\rceil$, can be solved in time $\rate{k}\,|I|^{\mathcal{O}(1)}$. For every fixed integer $d\ge1$, if each clause contains at most $d$ literals, the running time improves to $2^{\mathcal{O}_d(k/\sqrt{\lambda(k)})}\,|I|^{\mathcal{O}(1)}$.
\end{enumerate}

\end{theorem}

\smallskip
\noindent\textbf{Proof strategy.}
We first consider {\sc MaxSAT} with absolute target $K$ in Section~\ref{S:sec:maxsat}. A known kernel reduces the instance to $\mathcal{O}(K)$ variables and $\mathcal{O}(K)$ clauses. The reduced instance has only $\mathcal{O}(K)$ distinct literals, but it can have $\mathcal{O}(K^2)$ \emph{literal occurrences} because each clause can contain $\mathcal{O}(K)$ literals. In our encoding, a clause of length $\ell$ requires $\mathcal{O}(\ell)$ gates and hence contributes $\mathcal{O}(\ell)$ clauses to the resulting {\sc 3-SAT} formula. We therefore branch so that, at each leaf, the instance has $\mathcal{O}(K)$ clauses, each of length at most $w$. The instance at each leaf then has $\mathcal{O}(Kw)$ literal occurrences, and its {\sc 3-SAT} encoding has $\mathcal{O}(Kw)$ clauses.

We call the original {\sc MaxSAT} clauses \emph{soft clauses}. Branching may also introduce \emph{hard clauses}. An assignment is feasible for a branch if it satisfies every hard clause in that branch. The score of a feasible assignment is the number of soft clauses it satisfies, counting repeated clauses separately.

At each leaf of the branching tree, we encode the hard constraints and the number of satisfied soft clauses as a {\sc 3-SAT} formula. The formula enforces every hard constraint and uses a counter to check that the number of satisfied soft clauses meets the target at that leaf. We then apply Assumption~\ref{ass:D3M} to decide whether the formula is satisfiable. A smaller cutoff $w$ yields smaller formulas but may increase the number of leaves. In the running-time analysis, we choose $w$ to balance these two bounds.

For {\sc MaxSAT Above Half}, the preprocessing in Section~\ref{S:sec:abovehalf} either finds an assignment satisfying at least $\lceil m/2\rceil+k$ clauses or produces an equivalent instance with at most $10k-3$ clauses and an absolute target $B\le 6k-1$. We apply the algorithm of Section~\ref{S:sec:maxsat} to the reduced instance with $K=B$. Since $B=\mathcal{O}(k)$, this gives the running-time bound in terms of the excess $k$. If each clause has at most $d$ literals for a fixed integer $d$, the reduced instance has at most $d(10k-3)$ literal occurrences. We can therefore encode it directly as a {\sc 3-SAT} formula, obtaining the bounded-width running time in Theorem~\ref{S:thm:main} without branching.

\subsection{Solving {\sc MaxSAT} with No Bound on Clause Length}\label{S:sec:maxsat}
Throughout this subsection, $K$ denotes the original total target. Preprocessing may decrease the target, but we express every size and running-time bound in terms of $K$. Clause occurrences, including identical copies, are counted separately.

\smallskip
\noindent\textbf{Initial simplifications.}
We first remove repeated copies of the same literal within each clause. Any clause containing both $x$ and $\neg x$ for some variable $x$ is a \emph{tautology} and is satisfied by every assignment. We remove all such clauses and decrease the target by the number removed, counting repeated clauses separately. If the remaining target is nonpositive, we return YES. Otherwise, we apply the {\sc MaxSAT} kernel of Cygan et al.~\cite[Theorem~2.16, pp.~29--30]{book}. In polynomial time, it either solves the instance or produces an equivalent instance with at most $K$ variables, at most $2K$ clauses, and a target no larger than $K$.

Let $F$ be the resulting multiset of clauses and $K'\le K$ its target. Let $n\le K$ and $m\le 2K$ denote the numbers of variables and clauses in $F$, respectively, counting repeated clauses separately. If $K<3$, there are at most two variables, so we check all assignments directly. Otherwise, we use an integer cutoff $w$ with $3\le w\le K$. We specify $w$ in the running-time analysis.

\subsubsection{Shortening the Clauses}

Each node of the branching tree has a state $(H,S,p)$, where $H$ is a family of hard clauses, $S$ is the multiset of remaining soft clauses, and $p$ counts the soft clauses already satisfied and removed. The root has state $(\emptyset,F,0)$. At each node, we seek an assignment satisfying all clauses in $H$ and at least $K'-p$ clauses in $S$.

\begin{figure}[!tb]
\centering
\begin{tikzpicture}[>=stealth, every node/.style={font=\small},
 casebox/.style={draw,rounded corners,align=center,text width=.34\textwidth,inner sep=7pt}]
\node[align=center] (clause) at (0,0)
 {$C=x_1\vee x_2\vee x_3\vee x_4$\quad and\quad $E=x_1\vee x_2\vee x_3$};
\node[casebox] (yes) at (-3.35 ,-2.4)
 {\textbf{Require $E$ to be true}\\[3pt]
  Add $E$ as a hard clause.\\
  Remove the soft occurrence $C$.\\
  Count one satisfied clause.};
\node[casebox] (no) at (3.35 ,-2.4)
 {\textbf{Set $E$ to false}\\[3pt]
  Fix $x_1=x_2=x_3=0$.\\
  Replace $C$ by the soft clause $x_4$.\\
  Do not count a point for $C$ yet.};
\draw[->] (clause.south) -- (yes.north);
\draw[->] (clause.south) -- (no.north);
\end{tikzpicture}
\caption{The two exhaustive branches for one long clause, with cutoff $w=3$. The left branch keeps several possible satisfying assignments without choosing a particular true literal. The right branch fixes three variables. Only the contribution of $C$ is shown; other clauses are also simplified when variables are fixed.}
\label{fig:maxsat-branch}
\end{figure}
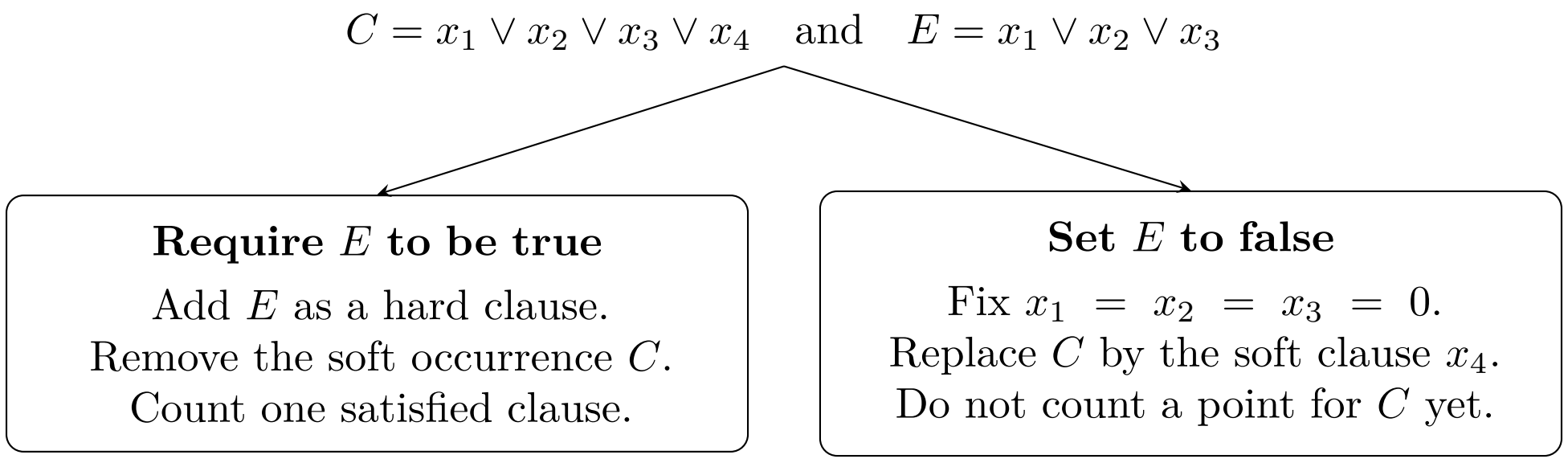

Suppose that a soft clause $C$ contains more than $w$ literals. We choose $w$ of its literals and let $E$ be their disjunction. In the first branch, we require $E$ to be true by adding it to $H$. Since this satisfies $C$, we remove one copy of $C$ from $S$ and increase $p$ by one. In the second branch, we set all literals of $E$ to false and substitute the fixed values into every clause. We remove satisfied clauses, increasing $p$ by one for each satisfied soft clause removed. We delete false literals from the remaining clauses and remove empty soft clauses. If a hard clause becomes empty, we discard the branch. Branching stops when every remaining soft clause has width at most $w$. Figure~\ref{fig:maxsat-branch} illustrates the two branches for $w=3$.

\begin{lemma}
\label{S:lem:branch}
Let $F$ be a multiset of $m\le 2K$ non-tautological clauses on $n\le K$ variables, with no repeated literal within a clause. Let $K'$ be its target and let $w$ be an integer with $3\le w\le K$. The branching procedure has the following properties.
\begin{enumerate}
\item There exists a truth assignment satisfying at least $K'$ clauses of $F$ if and only if there exist a non-discarded leaf with state $(H,S,p)$ and a truth assignment to its remaining variables that satisfies every clause in $H$ and at least $K'-p$ clauses in $S$.
\item At every non-discarded leaf, each clause in $H$ and $S$ has width at most $w$, and $|H|+|S|\le m$.
\item The tree has depth at most $m+\lfloor n/w\rfloor$ and at most $2^{\mathcal{O}(K\log w/w)}$ leaves, including discarded leaves. The work per node is polynomial.
\end{enumerate}
\end{lemma}

\begin{proof}
\emph{Item 1.} At a node with state $(H,S,p)$, an assignment meets the target if it satisfies every clause in $H$ and at least $K'-p$ clauses in $S$. Suppose that there exists such an assignment at a branching node. If it satisfies $E$, it also satisfies $C$. The same assignment meets the target at the first child because the increase in $p$ accounts for the satisfied copy of $C$ removed from $S$. If it falsifies $E$, it agrees with the values fixed in the second branch. Its restriction to the remaining variables satisfies all remaining hard clauses. Each satisfied soft clause removed during substitution contributes one to $p$, and each empty soft clause contributes zero. Thus the restriction meets the target at the second child.

Conversely, suppose that there exists an assignment meeting the target at a non-discarded child. At the first child, the assignment satisfies the hard clause $E$ and hence the soft clause $C$ of the parent. Counting that copy of $C$ at the parent gives the same total as counting it in $p$ at the child. At the second child, we extend the assignment by restoring the fixed values. This extension satisfies all hard clauses of the parent, and the increase in $p$ at the child equals the number of removed soft clauses satisfied by the extension. In either case, the assignment at the parent meets its target. A discarded child contains an empty hard clause and admits no feasible assignment. Since the root has state $(\emptyset,F,0)$, induction on the height of the tree gives the equivalence in item~1.

\emph{Item 2.} At the root, $|H|+|S|=m$. The first branch removes one soft clause and adds at most one hard clause. The second branch only shortens or removes clauses. Hence $|H|+|S|\le m$ at every node. Each hard clause has width $w$ when introduced, and subsequent substitutions can only decrease its width. At a non-discarded leaf, the stopping condition also bounds the width of every soft clause by $w$.

\emph{Item 3.} Along a root-to-leaf path, the first branch can occur at most $m$ times because it removes one soft clause and neither branch adds a soft clause. The $w$ literals chosen for $E$ belong to distinct variables because $C$ contains neither repeated nor complementary literals. These variables are still unfixed, so the second branch can occur at most $\lfloor n/w\rfloor$ times. The depth is therefore at most $m+\lfloor n/w\rfloor$.

For the leaf bound, let $q\coloneqq w^{2/w}$. Since $w\ge 3$, we have $0<2\ln w/w\le 1$. Using $1-e^{-x}\ge x/2$ for $0\le x\le 1$ and $w\ln w\ge 1$, we obtain
\[
q^{-1}+q^{-w}
=e^{-2\ln w/w}+\frac{1}{w^2}
\le 1-\frac{\ln w}{w}+\frac{1}{w^2}
\le 1.
\]
A node with $a$ unfixed variables and $b$ remaining soft clauses has at most $q^{a+b}$ leaves in its subtree. We prove this by induction on $a+b$. A leaf, including a discarded leaf, contributes exactly one. At a branching node, the first child has at least one fewer soft clause and the second child has at least $w$ fewer unfixed variables. By induction, their subtrees together have at most $q^{a+b-1}+q^{a+b-w}=q^{a+b}(q^{-1}+q^{-w})\le q^{a+b}$ leaves. At the root, $n+m\le 3K$, so the number of leaves is at most $q^{n+m}\le 2^{6K\log_2 w/w}$. Selecting a clause, constructing the children, and simplifying their clauses take polynomial time per node.
\end{proof}

\subsubsection{Encoding the Leaves}

By Lemma~\ref{S:lem:branch}, the branching procedure reduces the kernelized instance to a collection of leaves. At each non-discarded leaf $(H,S,p)$, it remains to decide whether there exists an assignment satisfying every clause in $H$ and at least $K'-p$ clauses in $S$. We express this question as a $3$-CNF formula.

\paragraph{Constructing the $3$-CNF formula for a leaf.}
Fix a non-discarded leaf $(H,S,p)$, and let $s\coloneqq |S|$ and $T\coloneqq K'-p$. If $T>s$, we discard the leaf because it contains only $s$ soft clauses.

Let $C_1,\ldots,C_s$ be the soft clauses, counting repeated clauses separately. For each $C_i$, we introduce a distinct \emph{indicator variable} $y_i$. We evaluate each hard or soft clause using a binary OR circuit and encode its gates by the equivalence clauses of Lemma~\ref{B:lem:tseitin}. For a soft clause $C_i$, we use $y_i$ as the output variable. If $C_i$ consists of a single literal $\ell$, we encode $y_i\leftrightarrow\ell$ with two clauses. For each hard clause, we require its output to be true, using the literal itself as the output of a unit clause.

If $1\le T\le s$, we apply Lemma~\ref{B:lem:counters} to the literals $\neg y_1,\ldots,\neg y_s$ with bound $s-T$. This imposes $\sum_{i=1}^s(1-y_i)\le s-T$. If $T\le 0$, we omit the cardinality constraint. Let $\Phi$ denote the conjunction of the resulting clauses.

\begin{lemma}
\label{S:lem:leaf-encoding}
Let $(H,S,p)$ be a non-discarded leaf with $K'-p\le |S|$, and let $\Phi$ be the $3$-CNF formula constructed for this leaf. Then the following hold.
\begin{enumerate}
\item The formula $\Phi$ is satisfiable if and only if there exists a truth assignment satisfying every clause in $H$ and at least $K'-p$ clauses in $S$.
\item The formula $\Phi$ has $\mathcal{O}(Kw)$ variables and $\mathcal{O}(Kw)$ clauses and can be constructed in polynomial time.
\end{enumerate}
\end{lemma}

\begin{proof}
\emph{Item 1.} Suppose that a truth assignment satisfies $\Phi$. By the gate equivalences, the output of each clause has the same truth value as the clause under the restriction of the assignment to the leaf variables. Since $\Phi$ requires every hard-clause output to be true, this restriction satisfies every clause in $H$. For each soft clause $C_i$, its indicator $y_i$ is true exactly when $C_i$ is satisfied. If $T>0$, the cardinality constraint allows at most $s-T$ indicators to be false, so the restriction satisfies at least $T$ soft clauses. If $T\le 0$, the score requirement holds for every assignment.

Conversely, suppose that a truth assignment satisfies every hard clause and at least $T$ soft clauses. We extend it by assigning each gate its computed value and each indicator the truth value of its soft clause. All gate equivalences and hard output requirements hold. When $T>0$, at most $s-T$ indicators are false, so Lemma~\ref{B:lem:counters} gives an extension satisfying the cardinality encoding. When $T\le 0$, the gate and output assignments already satisfy $\Phi$.

\emph{Item 2.} By Lemma~\ref{S:lem:branch}, the leaf contains at most $2K$ clauses, each of width at most $w$. Evaluating one clause requires at most $w-1$ binary OR gates. Since each gate contributes a constant number of variables and clauses, the gate encodings contribute $\mathcal{O}(Kw)$ variables and clauses in total. There are at most $K$ original variables and $s\le 2K$ indicators. The constraints for unit soft clauses and hard-clause outputs contribute $\mathcal{O}(K)$ clauses, and the cardinality encoding, when needed, contributes $\mathcal{O}(s)$ variables and clauses by Lemma~\ref{B:lem:counters}. Thus $\Phi$ has $\mathcal{O}(Kw)$ variables and $\mathcal{O}(Kw)$ clauses. Each clause contains at most three literals, and each variable index takes $\mathcal{O}(\log(Kw))$ bits. Hence we can write $\Phi$ in $\mathcal{O}(Kw\log(Kw))$ bits and construct it in polynomial time.
\end{proof}

\begin{proof}[Proof of Theorem~\ref{S:thm:main}, part 1]
By Lemma~\ref{S:lem:branch}, the reduced instance is a YES-instance if and only if there exists a non-discarded leaf $(H,S,p)$ at which an assignment satisfies every clause in $H$ and at least $K'-p$ clauses in $S$. A leaf with $K'-p>|S|$ cannot meet this target. By Lemma~\ref{S:lem:leaf-encoding}, it therefore suffices to test the formula $\Phi$ for each remaining leaf and return YES if and only if at least one such formula is satisfiable.

Let $M$ denote the number of distinct clauses in the $3$-CNF formula for a remaining leaf. By Lemma~\ref{S:lem:leaf-encoding}, $M=\mathcal{O}(Kw)$. Since $3\le w\le K$, we have $\lambda(Kw)=\Theta(\lambda(K))$. Applying the Clause-Based $d$-{\sc SAT} Assumption (Assumption~\ref{ass:D3M}) with $d=3$, we can therefore decide whether the formula is satisfiable in time $2^{\mathcal{O}(Kw/\sqrt{\lambda(K)})}\,|I|^{\mathcal{O}(1)}$.

By Lemma~\ref{S:lem:branch}, the number of leaves
is at most
\(
2^{\mathcal{O}(K\log w/w)}.
\)
Consequently, the total running time is
\begin{equation}
2^{\mathcal{O}(K\log w/w)}
\cdot
2^{\mathcal{O}(Kw/\sqrt{\lambda(K)})}
|I|^{\mathcal{O}(1)}.
\label{S:eq:balance}
\end{equation}
The polynomial factor accounts for kernelization,
constructing the branching tree, and encoding
the leaf formulas.

To balance the two terms in the exponent, we choose an integer $w$ within a constant factor of $\lambda(K)^{1/4}\sqrt{\eta(K)}$, subject to $3\le w\le K$. For this choice, $\log w=\mathcal{O}(\eta(K))$, and hence
\[
\frac{K\log w}{w}
=\mathcal{O}\!\left(\frac{K\sqrt{\eta(K)}}{\lambda(K)^{1/4}}\right)
\qquad\text{and}\qquad
\frac{Kw}{\sqrt{\lambda(K)}}
=\mathcal{O}\!\left(\frac{K\sqrt{\eta(K)}}{\lambda(K)^{1/4}}\right).
\]
Substituting these bounds into~\eqref{S:eq:balance} gives the claimed running time.
\end{proof}

\subsection{Satisfying More than Half the Clauses in {\sc MaxSAT}}\label{S:sec:abovehalf}
We now consider {\sc MaxSAT Above Half} with parameter $k$. Let $m_0$ denote the original number of clauses, counting repeated clauses separately, so the target is $\lceil m_0/2\rceil+k$. As in Section~\ref{S:sec:maxsat}, we remove repeated literals within each clause. We retain tautological clauses because the baseline depends on the clause count.
The total target $\lceil m_0/2\rceil+k$ can be arbitrarily large even for fixed $k$. Before applying the algorithm of Section~\ref{S:sec:maxsat}, we therefore preprocess the instance to either find an assignment meeting the target or obtain an equivalent instance with total target $\mathcal{O}(k)$. We begin by removing pairs of complementary unit clauses $(x)$ and $(\neg x)$ until no such pair remains. Every assignment satisfies exactly one clause in each removed pair. If we remove $r$ pairs, the remaining clause count is $m\coloneqq m_0-2r$, and the target decreases by $r$ to $B\coloneqq\lceil m/2\rceil+k$. Thus an assignment meets the original target if and only if it satisfies at least $B$ remaining clauses, and the excess remains $k$.

To see why few clauses remain unless we can already construct a solution, let $u$ count the remaining unit-clause occurrences and let $q$ count all other occurrences, so $m=u+q$. The unit clauses are now mutually consistent. Each other clause is satisfied by a random assignment with probability at least $3/4$: it either contains two literals on distinct variables or is a tautology. If $q\ge4k$, the expected score is at least $u/2+3q/4=m/2+q/4\ge m/2+k$. Successively fixing each variable to a value maximizing the conditional expectation, with ties resolved in favor of false, gives an integer score at least $B$. If $u\ge q+2k$, satisfying all unit clauses gives score at least $u\ge m/2+k$, again meeting $B$. If neither case applies, $q\le4k-1$ and $u\le q+2k-1$, which imply $m\le10k-3$ and $B\le6k-1$.

This is the classical above-half kernel of Mahajan and Raman~\cite{MahajanRaman1999}, strengthened by Crowston, Gutin, Jones, and Yeo~\cite{S-abovehalf}. 
We can now directly apply Part~1 of the theorem
with parameter $K=B$.
Since $B=\OO(k)$, this gives the claimed running time
\(
2^{\mathcal{O}\left(
\frac{k\sqrt{\eta(k)}}{\lambda(k)^{1/4}}
\right)}|I|^{\mathcal{O}(1)}.
\)

If every input clause has width at most $d$, the reduced instance has at most $10k-3$ clauses of width at most $d$. We apply the construction of Lemma~\ref{S:lem:leaf-encoding} directly, treating all remaining clauses as soft clauses with target $B$. Their total number of literal occurrences is at most $d(10k-3)$, so the resulting $3$-CNF formula has $\mathcal{O}_d(k)$ clauses. By Assumption~\ref{ass:D3M} for width three, we can decide its satisfiability in time $2^{\mathcal{O}_d(k/\sqrt{\lambda(k)})}\,|I|^{\mathcal{O}(1)}$.

\paragraph{Recovering an assignment.}
For a YES-instance of the absolute-target problem, we recover an assignment by fixing the original variables one at a time, as in the decision self-reduction of Lemma~\ref{B:lem:witness} in Section~\ref{B:sec:circuits}. When we fix a variable, we remove the clauses thereby satisfied and decrease the target by the number removed, counting repeated clauses separately. We delete false literals from the remaining clauses and discard any empty clauses. Once the target is nonpositive, we assign the remaining variables arbitrarily. Each query has target at most $K$, and recovery uses at most one additional decision query per variable.

For the above-half problem, the two direct cases already give an assignment. In the remaining case, start the same recovery procedure on the unpaired clauses with absolute target $B\le 6k-1$. Since fixing variables can only shorten or remove clauses, each recovery query still has at most $10k-3$ clauses of width at most $d$. Assign any variables occurring only in cancelled pairs arbitrarily. Every cancelled pair contributes exactly one satisfied clause, whatever value its variable received. The resulting assignment meets the original target, which we verify by evaluating the input clauses.

\section{Barriers to Subexponential Algorithms}\label{sec:subexp-barriers}\label{sec:intro-search}
The positive results above do not extend automatically
to closely related problems. We illustrate this with
two barriers.

Requiring a vertex cover to be connected changes the
picture. Although our counting-based algorithm for
{\sc Connected Vertex Cover} is subexponential in the
number of vertices, a deterministic
$2^{o(k)}|I|^{\mathcal O(1)}$-time algorithm parameterized
by the requested cover size $k$ would imply
$\mathrm{FPT}=\mathrm{W[1]}$
(Theorem~\ref{thm:connected-vc-wone}).

A similar distinction separates {\sc $d$-Hitting Set}
from {\sc Min-Weight $d$-SAT}. The latter asks for a
satisfying assignment with at most $k$ variables set
to one. When all literals are positive, this is exactly
{\sc $d$-Hitting Set}. Allowing negative literals,
however, creates a barrier: already for width three,
a deterministic $2^{o(k)}|I|^{\mathcal O(1)}$-time
algorithm would imply $\mathrm{FPT}=\mathrm{W[1]}$
(Theorem~\ref{thm:minweight-3sat-wone}).
Both implications use effective subexponential bounds,
with computable thresholds for the asymptotic savings.

Fixed-width SAT must also be distinguished from unrestricted
{\sc CNF-SAT}. A subexponential algorithm for every fixed clause
width does not by itself give one when clause width grows with the
input. Lower bounds based on unrestricted satisfiability can
therefore remain relevant; Section~\ref{sec:coloring-sat-lower-bounds}
explains this distinction for coloring. An effectively subexponential
algorithm for unrestricted {\sc CNF-SAT} would additionally imply
$\mathrm{FPT}=\mathrm{W[1]}$; Proposition~\ref{prop:unrestricted-cnf-wone} in Appendix~\ref{app:common:unrestricted-cnf} gives the reduction.

\subsection{A Parameterized Barrier for {\sc Connected Vertex Cover}}
\label{sec:connected-vc-barrier}

In {\sc Connected Vertex Cover}, the vertices of the cover must induce a connected subgraph. With the cover size $k$ as parameter, the problem admits a deterministic $2^k|I|^{\mathcal{O}(1)}$-time algorithm~\cite{STOC-CyganCVC2012}. The {\sc Set Cover} Conjecture rules out improving the base to $2-\varepsilon$ for any fixed $\varepsilon>0$~\cite{Intro-CNFSAT}. We show that $\mathrm{FPT}\ne\mathrm{W[1]}$ already rules out an effectively subexponential dependence on $k$.

\begin{theorem}\label{thm:connected-vc-wone}
Suppose that {\sc Connected Vertex Cover}, parameterized by the cover size $k$, has a deterministic algorithm running in time $2^{g(k)}|I|^C$, where $C$ is an absolute constant and $g(k)=o(k)$ effectively. That is, there is a computable function $b\colon\mathbb N_{\ge1}\to\mathbb N$ such that, for every integer $a\ge1$, we have $g(k)\le k/a$ whenever $k\ge b(a)$. Then $\mathrm{FPT}=\mathrm{W[1]}$.
\end{theorem}

\begin{proof}
We show that the assumed subexponential algorithm for {\sc Connected Vertex Cover} yields an FPT algorithm for {\sc Clique}, which would imply $\mathrm{FPT}=\mathrm{W[1]}$. To this end, we first reduce {\sc Clique} to {\sc Set Cover} on a small universe. Let $(G,\ell)$ be an instance of {\sc Clique}, where $G$ has $n$ vertices and $\ell$ is the target clique size. We may assume that $2\le\ell\le n$, since the remaining cases can be decided directly. Let $h\coloneqq\lceil\log_2 n\rceil$, $p\coloneqq\binom{\ell}{2}$, and $s\coloneqq\ell+p$. We assign distinct $h$-bit labels to the vertices of $G$ and denote the $t^{\sf th}$ bit of the label of $v$ by $\beta_t(v)$.

\paragraph{Construction of a Small-Universe {\sc Set Cover} Instance.}
We construct a {\sc Set Cover} instance $(U,\mathcal S,s)$ with budget $s=\ell+\binom{\ell}{2}$. The universe $U$ consists of the following elements. For each $i\in[\ell]$, we introduce an element $y_i$. For each pair of integers $i,j$ with $1\le i<j\le\ell$, we introduce an element $y_{ij}$. For each pair $i,j$ with $1\le i<j\le\ell$ and each $t\in[h]$, we introduce the two elements $x_{a,ij,t,0}$ and $x_{a,ij,t,1}$ for each of the two choices $a=i$ and $a=j$. All these elements are distinct. 

We now define the sets in $\mathcal S$.
\begin{enumerate}
\item \textbf{Vertex sets.} For each $a\in[\ell]$ and each vertex $v\in V(G)$, we construct the set
\[
 V_a(v)\coloneqq \{y_a\}\cup
 \bigl\{x_{a,ij,t,\beta_t(v)} \mid
  1\le i<j\le\ell,\ a\in\{i,j\},\ t\in[h]\bigr\}.
\]
For fixed $a$, these $n$ sets form the \emph{vertex group} $V_a\coloneqq\{V_a(v)\mid v\in V(G)\}$.
\item \textbf{Edge sets.} For each pair $1\le i<j\le\ell$ and each ordered pair $(v,w)$ of adjacent vertices of $G$, we construct the set
\[
 E_{ij}(v,w)\coloneqq \{y_{ij}\}\cup
 \bigcup_{t\in[h]}
 \bigl\{x_{i,ij,t,1-\beta_t(v)},\,x_{j,ij,t,1-\beta_t(w)}\bigr\}.
\]
For fixed $i<j$, the sets $E_{ij}(v,w)$ over all such ordered pairs form the \emph{edge group} $E_{ij}$.
\end{enumerate}
The family of available sets is
\[
 \mathcal S\coloneqq
 \bigcup_{a\in[\ell]} V_a
 \;\cup\!
 \bigcup_{1\le i<j\le\ell} E_{ij}.
\]
The instance asks whether at most $s$ sets from $\mathcal S$ cover $U$. Each $y_a$ belongs precisely to the sets in $V_a$, and each $y_{ij}$ belongs precisely to the sets in $E_{ij}$. Thus each group has a private element. With $p=\binom{\ell}{2}$, the construction gives
\begin{equation}\label{eq:cvc-small-universe}
 u\coloneqq |U|=s+4hp,\qquad
 |\mathcal S|=\ell n+2p|E(G)|\le \ell n+pn^2.
\end{equation}

\begin{lemma}\label{lem:cvc-clique-set-cover}
The graph $G$ has an $\ell$-clique if and only if $U$ can be covered by at most $s$ sets from $\mathcal S$.
\end{lemma}
\begin{proof}

A cover of $U$ by at most $s$ sets must select exactly one set from each of the $s$ groups to cover their private elements. Fix $i<j$, $a\in\{i,j\}$, and $t\in[h]$. Let $b$ be bit $t$ of the vertex specified by the selected set in $V_a$, and let $c$ be bit $t$ of the corresponding endpoint of the edge chosen for $ij$. The two selected sets cover the elements indexed by $b$ and $1-c$, respectively. No other selected set meets this pair, so both elements are covered if and only if $b=c$. Agreement in every bit identifies the chosen vertex with the corresponding endpoint, since vertex labels are distinct. Thus for every $i<j$, the vertices selected in $V_i$ and $V_j$ are the endpoints of the edge selected in $E_{ij}$. Hence the $\ell$ selected vertices form a clique. Conversely, ordering the vertices of an $\ell$-clique and selecting its vertex and edge sets covers every private element and both elements of every pair.
\end{proof}

\paragraph{Reduction to {\sc Connected Vertex Cover}.}
We now reduce the resulting {\sc Set Cover} instance to {\sc Connected Vertex Cover}. Let $B$ be the bipartite incidence graph of $(U,\mathcal S)$, with an edge between an element $x$ and a set $S$ whenever $x\in S$. Each of the $\ell n$ vertex sets has $1+(\ell-1)h$ elements, and each of the $2p|E(G)|$ edge sets has $1+2h$ elements. Thus $B$ has $\mathcal{O}(\ell^2n^2h)$ edges. We add a vertex $r$ adjacent to every set vertex. Let $X\coloneqq U\cup\{r\}$ and set
\begin{equation}\label{eq:cvc-clique-budget}
 K\coloneqq |X|+s=u+1+s=4ph+2s+1.
\end{equation}
We obtain $H$ by attaching $K+1$ private pendant vertices to every vertex of $X$. Any vertex cover of $H$ of size at most $K$ contains $X$, since excluding a vertex of $X$ would force all its $K+1$ pendant neighbors into the cover.

\begin{lemma}\label{lem:cvc-set-cover-connected-cover}
The universe $U$ can be covered by at most $s$ sets from $\mathcal S$ if and only if $H$ has a connected vertex cover of size at most $K$.
\end{lemma}
\begin{proof}

Suppose that a family $\mathcal C\subseteq\mathcal S$ of at most $s$ sets covers $U$. Let $D$ consist of $X$ and the set vertices corresponding to $\mathcal C$. Then $|D|\le |X|+s=K$, and $D$ covers every edge because every edge has an endpoint in $X$. Each selected set vertex is adjacent to $r$, and each element belongs to a selected set, so $H[D]$ is connected.

Conversely, let $D$ be a connected vertex cover of $H$ of size at most $K$. The pendant edges force $X\subseteq D$, so $D$ contains at most $K-|X|=s$ set vertices. Fix $x\in U$. Since $H[D]$ is connected, it contains a simple path from $x$ to $r$. The first vertex after $x$ must be a set vertex, since a pendant neighbor of $x$ cannot lie internally on this path. This set contains $x$. Hence the sets corresponding to the set vertices in $D$ cover $U$.
\end{proof}

By Lemmas~\ref{lem:cvc-clique-set-cover} and~\ref{lem:cvc-set-cover-connected-cover}, $G$ has an $\ell$-clique if and only if $H$ has a connected vertex cover of size at most $K$.
This incidence construction~\cite[Theorem~4.10]{Intro-CNFSAT} uses $(u+1)(K+1)$ pendant vertices to force $X$ into the cover. The construction time and binary output length are $(\ell n)^{\mathcal{O}(1)}$, with absolute polynomial exponents.

\paragraph{The FPT Running Time.}
Let $A(\ell)\coloneqq 4p+2s+1$. Since $4p\ge\ell$ and $h\ge1$, equation~\eqref{eq:cvc-clique-budget} gives $\ell h\le K\le A(\ell)h$. We choose $a\coloneqq 2A(\ell)$ and compute $b(a)$ in time depending only on $\ell$.

If $K<b(a)$, we test all ordered $\ell$-tuples of vertices of $G$ for an $\ell$-clique. The number of tuples is at most $n^\ell\le 2^{\ell h}\le 2^K<2^{b(a)}$, a computable bound depending only on $\ell$. If $K\ge b(a)$, we run the assumed algorithm on $(H,K)$. The choice of $a$ gives
\[
 g(K)\le K/a\le h/2,\qquad 2^{g(K)}\le 2^{h/2}\le\sqrt{2n}.
\]
The polynomial factor in its running time is $(\ell n)^{\mathcal{O}(1)}$ by the output-size bound. Both cases therefore yield a deterministic FPT algorithm for {\sc Clique}. Since {\sc Clique} is $\mathrm{W[1]}$-complete, this implies $\mathrm{FPT}=\mathrm{W[1]}$.
\end{proof}

\paragraph{Scope.}
Theorem~\ref{thm:connected-vc-wone} concerns the cover size $k$. The algorithms in Section~\ref{sec:connectivity} use the number of vertices as their parameter. For a bounded-error randomized algorithm with the same effective running-time bound, the reduction would give a bounded-error randomized FPT algorithm for {\sc Clique}. The assumption $\mathrm{FPT}\ne\mathrm{W[1]}$ alone does not exclude this possibility.

\subsection{A Boundary for {\sc Min-Weight $d$-SAT}}
\label{sec:hs-minweight-boundary}
In {\sc Min-Weight $d$-SAT}, the input consists of a CNF formula $F$ on $n$ variables with at most $d$ literals per clause and an integer $k\ge 0$. We ask whether $F$ has a satisfying assignment of weight at most $k$, where the \emph{weight} of an assignment is the number of variables it sets to one. For every fixed $d$, the Subexponential {\sc 3-SAT} Assumption gives an algorithm running in time $2^{o(n)}|I|^{\mathcal{O}_d(1)}$. By Lemma~\ref{B:lem:counters}, we can encode the weight bound using $\mathcal{O}(n)$ additional variables and clauses of width at most three. The resulting formula has $\mathcal{O}(n)$ variables and width at most $\max\{d,3\}$, so Proposition~\ref{prop:fixedwidth} applies.

This problem generalizes {\sc $d$-Hitting Set}. If every literal is
positive, selecting the variables set to one is exactly the same as
hitting every clause. Allowing negative literals still leaves a simple
$d^k|I|^{\mathcal{O}(1)}$-time branching algorithm. Start with the all-zero
assignment. If a clause is unsatisfied, any satisfying assignment that
keeps the current ones must set at least one of its positive literals
to one: all its negative literals are already false and remain false.
Branch on these at most $d$ choices, rejecting if there is no such
choice or if the number of ones exceeds $k$. Each branch adds one new
one, so the search has depth at most $k$.

We next ask whether the dependence on $k$ can be made subexponential, even for clauses of width at most three.

\begin{theorem}\label{thm:minweight-3sat-wone}
If {\sc Min-Weight 3-SAT}, parameterized by the allowed number $k$ of
ones, has a deterministic $2^{o(k)}|I|^{\mathcal{O}(1)}$-time algorithm
with an effective subexponential bound, then
$\mathrm{FPT}=\mathrm{W[1]}$.
\end{theorem}
Here effectiveness means that the running time is bounded by
$2^{g(k)}|I|^C$ for a constant $C$ and a function $g$ such that, given
any positive integer $a$, one can compute a threshold $b(a)$ satisfying
$g(t)\leq t/a$ for all $t\geq b(a)$.

\begin{proof}
We give an FPT algorithm for {\sc Clique}. Let $G$ be an $n$-vertex
graph and let $\ell$ be the requested clique size. Handle the trivial
cases directly, so that $2\leq\ell\leq n$, and put
$h=\lceil\log_2 n\rceil$.

\paragraph{Construction.}
For each position $i\in\{1,\ldots,\ell\}$, let $T_i$ be a binary tree in which every internal node has two children and every leaf has depth $h$. We introduce one variable for each node of $T_i$.
Label $n$ of its leaves by the vertices of $G$, writing $x_{i,v}$ for
the leaf labelled by $v$. Force the root to one by a unit clause and
every unused leaf to zero by a negative unit clause. For every internal
node $p$ with children $a,b$, add
\[
  \neg p\lor a\lor b.
\]
Thus, setting a node to one requires at least one of its children
to be one. For each pair $i<j$ and each ordered pair $u,v\in V(G)$
with $u=v$ or $uv\notin E(G)$, add
\[
  \neg x_{i,u}\lor\neg x_{j,v}.
\]
These clauses forbid equal or nonadjacent choices at different
positions. Set the weight bound to
\[
  K=\ell(h+1).
\]
The formula has $\mathcal{O}(\ell n)$ variables and
$\mathcal{O}(\ell^2n^2)$ clauses, all of width at most three.

\begin{figure}[t]
\centering
\begin{tikzpicture}[
  mw node/.style={circle,draw,minimum size=7mm,inner sep=1pt,font=\small},
  mw one/.style={mw node,fill=black,text=white},
  mw edge/.style={line width=.5pt,shorten >=4mm,shorten <=4mm}]
\node[mw one] (r) at (0,0) {$r_i$};
\node[mw one] (a) at (-1.7,-1) {$a$};
\node[mw node] (b) at (1.7,-1) {$b$};
\node[mw node] (x1) at (-2.55,-2) {$x_{i,1}$};
\node[mw one] (x2) at (-.85,-2) {$x_{i,2}$};
\node[mw node] (x3) at (.85,-2) {$x_{i,3}$};
\node[mw node] (x4) at (2.55,-2) {$z_i$};
\draw[mw edge] (r)--(a) (r)--(b) (a)--(x1) (a)--(x2)
  (b)--(x3) (b)--(x4);
\draw[mw edge,line width=1.5pt] (r)--(a) (a)--(x2);
\node[below,font=\small] at (-2.55,-2.45) {$v_1$};
\node[below,font=\small] at (-.85,-2.45) {$v_2$};
\node[below,font=\small] at (.85,-2.45) {$v_3$};
\node[below,font=\small] at (2.55,-2.45) {unused};
\end{tikzpicture}
\caption{One selection tree when $n=3$ and $h=2$.
Black nodes are set to one; white nodes are set to zero.
The highlighted path selects $v_2$ and uses $h+1=3$ ones.
The unused leaf $z_i$ is forced to zero. Clauses between leaves
of different trees enforce distinct, adjacent choices.}
\label{fig:minweight-selection-tree}
\end{figure}
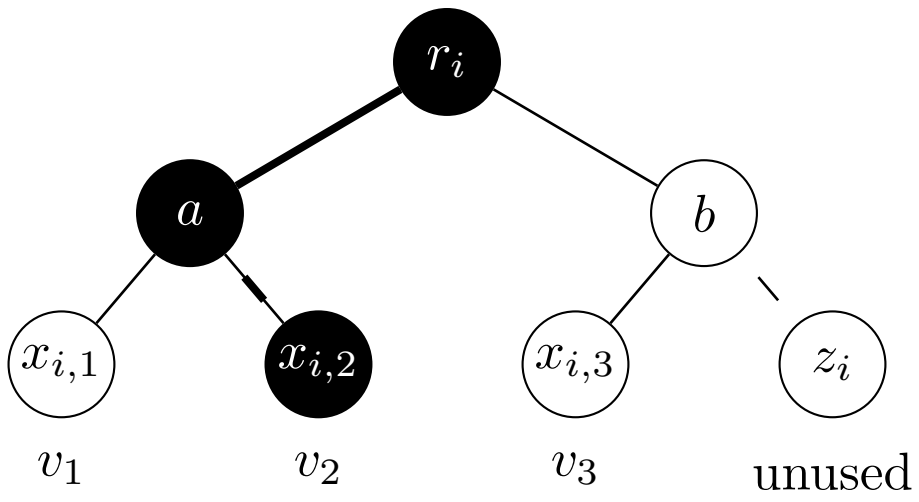

\paragraph{Correctness.}
Suppose $v_1,\ldots,v_\ell$ form a clique. In each $T_i$, set exactly
the variables on the path from its root to $x_{i,v_i}$ to one.
All tree clauses hold, no unused leaf is selected, and every clause
between different trees holds because the chosen vertices are
distinct and adjacent. The assignment has exactly $K$ ones.

Conversely, consider a satisfying assignment with at most $K$ ones.
Each root is one, and the tree clauses force a path of ones from that
root to a leaf. Each of the $\ell$ trees therefore contains at least $h+1$ variables set to one. Since $K=\ell(h+1)$, each tree contains exactly $h+1$ such variables, all on the forced root-to-leaf path. Its leaf must represent a vertex of $G$.
The clauses between trees ensure that the $\ell$ selected vertices
are distinct and pairwise adjacent, so they form a clique.

\paragraph{Running time.}
Suppose the stated algorithm exists, with exponent $g$ and computable
thresholds $b$. Compute $T=b(\ell)$. If $K\geq T$, apply the reduction
and run the assumed algorithm. Its exponential factor is at most
\[
  2^{g(K)}\leq 2^{K/\ell}=2^{h+1}\leq4n,
\]
so the total time is $(\ell n)^{\mathcal{O}(1)}$, with an absolute
polynomial exponent. If $K<T$, enumerate all ordered $\ell$-tuples
of vertices and test whether any forms a clique. Here
$n^\ell\leq2^{\ell h}<2^T$, so the enumeration time is bounded by
a computable function of $\ell$ times a polynomial in $n$.
Including the cost of computing $T$, both cases take
$f(\ell)n^{\mathcal{O}(1)}$ time for a computable $f$.
Since {\sc Clique} is $\mathrm{W[1]}$-complete, this proves
$\mathrm{FPT}=\mathrm{W[1]}$.
\end{proof}

% !TeX root = stoc-submission.tex
\section{Conclusion and Open Directions}
\label{sec:limits}
\begingroup
\setlength{\parskip}{2pt}

Under the stated decision and counting assumptions for fixed-width
satisfiability, we obtain subexponential algorithms for fundamental
parameterized problems, including {\sc Vertex Cover},
{\sc $d$-Hitting Set}, and {\sc Feedback Vertex Set}.
Their solution-size parameters can be much smaller than the input
size. The main task is to describe and verify a solution using few
SAT variables or clauses. A linear-size kernel makes this direct
for {\sc Vertex Cover}. For the other problems, we develop
sparsification arguments, compact descriptions of selected elements,
and counting encodings. For structural parameters, we also use
constraints that summarize how an assignment on a small boundary
extends to the rest of the graph.

The results address both questions posed in the introduction:
which problems inherit a subexponential parameterized algorithm,
and how closely its running time can match the assumed SAT bound.
The barriers for {\sc Connected Vertex Cover} and
{\sc Min-Weight 3-SAT} show that even closely related problems
can behave differently under the solution-size parameter.

The Counting $d$-{\sc SAT} Assumption also gives a deterministic
subexponential algorithm for {\sc Dominating Set} and randomized
subexponential algorithms for {\sc Connected Vertex Cover} and
unweighted {\sc Steiner Tree}, all measured in the number of vertices.
The latter two use the rooted component colorings and small
isolation weights developed for connected domination.

\smallskip\noindent\textcolor{overviewheading}{\emph{Related problems.}}
The algorithm for {\sc Feedback Vertex Set} is one of our most
technical results. Its combination of randomized sampling, tree
reductions, solution-preserving sparsification, and a counting
encoding of forests provides ingredients for studying related
problems. Natural candidates include {\sc Independent Feedback
Vertex Set}, where the deleted vertices must form an independent
set, variants with vertices that cannot be deleted,
{\sc Pseudoforest Deletion}, and {\sc Pathwidth-One Deletion}.
Although these problems are closely related to {\sc Feedback
Vertex Set}, the extra restrictions or different target classes
require additional structural and encoding ideas. We therefore
leave their treatment outside the present paper.

\smallskip\noindent\textcolor{overviewheading}{\emph{Counting solutions.}}
We first recall the counting problem used by our reduction.
\begin{tcolorbox}[after eth outline,colframe=AfterETHDefinitionLine]
\textbf{\#\,$d$-{\sc SAT}.}
Given a CNF formula $F$ on a specified set of variables,
with at most $d$ literals per clause, compute the exact
number of satisfying assignments of $F$.
\end{tcolorbox}

For every fixed $d$, the Counting $d$-{\sc SAT} Assumption
also lets us count all hitting sets of size at most $k$
in a set family, where each set is of size at most $d$, in time
$2^{o(k)}|I|^{\mathcal O_d(1)}$.
We obtain this consequence by making the sparsification
branches disjoint and using a direct encoding that preserves
the number of solutions.

Apply sparsification directly to the input family, making
each core/petal split disjoint:
one branch requires meeting the core $C$, while the other
forbids every element of $C$ and requires hitting every petal.
Each solution then belongs to exactly one leaf.

A leaf of frequency at most $T$ with more than $kT$ sets has no
solution of size at most $k$; every other leaf has at most $dkT$
occurring elements. Remove the elements forced to be absent
from its sets, and encode the remaining hitting conditions
with one selection variable per occurring element. For each
$s\le k$, a counter requires exactly $s$ selected elements.
Because the counter gates have unique extensions, the resulting
SAT count is exactly the number $a_s$ of size-$s$ hitting sets
on this support.

If $u$ elements outside the support remain freely selectable,
the leaf contributes
$\sum_{s=0}^k a_s\sum_{i=0}^{k-s}\binom{u}{i}$
solutions of size at most $k$. Choosing the sparsification
parameter to decrease sufficiently slowly with $k$ makes both
the number of leaves and the total counting time subexponential.
Summing the leaf counts gives the answer. This also counts
vertex-deletion sets for graph classes characterized by a fixed
finite family of forbidden induced subgraphs.

Counting original solutions for the remaining problems requires
further work. For {\sc Feedback Vertex Set}, one must retain the
multiplicities lost when pruning trees and shortening paths,
and replace the cancellation argument used to detect existence.

\smallskip\noindent\textcolor{overviewheading}{\emph{Open questions.}}
Can {\sc $d$-Hitting Set}
match the variable-based SAT bound? For every fixed $d\ge3$,
our algorithm under the Quantitative $d$-{\sc SAT} Assumption
runs in time
$2^{\mathcal O_d(k(\log\log k)^2/\sqrt{\log k})}|I|^{\mathcal O(1)}$.
Can this be improved to
$2^{\mathcal O_d(k\log\log k/\sqrt{\log k})}|I|^{\mathcal O(1)}$,
removing the extra factor of $\log\log k$ in the exponent
and matching the assumed SAT rate with the number of variables
replaced by $k$?

\iffalse % Original STOC question, expanded below.
The second direction is to consider other flagship parameterized problems within this framework. For example, does the Quantitative $d$-{\sc SAT} Assumption imply a
$2^{o(k)}|I|^{\mathcal O(1)}$-time algorithm for
{\sc Odd Cycle Transversal}? Here the task is to delete at most
$k$ vertices so that the remaining graph is bipartite.
The desired dependence is subexponential in the deletion budget
$k$, which may be much smaller than the number of vertices.
\fi
{\color{black}Three further questions ask whether the Quantitative $d$-SAT Assumption gives a $2^{o(k)}|I|^{O(1)}$-time algorithm.
\begin{enumerate}
\item For \textsc{Odd Cycle Transversal}, \textsc{Independent Odd Cycle Transversal}, and \textsc{Edge Bipartization}, the task is to make a general graph bipartite by deleting at most $k$ vertices, at most $k$ pairwise nonadjacent vertices, or at most $k$ edges, respectively. Which of these problems admit such an algorithm?
\item In \textsc{Subset Feedback Vertex Set}, a specified set $T$ designates the cycles that matter. Can we delete at most $k$ vertices to hit every cycle containing a vertex of $T$? Alternatively, can a reduction from binary \textsc{Subset Sum} on $n$ items with $O(n)$-bit weights establish a barrier with deletion budget $O(n)$?
\item In \textsc{Edge Multiway Cut}, can we delete at most $k$ edges to separate every pair of terminals when the number of terminals is unrestricted? Can a different complexity assumption explain a barrier in $k$?
% \item In \textsc{Perfect 3-Dimensional Matching}, each of three parts contains $k$ elements. Can we decide whether $k$ disjoint input triples cover all elements? Even if every pair of elements belongs to at most one triple, the instance may have $k^2$ triples. Can subexponential branching preserve a perfect matching on some branch while leaving only $O(k)$ triples on every branch?
\end{enumerate}}
\par\endgroup

\paragraph{AI Disclosure.}
We used ChatGPT (OpenAI), including Astra, to assist with literature
surveys, improve the language and exposition, suggest formulations,
draft and revise proofs, draw figures, and prepare this disclosure.
In discussions with the authors, the tool also suggested ideas and
approaches for some of the problems considered in this paper.
Its assistance materially affected the exposition across the paper.
The authors remain responsible for the mathematical content and
citations, including checking the correctness of statements and proofs
and the accuracy and attribution of references.

% Previously: \input{xa-stoc-order-limits}
\bibliographystyle{alpha}
\begingroup\small\bibliography{references}\endgroup
\clearpage\appendix
\section{Proofs of the {\sc SAT} Reductions and Counting Encodings}\label{app:common}
This appendix proves the tools stated in Section~\ref{sec:assumptions}.
We discuss the counting circuits and solution recovery. These tools are shared by the later applications. Finally, we give the unrestricted-CNF encoding used in the introduction to explain the connection with parameterized intractability.

\subsection{Unrestricted {\sc CNF-SAT} and Parameterized {\sc Clique}}\label{app:common:unrestricted-cnf}
The following standard encoding explains the implication used in Section~\ref{sec:intro-search}. It uses the same $k\log N$ principle as the miniaturization arguments of~\cite[Section~2.2]{Intro-Miniatures}. The size measure here is the number of {\sc SAT} variables, not the total formula or circuit size.

\begin{proposition}\label{prop:unrestricted-cnf-wone}
Suppose a single deterministic algorithm decides every unrestricted CNF formula $F$ on $n$ listed variables in time $2^{h(n)}|F|^c$, where $c$ is an absolute constant and $h(n)=o(n)$ effectively. More precisely, suppose there is a computable function $b$ such that, for every integer $r\ge1$ and every $n\ge b(r)$, we have $h(n)\le n/r$. Then $\mathrm{FPT}=\mathrm{W[1]}$.
\end{proposition}
\begin{proof}
We give an FPT algorithm for the $\mathrm{W[1]}$-complete problem {\sc Clique}. Let $G$ be a simple graph with $N$ vertices and let $k$ be the requested clique size. Handle $k\le1$, $k>N$, and $N\le1$ directly. Henceforth $2\le k\le N$. Label the vertices by the integers $0,\ldots,N-1$, and put $\ell=\lceil\log_2 N\rceil$.

Introduce $k$ blocks $x_1,\ldots,x_k$, each of $\ell$ Boolean variables. Block $x_i$ specifies the binary address of the $i$th selected vertex. For an address $a\in\{0,\ldots,2^\ell-1\}$ with binary bits $a_1,\ldots,a_\ell$, define the clause
\[
 D_i(a)=\bigvee_{j=1}^{\ell} L_{i,j}(a),\qquad
 L_{i,j}(a)=
 \begin{cases}
 x_{i,j},&a_j=0,\\
 \neg x_{i,j},&a_j=1.
 \end{cases}
\]
This clause is false exactly when block $i$ encodes $a$.

For every block $i$, include $D_i(a)$ for each invalid address $N\le a<2^\ell$. For every $i<j$ and every ordered pair $u,v\in V(G)$ with $u=v$ or $uv\notin E(G)$, include the clause
$D_i(u)\lor D_j(v)$.
The resulting formula $F_{G,k}$ has exactly $s=k\ell$ listed variables and at most $k(2^\ell-N)+\binom{k}{2}N^2$ clauses, each of width at most $2\ell$. Its binary encoding length and construction time are $(kN)^{\mathcal{O}(1)}$, with absolute polynomial exponents. No auxiliary variables are introduced. The invalid-address clauses ensure that each block selects a vertex, and the pair clauses ensure that selected vertices are distinct and mutually adjacent. Thus $F_{G,k}$ is satisfiable if and only if $G$ has a clique of size $k$.

For completeness, we make the FPT running-time bound explicit. Compute $b(2k)$, charging this computable cost to a function of $k$. If $s<b(2k)$, enumerate all ordered $k$-tuples of vertices and test them. Since $N^k\le2^{k\ell}=2^s<2^{b(2k)}$, this case takes $f_1(k)N^{\mathcal{O}(1)}$ time for a computable $f_1$. Otherwise apply the assumed {\sc SAT} algorithm. Its exponential factor satisfies
$2^{h(s)}\le2^{s/(2k)}=2^{\ell/2}\le\sqrt{2N}$,
so this case also takes $f_2(k)N^{\mathcal{O}(1)}$ time. The polynomial exponent is independent of $k$ in both cases. Consequently {\sc Clique} is fixed-parameter tractable, and $\mathrm{FPT}=\mathrm{W[1]}$.
\end{proof}

\paragraph{Scope of the Implication.}
The encoding has clause width up to $2\lceil\log_2 N\rceil$, which grows with the graph order. A solver guaranteed only for each fixed clause width therefore does not provide the algorithm used in the proof. The proposition establishes one implication; we do not assert its converse. Its contrapositive excludes effectively subexponential unrestricted {\sc CNF-SAT} under $\mathrm{FPT}\ne\mathrm{W[1]}$.

\subsection{Reported SAT Bounds and Their Formalizations}\label{app:common:sat-provenance}
The comparison below records the guarantees reported by the cited
manuscripts and their accompanying formalizations. The assumptions
used by our reductions are stated in Section~\ref{sec:assumptions}.

\paragraph{Results of the OpenAI and Anthropic Manuscripts.}
Both manuscripts give deterministic algorithms for exactly counting satisfying assignments, and hence also for deciding satisfiability. In the bounds below, $N$ is the number of variables that occur in the formula and $M$ is the number of clauses after removing duplicates. OpenAI's manuscript \emph{The Exponential Time Hypothesis is False}~\cite{OpenAI-ETH} gives, for every fixed clause width $d$, the counting bound
$
 (N+M)^{\mathcal{O}_d(1)}2^{\mathcal{O}_d(N\log\log N/\sqrt{\log N})}.
$
For $M\le DN$ and fixed $D$, its exponential factor improves to $2^{\mathcal{O}_{d,D}(N/\sqrt{\log N})}$. Its documented Lean formalization proves a weaker bound, with $(\log\log N)^2$ in place of $\log\log N$~\cite{B-scope}; this is the bound recorded in the Counting $d$-{\sc SAT} Assumption below.

Claude's (Anthropic) manuscript \emph{A $2^{o(n)}$ Time Algorithm for {\sc 3-SAT}}~\cite{sat} gives a single exact-counting algorithm with the bound in Assumption~\ref{ass:D}, with a constant independent of the clause width. Its accompanying formalization states the same two-parameter bound for formulas without repeated clauses in which every variable occurs~\cite{Anthropic-scope}. Duplicate clauses and unused variables can be removed before applying the algorithm; for counting, $u$ unused variables contribute a factor $2^u$. Bounded small cases are handled directly. Thus both manuscripts supply the Subexponential {\sc 3-SAT} and Counting $d$-{\sc SAT} guarantees, and Anthropic's theorem additionally supplies the Quantitative $d$-{\sc SAT} and Clause-Based $d$-{\sc SAT} guarantees. We retain these assumptions as separate statements of what each reduction needs.

\subsection{Combining Algorithms with Decreasing Exponential Rates}
\label{app:common:uniform}
We use the following simulation lemma to combine a uniform family of
algorithms into one subexponential algorithm.

\begin{lemma}\label{lem:uniform}
Suppose correct algorithms $A_j$, $j\ge1$, solve a parameter-$k$ problem after common preprocessing of cost $P(I,k)$. A single procedure can simulate $A_j$ from its index $j$. For every fixed $j$, suppose its subsequent running time satisfies
$T_j(I,k)\le 2^{\beta_j k+o_j(k)}|I|^c$ with $\beta_j\to0$,
where $c$ is independent of $j$. Assume that $A_1,\ldots,A_{\max\{1,k\}}$ can be simulated, including initialization, with a fixed polynomial overhead in their total work. If a correct fallback runs in time $f(k)|I|^{c_0}$ for computable $f$ and fixed $c_0$, then a single algorithm solves the problem in time
$P(I,k)+2^{o(k)}|I|^{\mathcal{O}(1)}$.
\end{lemma}

\begin{proof}
Perform the common preprocessing once. Run $A_1,\ldots,A_{\max\{1,k\}}$ and the fallback by interleaving their computation steps in round-robin order. Since each
algorithm is correct, stop as soon as one returns an answer. For a fixed simulation exponent $a$,
every fixed $j$, and $k\ge j$, the simulated work before $A_j$ finishes is
at most $k^{\mathcal{O}(1)}(T_j(I,k)+1)^a$. Initialization has not been performed
outside this bound. After removing the common factor
$|I|^{a(c+c_0)+\mathcal{O}(1)}$, the resulting parameter function $T(k)$ satisfies
$\limsup_{k\to\infty}\frac{\log_2 T(k)}k\le a\beta_j$.
This holds for each fixed $j$, so letting $j$ grow gives limit superior
zero. The fallback supplies the fixed-polynomial input bound on any
remaining bounded parameter range. No convergence rate for a {\sc SAT} solver
or effective choice of the fastest $j$ is needed.
\end{proof}

Factors such as $(k+1)^{c_j}$ are absorbed into $2^{o_j(k)}$ for each fixed $j$.

\section{Proof of the Solution-Preserving Sparsification Theorem}
\label{app:sparsifier}
\label{app:hs-additional}
We prove Theorem~\ref{B:thm:sparsify}. The branching rule replaces a large
flower either by its core or by its petals. Both choices introduce shorter
constraints. The main difficulty is to show that this process produces
at most $2^{\delta k}$ outputs even though the budget $k$ does not decrease.
We assign greater weight to shorter constraints and use the accumulated
weight to measure progress. The proof first justifies pruning, then
establishes the progress in each branch, and finally bounds the recursion
tree and the work at each node.

\smallskip\noindent\emph{Definitions and the Recursive Algorithm.}
Throughout, $d\ge2$ is fixed and $\delta=2^{-j}$ for an integer $j\ge2$,
as in Theorem~\ref{B:thm:sparsify}. An empty hyperedge makes the instance
infeasible. An empty family is returned immediately, including when
$k=0$; a nonempty family with $k=0$ is infeasible. Henceforth $k>0$ and
all hyperedges are nonempty.

\begin{definition}[Reduced families and layers]\label{B:def:reduced}
The operation $\reduce(\mathcal F)$ removes duplicate sets and every set
that strictly contains another member of $\mathcal F$. A family is
\emph{reduced} if this operation leaves it unchanged. Its \emph{layer}
of size $s$ is $\mathcal F_s=\{S\in\mathcal F:|S|=s\}$, and its
\emph{incidence length} is $\|\mathcal F\|=\sum_{S\in\mathcal F}|S|$,
the total number of element occurrences in its sets.
\end{definition}

Reduction preserves exactly the same hitting sets: hitting a smaller
set already hits each of its supersets. We reduce the input and every
family produced by the recursion. In particular, no two distinct members
of a current family contain one another.

\begin{definition}[Flowers]\label{B:def:flower}
A \emph{flower} in layer $\mathcal F_s$ is a nonempty subfamily $\mathcal Z$
whose full intersection $C=\bigcap_{S\in\mathcal Z}S$ is nonempty and
has size less than $s$. We call $C$ its \emph{core},
$\mathcal P(\mathcal Z)=\{S\setminus C:S\in\mathcal Z\}$ its family
of \emph{petals}, and $p=s-|C|$ its \emph{petal size}.
\end{definition}

The petals are distinct sets of size $p\ge1$. They need not be pairwise
disjoint; only their common intersection must be empty. Thus a flower
here need not be a sunflower. Using the full intersection as the core
matters: restricting a flower to fewer members can enlarge its core and
decrease its petal size.

Set $A=2d/\delta$, and define the thresholds and weights by
\begin{equation}\label{B:eq:weights}
 t_p=\frac{A^{4p}}{4d}\quad(1\le p\le d-1),
 \qquad w_s=\frac12 A^{4-4s}\quad(1\le s\le d).
\end{equation}
Since $A=2^{j+1}d$, every threshold $t_p$ is an integer at least two.
The thresholds increase with petal size, while the weights decrease with
set size. A smaller constraint therefore contributes more weight.

\begin{definition}[Sparsity and the measured layers]\label{B:def:measure}
A layer is \emph{sparse} if, for every positive petal size $p$, it contains
no flower with at least $t_p$ members. It is \emph{almost sparse} if the
corresponding forbidden threshold is $2t_p$. A family is sparse when all
its layers are sparse. A flower with at least $t_p$ members is called
\emph{eligible} for branching.

Let $\tau(\mathcal F)$ be the largest index in $\{1,\ldots,d\}$ such
that layers $1,\ldots,\tau(\mathcal F)$ are all almost sparse. Define
\begin{equation}\label{B:eq:measure}
 \mu(\mathcal F)=k-\sum_{s=1}^{\tau(\mathcal F)}w_s|\mathcal F_s|.
\end{equation}
\end{definition}

The singleton layer contains no flower, so $\tau(\mathcal F)$ always
exists. We count only this initial sequence of almost-sparse layers:
their sparsity bounds how much weight can be charged to one selected
element. An uncontrolled larger layer could carry too much weight for
pruning to be sound. The factor two in almost sparsity leaves room to
add shorter constraints without losing this bound.

\smallskip\noindent\textbf{The recursive step.}
Given a reduced family $\mathcal F$, discard the node if
$\mu(\mathcal F)\le0$; otherwise, return $\mathcal F$ if it is sparse.
If it is not sparse, choose the smallest layer size $s$ containing an
eligible flower, and within that layer choose the smallest eligible
petal size $p$. For such a flower $\mathcal Z$ with core $C$, recurse on
\begin{equation}\label{B:eq:branches}
 \mathcal F^{C}=\reduce(\mathcal F\cup\{C\}),
 \qquad
 \mathcal F^{P}=\reduce(\mathcal F\cup\mathcal P(\mathcal Z)).
\end{equation}
The first child requires the solution to hit the core; the second
requires it to hit every petal. These are added constraints, not choices
of elements for the solution, so the budget remains $k$ in both children.

\smallskip\noindent\textcolor{overviewheading}{\emph{Safe Pruning and the Gain from Shorter Constraints.}}
The next lemma shows that a feasible instance always has positive
measure. It is the reason we may discard a node with nonpositive measure.

\begin{lemma}\label{B:lem:positive}
If $\mathcal F$ has a hitting set of size at most $k>0$, then
$\mu(\mathcal F)>k/4$.
\end{lemma}
\begin{proof}
Let $X$ be such a hitting set. Every singleton forces a distinct element
into $X$, so $|\mathcal F_1|\le k$. In an almost-sparse layer of size
$s\ge2$, fewer than $2t_{s-1}$ sets contain any fixed element $u$.
Indeed, two or more such sets have a nonempty full intersection and
some petal size $q$ with $1\le q\le s-1$. Almost sparsity bounds their
number by a value less than $2t_q\le2t_{s-1}$; a collection of size at
most one also satisfies this bound.

Charge each set of a measured layer to one of its elements in $X$.
This gives $|\mathcal F_s|<2kt_{s-1}$ for $2\le s\le\tau(\mathcal F)$.
Since $w_1=1/2$ and $2w_st_{s-1}=1/(4d)$, the total weight subtracted
from $k$ is at most $k/2+(d-1)k/(4d)$. Hence
$\mu(\mathcal F)\ge(d+1)k/(4d)>k/4$, as required.
\end{proof}

\begin{figure}[!tb]
\centering
\begin{tikzpicture}[font=\small,
  layer/.style={draw=blue!50!black,fill=blue!5,rounded corners=2pt,
    minimum width=2.35cm,minimum height=.85cm,align=center},
  account/.style={draw=blue!45!black,fill=blue!3,rounded corners=2pt,
    text width=3.45cm,align=center,inner sep=6pt}]
\node[font=\small\bfseries] at (0,1.25) {Only an initial sequence of layers contributes to the measure};
\node[layer] at (-5.2,.45) {$\mathcal F_1$};
\node[layer] at (-2.6,.45) {$\mathcal F_2$};
\node[layer] at (0,.45) {$\mathcal F_3$};
\node[layer,draw=gray,fill=gray!8] at (2.6,.45) {$\mathcal F_4$};
\node[layer,draw=gray,fill=gray!8] at (5.2,.45) {$\mathcal F_5$};
\draw[blue!60!black,thick] (-6.38,-.13)--(-6.38,-.3)--(1.18,-.3)--(1.18,-.13);
\node[text=blue!60!black] at (-2.6,-.58) {Measured: all almost sparse ($\tau=3$)};
\node[text=gray!80!black] at (3.9,-.58) {Not yet counted};
\node[font=\small\bfseries] at (0,-1.35) {Accounting for one new set of size $h\le\tau$};
\node[account,minimum height=1.6cm] (add) at (-4.6,-2.6) {New constraint\\adds weight $w_h$};
\node[font=\large] at (-2.3,-2.6) {$-$};
\node[account,minimum height=1.6cm] (loss) at (0,-2.6) {Removed supersets\\lose weight\\at most $w_h/2$};
\node[font=\large] at (2.3,-2.6) {$\ge$};
\node[account,minimum height=1.6cm,fill=blue!10] at (4.6,-2.6) {Net added weight\\$w_h/2$\\so $\mu$ falls by at least $w_h/2$};
\end{tikzpicture}
\caption{The measure and the decrease in Lemma~\ref{B:lem:decrease}.
The upper panel illustrates the measured layers for $d=5$ and $\tau=3$.
The lower panel applies to any admissible new set. Reduction cannot
shorten the measured sequence; any newly counted layers give additional progress.}
\label{fig:B-measure}
\end{figure}
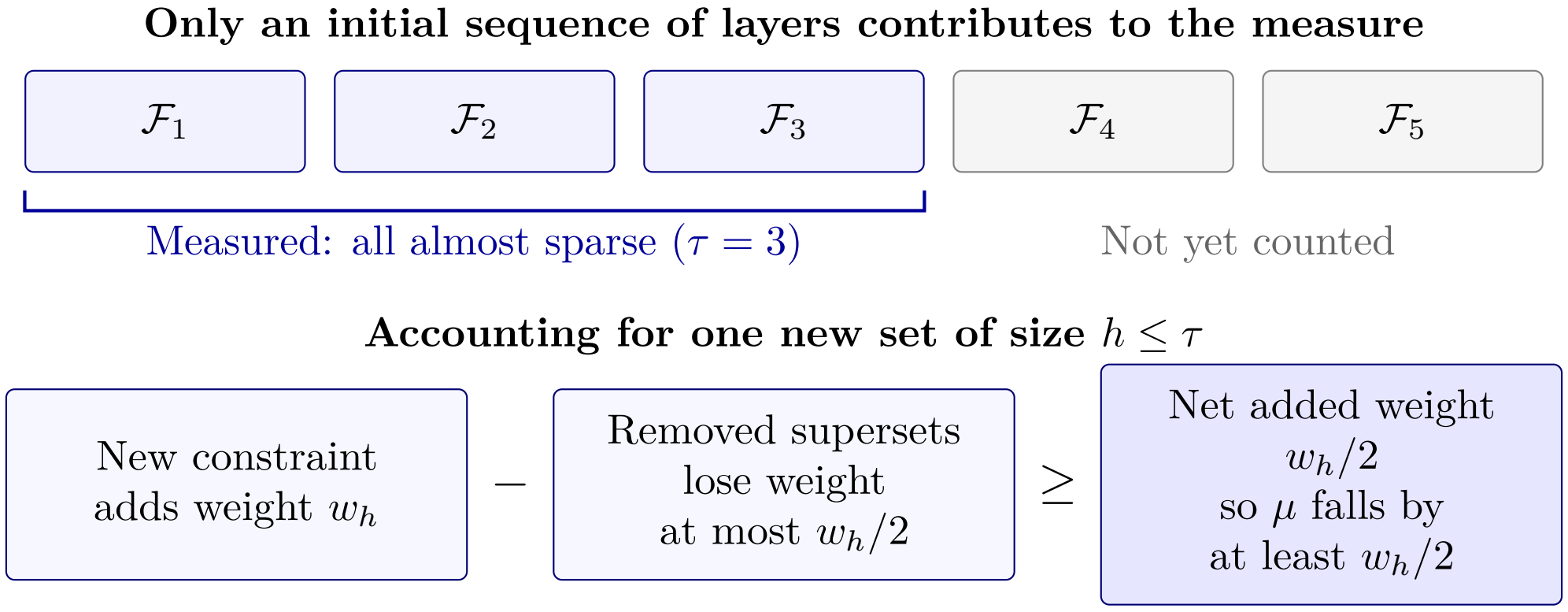

Adding a shorter constraint increases the subtracted weight, but reduction
also removes some old supersets. The following lemma shows that the added
weight is at least twice the weight that can be lost this way. Figure~\ref{fig:B-measure}
summarizes the accounting.

\begin{lemma}\label{B:lem:decrease}
Let $\mathcal F$ be reduced and $1\le h\le\tau(\mathcal F)$.
Let $\mathcal Q$ be a family of distinct $h$-element sets such that no
member of $\mathcal F$ is contained in any member of $\mathcal Q$.
If $\mathcal F_h\cup\mathcal Q$ is almost sparse, then
$\mu(\reduce(\mathcal F\cup\mathcal Q))
 \le\mu(\mathcal F)-(w_h/2)|\mathcal Q|$.
\end{lemma}
\begin{proof}
\smallskip\noindent\textbf{Which layers are still counted.}
All new sets survive reduction: no old set is contained in one, and
distinct new sets have the same size. Lower layers are unchanged,
layer $h$ remains almost sparse by assumption, and higher old layers
only lose sets. Thus $\tau$ cannot decrease. If it increases, the newly
counted layers only decrease the measure further.

\smallskip\noindent\textbf{Weight added and weight removed.}
Each new set contributes $w_h$ to the subtracted weight. Every old set
removed by reduction contains a new set. Fix $S\in\mathcal Q$ and an
old measured layer $j>h$. Fewer than $2t_{j-h}$ sets of $\mathcal F_j$
contain $S$: if there are at least two, their full intersection contains
$S$ and their positive petal size $q$ satisfies $q\le j-h$. Almost
sparsity then gives fewer than $2t_q\le2t_{j-h}$ such sets. The same
bound holds if there is at most one.

The identity $2w_jt_{j-h}=w_h/(2d)$ therefore bounds the weight of all
removed supersets charged to $S$ by
$\sum_{j=h+1}^d2w_jt_{j-h}=(d-h)w_h/(2d)\le w_h/2$.
Charging a removed set more than once only enlarges this upper bound.
Consequently, each new set decreases the measure by at least
$w_h-w_h/2=w_h/2$, proving the claim.
\end{proof}

\smallskip\noindent\textcolor{overviewheading}{\emph{Why the Decrease Lemma Applies to Both Branches.}}
Let the chosen flower have set size $s$, core size $c=s-p$, and petal
size $p$. Both $c$ and $p$ are smaller than $s$. By the choice of $s$,
all lower layers are sparse, so both layers are already measured.
We must still check that adding the core or all the petals keeps its
layer almost sparse. This is where choosing the smallest eligible
petal size becomes essential.

\begin{figure}[!tb]
\centering
\begin{tikzpicture}[font=\small,
  panel/.style={draw=blue!45!black,fill=blue!3,rounded corners=2pt,
    text width=3.55cm,minimum height=3.2cm,align=left,inner sep=7pt},
  arr/.style={-{Stealth[length=2mm]},thick}]
\node[panel] (orig) at (0,0) {\textbf{Original layer}\\Sets of size $4$\\[5pt]
  $\{\textcolor{blue}{z},a,b,x\}$\\
  $\{\textcolor{blue}{z},a,b,y\}$\\
  $\{\textcolor{blue}{z},u,v,w\}$\\[5pt]
  Core $C=\{z\}$; $p=3$};
\node[panel] (mixed) at (4.85,0) {\textbf{Augmented layer}\\Sets of size $3$\\[5pt]
  $\{a,b,x\}$\quad new\\
  $\{a,b,y\}$\quad new\\
  $\{a,u,v\}$\quad old\\[5pt]
  Core $\{a\}$; $p'=2$};
\node[panel] (restored) at (9.7,0) {\textbf{Original sets again}\\Sets of size $4$\\[5pt]
  $\{\textcolor{blue}{z,a,b},x\}$\\
  $\{\textcolor{blue}{z,a,b},y\}$\\[5pt]
  Core $\{z,a,b\}$\\
  $q=1\le p'<p$};
\draw[arr] (orig.east)--(mixed.west);
\draw[arr] (mixed.east)--(restored.west);
\node[align=center,text width=4cm,anchor=south] at (2.42,1.95)
  {Remove $C$ to obtain petals};
\node[align=center,text width=4.25cm,anchor=south] at (7.27,1.95)
  {Retain only new petals\\and restore $C$};
\node[align=center,text width=12.8cm,anchor=north] at (4.85,-2.05)
  {The old set $\{a,u,v\}$ is discarded before restoring $C$.\\
   The retained petals share $b$ as well as $a$, so the full core grows.};
\end{tikzpicture}
\caption{The key step in the petal-branch argument. The original family
also contains the old lower-layer set $\{a,u,v\}$.
This small example illustrates the set operations, not the much larger
thresholds required for an eligible flower. In the proof, enough new
petals remain to produce an eligible flower with smaller petal size.}
\label{fig:B-restoring-core}
\end{figure}
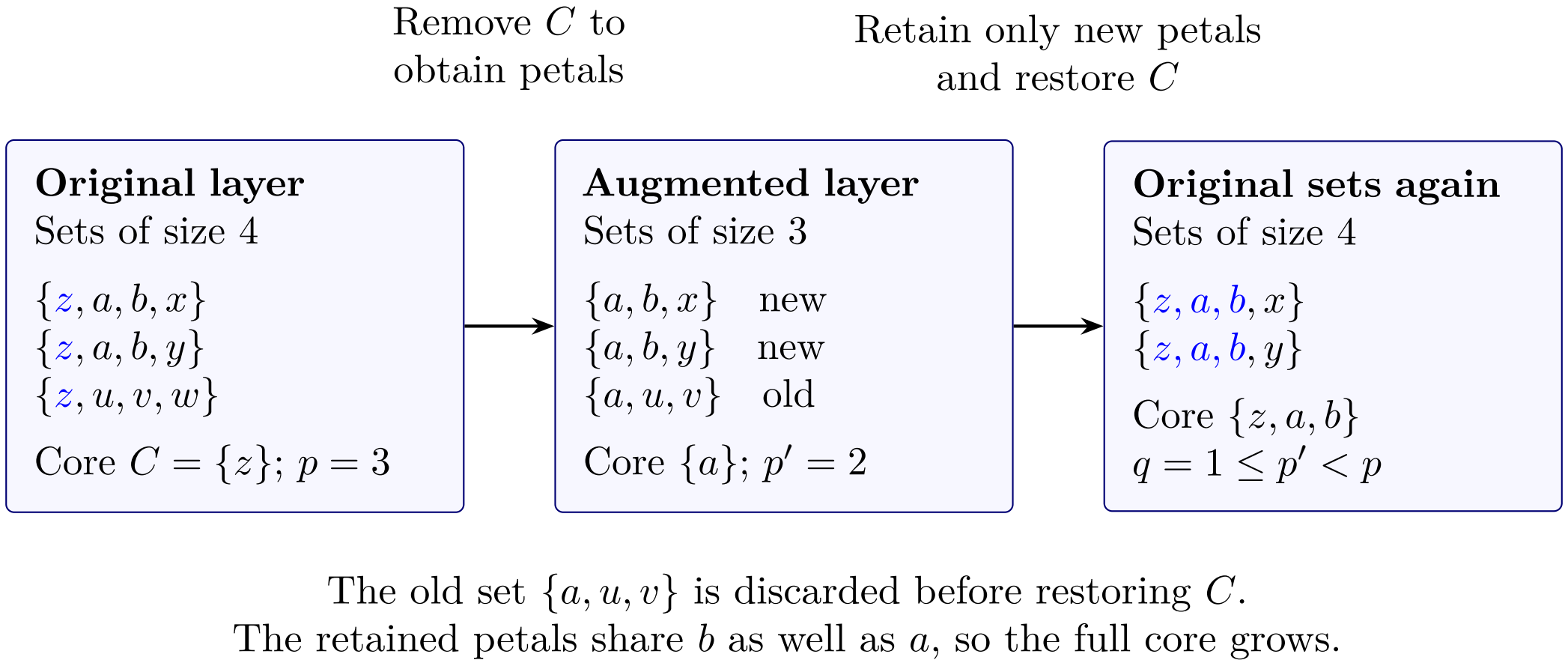

\begin{lemma}\label{B:lem:admissible}
No member of $\mathcal F$ is contained in $C$ or in any petal of
$\mathcal Z$. The layers $\mathcal F_c\cup\{C\}$ and
$\mathcal F_p\cup\mathcal P(\mathcal Z)$ are almost sparse.
Consequently, the core and petal branches decrease the measure by at least
$\Delta_C=w_c/2$ and $\Delta_P=w_pt_p/2$, respectively.
\end{lemma}
\begin{proof}
\smallskip\noindent\textbf{The new constraints survive reduction.}
An old set contained in $C$ would be a proper subset of each member of
$\mathcal Z$, contradicting reducedness. Similarly, an old set contained
in a petal $P$ would be a proper subset of $C\cup P\in\mathcal F$.
Thus the core and all petals are new and survive; the petals are also
distinct and of equal size.

\smallskip\noindent\textbf{Adding the core.}
Adding one set to a sparse layer always leaves it almost sparse.
To see this, take any flower of petal size $q$ in the augmented layer
and remove the new set, if present. If at least two old sets remain,
their full intersection can only grow, so their positive petal size
is at most $q$. Old sparsity bounds their number by a value less than
$t_q$. Zero or one old member also satisfies this bound. Restoring the
new set gives fewer than $t_q+1\le2t_q$ members. This applies to the
core layer $c$.

\smallskip\noindent\textbf{Adding all petals.}
For $p=1$, the augmented layer consists of singletons and is automatically
sparse. Otherwise, suppose that $\mathcal F_p\cup\mathcal P(\mathcal Z)$
contains a flower $\mathcal Z'$ with petal size $p'<p$ and at least
$2t_{p'}$ members. Fewer than $t_{p'}$ of these members are old sets.
Indeed, two or more old members have a core containing the core of
$\mathcal Z'$ and hence have positive petal size at most $p'$; sparsity
of $\mathcal F_p$ then applies. Zero or one old member causes no problem.
It follows that the subfamily
$\mathcal N=\mathcal Z'\cap\mathcal P(\mathcal Z)$ of new petals has
at least $t_{p'}$ members.

Restore the original core $C$ to \emph{only these new petals}, forming
$\mathcal L=\{C\cup P:P\in\mathcal N\}\subseteq\mathcal F_s$.
Old members of $\mathcal Z'$ cannot be used in this step: adding $C$
to an arbitrary old set need not give a member of $\mathcal F_s$.
Write $D=\bigcap_{P\in\mathcal N}P$. The full core of $\mathcal L$
is $C\cup D$, and its actual petal size is $q=p-|D|$.
Since $D$ contains the core of $\mathcal Z'$, we have $q\le p'$.
Also $q\ge1$, because $\mathcal N$ contains at least two distinct
$p$-element sets. Thus $\mathcal L$ has at least $t_{p'}\ge t_q$
members and petal size $q\le p'<p$. This is an eligible flower in
the original layer $s$, contradicting the choice of $p$.
Figure~\ref{fig:B-restoring-core} illustrates why the full core can
grow during this argument.

Both additions now satisfy Lemma~\ref{B:lem:decrease}. The core branch
adds one set, while the petal branch adds at least $t_p$ distinct sets,
giving the claimed decreases.
\end{proof}

\smallskip\noindent\textcolor{overviewheading}{\emph{Termination and Preservation of Hitting Sets.}}
\smallskip\noindent\textbf{Every branch shortens the input.}
Let $m=|\mathcal Z|$. In the core branch, reduction removes all $m$
original flower sets after adding their shorter core. The incidence
length therefore drops by at least $ms-c>0$. In the petal branch, all
these original sets disappear after adding their $m$ petals, so the
drop is at least $ms-mp=mc>0$. Additional reductions can only help.
Both children thus have smaller integer incidence length, and the
recursion depth is at most the original incidence length.

\smallskip\noindent\textbf{Which hitting sets survive.}
Every hitting set $X$ of $\mathcal F$ either meets $C$ or avoids $C$.
In the first case it hits $\mathcal F\cup\{C\}$; in the second it must
meet every petal and hence hits $\mathcal F\cup\mathcal P(\mathcal Z)$.
Conversely, a hitting set of either child hits the parent, because
reduction preserves hitting sets and the child was obtained by adding
constraints. These implications hold for sets $X$ of any size.
The branches may overlap: a set can meet both the core and every petal.

If $|X|\le k$, Lemma~\ref{B:lem:positive} ensures that a child hit by
$X$ is never pruned. Following such a child at each step eventually
reaches a returned sparse family. Thus every original solution of size
at most $k$ survives in at least one output. The reverse implication
holds without a size restriction: every hitting set of any output hits
every ancestor and therefore the original input.

\smallskip\noindent\textbf{Where output constraints come from.}
Each newly added core or petal is contained in a parent set. Induction
along a recursion path shows that every output set is contained in an
original input set. Pruning removes paths but does not affect this
property or the reverse implication for the outputs that are returned.

\smallskip\noindent\textcolor{overviewheading}{\emph{Bounding the Recursion Tree and the Computation Time.}}
The two branches can make very different amounts of progress. The next
inequality expresses the required balance: the many new constraints in
the petal branch compensate for the smaller decrease in the core branch.

\begin{lemma}\label{B:lem:branchfactor}
For the decreases $\Delta_C$ and $\Delta_P$ in
Lemma~\ref{B:lem:admissible},
$2^{-\delta\Delta_C}+2^{-\delta\Delta_P}\le1$.
\end{lemma}
\begin{proof}
Put $\rho=A^{-4d}$. Convexity of $4^{-x}$ gives $4^{-x}\le1-x$ for
$0\le x\le1/2$, by comparing the function with the line joining its
values at $0$ and $1/2$. Apply this with $x=\delta w_c/4\le1/2$.
Since $c\le d$ and $\delta A^4/8=2d^4/\delta^3>1$, we have
$\delta w_c/4\ge\rho$, and therefore
$2^{-\delta\Delta_C}\le1-\delta w_c/4\le1-\rho$.

For the other branch, direct multiplication gives
$\delta\Delta_P=\delta w_pt_p/2=(d/\delta)^3$, independently of $p$.
Write $z=d/\delta\ge8$. Since $d\le z/4$ and
$\log_2(2z)\le z$, we have
$4d\log_2(2z)\le z\log_2(2z)\le z^2\le z^3$.
It follows that $2^{-\delta\Delta_P}\le(2z)^{-4d}=\rho$.
Adding the two bounds proves the lemma, including when $p=1$.
\end{proof}

\smallskip\noindent\textcolor{overviewheading}{\emph{The terminal frequency bound.}}
\begin{lemma}\label{lem:terminal-frequency}
Let $A=2d/\delta$ and $t_p=A^{4p}/(4d)$ for $1\le p\le d-1$.
Every family returned by the recursion above
has frequency at most
$1+\sum_{p=1}^{d-1}t_p=T_d(\delta)=\mathcal{O}_d(\delta^{-(4d-4)})$.
In particular, this is at most the conservative bound $(2d/\delta)^{4d}$.
The statement holds also for $d=2$.
\end{lemma}
\begin{proof}
At termination, the recursion has removed duplicates and strict supersets. Moreover, among sets of any fixed cardinality, a flower with petal size $p$ has fewer than $t_p$ members; otherwise the recursion would branch again. Fix an element $u$. At most one singleton contains $u$. For $2\le s\le d$, let
$\mathcal Z$ be all $s$-sets containing $u$. If $|\mathcal Z|\ge2$, their
actual intersection contains $u$ and is a proper subset of every member:
distinct sets of equal size cannot have intersection of that full size.
Thus $\mathcal Z$ is a flower of actual petal size $p$ with
$1\le p\le s-1$. Terminal sparsity gives
$|\mathcal Z|<t_p\le t_{s-1}$.
The same bound holds when $|\mathcal Z|$ is zero or one, since every
$t_p>1$. Summing over the set cardinalities proves the first bound. Since successive
thresholds have ratio $A^4$ and $A\ge16$,
$\sum_{p=1}^{d-1}t_p\le2t_{d-1}$ and $T_d(\delta)\le1+\frac{A^{4d-4}}{2d}\le A^{4d}$.
For fixed $d$, this is $\mathcal{O}_d(\delta^{-(4d-4)})$. When $d=2$, the sum consists only of $t_1$, so the same proof applies.
\end{proof}

\begin{proof}[Completion of Theorem~\ref{B:thm:sparsify}]
\smallskip\noindent\textbf{Number of outputs and recursion nodes.}
Retain only recursion nodes with positive measure. If the root is pruned,
there is no output; otherwise, these nodes form a rooted tree. Its leaves
are either returned sparse families or nodes whose children were all
pruned. Write $L(v)$ for the number of leaves below a retained node $v$.
We prove $L(v)\le2^{\delta\mu(v)}$ by induction from the leaves.
At a leaf this follows from $1\le2^{\delta\mu(v)}$.
At a node of measure $\mu$ with two retained children,
Lemma~\ref{B:lem:branchfactor} gives
\[
 L(v)\le2^{\delta(\mu-\Delta_C)}+2^{\delta(\mu-\Delta_P)}
 =2^{\delta\mu}\bigl(2^{-\delta\Delta_C}+2^{-\delta\Delta_P}\bigr)
 \le2^{\delta\mu}.
\]
With just one retained child, its strict measure decrease suffices.
Since the root has measure at most $k$, there are at most $2^{\delta k}$
leaves. Every output is one of these leaves, so the same bound holds
even if identical families returned on different paths are counted
separately.

Let $N$ be the incidence length of the original input. The depth is at
most $N$, and every retained node lies on a path to a leaf. There are
therefore at most $(N+1)2^{\delta k}$ retained nodes. Reattaching the
pruned children increases this by at most a constant factor. This bounds
all recursive calls, including calls that return no output.

\smallskip\noindent\textbf{Finding flowers in polynomial time.}
For each layer $s$, enumerate every nonempty proper subset $C$ of one
of its members and form
$\mathcal F_s(C)=\{S\in\mathcal F_s:C\subseteq S\}$.
If this family has at least two members, compute its full intersection
$C^*$ and petal size $p^*=s-|C^*|$, then compare its size with $t_{p^*}$.
There are at most $2^d|\mathcal F|$ candidates over all layers.

This procedure finds every eligible petal size needed by the algorithm.
Indeed, if a flower $\mathcal Z$ has full core $C$, then it is contained
in the tested family $\mathcal F_s(C)$ and
$C\subseteq\bigcap\mathcal F_s(C)\subseteq\bigcap\mathcal Z=C$.
Thus the tested family has the same core and petal size and at least as
many members. We can consequently select the smallest eligible layer
and then the smallest eligible petal size. Using thresholds $2t_p$
instead determines which layers are almost sparse and hence computes
$\tau$. No step enumerates a number of objects proportional to $t_p$;
large thresholds are only compared with family sizes.

\smallskip\noindent\textbf{Exact arithmetic and total time.}
Containment tests, intersections, and reduction take polynomial time for
fixed $d$. Every current family has incidence length at most $N$.
The thresholds are integers, and the weights have a common denominator
$2A^{4d-4}$. Their binary representations have
$\mathcal O(d(\log d+\operatorname{bits}(\delta)))$ bits. Computing the
measure adds only polynomial overhead for the input budget, the family
sizes, and element indices. In particular, comparisons with zero can
be performed exactly, without rounding. Combining this cost with the
node bound gives
$2^{\delta k}\poly_d(|I|,\operatorname{bits}(\delta))$ time.

\smallskip\noindent\textbf{Frequency in a returned family.}
Every output is sparse. As proved in Lemma~\ref{lem:terminal-frequency},
any element belongs to at most one singleton and to fewer than $t_{s-1}$
sets of size $s\ge2$; otherwise these sets would form an eligible flower.
Its frequency is therefore at most
$T_d(\delta)=1+\sum_{p=1}^{d-1}t_p
=\mathcal O_d(\delta^{-(4d-4)})$.
Together with the preservation properties above, this proves every
claim of Theorem~\ref{B:thm:sparsify}.
\end{proof}

\section{Problem and Parameter Conventions}\label{app:problems}
This appendix collects the problem definitions and parameter conventions used in the paper. Unless stated otherwise, graphs are finite, simple, undirected, and unweighted. For a graph $G$, write $n=|V(G)|$ and $m=|E(G)|$. The notation $G-X$ means the induced graph on $V(G)\setminus X$.

A budget is an upper bound on the size of a solution, whereas a target is a lower bound on its score. Budgets, absolute satisfaction targets, and surplus parameters are nonnegative integers; numerical data, including signed coefficients when allowed, are encoded in binary. A \emph{decision} algorithm determines whether a feasible solution exists. A \emph{search} algorithm also returns a solution to the original instance. An \emph{exact-counting} algorithm returns the number of solutions specified in its statement, counting each subset or assignment once. In particular, counting solutions of size at most a budget includes nonminimal solutions. The use of auxiliary counts in a decision or search algorithm does not by itself give an exact-counting algorithm for the original problem.

\subsection{Covering and Forbidden-Subgraph Deletion}

\paragraph{Vertex Cover.}
Given a graph $G$ and a budget $k$, find a set $S\subseteq V(G)$ of size at most $k$ such that every edge has an endpoint in $S$. The parameter is $k$ (Theorem~\ref{thm:s4-vc-direct}). Equivalently, $G-S$ is an independent set, meaning that it has no edges.

\paragraph{Split Vertex Deletion.}
Given $G$ and a budget $k$, find $S\subseteq V(G)$ with $|S|\le k$ such that $G-S$ is a \emph{split graph}: its vertices can be partitioned into a clique and an independent set. A clique is a set of pairwise adjacent vertices; either part of the partition may be empty. The parameter is the deletion budget $k$ (Corollary~\ref{cor:split-vc}).

\paragraph{Hitting Set.}
Given a finite universe $U$, an explicitly listed family $\mathcal F$ of subsets of $U$, and a budget $k$, find $S\subseteq U$ with $|S|\le k$ such that $S\cap F\ne\varnothing$ for every $F\in\mathcal F$. In $d$-\textsc{Hitting Set}, each set in $\mathcal F$ has size at most $d$, where $d$ is fixed and the parameter is $k$. An empty family is hit by the empty set; a family containing the empty set has no hitting set. Section~\ref{sec:constraints} gives the algorithms and their solution-recovery guarantees.

\paragraph{Set Cover.}
Given a finite universe $U$, an indexed family $S_1,\ldots,S_q\subseteq U$, and a budget $b$, find an index set $A\subseteq\{1,\ldots,q\}$ with $|A|\le b$ and $\bigcup_{i\in A}S_i=U$. In the exact-counting version, count these index sets $A$. Equal sets at different indices remain distinct choices. The incidence-counting result uses $t=|U|+q$ as its running-time measure (Theorem~\ref{B:thm:coverincidence}); the universe-size parameterization discussed in the lower-bound comparisons instead uses $|U|$.

\paragraph{Finite-Obstruction Vertex Deletion.}
Fix a finite family $\mathcal A$ of graphs. Given $G$ and a budget $k$, find $S\subseteq V(G)$ with $|S|\le k$ such that $G-S$ has no induced subgraph isomorphic to any member of $\mathcal A$. Thus every forbidden induced copy must lose at least one vertex. The parameter is $k$, and $\mathcal A$ is fixed (Corollary~\ref{B:cor:deletion}).

\paragraph{Cluster Vertex Deletion.}
Given $G$ and $k$, delete at most $k$ vertices so that every remaining connected component is a clique. This is finite-obstruction vertex deletion with $\mathcal A=\{P_3\}$, where $P_3$ is the path on three vertices. The parameter is $k$.

\paragraph{Tournament Feedback Vertex Set.}
A \emph{tournament} is a directed graph with exactly one of the arcs $u\to v$ and $v\to u$ for every pair of distinct vertices. Given a tournament and $k$, delete at most $k$ vertices so that the remaining directed graph has no directed cycle. In a tournament this is equivalent to hitting every directed triangle, so it is an instance of $3$-\textsc{Hitting Set}. The parameter is $k$.

\subsection{Coloring and Structural Parameters}

\paragraph{Coloring and List Coloring.}
Fix an integer $q\ge2$ and write $[q]=\{1,\ldots,q\}$. A \emph{proper $q$-coloring} of $G$ is a map $\alpha:V(G)\to[q]$ such that $\alpha(u)\ne\alpha(v)$ whenever $uv\in E(G)$. The $q$-\textsc{Coloring} problem asks whether such a map exists. In \textsc{List} $q$-\textsc{Coloring}, each vertex also has a list $L(v)\subseteq[q]$, and we require $\alpha(v)\in L(v)$. Ordinary coloring is the special case $L(v)=[q]$ for every vertex. The number of colors $q$ is fixed in our results.

\paragraph{Vertex-Cover Number.}
The vertex-cover number is the minimum size of a vertex cover of $G$. Corollary~\ref{cor:coloring-vc} uses this minimum size as the parameter $k$, for both coloring problems. A vertex cover need not be supplied as part of the input.

\paragraph{Treedepth and Modulators.}
An \emph{elimination forest} of $H$ is a rooted forest on $V(H)$ in which the endpoints of every edge of $H$ are related as ancestor and descendant. Its height is the maximum number of vertices on a root-to-leaf path. The \emph{treedepth} $\operatorname{td}(H)$ is the minimum such height; the empty graph has treedepth zero. For a fixed integer $d\ge1$, a \emph{treedepth-$d$ modulator} is a set $X$ such that $\operatorname{td}(G-X)\le d$. The coloring result in Corollary~\ref{cor:q-coloring-treedepth} uses $k=\min\{|X|:\operatorname{td}(G-X)\le d\}$, with both $q$ and $d$ fixed. A modulator need not be supplied. When $d=1$, the remaining graph is independent, so this parameter is exactly the vertex-cover number.

\subsection{Domination and Connected Solutions}
For the connected domination, connected cover, and Steiner tree algorithms in Section~\ref{sec:connectivity}, the running-time measure is the graph order $n$. We use $b$ for the requested solution budget to distinguish it from this measure.

\paragraph{Dominating Set and Total Dominating Set.}
A \emph{dominating set} is a set $D\subseteq V(G)$ such that every vertex belongs to $D$ or has a neighbor in $D$. A \emph{total dominating set} requires every vertex to have a neighbor in $D$, including the vertices of $D$ themselves. Each problem asks for such a set of size at most $b$. In particular, a graph with an isolated vertex has no total dominating set. The exact-counting versions count all qualifying subsets of size at most $b$ (Corollary~\ref{B:cor:domination}).

\paragraph{Connected Dominating Set.}
Find a dominating set $D$ with $|D|\le b$ such that the induced graph $G[D]$ is connected. The empty set is admitted only when $G$ is empty.

\paragraph{Connected Vertex Cover.}
Find a vertex cover $S$ with $|S|\le b$ such that $G[S]$ is connected when $S$ is nonempty. We admit the empty cover for an edgeless graph. The connectivity algorithm uses $n$ as its measure; the separate parameterized-complexity comparison uses the requested cover budget.

\paragraph{Steiner Tree.}
Given $G$, a terminal set $R\subseteq V(G)$, and a budget $b$, find a tree subgraph of $G$ that contains every terminal and has at most $b$ edges. The tree may also contain vertices outside $R$ and need not be induced. If $R$ is empty, the empty solution is admitted; a single terminal needs no edge. The algorithm in Theorem~\ref{B:thm:cutcount} uses $n$ as its measure, rather than $|R|$ or $b$.

\subsection{Spanning Trees and Cycle Deletion}

\paragraph{Max Leaf Spanning Tree.}
Given $G$ and a target $k$, find a spanning tree with at least $k$ leaves, where a leaf has degree one in the tree. The parameter is the leaf target $k$ (Theorem~\ref{B:thm:maxleaf}). A one-vertex tree has zero leaves and a two-vertex tree has two. A disconnected nonempty graph has no spanning tree.
\subsection{Satisfiability and Clause-Satisfaction Targets}

\paragraph{SAT and Exact Counting.}
A Boolean variable takes a value in $\{0,1\}$. A \emph{literal} is a variable or its negation, a \emph{clause} is a disjunction of literals, and a formula in \emph{conjunctive normal form} (CNF) is a conjunction of clauses. The width of a clause is its number of literals, after repeated literals within that clause are removed. In $d$-\textsc{SAT}, every clause has width at most the fixed integer $d$. The decision problem asks for an assignment satisfying every clause; the exact-counting problem counts satisfying assignments to the specified variables. The SAT assumptions distinguish the number of variables from the number of clauses as their running-time measure.

\paragraph{Min-Weight SAT.}
Given a CNF formula and a budget $k$, find a satisfying assignment that sets at most $k$ variables to one. Here \emph{weight} means the number of variables set to one, not a list of numerical weights supplied with the input. In \textsc{Min-Weight} $d$-\textsc{SAT}, the clause width is at most the fixed integer $d$, and the parameter is $k$. This is the problem used in the comparison with hitting sets in Section~\ref{sec:hs-minweight-boundary}.

\paragraph{MaxSAT with an Absolute Target.}
The input is an explicitly listed, unweighted multiset of clauses and an integer target $K$. The score of an assignment is the number of clause occurrences it satisfies, and the question is whether its score can be at least $K$. The parameter is the absolute target $K$. Repeated clauses count separately; repeating a literal within one clause does not increase its contribution. An empty clause is always false and may be discarded in this version. A clause containing both a variable and its negation is always true and contributes one.

\paragraph{MaxSAT Above Half.}
Here all $m$ input clause occurrences are nonempty, and the target is $\lceil m/2\rceil+k$. The parameter $k$ is the additional number of satisfied clauses requested beyond the baseline $\lceil m/2\rceil$; it is not the total target. Every nonempty clause is satisfied with probability at least one half by a uniformly random assignment, which explains this baseline. Clauses may have arbitrary width unless a fixed width bound $d$ is specified. Theorem~\ref{S:thm:main} covers the absolute-target, above-half, and fixed-width versions. Empty clauses are excluded from the above-half input convention because they would change the meaning of its baseline.

\begingroup\color{black}
\section{A Compendium of Further Applications}\label{app:problem-compendium}
We give short reductions for further problems. Throughout this appendix, a subexponential bound in a parameter $p$ means $2^{o(p)}|I|^{O(1)}$, where $I$ is the original input. Each reduction specifies the parameter and the SAT assumption it uses.

\subsection{Hitting small obstructions}
The next applications use the deterministic algorithm for fixed-rank \textsc{Hitting Set} from Section~\ref{sec:constraints} under the Quantitative $d$-SAT Assumption. In each case the parameter $k$ is the number of objects that may be changed or deleted. We enumerate the witnesses in polynomial time and put the removable objects of each witness into a set. An empty set certifies a no-instance.

\paragraph{\textsc{Convex Recoloring of Trees}.}
Recolor at most $k$ vertices of a colored tree so that each color induces a connected subtree. Two colors cannot both keep their current vertices if their spanning subtrees intersect. Such an intersection is witnessed by a path between two vertices of one color meeting a path between two vertices of the other. Either path may be a singleton. Hit the at most four endpoints of every witness. The subtrees spanned by the vertices of each color that we keep are now pairwise disjoint. Color each subtree with its own color, then extend these colors to the remaining vertices by repeatedly coloring a vertex from a colored neighbor. Only vertices in the hitting set can change color.

\paragraph{\textsc{Maximum Agreement Subtree}.}
Given leaf-labeled phylogenetic trees on the same taxa, delete at most $k$ taxa so that the induced trees agree. Rooted binary trees are determined by their restrictions to triples of leaves, and unrooted binary trees by their restrictions to quartets. List every triple or quartet on which two input trees disagree. Deleting a taxon outside a witness leaves that disagreement intact. Conversely, once every witness has been hit, the remaining trees agree on every restriction and hence agree. The resulting ranks are three and four.

\paragraph{\textsc{Taxon and Character Deletion to Perfect Phylogeny}.}
Consider complete binary character data and an unrooted perfect phylogeny. Two characters are incompatible precisely when four taxa display all four pairs of states, and pairwise compatibility suffices. For each such choice of four rows and two columns, form a set of its permitted deletions. The rank is four for taxon deletion, two for character deletion, and six when both are allowed. A hitting set removes all incompatible pairs from the surviving matrix.

\paragraph{\textsc{Deletion to Single-Peakedness} and \textsc{Deletion to Single-Crossingness}.}
The finite forbidden-subprofile characterizations for strict complete rankings are due to \href{https://bse.eu/research/working-papers/characterization-single-peaked-preferences}{Ballester and Haeringer} and \href{https://research.tue.nl/p/en/research-outputs/a-characterization-of-the-single-crossing-domain}{Bredereck, Chen, and Woeginger}, respectively. Enumerate their occurrences. A forbidden subprofile survives precisely when all its voters and candidates survive. Each occurrence therefore gives a bounded-size set of permitted voters and candidates to delete. Hitting these sets solves the deletion problem with the same budget.

\paragraph{\textsc{Pairwise Multiclass Linear Separation}.}
Delete at most $k$ labeled points in fixed dimension $b$ so that each pair of classes is strictly linearly separable. For a finite input, scale a strict separator to have margin at least one. Its coefficients and offset are $b+1$ real variables. By Helly's theorem, infeasibility for a pair of classes is witnessed by at most $b+2$ point inequalities. Enumerate and hit these witnesses across all pairs. Each surviving pair then admits its own separator.

\paragraph{\textsc{Database Tuple Responsibility}.}
Fix a positive Boolean conjunctive query with $a$ atoms and a designated tuple $t$. Delete at most $k$ other permitted tuples so that the query remains true but becomes false upon removal of $t$. Enumerate all query witnesses, each using at most $a$ tuples. Guess a witness containing $t$ that will survive and protect its tuples. Hit every witness avoiding $t$ using deletable, unprotected tuples. Any solution preserves some guessed witness, and any returned hitting set makes $t$ necessary. The number of guesses is polynomial for the fixed query.

\subsection{Small SAT encodings}
For the following problems it suffices to assume subexponential decision SAT at every fixed width. A formula on $O(k)$ variables gives the required running time. We use linear-size binary addition trees for cardinality and recover a satisfying assignment by fixing variables one at a time.

\paragraph{Bounded-frequency $d$-\textsc{Set Packing}.}
Suppose every set has size at most $d$ and every element occurs in at most $f$ sets, for fixed $d,f$. Include all empty sets up to the target and adjust $k$. A maximal packing either reaches the remaining target or has a union of at most $d(k-1)$ elements meeting every remaining set. There are then at most $df(k-1)$ candidates. Use a variable per candidate, forbid intersecting pairs, and require at least $k$ selections.

\paragraph{\textsc{Kidney Exchange}.}
Consider exchanges consisting of vertex-disjoint directed cycles of length two or three in a compatibility digraph of fixed maximum outdegree. The target $k$ counts patients covered. Enumerate the short cycles and take a maximal packing. If it covers fewer than $k$ vertices, every candidate cycle meets one of those vertices. At most constantly many cycles of length at most three pass through any vertex, since such a cycle can be traversed from that vertex by at most three outgoing choices. Thus $O(k)$ cycle variables suffice. Forbid intersecting cycles and sum their lengths to test the target.

\paragraph{\textsc{Maximum-Duo Preservation String Mapping} and \textsc{Color-Preserving Graph Matching}.}
In two anagrams, or in two simple vertex-colored graphs with matching color multiplicities, seek a color-preserving bijection preserving at least $k$ directed consecutive pairs or graph edges, respectively. Suppose each color occurs at most a fixed number $b$ of times. Call a source pair eligible if a target pair has the required colors in the required order (in either order for an undirected edge). Under independent uniform bijections within color classes, each eligible pair is preserved with probability at least $1/b^2$, including when its endpoints have the same color. With at least $b^2 k$ eligible pairs, conditional expectation constructs the desired bijection. Otherwise $O_b(k)$ colors participate. Choose one of at most $b!$ permutations for each such color, test preservation for each eligible pair, and count the successes. Extend the bijection arbitrarily on the other colors.

\paragraph{\textsc{Minimum Bounded Chain}.}
Choose at most $k$ triangles of a simplicial complex whose mod-two boundary is a prescribed cycle. Suppose each edge lies in at most three triangles and at most $Ck$ edges lie in three, for a fixed $C$. Each edge gives a parity equation on its incident triangle variables. Unary and binary equations can be propagated, reporting a contradiction or leaving components with two complementary assignments and known costs. For a component outside the ternary equations take its cheaper assignment. At most $3Ck$ components remain. Subtract their cheaper costs from the budget. For any fixed $B$, at most $k/B$ components can pay an extra cost greater than $B$. Guess their identities among the $3Ck$ components and fix all other expensive choices to their cheaper assignment. This costs $2^{O_C(k\log B/B)}$ guesses for large $B$. The remaining parity tests and cost counter use $O_{B,C}(k)$ variables, since every unfixed extra cost is at most $B$. Taking $B$ sufficiently large for each desired saving gives subexponential search by the parameter choice in Section~\ref{sec:assumptions}.

\paragraph{\textsc{Maximum 2-Edge-Colorable Subgraph}.}
The budget $k$ counts discarded edges. Each deleted edge removes at most two units of excess degree, so reject if $\sum_v\max(0,\deg(v)-2)>2k$. Components of maximum degree two require one deletion per odd cycle and none otherwise. In the other components, decompose the edges into maximal chains with internal vertices of degree two. There are $O(k)$ chains: the total degree of the vertices of degree at least three is at most three times the excess, and each chain in these components meets such a vertex. For each chain tabulate the cheapest extension of its two end-edge states (deleted, red, or blue) by a path dynamic program. Every feasible pair of end states costs at most three deletions: besides the prescribed end deletions, one interior deletion suffices to break a parity conflict. Short chains can be checked directly. Use a constant-size table per chain, forbid equal surviving colors at a common endpoint, and check the total cost. The assignment and the stored chain extensions recover the edges.

\subsection{Domination and connectivity}
Here we use the Counting $d$-SAT Assumption and the algorithms of Section~\ref{sec:connectivity}. The parameters differ between the two applications.

\paragraph{\textsc{Nonblocker}.}
Find at least $k$ vertices whose complement dominates the input graph. Discard isolated vertices, which are forced into the dominating set. In each remaining component take a spanning tree. Each part of its bipartition dominates the tree, so the larger part can be placed in the nonblocker. If at least $2k$ vertices remain, this already supplies a solution. Otherwise run the deterministic graph-order domination algorithm on fewer than $2k$ vertices, ask for a dominating set of size at most $|V|-k$, and take its complement. This gives deterministic subexponential search in $k$.

\paragraph{\textsc{Graph Motif}.}
In an $n$-vertex colored graph find a connected set $S$ with prescribed color multiplicities. Impose one cardinality counter on each color class. Since the classes partition the vertices, the counters together use $O(n)$ variables and extend each selection uniquely. For a nonempty motif, guess a root in $S$ and assign the vertices of $S$ to two sides with the root on the first side and no edge crossing. A set with $c$ components admits $2^{c-1}$ such assignments. The parity and isolation argument of Section~\ref{sec:connectivity} therefore gives randomized subexponential search in $n$.
\paragraph{\textsc{Weakly Connected Dominating Set}.}
Find a dominating set $S$ of size at most the budget such that the spanning subgraph consisting of all edges incident with $S$ is connected. For nonempty $S$ this is equivalent to domination in $G$ and connectivity of $G^2[S]$. Indeed, every outside vertex attaches to $S$, and consecutive visits to $S$ along an incident-edge path are at distance at most two. Conversely, each edge of $G^2[S]$ lifts to such a path. Use the consistent-cut clauses on $G^2[S]$. Give each vertex an optional marker allowed precisely when its closed neighborhood in $G$ misses $S$. For a guessed selected root and a fixed $S$, the number of extensions is $2^{c-1+u}$, where $c$ counts components of $G^2[S]$ and $u$ counts undominated vertices. Parity recognizes the feasible sets. These checks use $O(n)$ variables on $n$ vertices even when $G^2$ is dense. Isolating the selection gives randomized subexponential search in $n$.

\par\endgroup

\end{document}